\documentclass[11pt]{article}

\usepackage[margin=1in]{geometry}

\usepackage{fullpage}
\usepackage[utf8]{inputenc}
\usepackage[english]{babel}
\usepackage[shortlabels]{enumitem}
\usepackage{mathtools,
  booktabs,
  braket,
  mathrsfs,
  latexsym,
  epsfig,
  xcolor,
  url,
  setspace,
  graphics,
  lipsum,
  float,
  lineno,
  placeins
}
\usepackage{subfigure}
\usepackage{float}
\usepackage{pdflscape}
\newcommand{\bland}{\begin{landscape}}
\newcommand{\eland}{\end{landscape}}
\usepackage[linesnumbered,ruled,vlined]{algorithm2e}
\usepackage{longtable,booktabs}
\usepackage{threeparttable}

\usepackage[flushmargin]{footmisc}
\definecolor{CardinalRed}{cmyk}{0,1,0.65,0.34} %
\definecolor{LinkNavy}{HTML}{1F3A5F}   %
\usepackage[colorlinks, linkcolor=CardinalRed, citecolor=CardinalRed, urlcolor=CardinalRed, hyperfootnotes=false]{hyperref}
\setdisplayskipstretch{1}          %
\makeatletter
\g@addto@macro\normalsize{%
  \setlength\abovedisplayskip{6.875pt plus 1.25pt minus 1.25pt}%
  \setlength\belowdisplayskip{6.875pt plus 1.25pt minus 1.25pt}%
  \setlength\abovedisplayshortskip{3pt plus 1.25pt}%
  \setlength\belowdisplayshortskip{5pt plus 1.25pt minus 0.6pt}}
\makeatother

\makeatletter
\def\maxwidth{\ifdim\Gin@nat@width>\linewidth\linewidth\else\Gin@nat@width\fi}
\def\maxheight{\ifdim\Gin@nat@height>\textheight\textheight\else\Gin@nat@height\fi}
\makeatother

\setkeys{Gin}{width=\maxwidth,height=\maxheight,keepaspectratio}

\makeatletter\newcommand{\assumpart}[2]{\textup{(#1)}\protected@edef\@currentlabel{\theassum(#1)}\label{#2}}\makeatother   %

\newcommand{\burl}[1]{\textcolor{blue}{\url{#1}}}

\usepackage[round]{natbib}
\usepackage{multibib}\newcites{SM}{References}   %

\usepackage[T1]{fontenc}   %
\usepackage{lmodern}
\usepackage{microtype}

\usepackage{todonotes}

\makeatletter
\providecommand\@dotsep{5}
\def\listtodoname{List of Todos}
\def\listoftodos{\@starttoc{tdo}\listtodoname}
\makeatother

\graphicspath{{./graphs/}}%

\usepackage{caption}   %
\usepackage[figuresright]{rotating}
\usepackage{titlesec}
\titlelabel{\thetitle.\ }
\usepackage{etoc}                 %
\usepackage{etoolbox}
\makeatletter\patchcmd{\l@section}{1.5em}{2.6em}{}{}\patchcmd{\l@subsection}{2.3em}{3.4em}{}{}\patchcmd{\l@subsubsection}{3.2em}{4.4em}{}{}\makeatother   %

\usepackage{titling}
\usepackage{titlesec}
\titleformat{\section}
{\normalfont\fontsize{15}{15}\bfseries}{\thesection.}{0.5em}{}

\newenvironment{itemize*}%
  {\begin{itemize}%
    \setlength{\itemsep}{0pt}%
    \setlength{\parskip}{0pt}}%
  {\end{itemize}}
\newenvironment{enumerate*}%
  {\begin{enumerate}%
    \setlength{\itemsep}{0pt}%
    \setlength{\parskip}{0pt}}%
  {\end{enumerate}}

\usepackage{
  amscd,
  amsfonts,
  amsmath,
  amssymb,
  amsbsy,
  amsthm,
  bm, %
  dsfont,
  cancel, %
  latexsym,
  mathtools,
  graphicx,
  xcolor,
  xargs
}

\usepackage{longtable}

\newcommand{\beq}{\begin{equation}}
\newcommand{\eeq}{\end{equation}}

\newcommand*\Bigpar[1]{\left( #1 \right )}

\newcommand{\ba}{\begin{array}}
\newcommand{\ea}{\end{array}}
\newcommand{\be}{\begin{enumerate}}
\newcommand{\ee}{\end{enumerate}}
\newcommand{\bi}{\begin{itemize}}
\newcommand{\ei}{\end{itemize}}
\newcommand{\bs}{\begin{align}\begin{split}\nonumber}
\newcommand{\bsnumber}{\begin{align}\begin{split}}
\newcommand{\es}{\end{split}\end{align}}

\newcommandx{\deriv}[2][1=x,2=f]{\nabla \, #2 \Bigpar{ #1 } }

\renewcommand{\to}{{\rightarrow}}

\newcommand\frakfamily{\usefont{U}{yfrak}{m}{n}}
\DeclareTextFontCommand{\textfrak}{\frakfamily}

\newcommand{\argmin}{\operatornamewithlimits{arg\,min}}

\renewcommand{\to}{{\rightarrow}}

\newcommand{\E}{\mathbb{E}} %
\providecommand{\argmin}{\mathop{\rm argmin}}

\newcommand{\Var}[1]{\mathbb{V}\left[#1\right]}

\def\ind{\ensuremath{\perp\!\!\!\perp}\xspace}

\newcommand{\hyp}[2]{
\ensuremath{H_0:#1 \ifhmode\quad\text{versus}\quad\fi\text{ vs. } H_1:#2}}

\newcommandx{\uniff}[1][1={a,b}]{\textrm{Unif}\left({#1}\right)}
\newcommandx{\unifd}[1][1={a,\ldots,b}]{\textrm{Unif}\left\{{#1}\right\}}
\newcommandx{\dunif}[3][1=x,2=a,3=b]{\frac{I(#2<#1<#3)}{#3-#2}}
\newcommandx{\dunifd}[3][1=x,2=a,3=b]{\frac{I(#2\le#1\le#3)}{#3-#2+1}}
\newcommandx{\punif}[3][1=x,2=a,3=b]{
\begin{cases} 0 & #1 < #2 \\ \frac{#1-#2}{#3-#2} & #2 < #1 < #3 \\ 1 & #1 > #3\\\end{cases}}
\newcommandx{\punifd}[3][1=x,2=a,3=b]{
\begin{cases} 0 & #1 < #2\\ \frac{\lfloor#1\rfloor-#2+1}{#3-#2} & #2 \le #1 \le #3 \\ 1 & #1 > #3\\ \end{cases}}

\newcommandx\bern[1][1=p]{\textrm{Bern}\left({#1}\right)}
\newcommandx\dbern[2][1=x,2=p]{#2^{#1} \left(1-#2\right)^{1-#1}}
\newcommandx\pbern[2][1=x,2=p]{\left(1-#2\right)^{1-#1}}

\newcommandx\bin[1][1={n,p}]{\textrm{Bin}\left(#1\right)}
\newcommandx\dbin[3][1=x,2=n,3=p]{\binom{#2}{#1}#3^#1\left(1-#3\right)^{#2-#1}}

\newcommandx\mult[1][1={n,p}]{\textrm{Mult}\left(#1\right)}
\newcommandx\dmult[3][1=x,2=n,3=p]{\frac{#2!}{#1_1!\ldots#1_k!}#3_1^{#1_1}\cdots#3_k^{#1_k}}

\newcommandx\hyper[1][1={N,m,n}]{\textrm{Hyp}\left({#1}\right)}
\newcommandx\dhyper[4][1=x,2=N,3=m,4=n]{\frac{\binom{#3}{#1}\binom{#2-#3}{#4-#1}}{\binom{#2}{#4}}}

\newcommandx\nbin[1][1={r,p}]{\textrm{NBin}\left({#1}\right)}
\newcommandx\dnbin[3][1=x,2=r,3=p]{\binom{#1+#2-1}{#2-1}#3^#2(1-#3)^#1}
\newcommandx\pnbin[3][1=x,2=r,3=p]{I_#3(#2,#1+1)}

\newcommandx\geo[1][1=p]{\textrm{Geo}\left(#1\right)}
\newcommandx\dgeo[2][1=x,2=p]{#2(1-#2)^{#1-1}}
\newcommandx\pgeo[2][1=x,2=p]{1-(1-#2)^#1}

\newcommandx\pois[1][1=\lambda]{\textrm{Po}\left({#1}\right)}
\newcommandx\dpois[2][1=x,2=\lambda]{\frac{#2^#1 e^{-#2}}{#1!}}
\newcommandx\ppois[2][1=x,2=\lambda]{e^{-#2}\sum_{i=0}^#1\frac{#2^i}{i!}}

\newcommandx\normall[1][1={\mu,\sigma^2}]{\mathcal{N}\left({#1}\right)}
\newcommandx\dnormall[3][1=x,2=\mu,3=\sigma]%
  {\frac{1}{#3\sqrt{2\pi}}\exp \Bigpar{-\frac{\left(#1-#2\right)^2}{2 #3^2}}}
\newcommandx\pnormall[1][1=x]{\Phi\left({#1}\right)}
\newcommandx\qnormall[1]{\Phi^{-1}\left({#1}\right)}

\newcommandx\mvn[1][1={\mu,\Sigma}]{\mathrm{MVN}\left({#1}\right)}

\newcommandx\ex[1][1=\lambda]{\textrm{Exp}\left(#1\right)}
\newcommandx\dex[2][1=x,2=\lambda]{#2e^{-#1 #2}}
\newcommandx\pex[2][1=x,2=\lambda]{1-e^{-#1 #2}}

\newcommandx\gam[1][1={\alpha,\lambda}]{\textrm{Gamma}\left({#1}\right)}
\newcommandx\dgamma[3][1=x,2=\alpha,3=\lambda]%
  {\frac{#3^{#2}}{\Gamma\left( #2 \right)} #1^{#2-1}e^{-#3#1}}

\newcommandx\invgamma[1][1={\alpha,\beta}]{\textrm{InvGamma}\left({#1}\right)}
\newcommandx\dinvgamma[3][1=x,2=\alpha,3=\beta]%
{\frac{#3^{#2}}{\Gamma\left(#2\right)}#1^{-#2-1}e^{-#3/#1}}
\newcommandx\pinvgamma[3][1=x,2=\alpha,3=\beta]%
{\frac{\Gamma\left(#2,\frac{#3}{#1}\right)}{\Gamma\left(#2\right)}}

\newcommandx\bet[1][1={\alpha,\beta}]{\textrm{Beta}\left(#1\right)}
\newcommandx\dbeta[3][1=x,2=\alpha,3=\beta]
{\frac{\Gamma\left(#2+#3\right)}{\Gamma\left(#2\right)\Gamma\left(#3\right)}#1^{#2-1}\left(1-#1\right)^{#3-1}}

\newcommandx\dir[1][1={\alpha}]{\textrm{Dir}\left(#1\right)}
\newcommandx\ddir[3][1=x,2=\alpha]{\frac{\Gamma\left(\sum_{i=1}^k #2_i\right)}{\prod_{i=1}^k\Gamma\left(#2_i\right)}\prod_{i=1}^k #1_i^{#2_i-1}}

\newcommandx\weibull[1][1={\alpha}]{\textrm{Dir}\left(#1\right)}
\newcommandx\dweibull[3][1=x,2=\lambda,3=k]{\frac{#3}{#2}
\left(\frac{#1}{#2}\right)^{#3-1} e^{-(#1/#2)^k}}

\newcommandx\chisq[1][1=k]{\chi_{#1}^2}

\newcommandx\zet[1][1=s]{\textrm{Zeta}\left(#1\right)}
\newcommandx\dzeta[2][1=x,2=s]{\frac{#1^{-#2}}{\zeta\left(#2\right)}}

\newtheoremstyle{mystyle}%
  {}%
  {}%
  {}%
  {}%
  {\sffamily \bfseries }%
  {.}%
  {.5em}%
  {\thmname{#1}\thmnumber{ #2}\thmnote{ (#3)}}%

\theoremstyle{mystyle}

\newtheorem{thm}{Theorem}[section]
\newtheorem{assum}{Assumption}

\newtheorem{cor}[thm]{Corollary}

\newtheorem{lem}[thm]{Lemma}

\newtheorem{prop}[thm]{Proposition}

\newtheorem{rem}[thm]{Remark}

\renewenvironment{proof}{\noindent{\bf Proof}\hspace*{1em}}{\qed\bigskip\\}
\newenvironment{proof-sketch}{\noindent{\bf Sketch of Proof}
  \hspace*{1em}}{\qed\bigskip\\}
\newenvironment{proof-idea}{\noindent{\bf Proof Idea}
  \hspace*{1em}}{\qed\bigskip\\}
\newenvironment{proof-of-lemma}[1][{}]{\noindent{\bf Proof of Lemma {#1}}
  \hspace*{1em}}{\qed\bigskip\\}
\newenvironment{proof-of-proposition}[1][{}]{\noindent{\bf
    Proof of Proposition {#1}}
  \hspace*{1em}}{\qed\bigskip\\}
\newenvironment{proof-of-theorem}[1][{}]{\noindent{\bf Proof of Theorem {#1}}
  \hspace*{1em}}{\qed\bigskip\\}
\newenvironment{inner-proof}{\noindent{\bf Proof}\hspace{1em}}{
  $\bigtriangledown$\medskip\\}
\newenvironment{proof-attempt}{\noindent{\bf Proof Attempt}
  \hspace*{1em}}{\qed\bigskip\\}
\newenvironment{proofof}[1]{\noindent{\bf Proof} of {#1}:
  \hspace*{1em}}{\qed\bigskip\\}

\usepackage{array}
\newcolumntype{L}[1]{>{\raggedright\let\newline\\\arraybackslash\hspace{0pt}}m{#1}}
\newcolumntype{C}[1]{>{\centering\let\newline\\\arraybackslash\hspace{0pt}}m{#1}}
\newcolumntype{R}[1]{>{\raggedleft\let\newline\\\arraybackslash\hspace{0pt}}m{#1}}

\usepackage{multirow}

\def\E{\mathbb{E}} %

\usepackage{tabularx}
\usepackage{tikz}
\usetikzlibrary{arrows.meta,positioning}
\graphicspath{{./figs/}}%
\newcolumntype{L}[1]{>{\raggedright\arraybackslash}p{#1}}
\newcolumntype{Y}{>{\raggedright\arraybackslash}X}

\newcommand{\Prb}{\mathbb{P}}
\renewcommand{\ind}{\mathbf{1}}   %
\renewcommand{\to}{\rightarrow}   %
\newcommand{\Tset}{\mathcal{T}}
\newcommand{\Cset}{\mathcal{C}}
\newcommand{\Mset}{\mathcal{M}}
\newcommand{\Hset}{\mathcal{H}}
\newcommand{\vect}[1]{\boldsymbol{#1}}

\newcommand{\op}{o_p(1)}

\newcommand{\nwplain}[1]{\ifcase\numexpr#1\relax zero\or one\or two\or three\or four\or five\or six\or seven\or eight\or nine\or ten\else#1\fi}
\newcommand{\Nwplain}[1]{\ifcase\numexpr#1\relax Zero\or One\or Two\or Three\or Four\or Five\or Six\or Seven\or Eight\or Nine\or Ten\else#1\fi}
\renewcommand{\topfraction}{0.9}\renewcommand{\textfraction}{0.07}\renewcommand{\floatpagefraction}{0.8}



\newcommand{\auditAJPSArticles}{218}

\newcommand{\auditAPSRArticles}{257}

\newcommand{\auditAllFormsArticles}{646}
\newcommand{\auditAllFormsContrasts}{1{,}817}

\newcommand{\auditAllFormsShareCM}{15.4}
\newcommand{\auditAllFormsShareEM}{82.8}
\newcommand{\auditAllFormsShareEMproc}{49.9}
\newcommand{\auditAllFormsShareEither}{9.6}
\newcommand{\auditAllFormsShareMainPre}{33.7}

\newcommand{\auditAllFormsSharePre}{5.4}

\newcommand{\auditArtCM}{151}

\newcommand{\auditArtEMdesc}{172}
\newcommand{\auditArtEMproc}{302}
\newcommand{\auditArtMulti}{249}

\newcommand{\auditArtNC}{22}

\newcommand{\auditArtShareCM}{32.5}

\newcommand{\auditArtShareEMdesc}{37.1}
\newcommand{\auditArtShareEMproc}{65.1}
\newcommand{\auditArtShareMultiMixed}{60.6}
\newcommand{\auditArtShareNC}{4.7}

\newcommand{\auditArticlesWithComparison}{698}

\newcommand{\auditBinaryN}{496}

\newcommand{\auditCM}{206}

\newcommand{\auditContinuousN}{528}
\newcommand{\auditContrastArticles}{464}
\newcommand{\auditContrasts}{1{,}024}

\newcommand{\auditDiagItemArticles}{582}
\newcommand{\auditDiagItems}{6{,}001}

\newcommand{\auditEMDescriptive}{268}

\newcommand{\auditEMProcess}{523}

\newcommand{\auditExcludedModNotLabelled}{101}

\newcommand{\auditFlagsAny}{255}
\newcommand{\auditFlagsLongReason}{254}

\newcommand{\auditInteractionArticles}{454}
\newcommand{\auditInteractionContrasts}{993}
\newcommand{\auditJOPArticles}{370}

\newcommand{\auditKeptArticles}{464}
\newcommand{\auditKeptN}{1{,}024}
\newcommand{\auditKeptNCN}{27}
\newcommand{\auditKeptShareAllForms}{56.4}
\newcommand{\auditKeptShareCM}{20.1}
\newcommand{\auditKeptShareEM}{77.2}
\newcommand{\auditKeptShareEMproc}{51.1}
\newcommand{\auditKeptShareEither}{12.4}
\newcommand{\auditKeptShareMainPre}{33.2}

\newcommand{\auditKeptSharePre}{6.2}

\newcommand{\auditModTypeConcurrent}{38.3}

\newcommand{\auditModTypeSample}{149}
\newcommand{\auditModTypeUnclear}{17.4}

\newcommand{\auditMtAllArt}{123}
\newcommand{\auditMtAllBase}{14.8}
\newcommand{\auditMtAllConc}{38.3}

\newcommand{\auditMtAllCtx}{16.1}
\newcommand{\auditMtAllFixed}{13.4}
\newcommand{\auditMtAllN}{149}
\newcommand{\auditMtAllUnk}{17.4}
\newcommand{\auditMtCMBase}{6.7}
\newcommand{\auditMtCMConc}{43.3}

\newcommand{\auditMtCMCtx}{20.0}
\newcommand{\auditMtCMFixed}{13.3}
\newcommand{\auditMtCMN}{30}
\newcommand{\auditMtCMUnk}{16.7}
\newcommand{\auditMtEMdescBase}{15.8}
\newcommand{\auditMtEMdescConc}{31.6}

\newcommand{\auditMtEMdescCtx}{15.8}
\newcommand{\auditMtEMdescFixed}{13.2}
\newcommand{\auditMtEMdescN}{38}
\newcommand{\auditMtEMdescUnk}{23.7}
\newcommand{\auditMtEMprocBase}{17.5}
\newcommand{\auditMtEMprocConc}{40.0}

\newcommand{\auditMtEMprocCtx}{15.0}
\newcommand{\auditMtEMprocFixed}{12.5}
\newcommand{\auditMtEMprocN}{80}
\newcommand{\auditMtEMprocUnk}{15.0}
\newcommand{\auditMtNCN}{1}
\newcommand{\auditNC}{27}

\newcommand{\auditNCConceptBothAffected}{15}

\newcommand{\auditNCConceptStated}{11}

\newcommand{\auditOtherFormArticles}{68}
\newcommand{\auditOtherFormN}{114}
\newcommand{\auditOtherFormNCN}{0}
\newcommand{\auditOtherFormShareAllForms}{6.3}
\newcommand{\auditOtherFormShareCM}{9.6}
\newcommand{\auditOtherFormShareEM}{90.4}
\newcommand{\auditOtherFormShareEMproc}{48.2}
\newcommand{\auditOtherFormShareEither}{3.5}
\newcommand{\auditOtherFormShareMainPre}{41.2}

\newcommand{\auditOtherFormSharePre}{0.9}

\newcommand{\auditPdAArtMainPre}{18.4}

\newcommand{\auditPdFArtMainPre}{41.7}

\newcommand{\auditRetainedComparisons}{2{,}210}

\newcommand{\auditShareBeyondDescription}{71.2}

\newcommand{\auditShareCM}{20.1}

\newcommand{\auditShareMainPretrend}{33.2}

\newcommand{\auditSharePretrend}{6.2}

\newcommand{\auditSplitArticles}{342}
\newcommand{\auditSplitN}{679}
\newcommand{\auditSplitNCN}{5}
\newcommand{\auditSplitShareAllForms}{37.4}
\newcommand{\auditSplitShareCM}{9.3}
\newcommand{\auditSplitShareEM}{90.0}
\newcommand{\auditSplitShareEMproc}{48.5}
\newcommand{\auditSplitShareEither}{6.5}
\newcommand{\auditSplitShareMainPre}{33.3}

\newcommand{\auditSplitSharePre}{5.2}

\newcommand{\auditTabAllEither}{12.4}
\newcommand{\auditTabAllMainPre}{33.2}
\newcommand{\auditTabAllN}{1{,}024}

\newcommand{\auditTabAllPre}{6.2}
\newcommand{\auditTabAllShare}{100.0}

\newcommand{\auditTabBeyondPre}{4.8}

\newcommand{\auditTabCMEither}{17.5}
\newcommand{\auditTabCMMainPre}{25.7}
\newcommand{\auditTabCMN}{206}

\newcommand{\auditTabCMPre}{5.3}

\newcommand{\auditTabEMdescEither}{11.2}
\newcommand{\auditTabEMdescMainPre}{34.7}
\newcommand{\auditTabEMdescN}{268}

\newcommand{\auditTabEMdescPre}{7.5}

\newcommand{\auditTabEMprocEither}{10.1}
\newcommand{\auditTabEMprocMainPre}{35.4}
\newcommand{\auditTabEMprocN}{523}

\newcommand{\auditTabEMprocPre}{4.6}

\newcommand{\auditTabNCEither}{29.6}
\newcommand{\auditTabNCMainPre}{33.3}
\newcommand{\auditTabNCN}{27}

\newcommand{\auditTabNCPre}{29.6}

\newcommand{\auditThreeWayN}{31}

\newcommand{\auditTreatmentVersion}{252}

\newcommand{\auditUnresolved}{40}
\newcommand{\auditValidationFailed}{1}

\newcommand{\auditAArtShareNoneOrPooled}{77.6}

\newcommand{\auditAOldCMN}{206}
\newcommand{\auditAOldCMNoneOrPooled}{78.6}

\newcommand{\auditAOldCMRandom}{20.4}

\newcommand{\auditAOldEMN}{791}

\newcommand{\auditAOldEMdescNoneOrPooled}{92.2}

\newcommand{\auditAOldEMprocNoneOrPooled}{86.8}

\newcommand{\auditAOldNCN}{27}
\newcommand{\auditAOldNCNoneOrPooled}{40.7}

\newcommand{\auditAShareContrast}{14.6}
\newcommand{\auditAShareContrastHi}{17.6}
\newcommand{\auditAShareContrastLo}{11.8}
\newcommand{\auditAShareEqual}{3.5}
\newcommand{\auditAShareNone}{48.4}

\newcommand{\auditAShareNoneOrPooled}{85.4}
\newcommand{\auditAShareNoneOrPooledHi}{88.2}
\newcommand{\auditAShareNoneOrPooledLo}{82.4}
\newcommand{\auditASharePooled}{36.9}
\newcommand{\auditAShareRandom}{9.3}
\newcommand{\auditAShareUnaffected}{0.3}
\newcommand{\auditAShareWithin}{1.6}
\newcommand{\auditEMTAnyLevelsN}{368}

\newcommand{\auditEMTAnyLevelsWithinN}{17}

\newcommand{\auditEMTBothShare}{37.7}

\newcommand{\auditEMTContrastShare}{52.7}

\newcommand{\auditEMTLevelsShare}{8.8}
\newcommand{\auditEMTLevelsShareEMdesc}{12.7}
\newcommand{\auditEMTLevelsShareEMproc}{6.9}
\newcommand{\auditEMTLevelsShareHi}{11.6}
\newcommand{\auditEMTLevelsShareLo}{6.2}

\newcommand{\auditEMTNoneShare}{0.8}

\newcommand{\auditFEBothN}{772}
\newcommand{\auditFEBothYes}{56.2}
\newcommand{\auditFEBothYesHi}{62.0}
\newcommand{\auditFEBothYesLo}{50.0}
\newcommand{\auditFECommonOfTold}{92.2}
\newcommand{\auditFECommonOfToldHi}{94.9}
\newcommand{\auditFECommonOfToldLo}{89.2}
\newcommand{\auditFECommonOfToldN}{639}

\newcommand{\auditKBootDraws}{2{,}000}
\newcommand{\auditKFullAssumption}{0.67}
\newcommand{\auditKFullAssumptionAgree}{80.3}

\newcommand{\auditKFullAssumptionHi}{0.73}
\newcommand{\auditKFullAssumptionLo}{0.60}
\newcommand{\auditKFullAssumptionN}{1{,}024}

\newcommand{\auditKFullAssumptionResolved}{202}
\newcommand{\auditKFullAssumptionTwo}{0.77}
\newcommand{\auditKFullAssumptionTwoAgree}{94.5}
\newcommand{\auditKFullAssumptionTwoHi}{0.84}
\newcommand{\auditKFullAssumptionTwoLo}{0.69}
\newcommand{\auditKFullEMTarget}{0.76}
\newcommand{\auditKFullEMTargetAgree}{85.8}

\newcommand{\auditKFullEMTargetHi}{0.81}
\newcommand{\auditKFullEMTargetLo}{0.71}
\newcommand{\auditKFullEMTargetN}{791}

\newcommand{\auditKFullEMTargetResolved}{112}

\newcommand{\auditKFullNCUse}{0.72}
\newcommand{\auditKFullNCUseAgree}{85.2}

\newcommand{\auditKFullNCUseHi}{1.00}
\newcommand{\auditKFullNCUseLo}{0.43}
\newcommand{\auditKFullNCUseN}{27}

\newcommand{\auditKFullNCUseResolved}{4}
\newcommand{\auditKFullOpusGPT}{134}
\newcommand{\auditKFullOpusNeither}{10}
\newcommand{\auditKFullOpusSonnet}{174}

\newcommand{\auditKFullPeriodFE}{0.70}
\newcommand{\auditKFullPeriodFEAgree}{83.5}
\newcommand{\auditKFullPeriodFEHi}{0.75}
\newcommand{\auditKFullPeriodFELo}{0.63}
\newcommand{\auditKFullPeriodFEN}{1{,}024}
\newcommand{\auditKFullUnitFE}{0.73}
\newcommand{\auditKFullUnitFEAgree}{84.5}
\newcommand{\auditKFullUnitFEHi}{0.78}
\newcommand{\auditKFullUnitFELo}{0.67}
\newcommand{\auditKFullUnitFEN}{1{,}024}
\newcommand{\auditKFullVerbatimMax}{100.0}
\newcommand{\auditKFullVerbatimMin}{78.0}

\newcommand{\auditKPilotAssumption}{0.79}

\newcommand{\auditKPilotN}{116}

\newcommand{\auditKPilotPurpose}{0.68}
\newcommand{\auditKPilotPurposeAgree}{77.6}

\newcommand{\auditKPilotPurposeHi}{0.80}
\newcommand{\auditKPilotPurposeLo}{0.57}

\newcommand{\auditKPilotRandom}{80}

\newcommand{\auditKPilotSpecial}{36}

\newcommand{\auditKThreshold}{0.7}

\newcommand{\auditNCUseBiasBothAffectedN}{9}
\newcommand{\auditNCUseBiasEqualAndUnaffectedN}{3}
\newcommand{\auditNCUseBiasN}{17}

\newcommand{\auditNCUseBiasUnaffectedN}{8}

\newcommand{\auditNCUseLabelN}{9}

\newcommand{\auditNCUseNoneN}{1}

\newcommand{\auditNCUseOutsideN}{9}
\newcommand{\auditQuoteMaxWords}{40}

\newcommand{\lawallCellN}{17{,}988}%
\newcommand{\lawallEmailedN}{71{,}952}%
\newcommand{\lawallNegN}{35{,}976}%
\newcommand{\lawallNoEmailN}{17{,}989}%
\newcommand{\lawallNboot}{2{,}000}%
\newcommand{\lawallDays}{21}%
\newcommand{\lawallPubP}{0.011}%
\newcommand{\lawallPubSix}{0.005226}%
\newcommand{\lawallPubSESix}{0.002060}%
\newcommand{\lawallQzero}{0.005226}%
\newcommand{\lawallQzeroLo}{0.001334}%
\newcommand{\lawallQzeroHi}{0.009284}%
\newcommand{\lawallQone}{0.005059}%
\newcommand{\lawallQoneLo}{0.001056}%
\newcommand{\lawallQoneHi}{0.009228}%
\newcommand{\lawallQthree}{0.004535}%
\newcommand{\lawallQthreeLo}{0.000015}%
\newcommand{\lawallQthreeHi}{0.009157}%
\newcommand{\lawallQfour}{0.003153}%
\newcommand{\lawallQfourLo}{\ensuremath{-0.000262}}%
\newcommand{\lawallQfourHi}{0.006298}%
\newcommand{\lawallStepOne}{\ensuremath{-0.000167}}%
\newcommand{\lawallStepTwo}{\ensuremath{-0.000524}}%
\newcommand{\lawallStepThree}{\ensuremath{-0.001382}}%
\newcommand{\lawallGPSLo}{0.457}%
\newcommand{\lawallGPSHi}{0.579}%
\newcommand{\lawallHunCon}{0.453}\newcommand{\lawallHunConLo}{0.002}\newcommand{\lawallHunConHi}{0.916}
\newcommand{\lawallHunIssue}{0.392}\newcommand{\lawallHunIssueLo}{0.070}\newcommand{\lawallHunIssueHi}{0.729}
\newcommand{\lawallHunParty}{\ensuremath{-0.062}}\newcommand{\lawallHunPartyLo}{\ensuremath{-0.378}}\newcommand{\lawallHunPartyHi}{0.247}
\newcommand{\lawallHunCM}{0.450}\newcommand{\lawallHunCMLo}{\ensuremath{-0.004}}\newcommand{\lawallHunCMHi}{0.910}
\newcommand{\lawallHunPub}{0.52}
\newcommand{\lawallHunPool}{0.315}\newcommand{\lawallHunPoolLo}{\ensuremath{-0.026}}\newcommand{\lawallHunPoolHi}{0.630}
\newcommand{\lawallHunPos}{\ensuremath{-0.138}}\newcommand{\lawallHunPosLo}{\ensuremath{-0.446}}\newcommand{\lawallHunPosHi}{0.186}

\newcommand{\foPubDDD}{0.94}%
\newcommand{\foPubDDDSE}{0.07}%
\newcommand{\foPubDDDLog}{0.37}%
\newcommand{\foPubDDDLogSE}{0.04}%
\newcommand{\foLegislators}{24{,}845}%
\newcommand{\foLegYears}{82{,}981}%
\newcommand{\foChambers}{99}%
\newcommand{\foSectors}{nine}%
\newcommand{\foTreatedLY}{9{,}233}%
\newcommand{\foCompLY}{58{,}468}%
\newcommand{\foLeftOutLY}{15{,}280}%
\newcommand{\foSpells}{5{,}307}%
\newcommand{\foSpellsEnd}{2{,}428}%
\newcommand{\foSpellChange}{412}%
\newcommand{\foSpellTwoPlus}{2{,}181}%
\newcommand{\foImpT}{1.24}%
\newcommand{\foImpTLo}{1.02}%
\newcommand{\foImpTHi}{1.43}%
\newcommand{\foImpP}{0.29}%
\newcommand{\foImpPLo}{0.22}%
\newcommand{\foImpPHi}{0.36}%
\newcommand{\foImpDDD}{0.95}%
\newcommand{\foNC}{0.94}%
\newcommand{\foNCLo}{0.76}%
\newcommand{\foNCHi}{1.12}%
\newcommand{\foNCPool}{0.92}%
\newcommand{\foNCPoolLo}{0.77}%
\newcommand{\foNCPoolHi}{1.08}%
\newcommand{\foNCEarly}{1.05}%
\newcommand{\foNCEarlyLo}{0.82}%
\newcommand{\foNCEarlyHi}{1.25}%
\newcommand{\foNCLY}{0.92}%
\newcommand{\foNCLYLo}{0.73}%
\newcommand{\foNCLYHi}{1.09}%
\newcommand{\foNCNoFormer}{0.94}%
\newcommand{\foNCNoFormerLo}{0.76}%
\newcommand{\foNCNoFormerHi}{1.12}%
\newcommand{\foHeldDiff}{0.08}%
\newcommand{\foHeldDiffLo}{\ensuremath{-0.10}}%
\newcommand{\foHeldDiffHi}{0.24}%
\newcommand{\foHeldTgt}{0.07}%
\newcommand{\foHeldTgtLo}{\ensuremath{-0.11}}%
\newcommand{\foHeldTgtHi}{0.21}%
\newcommand{\foHeldMax}{0.18}%
\newcommand{\foTip}{0.94}%
\newcommand{\foNTgap}{3{,}535}%
\newcommand{\foNTnogap}{1{,}902}%
\newcommand{\foImpTLog}{0.65}%
\newcommand{\foImpTLogLo}{0.54}%
\newcommand{\foImpTLogHi}{0.77}%
\newcommand{\foImpPLog}{0.28}%
\newcommand{\foImpPLogLo}{0.21}%
\newcommand{\foImpPLogHi}{0.35}%
\newcommand{\foNCLog}{0.37}%
\newcommand{\foNCLogLo}{0.24}%
\newcommand{\foNCLogHi}{0.47}%
\newcommand{\foNCPoolLog}{0.40}%
\newcommand{\foNCPoolLogLo}{0.30}%
\newcommand{\foNCPoolLogHi}{0.49}%
\newcommand{\foHeldChairs}{1{,}151}%
\newcommand{\foNineSumMedian}{6.8}%
\newcommand{\foLooDiffOne}{\ensuremath{-0.02}}%
\newcommand{\foLooChairsOne}{1{,}092}%
\newcommand{\foLooDiffTwo}{0.01}%
\newcommand{\foLooChairsTwo}{1{,}032}%
\newcommand{\foLooTThree}{\ensuremath{-0.19}}%
\newcommand{\foLooDiffThree}{\ensuremath{-0.17}}%
\newcommand{\foLooDiffThreeLo}{\ensuremath{-0.32}}%
\newcommand{\foLooDiffThreeHi}{\ensuremath{-0.02}}%
\newcommand{\foLooChairsThree}{596}%
\newcommand{\foLooTFour}{\ensuremath{-0.15}}%
\newcommand{\foLooDiffFour}{\ensuremath{-0.02}}%
\newcommand{\foLooChairsFour}{312}%
\newcommand{\foLooAvg}{\ensuremath{-0.05}}%
\newcommand{\foLooAvgLo}{\ensuremath{-0.10}}%
\newcommand{\foLooAvgHi}{\ensuremath{-0.00}}%
\newcommand{\foLooP}{0.117}%
\newcommand{\foLooPT}{0.035}%
\newcommand{\foLooPS}{0.060}%
\newcommand{\foLooPLog}{0.388}%
\newcommand{\foCarryTOne}{0.56}%
\newcommand{\foCarryTOneLo}{0.31}%
\newcommand{\foCarryTOneHi}{0.88}%
\newcommand{\foCarryPOne}{0.07}%
\newcommand{\foCarryPOneLo}{\ensuremath{-0.08}}%
\newcommand{\foCarryPOneHi}{0.21}%
\newcommand{\foCarryDiffOne}{0.54}%
\newcommand{\foCarryDiffOneLo}{0.25}%
\newcommand{\foCarryDiffOneHi}{0.84}%
\newcommand{\foCarryTTwo}{0.23}%
\newcommand{\foCarryTTwoLo}{\ensuremath{-0.20}}%
\newcommand{\foCarryTTwoHi}{0.72}%
\newcommand{\foCarryPTwo}{0.10}%
\newcommand{\foCarryPTwoLo}{\ensuremath{-0.07}}%
\newcommand{\foCarryPTwoHi}{0.28}%
\newcommand{\foCarryDiffTwo}{0.10}%
\newcommand{\foCarryDiffTwoLo}{\ensuremath{-0.29}}%
\newcommand{\foCarryDiffTwoHi}{0.60}%
\newcommand{\foCarryChairsOne}{449}%
\newcommand{\foCarryChairsTwo}{264}%
\newcommand{\foNCNoCarry}{1.09}%
\newcommand{\foNCNoCarryLo}{0.90}%
\newcommand{\foNCNoCarryHi}{1.27}%
\newcommand{\foLooNPDiffOne}{0.10}%
\newcommand{\foLooNPDiffTwo}{0.09}%
\newcommand{\foLooNPDiffThree}{\ensuremath{-0.22}}%
\newcommand{\foLooNPDiffFour}{0.07}%
\newcommand{\foLooNPP}{0.057}%
\newcommand{\foDraws}{200}%
\newcommand{\pfxNoTimeN}{22}  %
\newcommand{\pfxN}{432}

\newcommand{\pfxPeriodTold}{387}
\newcommand{\pfxAllowN}{78}
\newcommand{\pfxAllowFinerN}{39}  %
\newcommand{\pfxModSpecN}{63}
\newcommand{\pfxModSpecShare}{15}

\newcommand{\pfxModSpecPeriodShare}{16}

\newcommand{\pfxModTrendN}{15}
\newcommand{\pfxModTrendShare}{3}

\newcommand{\pfxModTrendPeriodShare}{4}

\newcommand{\pfxPooledN}{309}
\newcommand{\pfxPooledShare}{72}

\newcommand{\pfxPooledPeriodShare}{80}

\newcommand{\pfxNoPeriodN}{11}
\newcommand{\pfxNoPeriodShare}{3}

\newcommand{\pfxCannotTellN}{34}
\newcommand{\pfxCannotTellShare}{8}

\newcommand{\pfxAllowShare}{18}

\newcommand{\pfxAllowPeriodShare}{20}

\newcommand{\pfxKappa}{0.58}
\newcommand{\pfxKappaLo}{0.50}
\newcommand{\pfxKappaHi}{0.65}
\newcommand{\pfxAgree}{80}
\newcommand{\pfxDisagreeN}{86}

\renewcommand{\auditModTypeSample}{1{,}024}  %
\renewcommand{\auditMtAllArt}{464}
\renewcommand{\auditMtAllN}{1{,}024}
\renewcommand{\auditMtAllFixed}{16.9}
\renewcommand{\auditMtAllBase}{15.6}
\renewcommand{\auditMtAllConc}{24.6}
\renewcommand{\auditMtAllCtx}{13.1}
\renewcommand{\auditMtAllUnk}{29.8}

\renewcommand{\auditMtEMdescN}{268}
\renewcommand{\auditMtEMdescFixed}{20.9}
\renewcommand{\auditMtEMdescBase}{16.8}
\renewcommand{\auditMtEMdescConc}{13.4}
\renewcommand{\auditMtEMdescCtx}{10.8}
\renewcommand{\auditMtEMdescUnk}{38.1}

\renewcommand{\auditMtEMprocN}{523}
\renewcommand{\auditMtEMprocFixed}{15.1}
\renewcommand{\auditMtEMprocBase}{17.6}
\renewcommand{\auditMtEMprocConc}{27.5}
\renewcommand{\auditMtEMprocCtx}{13.4}
\renewcommand{\auditMtEMprocUnk}{26.4}

\renewcommand{\auditMtCMN}{206}
\renewcommand{\auditMtCMFixed}{14.6}
\renewcommand{\auditMtCMBase}{10.7}
\renewcommand{\auditMtCMConc}{33.0}
\renewcommand{\auditMtCMCtx}{12.6}
\renewcommand{\auditMtCMUnk}{29.1}

\renewcommand{\auditMtNCN}{27}

\renewcommand{\auditModTypeConcurrent}{24.6}

\renewcommand{\auditModTypeUnclear}{29.8}

\newcommand{\auditMtDisagreeN}{293}
\newcommand{\auditMtKappa}{0.64}
\newcommand{\auditMtKappaLo}{0.59}
\newcommand{\auditMtKappaHi}{0.68}
\newcommand{\auditMtAgree}{71}

\newcommand{\simR}{500}

\newcommand{\simDOneNCWrongBias}{$-$0.20}

\newcommand{\simDOneNCLevZeroMean}{0.37}
\newcommand{\simDTwoTWFEPooledMean}{0.53}
\newcommand{\simDTwoTWFEPooledBias}{0.23}

\newcommand{\simDThreePooledBias}{0.10}
\newcommand{\simDThreeBbarDiff}{0.09}

\newcommand{\simDThreeStdBias}{0.008}

\newcommand{\simDFourAContrastBias}{0.001}

\newcommand{\simDFourBContrastBias}{0.010}
\newcommand{\simDFourBContrastMCSE}{0.006}

\newcommand{\simDFourCPooledBias}{$-$0.03}

\newcommand{\simDFourCStdBias}{$-$0.10}

\newcommand{\simDSixCovC}{95.0}
\newcommand{\simDSixCovPctC}{94.8}
\newcommand{\simDSixCovPT}{94.2}
\newcommand{\simDSixCovPB}{95.4}
\newcommand{\simDSixCovUB}{85.2}

\newcommand{\simDSixUBContrastBias}{0.18}

\newcommand{\simDFourCStdTEBias}{$-$0.06}

\newcommand{\simDFourCMatchBias}{0.002}%

\newcommand{\twfeLaCommon}{0.315}\newcommand{\twfeLaCommonLo}{\ensuremath{-0.011}}\newcommand{\twfeLaCommonHi}{0.641}
\newcommand{\twfeLaSpecific}{0.453}\newcommand{\twfeLaSpecificLo}{\ensuremath{-0.000}}\newcommand{\twfeLaSpecificHi}{0.907}
\newcommand{\twfeLaPooledCommon}{0.168}\newcommand{\twfeLaPooledCommonLo}{\ensuremath{-0.133}}\newcommand{\twfeLaPooledCommonHi}{0.469}
\newcommand{\twfeLaPooledSpecific}{0.154}\newcommand{\twfeLaPooledSpecificLo}{\ensuremath{-0.268}}\newcommand{\twfeLaPooledSpecificHi}{0.577}

\newcommand{\twfeFoCommon}{0.85}\newcommand{\twfeFoCommonLo}{0.73}\newcommand{\twfeFoCommonHi}{0.98}
\newcommand{\twfeFoSpecific}{0.82}\newcommand{\twfeFoSpecificLo}{0.69}\newcommand{\twfeFoSpecificHi}{0.96}

\newcommand{\twfeSimReps}{500}\newcommand{\twfeSimN}{2{,}000}

\newcommand{\twfeSimBTauCContrast}{0.00}

\newcommand{\twfeSimBTauSContrast}{\ensuremath{-0.50}}

\newcommand{\twfeSimBLevCLevel}{0.08}

\newcommand{\twfeSimBLevSLevel}{\ensuremath{-0.20}}

\newcommand{\twfeSimCTauCContrast}{0.00}

\newcommand{\twfeSimCTauCCM}{0.25}

\newcommand{\twfeSimCTauSContrast}{0.00}

\newcommand{\twfeSimCTauSCM}{0.25}

\newcommand{\twfeSimCTauSHCM}{0.25}

\newcommand{\twfeSimDOneTauSContrast}{\ensuremath{-0.12}}
\newcommand{\twfeSimDTwoTauSContrast}{0.11}
\newcommand{\twfeSimEOneTauSContrast}{\ensuremath{-0.16}}
\newcommand{\twfeSimEOneTauSStd}{0.24}

\newcommand{\twfeSimEOneLevSLevel}{\ensuremath{-0.78}}
\newcommand{\twfeSimEOneImpContrast}{\ensuremath{-0.01}}

\newcommand{\twfeSimEOneImpLevLevel}{\ensuremath{-0.01}}
\newcommand{\twfeSimETwoTauSContrast}{\ensuremath{-0.58}}

\newcommand{\twfeSimETwoLevSLevel}{\ensuremath{-2.08}}

\newcommand{\twfeSimBTargetLevel}{1.00}
\newcommand{\twfeSimBTargetContrast}{1.00}

\newcommand{\twfeSimCTargetContrast}{0.25}
\newcommand{\twfeSimCTargetCM}{0.00}
\newcommand{\twfeSimDOneTargetContrast}{1.07}
\newcommand{\twfeSimDTwoTargetContrast}{0.44}
\newcommand{\twfeSimEOneTargetContrast}{0.40}
\newcommand{\twfeSimEOneTargetLevel}{1.15}
\newcommand{\twfeSimETwoTargetContrast}{0.58}
\newcommand{\twfeSimETwoTargetLevel}{1.42}
\newcommand{\twfeSimETwoNegShare}{27}%

\newcommand{\emcDraws}{200}
\newcommand{\emxU}{55}
\newcommand{\emxStatusOne}{11}

\newcommand{\emxWithData}{44}
\newcommand{\emxNotRepro}{4}
\newcommand{\emxOutData}{9}
\newcommand{\emxNotComp}{3}
\newcommand{\emxComputed}{28}

\newcommand{\emxUonData}{46}
\newcommand{\emxEmU}{41}
\newcommand{\emxEmStatusOne}{8}

\newcommand{\emxEmWithData}{33}
\newcommand{\emxEmNotRepro}{4}
\newcommand{\emxEmOutData}{5}
\newcommand{\emxEmNotComp}{2}
\newcommand{\emxEmComputed}{22}

\newcommand{\emxCmU}{7}
\newcommand{\emxCmStatusOne}{1}

\newcommand{\emxCmWithData}{6}
\newcommand{\emxCmNotRepro}{0}
\newcommand{\emxCmOutData}{3}
\newcommand{\emxCmNotComp}{1}
\newcommand{\emxCmComputed}{2}

\newcommand{\emxNcU}{7}
\newcommand{\emxNcStatusOne}{2}

\newcommand{\emxNcWithData}{5}
\newcommand{\emxNcNotRepro}{0}
\newcommand{\emxNcOutData}{1}
\newcommand{\emxNcNotComp}{0}
\newcommand{\emxNcComputed}{4}

\newcommand{\emxHeld}{3}

\newcommand{\emxCompCont}{13}
\newcommand{\emxCompBin}{15}

\newcommand{\emxPostN}{22}
\newcommand{\emxPostSmaller}{10}
\newcommand{\emxSignFlip}{2}

\newcommand{\emxTermsAcc}{19}
\newcommand{\emxWaldN}{28}

\newcommand{\emxFoHalf}{0.375}

\newcommand{\emxFoAvgLo}{-0.220}
\newcommand{\emxFoAvgHi}{0.176}

\newcommand{\emxPgPub}{-9.2}

\newcommand{\emxPgPost}{-17.1}
\newcommand{\emxPgHalf}{8.6}

\newcommand{\emxPgAvgLo}{-2.6}
\newcommand{\emxPgAvgHi}{8.4}

\newcommand{\cenNBin}{15}
\newcommand{\cenNCont}{13}

\newcommand{\tstN}{28}
\newcommand{\tstWaldRej}{10}
\newcommand{\tstEqRej}{5}
\newcommand{\tstCont}{13}

\newcommand{\tstCurveN}{12}

\newcommand{\tstFlatRej}{4}

\newcommand{\tstNeither}{15}
\newcommand{\tstWaldOnly}{8}
\newcommand{\tstEqOnly}{3}
\newcommand{\tstBoth}{2}
\newcommand{\tstEqNoRej}{23}
\newcommand{\tstEqNoRejOut}{14}
\newcommand{\tstEqNoRejIn}{9}

\newcommand{\tstWaldRejEM}{9}
\newcommand{\tstEqRejEM}{2}
\newcommand{\tstCurveNEM}{11}
\newcommand{\tstFlatRejEM}{4}

\newcommand{\tstWaldRejCM}{0}
\newcommand{\tstEqRejCM}{1}
\newcommand{\tstCurveNCM}{1}
\newcommand{\tstFlatRejCM}{0}

\newcommand{\tstWaldRejNC}{1}
\newcommand{\tstEqRejNC}{2}
\newcommand{\tstCurveNNC}{0}
\newcommand{\tstFlatRejNC}{0}

\newcommand{\tstPgEqPrel}{=0.050}

\newcommand{\tstFoEqPrel}{<0.005}

\newcommand{\tstDoEqPrel}{=0.141}

\newcommand{\tstNeitherTwo}{17}

\newcommand{\rvwEMN}{22}
\newcommand{\rvwEMWald}{41\%}
\newcommand{\rvwEMEqNo}{95\%}

\newcommand{\rvwEMFlatN}{11}
\newcommand{\rvwEMFlat}{36\%}
\newcommand{\rvwCMN}{2}
\newcommand{\rvwCMWald}{0\%}
\newcommand{\rvwCMEqNo}{100\%}

\newcommand{\rvwCMFlatN}{1}
\newcommand{\rvwCMFlat}{0\%}
\newcommand{\rvwNCN}{4}
\newcommand{\rvwNCWald}{25\%}
\newcommand{\rvwNCEqNo}{50\%}

\newcommand{\rvwNCFlatN}{0}
\newcommand{\rvwNCFlat}{--}
\newcommand{\rvwBinN}{15}
\newcommand{\rvwBinWald}{33\%}
\newcommand{\rvwBinEqNo}{87\%}

\newcommand{\rvwContN}{13}
\newcommand{\rvwContWald}{38\%}
\newcommand{\rvwContEqNo}{92\%}

\newcommand{\rvwContFlatN}{12}
\newcommand{\rvwContFlat}{33\%}
\newcommand{\rvwAllN}{28}
\newcommand{\rvwAllWald}{36\%}
\newcommand{\rvwAllEqNo}{89\%}

\newcommand{\rvwAllFlatN}{12}
\newcommand{\rvwAllFlat}{33\%}

\newcommand{\uniAPSRAud}{257}%
\newcommand{\uniAPSRArt}{140}%
\newcommand{\uniAPSRCon}{311}
\newcommand{\uniAPSREMdesc}{77}
\newcommand{\uniAPSREMproc}{163}
\newcommand{\uniAPSRCM}{63}
\newcommand{\uniAPSRNC}{8}
\newcommand{\uniAJPSAud}{218}%
\newcommand{\uniAJPSArt}{122}%
\newcommand{\uniAJPSCon}{259}
\newcommand{\uniAJPSEMdesc}{58}
\newcommand{\uniAJPSEMproc}{148}
\newcommand{\uniAJPSCM}{49}
\newcommand{\uniAJPSNC}{4}
\newcommand{\uniJOPAud}{370}%
\newcommand{\uniJOPArt}{202}%
\newcommand{\uniJOPCon}{454}
\newcommand{\uniJOPEMdesc}{133}
\newcommand{\uniJOPEMproc}{212}
\newcommand{\uniJOPCM}{94}
\newcommand{\uniJOPNC}{15}
\newcommand{\uniAllAud}{845}%
\newcommand{\uniShareWithContrast}{54.9}
\newcommand{\uniFirstYear}{2010}
\newcommand{\uniLastYear}{2026}
\newcommand{\uniAllArt}{464}
\newcommand{\uniAllCon}{1{,}024}
\newcommand{\uniAllEMdesc}{268}
\newcommand{\uniAllEMdescShare}{26.2}
\newcommand{\uniAllEMproc}{523}
\newcommand{\uniAllEMprocShare}{51.1}
\newcommand{\uniAllCM}{206}
\newcommand{\uniAllCMShare}{20.1}
\newcommand{\uniAllNC}{27}
\newcommand{\uniAllNCShare}{2.6}

\newcommand{\lawallDiagDraws}{2{,}000}%
\newcommand{\lawallHoAvg}{\ensuremath{-0.07}}%
\newcommand{\lawallHoAvgLo}{\ensuremath{-0.245}}%
\newcommand{\lawallHoAvgHi}{0.124}%
\newcommand{\lawallHalf}{0.227}%
\newcommand{\lawallHoMiss}{0.018}%
\newcommand{\lawallWaldP}{0.69}%
\newcommand{\lawallTostP}{0.072}%
\newcommand{\lawallPostSE}{0.23}%
\newcommand{\lawallHoAvgSE}{0.11}%

\newcommand{\dorPub}{\ensuremath{-0.026}}%
\newcommand{\dorPubSE}{0.01}%
\newcommand{\dorOurs}{\ensuremath{-0.0256}}%
\newcommand{\dorNimp}{100}%
\newcommand{\dorNCountries}{93}%
\newcommand{\dorNTreated}{995}%
\newcommand{\dorHoAvgLo}{\ensuremath{-1.70}}%
\newcommand{\dorHoAvgHi}{1.61}%
\newcommand{\dorHalf}{1.17}%
\newcommand{\dorHoAvgLoNoMI}{\ensuremath{-0.93}}%
\newcommand{\dorHoAvgHiNoMI}{0.85}%
\newcommand{\dorHoAvgLoT}{\ensuremath{-3.67}}%
\newcommand{\dorHoAvgHiT}{3.26}%
\newcommand{\dorWaldP}{0.999}%
\newcommand{\dorTostP}{0.141}%
\newcommand{\dorFlatP}{1.000}%
\newcommand{\dorGridLo}{27}%
\newcommand{\dorGridHi}{52}%
\newcommand{\dorCurveLow}{2.8}%
\newcommand{\dorCurveHigh}{\ensuremath{-2.5}}%
\newcommand{\dorHoCurveMax}{0.5}%
\newcommand{\dorRows}{2{,}396}%
\newcommand{\dorNever}{37}%
\newcommand{\dorHeldout}{168}%
\newcommand{\dorPreStart}{41}%

\newcommand{\foPbDraws}{200}%
\newcommand{\foPbHoAvg}{\ensuremath{-0.08}}%
\newcommand{\foPbHoAvgLo}{\ensuremath{-0.28}}%
\newcommand{\foPbHoAvgHi}{0.06}%
\newcommand{\foPbHalf}{0.47}%
\newcommand{\foPbWaldP}{0.67}%
\newcommand{\foPbTostP}{<0.005}%
\newcommand{\cenPanelsFlatRej}{16, 18, 23, and~27}%

\newcommand{\tstEqTwoRej}{3}%
\newcommand{\tstEqTwoDiffer}{2}%
\newcommand{\tstBothTwo}{2}%
\newcommand{\eqTwoLawallP}{=0.199}%
\newcommand{\eqTwoDorschP}{=0.195}%
\newcommand{\eqTwoFouirnaiesP}{<0.005}%
\newcommand{\eqTwoFouirnaiesPost}{1.00}%

\newcommand{\simDSixKCEqOne}{0.2}\newcommand{\simDSixKCEqTwo}{0.0}
\newcommand{\simDSixKPTRejOne}{5.8}\newcommand{\simDSixKPTRejZero}{4.4}\newcommand{\simDSixKPTRejDiff}{5.2}\newcommand{\simDSixKPTRejWald}{5.2}
\newcommand{\simDSixKPTEqOne}{0.2}\newcommand{\simDSixKPTEqTwo}{0.0}
\newcommand{\simDSixKPBRejOne}{26.8}\newcommand{\simDSixKPBRejZero}{30.2}\newcommand{\simDSixKPBRejDiff}{5.4}\newcommand{\simDSixKPBRejWald}{6.8}
\newcommand{\simDSixKPBEqOne}{0.2}\newcommand{\simDSixKPBEqTwo}{0.2}
\newcommand{\simDSixKUBRejOne}{31.6}\newcommand{\simDSixKUBRejZero}{3.6}\newcommand{\simDSixKUBRejDiff}{16.6}\newcommand{\simDSixKUBRejWald}{26.2}
\newcommand{\simDSixKUBEqOne}{2.0}

\newcommand{\simDSixKBPEqOne}{3.6}\newcommand{\simDSixKBPEqTwo}{2.0}

\newcommand{\simDSixKBNEqOne}{0.0}\newcommand{\simDSixKBNEqTwo}{0.0}
\newcommand{\simDSixKHalfWidth}{0.32}%
\newcommand{\simDSixKMargin}{0.15}%

\newcommand{\nw}[1]{\nwplain{#1}}

\newcommand{\screenPop}{4{,}764}
\newcommand{\screenShort}{387}
\newcommand{\screenAPSR}{1{,}252}
\newcommand{\screenAJPS}{1{,}175}
\newcommand{\screenJOP}{2{,}337}
\newcommand{\screenGPT}{2{,}085}
\newcommand{\screenGPTRandom}{305}

\newcommand{\screenNoCut}{348}
\newcommand{\screenTrunc}{8}
\newcommand{\screenOpus}{130}
\newcommand{\screenIn}{847}

\newcommand{\screenInRCS}{100}

\newcommand{\screenNoFirstCoding}{2}
\newcommand{\routeCheckN}{40}
\newcommand{\routeCheckArticlesAgree}{37}
\newcommand{\routeCheckPairs}{28}
\newcommand{\routeCheckLabelAgree}{25}

\newcommand{\revCover}{12}
\newcommand{\revCoverSig}{7}
\newcommand{\tstBigN}{15}
\newcommand{\tstSmallN}{13}
\newcommand{\dorLateGini}{64}
\newcommand{\dorLagDem}{105}
\newcommand{\foSpellChangeShare}{19}
\newcommand{\cpContr}{392}
\newcommand{\cpArt}{230}
\newcommand{\cpDisp}{83}
\newcommand{\cpDispArt}{54}
\newcommand{\cpAgreeArt}{97\%}
\newcommand{\cpOth}{217}
\newcommand{\cpChkN}{27}
\newcommand{\cpChkQual}{1}
\newcommand{\cpChkMissed}{8}
\newcommand{\cpChkHi}{41}
\newcommand{\cpNullOnly}{12}
\newcommand{\cpNoClaim}{2}
\newcommand{\screenGPTOther}{347}
\newcommand{\cpRcsDone}{5}
\newcommand{\cpSampOut}{4}
\newcommand{\cpAgreeTwo}{96\%}
\newcommand{\cpKappaTwo}{0.92}
\newcommand{\cpAgreeThree}{90\%}
\newcommand{\cpKappaThree}{0.82}
\newcommand{\cpAgreeFour}{91\%}
\newcommand{\cpKappaFour}{0.85}
\newcommand{\cpAgreeClaim}{99\%}
\newcommand{\cpKappaClaim}{0.98}
\newcommand{\figPfxMin}{74}
\newcommand{\figPfxMax}{87}
\newcommand{\figArtConMax}{14.8}

\begin{document}
\invisibletableofcontents %
\etocdepthtag.toc{mtmain}

\title{\bf\Large Triple Differences in Political Science:\\
Effect Modification, Causal Moderation, and Negative Control\thanks{Jingyu Zhang, Lecturer, Department of Public Administration, School of Public Administration and Policy, Renmin University of China. Email: \url{jingyu.zhang@ruc.edu.cn}. Tianzhu Qin, PhD student, Centre for Human-Inspired Artificial Intelligence, University of Cambridge. Email: \url{tq224@cam.ac.uk}. Yiqing Xu, Associate Professor, Department of Political Science, Stanford University. Email: \url{yiqingxu@stanford.edu}. The R package \texttt{fect} of \citet{liu2024} implements our imputation estimators, parallel bias plot, and moderator-curve plot; see the tutorial at \url{https://yiqingxu.org/packages/fect/ddd}. We used Claude (Anthropic), Codex (OpenAI), and Gemini (Google) as research, coding, and writing assistants, including to check proofs and code and to edit the manuscript. We also used language models to classify published articles, as described in the paper and the Supplementary Materials. All errors are our own.}}

\author{Jingyu Zhang\\(RUC)\and Tianzhu Qin\\(Cambridge)\and Yiqing Xu\\(Stanford)%
}

\date{
  \today
}

\onehalfspacing
\maketitle
\thispagestyle{empty}   %

\begin{abstract}
\noindent Political scientists often interact a treatment with a moderator in a two-way fixed effects (TWFE) regression, a strategy colloquially known as triple differences. Researchers use this specification for four distinct purposes: (a) estimating effects within moderator-defined groups, (b) comparing effects across groups, (c) asking whether changing the moderator alters the effect, and (d) isolating one group's effect using a placebo group to remove shared bias. Although each purpose relies on distinct identifying assumptions, published studies routinely conflate them and rarely state or test what their claims require. We formalize all four uses, derive their identifying conditions, show when TWFE regressions fail to recover the target estimands, and propose imputation estimators with diagnostic plots. An audit and reanalyses of articles in leading journals document these gaps. We recommend starting from the estimand, focusing on claims observational data can support, and testing identifying assumptions with held-out placebo periods.

\end{abstract}

\doublespacing
\clearpage
\setcounter{page}{1}   %

\section{Introduction}\label{sec:introduction}

Political scientists routinely interact a treatment with a third variable---a \emph{moderator}---to make fundamentally different associative or causal claims, a strategy colloquially known as triple differences.\footnote{We use ``triple differences'' colloquially for two-way fixed effects interactions, subgroup comparisons, and three-way interactions. Because it names a comparison without specifying a target quantity or identifying assumptions, it is not an identification strategy.} In a 2019 field experiment with a British political party, \citet{lawall2025} send fundraising emails that randomly pair negative or positive identity appeals, emphasizing what supporters oppose or support, with cues framing the appeal around an issue or the party. Finding that negative appeals raise donations only under issue cues, they use the cue's randomization to argue that switching the cue changes the appeal's effect. By contrast, \citet{dorsch2019} find that democratization raised inequality in egalitarian autocracies and lowered it in unequal ones, describing how the effect differs across countries by their prior inequality. Finally, \citet{fouirnaies2018} finds that new state legislative committee chairs receive a larger share of donations from sectors regulated by their committees, using contributions from unregulated sectors to net out shared shocks and isolate the regulated-sector effect.

Despite asking distinct questions, panel-data studies typically estimate the same two-way fixed effects (TWFE) interaction regression:
\begin{equation}
Y_{it}=\beta_0+\tau D_{it}M_{it}+\beta_DD_{it}+\beta_MM_{it}
       +X_{it}'\beta_X+\alpha_i+\lambda_t+\epsilon_{it},
\label{eq:linear-interaction}
\end{equation}
where $D_{it}$ is the treatment, $M_{it}$ is the moderator, $X_{it}$ are covariates, $\alpha_i$ and $\lambda_t$ are unit and period fixed effects, and $\tau$ is the coefficient of interest (unit effects absorb $\beta_MM_{it}$ when $M_{it}$ is time-invariant). Because these uses share one specification and coefficient, $\tau$ is often read as whichever claim the argument requires, leaving the target estimand and its identifying assumptions unstated.

\begin{figure}[tp]
\centering
\caption{Treatment--Moderator Interactions in Three Political Science Journals}\label{fig:interactions-years}
\includegraphics[width=.95\linewidth]{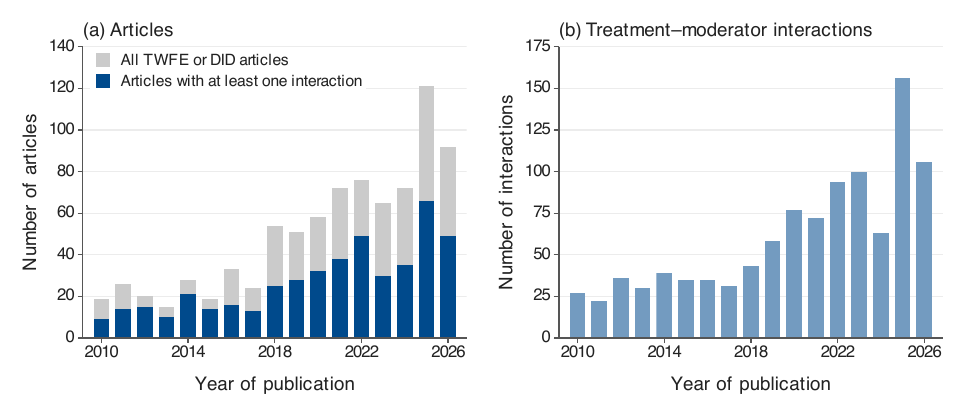}
\par\smallskip
\begin{minipage}{.95\linewidth}\footnotesize\textit{Notes:} Panel (a) shows all \nw{\uniAllAud} TWFE or DID articles in grey and, overlaid in blue, the \nw{\auditContrastArticles} that estimate at least one treatment--moderator interaction. Panel (b) counts the \auditContrasts{} interactions in those articles, which we call contrasts. Articles are dated by the year of their journal issue, or by the year of online publication if not yet assigned to an issue. The 2026 bars are incomplete because our database ends in March 2026.\end{minipage}
\end{figure}

This omission is widespread in applied political science. We audited \nw{\uniAllAud} TWFE or difference-in-differences (DID) articles from \uniFirstYear{} to early \uniLastYear{} in the \textit{American Political Science Review} (APSR), \textit{American Journal of Political Science} (AJPS), and \textit{The Journal of Politics} (JOP). Of these, \nw{\auditContrastArticles} (\uniShareWithContrast\%) estimate at least one treatment--moderator interaction, yielding \auditContrasts{} \emph{contrasts} (Figure~\ref{fig:interactions-years}). By a contrast, we mean a comparison of a treatment's effect across values of a moderator, estimated by one interaction. In provisional language-model coding awaiting hand validation, we classify authors' wording into four mutually exclusive claims (Table~\ref{tab:universe}): \nw{\auditEMDescriptive} describe how the effect differs across groups, using phrases such as ``larger among''; \nw{\auditEMProcess} interpret a group difference as evidence of a mechanism; \nw{\auditCM} (\auditShareCM\%) use causal verbs such as ``amplifies'' or ``weakens'' to state that the moderator alters the treatment effect; and \nw{\auditNC} use negative-control framing, labeling the contrast a triple difference or claiming that a comparison group nets out shared influences. Together, mechanism and causal-verb claims take \auditShareBeyondDescription\% of contrasts beyond description. Rather than starting from a regression specification, researchers should first define the estimand from the research question, state its identifying assumptions, choose an estimator valid under these assumptions, and run diagnostic checks.

\suppressfloats[t] %
\begin{table}[tp]
\centering
\caption{Audited Articles and Their Moderator Contrasts, by Journal and Claim, \uniFirstYear--\uniLastYear}\label{tab:universe}
\small
\setlength{\tabcolsep}{5pt}
\begin{tabular}{@{}l rr r rrrr@{}}
\toprule
 & \multicolumn{2}{c}{Articles} & & \multicolumn{4}{c}{Contrasts, by claim as coded} \\
\cmidrule(lr){2-3}\cmidrule(l){5-8}
Journal & All & \begin{tabular}[b]{@{}r@{}}With an\\interaction\end{tabular} & Contrasts & \begin{tabular}[b]{@{}r@{}}EM,\\description\end{tabular} & \begin{tabular}[b]{@{}r@{}}EM,\\mechanism\end{tabular} & CM & \begin{tabular}[b]{@{}r@{}}NC-\\labeled\end{tabular} \\
\midrule
APSR & \uniAPSRAud & \uniAPSRArt & \uniAPSRCon & \uniAPSREMdesc & \uniAPSREMproc & \uniAPSRCM & \uniAPSRNC \\
AJPS & \uniAJPSAud & \uniAJPSArt & \uniAJPSCon & \uniAJPSEMdesc & \uniAJPSEMproc & \uniAJPSCM & \uniAJPSNC \\
JOP & \uniJOPAud & \uniJOPArt & \uniJOPCon & \uniJOPEMdesc & \uniJOPEMproc & \uniJOPCM & \uniJOPNC \\
\midrule
Total & \uniAllAud & \uniAllArt & \uniAllCon & \uniAllEMdesc & \uniAllEMproc & \uniAllCM & \uniAllNC \\
Share of contrasts & & & & \uniAllEMdescShare\% & \uniAllEMprocShare\% & \uniAllCMShare\% & \uniAllNCShare\% \\
\bottomrule
\end{tabular}
\par\vspace{6pt}
\parbox{\textwidth}{\footnotesize \textit{Notes:} \emph{With an interaction} counts articles estimating at least one treatment--moderator interaction. Claims are coded from authors' wording by a language model; see Section~\ref{sec:si-corpus-audit} of the Supplementary Materials (SM). EM, CM, and NC denote effect modification, causal moderation, and negative control, respectively. CM contrasts use causal verbs stating that the moderator alters the treatment effect, and NC-labeled contrasts carry a triple-difference label or state that a placebo group nets out shared influences.}
\end{table}

Building on applied practice, we formalize four distinct uses of this strategy. \emph{Effect modification} \citep[EM;][]{vanderweele2007,vanderweele2009} targets effects in existing groups---each group's effect (EM levels) or their difference (EM contrast). \emph{Causal moderation} \citep[CM;][]{vanderweele2009,bansak2021} asks whether the effect would change if the same treated units held another moderator value. A \emph{negative control} \citep[NC;][]{lipsitch2010} identifies one group's effect using a placebo group assumed unaffected. We define these uses under potential outcomes with reversible treatment and no carryover, showing every use requires an admissible moderator (one unaffected by treatment).

\begin{figure}[tp]
\centering
\caption{How the DDD Connects to the Four Uses}\label{fig:roadmap}
\includegraphics[width=.95\linewidth]{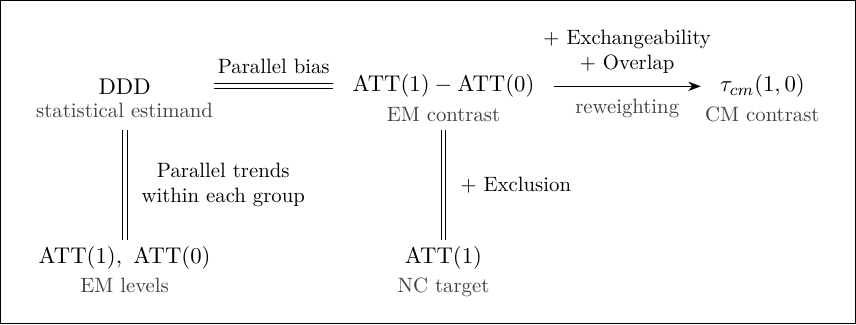}
\par\smallskip
\begin{minipage}{.95\linewidth}\footnotesize\textit{Notes:} Double lines connect quantities that are equal under the stated assumptions. $\mathrm{ATT}(m)$ is the average treatment effect on the treated in moderator group $m$; $\tau_{cm}(1,0)$ is the causal-moderation estimand, measuring how much treated units' average effect would change if their moderator switched from $0$ to $1$, holding units fixed. Each group’s DID identifies its EM level. The arrow shows CM identified by reweighting covariate-specific effects to all treated units under parallel bias given covariates. All links require an admissible moderator. A plus sign marks an assumption added to parallel bias.\end{minipage}
\end{figure}

We next derive identifying conditions in general panels with reversible treatment, moderator groups treated at different times, and binary or continuous moderators. We define DDD as a statistical estimand: the population difference between two groups' difference-in-differences. This equals the difference in their treatment effects plus the difference in average \emph{trend bias}, that is, the gap in untreated trends between treated and comparison units. EM levels thus require within-group parallel trends, whereas the EM contrast requires equal average trend biases across groups---\emph{parallel bias},\footnote{With two periods, this is also called constant violation of conditional parallel trends \citep{strezhnev2023}, DDD-conditional parallel trends \citep{ortiz2025}, and parallel gaps \citep{caron2025}; their staggered versions are stronger.} or triple-difference parallel trends in \citet{olden2022}. NC adds an \emph{exclusion} restriction, that is, zero average effect in the placebo group. Furthermore, CM requires comparability across moderator values given pre-moderator covariates (\emph{exchangeability}) and positive probability or density at each value (\emph{overlap}). Figure~\ref{fig:roadmap} maps the DDD to the four uses.

We then examine when Equation~(\ref{eq:linear-interaction}) recovers these estimands. In a balanced two-period panel without covariates, moderator-specific period fixed effects $\lambda_t(M_i)$ \citep{olden2022} make $\tau$ equal the DDD. Under common period fixed effects---used in \nw{\pfxPooledN} of the \nw{\pfxPeriodTold} audited articles with codable period effects---comparison units drop out, so $\tau$ recovers the difference in effects only if treated units in both groups share an untreated common trend, an assumption different from parallel bias. With many periods and moderator-specific period fixed effects, $\tau$ equals the difference between group-specific TWFE coefficients, and potentially negative cohort and timing weights can cause it to depart from the target contrast even under parallel bias.

To avoid these TWFE restrictions, we propose imputation estimators \citep{liu2024, borusyak2024} with moderator-specific period fixed effects. Valid under parallel bias, they average each group's gap between observed treated and imputed untreated outcomes, reweighted for CM by the inverse probability (or density) of each unit's moderator value given pre-moderator covariates. We pair them with two diagnostic plots. First, the \emph{parallel bias plot} omits the last few pre-treatment periods from the fit and compares the two groups' held-out gaps, similar to the placebo test in \citet{liu2024}. Second, for a continuous moderator, the \emph{moderator-curve plot} tracks those held-out gaps and the post-treatment effects across the moderator.

Reanalyzing one contrast from each motivating study illustrates what our framework reveals without evaluating the authors' broader conclusions. In \citet{lawall2025}, randomizing both treatment and moderator identifies and equates the EM and CM contrasts. Yet switching our imputation estimator from cue-specific to common day fixed effects shifts the contrast from \lawallHunCon{} to \lawallHunPool{} donations per 100 recipients. Doing so implicitly assumes that the cue leaves positive-email donations unchanged, a restriction randomization does not guarantee. In \citet{dorsch2019}, held-out pre-treatment gaps in the moderator-curve plot show no evidence that trend bias varies with prior inequality. In \citet{fouirnaies2018}, using other sectors as a placebo group to isolate the regulated sector's effect relies on exclusion, meaning that becoming chair leaves donations from those sectors unchanged. 

We also applied the parallel bias plot with prespecified held-out periods to one qualifying contrast per eligible audited article with usable data. Across \nw{\tstN} contrasts, a joint Wald test of zero held-out differences rejects at the 5\% level in \nw{\tstWaldRej}, yet an equivalence test rules out average pre-treatment bias as large as half the post-treatment contrast in only \nw{\tstEqTwoRej}. Among the \nw{\tstCurveN} continuous-moderator contrasts with a testable held-out curve, a \emph{flatness test} of whether the curve is constant rejects in \nw{\tstFlatRej}. Failing to reject in the Wald and flatness tests does not mean bias is absent.

This paper builds on three literatures. Econometric work on triple differences since \citet{gruber1994} typically assumes a categorical moderator and a treatment that stays on, covering negative controls \citep{olden2022}, regression decomposition under staggered adoption \citep{strezhnev2023}, doubly robust covariate-adjusted estimators and the bias from pooling not-yet-treated units \citep{ortiz2025}, and contrasts in subgroup average treatment effects on the treated (ATTs) under shared bias, together with their causal counterpart given covariates \citep{caron2025}. Political science work on interaction models \citep{bcg2006,HMX2019,BO2022} addresses specification and interpretation without panel identification. Finally, \citet{vanderweele2009} separates effect modification from interaction, \citet{bansak2021} names causal moderation, and \citet{xu2026factorial} bring these distinctions to panels with universal events.

We make four contributions. First, we unify all four uses in one panel-data framework and clarify testable implications. Second, we extend identification and imputation estimation to continuous moderators and treatments that turn on and off, adapting the kernel estimator of \citet{HMX2019}. Third, we clarify what the TWFE interaction term estimates in two- and multi-period panels, under common or moderator-specific period effects. Fourth, we develop two visual diagnostics for parallel bias and assess applied practice by auditing published claims and cataloging pre-treatment tests.

\section{Framework and Quantities of Interest}\label{sec:framework}

EM in levels, the EM contrast, and CM target three distinct estimands; the fourth use, NC, shares the EM-level estimand but relies on a different identification strategy.

\subsection{Setup}\label{sec:estimands}

Consider a panel of $N$ units observed over periods $t=1,\ldots,T$. For unit $i$ in period $t$, we observe an outcome $Y_{it}$, a binary treatment $D_{it}$ that may switch on and off, a moderator $M_{it}$, and covariates $X_{it}$ unaffected by the treatment.\footnote{Our results also extend to repeated cross-sections, where new individuals are sampled in each period, by aggregating individuals into cells, such as state-by-moderator cells, that serve as panel units. This extension requires that treatment leave cell composition unchanged and that the moderator be a trait unaffected by treatment (SM, Remark~\ref{rem:si-rcs}).} Our formal results assume a moderator $M_{it}=M_i$ fixed at its value before treatment, which treatment cannot affect.\footnote{When a moderator varies over time, we fix it at its last value before a unit's first treatment; the estimand then captures how effects vary with that baseline value, which may differ from how they vary with its current value (SM, Remark~\ref{rem:si-baseline}).}

Let $Y_{it}(d,m)$ denote unit $i$'s potential outcome in period $t$ under treatment $d$ and moderator value $m$. Here, $m$ indexes the unit's observed group for EM and a value set by intervention for CM. Under consistency, we observe this potential outcome at the unit's realized values,
\begin{equation}
Y_{it}=Y_{it}(D_{it},M_{it}).
\label{eq:consistency}
\end{equation}
Following \citet{liu2024}, we rule out anticipation of future treatment and carryover of past treatment into untreated periods. The no-carryover assumption restricts only untreated periods; in treated periods, outcomes may still depend on treatment history and exposure duration. In a treated period, $Y_{it}(1,m)$ denotes the outcome under the unit's realized treatment path, and $Y_{it}(0,m)$ denotes its counterfactual untreated outcome, which under no carryover equals the outcome had the unit never been treated. Focusing on treated observations of units observed untreated at least once, we define unit $i$'s treatment response at moderator value $m$ as
\begin{equation}
R_{it}(m)=Y_{it}(1,m)-Y_{it}(0,m).
\label{eq:response}
\end{equation}

\subsection{An admissible moderator}\label{sec:admissible}

All four uses share one baseline requirement.
\begin{assum}[Admissible moderator]\label{ass:admissible}
The treatment under study does not affect the moderator value that defines a unit's
group at period $t$. For every treatment path $\vect d$ through period $t$,
$M_{it}(\vect d)=M_{it}$, where $M_{it}(\vect d)$ is the moderator value under that path.
\end{assum}

\begin{figure}[tp]
\caption{A Causal Template for One Target Period}
\label{fig:compact-dag}
\centering
\definecolor{dagred}{HTML}{a8003b}
\tikzset{
  dagnode/.style={rectangle,rounded corners=2pt,draw,minimum width=15.5mm,minimum height=8.5mm,inner sep=2pt,font=\scriptsize,align=center},
  daglatent/.style={dagnode,dashed}
}
\newcommand{\dagbase}[1]{%
  \node[dagnode] (H) at (0,0) {History\\$H_t$};
  \node[dagnode] (M) at (2.2,0) {Moderator\\$M_t$};
  \node[dagnode] (D) at (4.4,0) {Treatment\\$D_t$};
  \node[dagnode] (Y) at (6.6,0) {Outcome\\$Y_t$};
  \node[daglatent] (U) at (3.3,-1.8) {Unobserved\\causes $U_t$};
  \draw[->] (H) -- (M);
  \draw[->] (D) -- (Y);
  \draw[->] (H) to[out=32,in=148] (D);
  \draw[->] (H) to[out=52,in=128,looseness=0.85] (Y);
  \draw[->] (M) to[out=-28,in=-152] (Y);
  \draw[->,dashed] (U) -- (M);
  \draw[->,dashed] (U) -- (D);
  \draw[->,dashed] (U) to[out=0,in=-110] (Y);
  #1}
\begin{minipage}[b]{.495\linewidth}\centering
\begin{tikzpicture}[>=Latex]
\dagbase{\draw[->] (M) -- (D);}
\node[anchor=south west,font=\small] at (-0.75,1.75) {(a) Admissible moderator};
\node[anchor=north,font=\footnotesize] at (3.3,-2.35) {\phantom{Red arrow}};
\end{tikzpicture}
\end{minipage}\hfill
\begin{minipage}[b]{.495\linewidth}\centering
\begin{tikzpicture}[>=Latex]
\dagbase{\draw[->,dagred,line width=1pt] (D) -- (M);
  \node[dagnode] (Dp) at (0.9,-1.8) {Earlier\\treatment $D_{t-1}$};
  \draw[->,dagred,line width=1pt] (Dp) -- (M);}
\node[anchor=south west,font=\small] at (-0.75,1.75) {(b) Inadmissible moderator};
\node[anchor=north,font=\footnotesize,text=dagred] at (3.3,-2.35) {Red arrows: treatment changes the moderator};
\end{tikzpicture}
\end{minipage}
\par\medskip
\begin{minipage}{.97\linewidth}\footnotesize\textit{Notes:} $H_t$ denotes observed pre-moderator history, the covariates fixed before the moderator. (a) Neither current nor earlier treatment affects $M_t$; causal moderation generally also rules out the dashed arrow from $U_t$ to $M_t$. (b) If current or earlier treatment affects $M_t$ (red), groups are formed after treatment, and none of the four claims applies to them.
 SM~\ref{sec:graphical-foundation} extends the template to the full panel.
\end{minipage}
\end{figure}
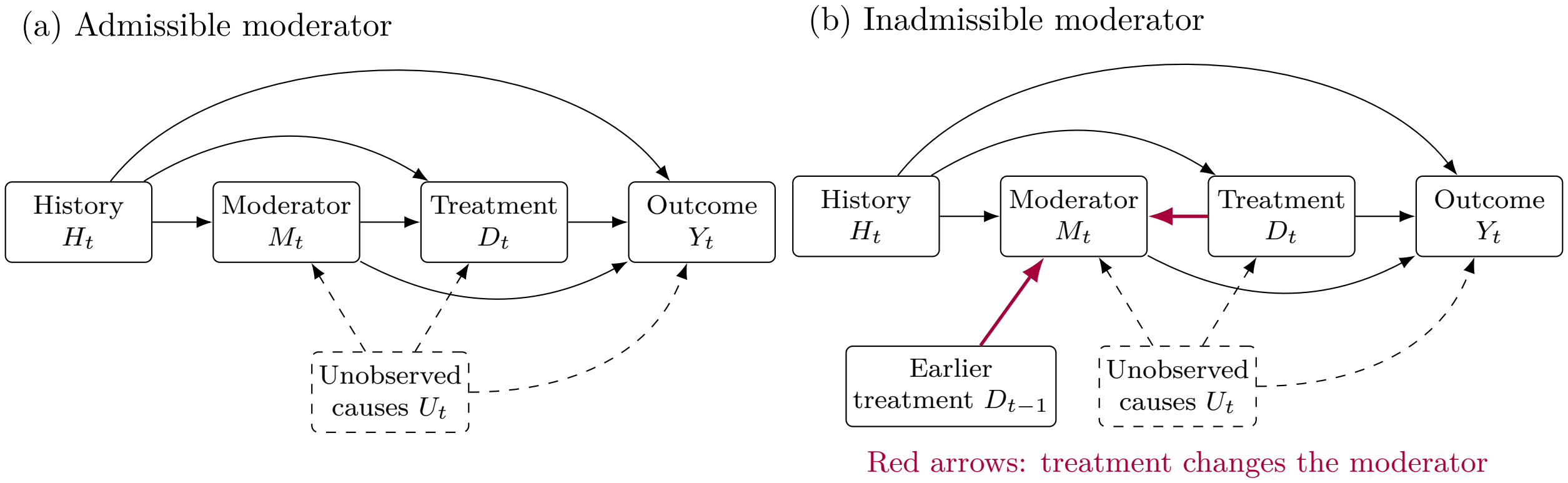

A moderator fixed before treatment begins \citep{vanderweele2009,bansak2021} satisfies Assumption~\ref{ass:admissible}, provided units do not adjust it in anticipation of treatment. \citet{lawall2025} meet this requirement by randomizing the cue alongside the appeal. \citet{dorsch2019} analyze a country-year panel in which states can enter and leave democracy. In most spells, they measure inequality roughly five years before each transition. In others, it is measured closer to the transition or under democracy, raising an admissibility concern because democracy may already have affected it (SM, Section~\ref{sec:si-case-dorsch}). Whenever treatment can alter the moderator, researchers must either use its pre-treatment value or turn to mediation analysis. Figure~\ref{fig:compact-dag} illustrates this requirement for a single period.

\subsection{Effect modification: levels and contrast}\label{sec:em}

Effect modification concerns treatment effects in existing subpopulations. At period $t$, the EM level $q_{em,t}(m)$ is the average treatment response among treated units with moderator value $m$, and the EM contrast $\tau_{em,t}(m,m')$ is the difference between two levels:
\begin{align}
q_{em,t}(m)&=\E\!\left[R_t(M_t)\mid D_t=1,M_t=m\right],
\label{eq:em-period}\\
\tau_{em,t}(m,m')&=q_{em,t}(m)-q_{em,t}(m').
\label{eq:em-contrast}
\end{align}
In \citet{dorsch2019}, EM levels measure democratization's effect at a given level of prior inequality, whereas the EM contrast shows only how much those effects differ across levels. Claiming that democratization raised inequality in egalitarian autocracies and lowered it in unequal ones therefore concerns EM levels. Neither quantity explains why effects differ or establishes a mechanism.

\subsection{Negative control}\label{sec:nc}

A negative control has the same estimand as an EM level: the treatment effect in a target group ($M=1$),
\begin{equation}
\tau_{nc,t}=q_{em,t}(1)=\E\!\left[R_t(1)\mid D_t=1,M_t=1\right].
\label{eq:nc-period}
\end{equation}
What distinguishes NC is that it uses a separate placebo group ($M=0$) to remove shared trend bias. Identifying this estimand requires both \emph{exclusion} and \emph{parallel bias}. Exclusion requires a zero average treatment effect in the placebo group, while parallel bias requires equal trend bias in both groups. In \citet{fouirnaies2018}, for example, the target group is the sector regulated by a legislative chair's committee, and the placebo group consists of all other sectors.

\subsection{Causal moderation}\label{sec:cm}

Causal moderation asks what the average treatment effect would be if all treated units kept their treatment histories while an intervention set their moderator to $m$. The period-$t$ CM level and contrast are
\begin{align}
q_{cm,t}(m)&=\E\!\left[R_t(m)\mid D_t=1\right],
\label{eq:cm-period}\\
\tau_{cm,t}(m,m')&=q_{cm,t}(m)-q_{cm,t}(m')
=\E\!\left[R_t(m)-R_t(m')\mid D_t=1\right].
\label{eq:cm-contrast}
\end{align}
In \citet{dorsch2019}, CM asks whether democratization would lower inequality by more in the same country had it been more unequal beforehand, a stronger claim than the EM contrast.

The two estimands diverge because EM averages over treated units observed at $m$, whereas CM averages over all treated units. If more unequal autocracies were also poorer, and poorer countries responded differently to democratization for reasons unrelated to inequality, the EM contrast would absorb those background differences while the CM contrast would not. In \citet{lawall2025}, by contrast, randomizing the cue makes EM and CM coincide.\footnote{The two estimands are equal as population quantities. In a given sample, the issue-cue and party-cue groups differ by chance, so separate EM and CM estimators can return different estimates.}

\subsection{Beyond two periods}\label{sec:beyond}

With more than two periods, treatment may start at different times and switch on and off. Studies then aggregate period-specific effects into a conditional marginal effect (CME), averaging over treated periods at each fixed value of the moderator. The CME weights periods by each group's own treated observations for EM and by all treated observations for CM:
\begin{align}
\tau_{em}^{CME}(m)
 &=\sum_{t=1}^T\omega_t^{em}(m)\,q_{em,t}(m),
&\omega_t^{em}(m)
 &=\frac{\pi_tf_t(m)}{\sum_{r=1}^T\pi_rf_r(m)},
\label{eq:em-aggregate-main}\\
\tau_{cm}^{CME}(m)
 &=\sum_{t=1}^T\omega_t^{cm}\,q_{cm,t}(m),
&\omega_t^{cm}
 &=\frac{\pi_t}{\sum_{r=1}^T\pi_r}.
\label{eq:cm-aggregate-main}
\end{align}
Here $\pi_t$ is the share of units treated in period $t$, and $f_t(m)$ is the share of those treated units with moderator value $m$ (or its density when $M$ is continuous).

Because $\omega_t^{em}(m)$ depends on $m$, the overall EM contrast $\tau_{em}^{CME}(1)-\tau_{em}^{CME}(0)$ mixes differences in effects with differences in treatment timing across groups. The \emph{standardized contrast} removes this timing shift by comparing groups within strata of calendar period and time since treatment where both have treated observations, using common weights. By contrast, the NC estimand retains the target group's own mix of strata because it targets that group's effect.

\subsection{Choosing an estimand}\label{sec:choose}

The choice of estimand should follow from the research question rather than the estimator. When the goal is to study subpopulations as they exist, such as deciding where to target a policy, EM levels or the EM contrast are appropriate. When the focus is a single group's effect and domain knowledge supplies an unaffected placebo group, NC is the natural choice. Finally, questions about whether changing the moderator itself would alter the treatment effect, such as whether inequality weakens the effect of democracy \citep{allen2026}, call for CM.

\section{Identification}\label{sec:identification}

Our identification results rest on a single identity: the difference in DID across two moderator groups equals the difference in their treatment effects plus the difference in their trend biases. Throughout, we assume a fixed, admissible moderator (Assumption~\ref{ass:admissible}), consistency~\eqref{eq:consistency}, and no anticipation or carryover.
SM~\ref{sec:si-identification} provides the proofs and the remaining standing conditions, and SM, Table~\ref{tab:quantities} summarizes the estimands and identifying conditions. We also checked formal versions of Propositions~\ref{v4:prop:identity-main}--\ref{prop:cm-id-main} and~\ref{v4:prop:interaction-main} in the proof assistant Lean~4 \citep{zhang2026lean}.

\subsection{Two periods: the DDD identity}\label{sec:identity}

With two periods and no unit treated in the first period, the difference in DID across two groups isolates the difference in treatment effects whenever both groups share the same trend bias. Consider a stylized example comparing democratizing countries (treated) with autocracies (comparison), split by prior inequality. In the high-inequality group, the Gini falls by three points among democratizers and rises by one among autocracies, giving a DID of $-4$. In the low-inequality group, it rises by three among democratizers and stays flat among autocracies, giving a DID of $3$. Their difference, the DDD, is $-7$. If the true effects are $-3$ and $4$, each DID is off by the same trend bias of $-1$. These biases cancel in the DDD, which recovers the true contrast of $-7$, even though neither DID recovers its own group's effect.

Formally, let $\Delta Y_i=Y_{i2}-Y_{i1}$ denote unit $i$'s observed outcome change, let $\Delta Y_i(0,m)$ denote its untreated outcome change at moderator value $m$, and let $D_i$ indicate treatment in period~2. Dropping the subscript $i$, we define each group's ATT, DID, and trend bias as
\begin{align}
\mathrm{ATT}(m)&=\E\!\left[R_{2}(m)\mid D=1,M=m\right],\nonumber\\
\mathrm{DID}(m)&=\E\!\left[\Delta Y\mid D=1,M=m\right]-\E\!\left[\Delta Y\mid D=0,M=m\right],\nonumber\\
b(m)&=\E\!\left[\Delta Y(0,m)\mid D=1,M=m\right]-\E\!\left[\Delta Y(0,m)\mid D=0,M=m\right].
\label{v4:eq:bias-main}
\end{align}

\begin{prop}[The DDD identity]\label{v4:prop:identity-main}\label{v4:cor:contrast-levels-main}\label{v4:cor:nc-main}
Consider two periods with a fixed binary moderator and no unit treated in period~1. Under consistency~\eqref{eq:consistency}, if each of the four cells defined by $D$ and $M$ has positive probability and outcomes have finite means, then $\mathrm{DID}(m)=\mathrm{ATT}(m)+b(m)$ for $m=0,1$, and $\mathrm{DDD}=\mathrm{DID}(1)-\mathrm{DID}(0)$ satisfies
\begin{equation}
\mathrm{DDD}
=\underbrace{\mathrm{ATT}(1)-\mathrm{ATT}(0)}_{\mathclap{\textup{difference in effects}}}
\;+\;\underbrace{b(1)-b(0)}_{\mathclap{\textup{difference in trend biases}}}.
\label{v4:eq:ddd-main}
\end{equation}
\end{prop}

Like each group's DID, the DDD is a statistical estimand defined from observed outcomes. By Equation~\eqref{v4:eq:ddd-main}, it equals the EM contrast, $\mathrm{ATT}(1)-\mathrm{ATT}(0)$, if and only if parallel bias holds, so that both groups share the same trend bias, $b(1)=b(0)$. In turn, a group's DID identifies its EM level, $\mathrm{ATT}(m)$, if and only if parallel trends holds within group $m$, so that $b(m)=0$. NC combines parallel bias with exclusion, $\mathrm{ATT}(0)=0$. This reduces the DDD to the target group's effect, $\mathrm{ATT}(1)$, while the placebo group's DID directly measures the shared bias, $\mathrm{DID}(0)=b(0)$. Exclusion is a substantive assumption about exposed placebo units that cannot be verified from the data alone \citep{caron2025,xu2026factorial}. Finally, CM averages over all treated units and cannot be identified from DIDs alone.

\begin{figure}[tp]
\centering
\caption{How Parallel Bias Identifies the Difference in Effects}\label{fig:identification}
\includegraphics[width=.92\linewidth]{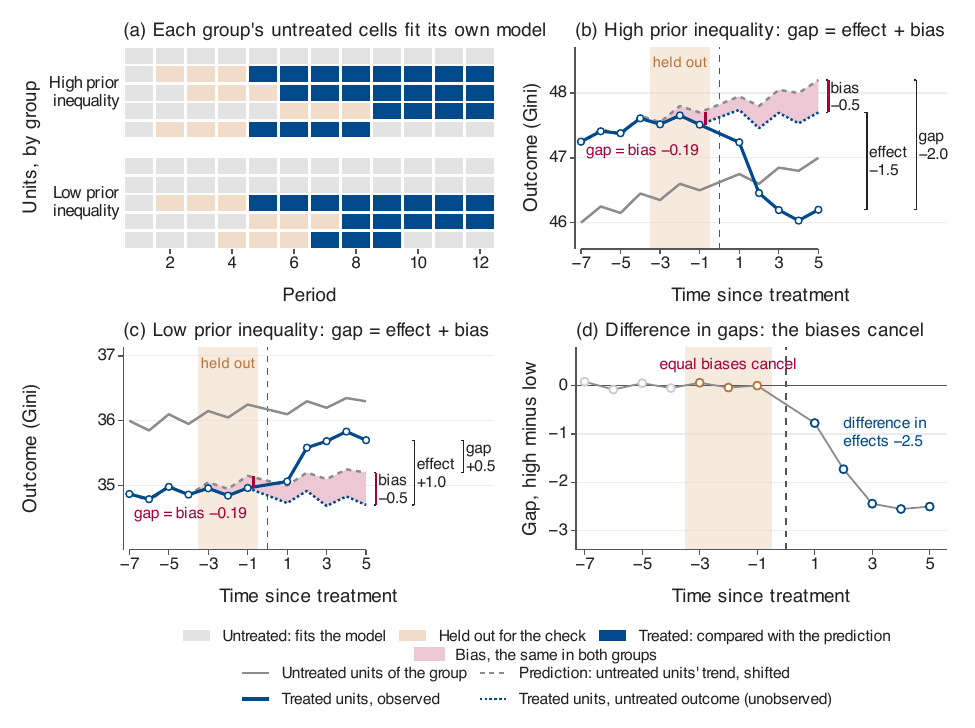}
\par\smallskip
\begin{minipage}{.95\linewidth}\footnotesize\textit{Notes:} Stylized democratization and inequality panel. (a) Treatment status for five units per group. Within each group, Equation~\eqref{v4:eq:first-stage-main} is fit to untreated observations in light grey, excluding three periods before first treatment in orange, held out to check the model's predictions. (b)--(c) Group averages across treated units by time since treatment, where $-1$ denotes the last untreated period. Each gap between observed and predicted outcomes equals the treatment effect plus the trend bias, shown by the shaded region. (d) The difference between the high- and low-inequality gaps is near zero by construction in fit periods, zero in held-out periods as the biases cancel, and equal to the difference in treatment effects after treatment.\end{minipage}
\end{figure}

\subsection{Effect modification in panel datasets}\label{sec:id-em}

With many periods and staggered timing, no single model-free DID exists. We define a group's DID by comparing each treated observation against a trend constructed from all untreated observations in that group, including untreated periods of ever-treated units. We specify a two-way model for each group's untreated outcomes:
\makeatletter\providecommand{\secondlabel}[1]{\ltx@label{#1}}\makeatother
\begin{equation}
Y_{it}(0)=\alpha_i+\lambda_t(M_i)+X_{it}'\beta+\epsilon_{it}.
\label{v4:eq:first-stage-main}\secondlabel{eq:fect-main}
\end{equation}
Here $Y_{it}(0)$ denotes $Y_{it}(0,M_i)$, $\alpha_i$ are unit fixed effects, $\lambda_t(m)$ are moderator-specific period fixed effects, $\beta$ are covariate coefficients that may vary by group, and $\epsilon_{it}$ is the error term. Equation~\eqref{v4:eq:first-stage-main} defines a prediction rule from untreated observations rather than an assumption (SM~\ref{sec:si-id-contrast}). The trend conditions below restrict only how $\epsilon_{it}$ averages over treated observations.

Let $\bar\E_m[\cdot]$ denote the average over group $m$'s treated observations, weighted by each period's share as in Equation~\eqref{eq:em-aggregate-main}, so that $\tau_{em}^{CME}(m)=\bar\E_m[R_t(m)]$. Dropping the subscript $i$, we define group $m$'s DID as the average difference between observed and predicted outcomes, and its trend bias as the average prediction error:
\begin{equation}
\mathrm{DID}(m)=\bar\E_m\!\left[Y_t-\alpha-\lambda_t(m)-X_t'\beta\right],
\qquad
\bar b(m)=\bar\E_m\!\left[\epsilon_t\right].
\label{eq:panel-did-main}
\end{equation}
Thus, $\bar b(m)$ is the average amount by which the model's predictions miss the untreated outcomes of group $m$'s treated observations. For a binary moderator, Proposition~\ref{v4:prop:identity-main} extends directly to panel datasets:
\begin{equation}
\mathrm{DID}(1)-\mathrm{DID}(0)
=\bigl[\tau_{em}^{CME}(1)-\tau_{em}^{CME}(0)\bigr]+\bigl[\bar b(1)-\bar b(0)\bigr].
\label{v4:eq:pooled-main}
\end{equation}
In Figure~\ref{fig:identification}, neither group's gap equals its treatment effect, yet their difference recovers the difference in effects because both groups share the same trend bias.

With staggered timing, equal bias in every period does not guarantee equal average biases when groups are treated at different times. Suppose prediction errors among treated observations average $0$ in early periods and $1$ in late periods for both groups, while $80\%$ of one group's treated observations occur late compared with $20\%$ of the other's. Their average biases are then $0.8$ and $0.2$, leaving $\mathrm{DID}(1)-\mathrm{DID}(0)$ off by $0.6$. Stratifying by period removes this discrepancy but shifts the target to the standardized contrast introduced above. Formally, partition treated observations into finitely many strata $\kappa$, such as cells defined by period and time since treatment. Within each stratum $\kappa$ and moderator group $m$, let $\tau_{em}(m\mid\kappa)$ be the average treatment response $R_t(m)$, $\mathrm{DID}(m\mid\kappa)$ the average gap between observed and predicted outcomes, and $\bar b(m\mid\kappa)$ the average prediction error $\epsilon_t$ across group $m$'s treated observations. Given weights $p^*_\kappa$ that sum to one and are positive only on strata where both groups have treated observations, the standardized contrast is $\tau_{em}^{std}(1,0;p^*)=\sum_\kappa p^*_\kappa\{\tau_{em}(1\mid\kappa)-\tau_{em}(0\mid\kappa)\}$.

\begin{assum}[Comparison support]\label{ass:em-overlap-main}
Every unit with a treated observation also has at least one untreated observation. Within each moderator group, every period contains untreated observations with positive probability, and the regressors in Equation~\eqref{v4:eq:first-stage-main} satisfy the full-rank condition on untreated observations.
\end{assum}

Assumption~\ref{ass:em-overlap-main} fails when an event reaches every unit at once, such as a nationwide famine. Because no moderator group has untreated observations after the event, each group's DID is instead defined as its before-after change, and its trend bias equals its entire untreated trend. This setting is the factorial DID design of \citet{xu2026factorial}. Here, parallel bias amounts to equal untreated trends across moderator groups, which identifies the EM contrast but not EM levels.

\begin{assum}[Parallel bias and parallel trends]\label{v4:ass:trends-main}
\assumpart{a}{v4:ass:pb-main} \emph{Parallel bias.} $\bar b(1)=\bar b(0)$.
\emph{Parallel bias by stratum} requires $\bar b(1\mid\kappa)=\bar b(0\mid\kappa)$ for every stratum $\kappa$
with $p^*_\kappa>0$.
\assumpart{b}{ass:em-pt-main} \emph{Parallel trends within group $m$.} $\bar b(m)=0$.
\end{assum}

Under parallel bias, the untreated-outcome model makes the same average error on both groups' treated observations.

\begin{prop}[Effect modification in panel datasets]\label{v4:prop:contrast-main}\label{prop:em-id-main}
Suppose the moderator is fixed over time, and consistency~\eqref{eq:consistency} and
Assumption~\ref{ass:em-overlap-main} hold. Then $\mathrm{DID}(m)=\tau_{em}^{CME}(m)+\bar b(m)$ for every
group $m$, with the analogous decomposition holding within every stratum; for a binary moderator,
Equation~\eqref{v4:eq:pooled-main} holds as well.
\begin{enumerate}[label=(\alph*),leftmargin=2em,itemsep=2pt,topsep=2pt]
\item \emph{Levels.} Under Assumption~\ref{ass:em-pt-main}, $\mathrm{DID}(m)=\tau_{em}^{CME}(m)$.
\item \emph{Contrast.} Under Assumption~\ref{v4:ass:pb-main},
$\mathrm{DID}(1)-\mathrm{DID}(0)=\tau_{em}^{CME}(1)-\tau_{em}^{CME}(0)$. Under parallel bias by stratum,
$\sum_\kappa p^*_\kappa\{\mathrm{DID}(1\mid\kappa)-\mathrm{DID}(0\mid\kappa)\}=\tau_{em}^{std}(1,0;p^*)$.
Neither form of parallel bias implies the other.
\end{enumerate}
\end{prop}

As in the two-period case, EM levels require parallel trends within a group, whereas the EM contrast requires only equal average departures from untreated trends. With a continuous moderator and prespecified $\lambda_t(\cdot)$, a trend bias constant in $m$ likewise identifies differences and slopes of the effect curve, though not its level unless the bias is zero (Remark~\ref{v4:rem:continuous}).

\subsection{Negative control}\label{sec:id-nc}

In panel datasets, exclusion again ensures that the placebo group's DID captures only trend bias. Under parallel bias, whether overall or by stratum, we can then subtract that bias from the target group's DID.

\begin{assum}[Exclusion]\label{v4:ass:exclusion-main}
$\tau_{em}(0\mid\kappa)=0$ for every stratum $\kappa$ in which the placebo group has treated observations.
\end{assum}

\begin{prop}[Negative control]\label{v4:prop:nc-main}
Suppose the conditions of Proposition~\ref{v4:prop:contrast-main} and Assumption~\ref{v4:ass:exclusion-main}
hold. Then $\mathrm{DID}(0)=\bar b(0)$, and $\mathrm{DID}(0\mid\kappa)=\bar b(0\mid\kappa)$ in every stratum
where the placebo group has treated observations. Under Assumption~\ref{v4:ass:pb-main},
$\mathrm{DID}(1)-\mathrm{DID}(0)=\tau_{em}^{CME}(1)$. If the placebo group has treated observations in
every stratum where the target group does, and parallel bias by stratum holds across those strata, then
\begin{equation}
\sum_\kappa\mu_1(\kappa)\bigl\{\mathrm{DID}(1\mid\kappa)-\mathrm{DID}(0\mid\kappa)\bigr\}
=\tau_{em}^{CME}(1),
\label{v4:eq:nc-main}
\end{equation}
which equals the target group's CME, where $\mu_1(\kappa)$ is the share of the target group's treated observations in stratum $\kappa$.
\end{prop}

Exclusion cannot be tested from the data, because under parallel bias a compensating bias can offset any placebo-group effect that keeps both groups' untreated means within the outcome bounds (Remark~\ref{v4:rem:exclusion-untestable}). A placebo-group DID near zero may therefore reflect either exclusion under parallel trends or a nonzero effect canceled out by bias. Conversely, a nonzero placebo-group DID, such as the DID of \foImpP{} points we estimate for other sectors in \citet{fouirnaies2018}, could reflect pure bias, a pure treatment effect, or both.

\subsection{Causal moderation}\label{sec:id-cm}

Identifying CM requires two steps beyond EM. First, once pre-moderator history is held fixed, treated units at different moderator values must be comparable in their potential treatment responses, i.e., exchangeable, and overlap in support. Second, untreated outcomes must identify each group's average treatment response at each history through a conditional trend assumption. Because treated units at different moderator values can differ in background characteristics that shape how they respond to treatment, CM conditions on a history $H_t$ of covariates determined before the moderator, excluding lagged treatments and outcomes that may already be affected by the moderator. Let $q_t(m,h)$ denote the response surface for treated units with moderator value $m$ and history $h$:
\begin{equation}
q_t(m,h)=\E\!\left[R_t(M_t)\mid D_t=1,M_t=m,H_t=h\right].
\label{eq:q-surface-main}
\end{equation}

\begin{assum}[Exchangeability and overlap of the moderator]\label{v4:ass:cm-main}
Let $r_t(m\mid h)$, the moderator's generalized propensity score (GPS), be the
probability or density of moderator value $m$ among units treated in period $t$ with
$H_t=h$, and let $\Mset_0$ denote the set of moderator values for which the claim is made.
For every $m\in\Mset_0$ and almost every $h$ under the distribution of $H_t$ among units treated in period $t$:
\begin{enumerate}[label=(\alph*),ref=\theassum(\alph*),leftmargin=2em,itemsep=2pt,topsep=2pt]
\item\label{ass:cm-exch-main} \emph{Exchangeability.}
\begin{equation}
\E\!\left[R_t(m)\mid D_t=1,M_t=m,H_t=h\right]=\E\!\left[R_t(m)\mid D_t=1,H_t=h\right].
\label{eq:cm-exch-main}
\end{equation}
\item\label{ass:cm-pos-main} \emph{Overlap.} $r_t(m\mid h)\ge c$ for some constant $c>0$.
\end{enumerate}
\end{assum}

Substantively, exchangeability requires that treated units with the same pre-moderator history $H_t$ share the same average response at $m$ regardless of their observed moderator value; in \citet{dorsch2019}, democratizing countries with the same pre-inequality history must not differ systematically in their response at a given inequality level. Conditioning on $D_t=1$ can violate exchangeability by inducing dependence between $M_t$ and unobserved determinants of the treatment response whenever both affect treatment selection (SM, Remark~\ref{v4:rem:exch-selection}). Overlap requires that every moderator value in $\Mset_0$ appear among treated units at every history $h$, so comparisons rely on observed counterparts rather than extrapolation.

\begin{prop}[What EM averages over, and the g-formula for CM]\label{prop:cm-id-main}\label{v4:lem:em-mixing-main}\label{cor:mixing-main}
Let $F_t(h\mid\cdot)$ denote the distribution of $H_t$ in the stated set of units.
\begin{enumerate}[label=(\alph*),leftmargin=2em,itemsep=2pt,topsep=2pt]
\item For any observed $H_t$ and every $m$ with $f_t(m)>0$, provided the response has a finite
mean and without any assumptions on trends or the moderator,
\begin{equation}
q_{em,t}(m)=\int q_t(m,h)\,dF_t(h\mid D_t=1,M_t=m).
\label{eq:em-mixing-main}
\end{equation}
\item Under Assumptions~\ref{ass:cm-exch-main} and~\ref{ass:cm-pos-main}, for every
$m\in\Mset_0$,
\begin{equation}
q_{cm,t}(m)=\int q_t(m,h)\,dF_t(h\mid D_t=1).
\label{eq:cm-gformula-main}
\end{equation}
\end{enumerate}
\end{prop}

By Proposition~\ref{prop:cm-id-main}, EM at $m$ averages the response surface over the histories of treated units observed at $m$, whereas CM averages it over all treated units. Under Assumption~\ref{v4:ass:cm-main}, the two coincide at $m$ in period $t$ whenever $H_t$ either does not predict the moderator or does not alter the response among units treated in period $t$. Even then, timing differences can separate them once averaged over periods (SM~\ref{sec:si-twfe-cm-many}).

In the second step, identifying $q_t(m,h)$ from untreated outcomes requires imposing the trend assumptions conditional on $H_t$. For a time-invariant moderator, we set $H_t=H_i$ and allow the period fixed effects in Equation~\eqref{v4:eq:first-stage-main} to vary with $H_i$. Conditional parallel trends given $H_t$ in every period and for almost every history identifies CM levels, whereas conditional parallel bias given $H_t$ identifies only CM contrasts. Unconditional parallel bias does not imply parallel bias given $H_t$, because each group averages its errors over its own mix of histories. Panel data aid CM less than EM: differencing removes time-invariant differences in untreated outcomes, not in treatment responses. A richer $H_t$ makes exchangeability more plausible but overlap harder to satisfy. A moderator randomized alongside treatment, as in \citet{lawall2025}, satisfies both conditions by design. By contrast, a CM interpretation of \citet{dorsch2019} requires prior inequality to be exchangeable given pre-moderator history, which panel data cannot guarantee.

\section{What the Interaction Regression Recovers}\label{sec:twfe}\label{sec:interaction}

When do $\tau$, $\beta_D$, and $\beta_D+\tau$ in Equation~\eqref{eq:linear-interaction} equal the estimand a researcher has in mind? Even when the identifying assumptions above hold, the TWFE interaction regression imposes extra restrictions of its own. SM~\ref{sec:si-twfe} states and proves the full results.

\subsection{Two periods}

We define the \emph{two-period case} as a balanced two-period panel with a fixed binary moderator, no unit treated in period~1, treated and comparison units in both groups, and no covariates. We compare Equation~\eqref{eq:linear-interaction} with \emph{common} period fixed effects $\lambda_t$ against \emph{moderator-specific} period fixed effects $\lambda_t(M_i)$.

In the stylized democratization example, common period fixed effects benchmark both groups' democratizers against a single pooled comparison trend. When the two groups are differenced, that shared trend cancels, reducing $\tau$ to the difference in Gini changes between high- and low-inequality democratizers, $-3-3=-6$ points, compared with a DDD of $-7$. The autocracies' separate trends, $1$ and $0$ points, drop out entirely, so $\tau$ departs from the DDD by their difference, $1-0=1$.

To generalize this calculation, we define three quantities for each group $m$: the observed trend among comparison units, $\chi_m=\E[\Delta Y\mid D=0,M=m]$; the counterfactual untreated trend among treated units, $\theta_m=\E[\Delta Y(0,m)\mid D=1,M=m]=b(m)+\chi_m$; and the share of comparison units in group $m$, $\varpi_m=\Prb(M=m\mid D=0)$.

\begin{prop}[What the coefficients recover with two periods]\label{v4:prop:interaction-main}
In the two-period case, the population least-squares coefficients in Equation~\eqref{eq:linear-interaction} are as follows.
\begin{enumerate}[label=(\alph*),leftmargin=2em,itemsep=2pt,topsep=2pt]
\item With common period fixed effects,
\begin{align}
\beta_D&=\mathrm{ATT}(0)+b(0)+\varpi_1(\chi_0-\chi_1),\qquad
\beta_D+\tau=\mathrm{ATT}(1)+b(1)+\varpi_0(\chi_1-\chi_0),\nonumber\\
\tau&=\E[\Delta Y\mid D=1,M=1]-\E[\Delta Y\mid D=1,M=0]\nonumber\\
&=\bigl[\mathrm{ATT}(1)-\mathrm{ATT}(0)\bigr]+\bigl[\theta_1-\theta_0\bigr]
=\mathrm{DDD}+(\chi_1-\chi_0).
\label{v4:eq:interaction-main}
\end{align}
\item With moderator-specific period fixed effects, or with the model without the interaction fitted separately in each moderator group, $\beta_D=\mathrm{DID}(0)$, $\beta_D+\tau=\mathrm{DID}(1)$, and $\tau=\mathrm{DDD}$.
\end{enumerate}
The two interaction coefficients differ by $\chi_1-\chi_0$.
\end{prop}

Part~(b) also covers the three-way regression common in applied work. In two periods, interacting $\mathrm{Post}_t\times\mathrm{Treated}_i\times\mathrm{Group}_i$ with all lower-order interactions and unit fixed effects is algebraically identical to Equation~\eqref{eq:linear-interaction} with moderator-specific period fixed effects, so its interaction coefficient equals the DDD. Under within-group parallel trends, $\beta_D$ and $\beta_D+\tau$ recover the EM levels, while $\tau$ recovers the EM contrast under parallel bias and the NC estimand under parallel bias and exclusion. Common period fixed effects additionally require parallel comparison trends, $\chi_1=\chi_0$.

Even without parallel bias, the common-period $\tau$ equals $\mathrm{ATT}(1)-\mathrm{ATT}(0)$ if and only if treated units in both groups share the same untreated trend, $\theta_1=\theta_0$ (SM, Section~\ref{sec:si-twfe-two}). Since $\theta_1-\theta_0=[b(1)-b(0)]+[\chi_1-\chi_0]$, the two specifications disagree whenever comparison trends differ, and at most one is unbiased. Because both parallel bias and $\theta_1=\theta_0$ concern counterfactual trends, only $\chi_1=\chi_0$ can be checked in the data by comparing the two interaction estimates.

\subsection{Causal moderation, a continuous moderator, and many periods}

Under a causal-moderation claim, no interaction regression directly targets the CM contrast. Even in two periods with moderator-specific period fixed effects, $\tau$ departs from the CM contrast by the EM--CM gap plus the trend-bias difference $b(1)-b(0)$, since treated units in different moderator groups may differ in pre-moderator history $H$. Simply adding $H$ linearly to the regression does not remove this gap (SM, Proposition~\ref{prop:twfe-covariates}).

With a continuous moderator, $\tau$ estimates a single linear slope and summarizes heterogeneity accurately only under linearity. In two periods with period effects that are linear in $M$, if the linear-in-$M$ model's trend bias has no linear slope in $M$ among treated units, $\tau$ is a nonnegatively weighted average of the derivative of an absolutely continuous effect curve. Even then, $\tau(m-m')$ recovers every pairwise EM contrast if and only if the treatment effect is linear across the treated support \citep{HMX2019}. Using common period fixed effects additionally requires that comparison trends have no linear slope in $M$; see Proposition~\ref{prop:twfe-continuous}, and Remark~\ref{rem:twfe-cont-many} in the SM for many periods.

With many periods, no covariates, and moderator-specific period fixed effects, $\tau$ equals the difference between the two groups' TWFE coefficients. Because TWFE weights observations differently from the target estimand and can assign negative weights \citep{dcdh2020,goodman2021,strezhnev2023,borusyak2024}, parallel bias no longer guarantees that $\tau$ is consistent for the EM contrast (Proposition~\ref{prop:twfe-many}), even though it suffices for imputation. When moderator groups adopt treatment on different schedules, $\tau$ can be nonzero even if treatment effects and trend errors are identical across groups in every period and at every exposure duration.

\begin{table}[tp]
\centering
\caption{Additional Sufficient Conditions for TWFE to Recover Each Estimand}\label{tab:twfe-main}
\setstretch{1}\small
\setlength{\tabcolsep}{6pt}
\begin{tabularx}{\textwidth}{@{}L{4.2cm}YL{1.9cm}@{}}
\toprule
Estimand & Sufficient condition beyond identification & Checkable in data? \\
\midrule
\multicolumn{3}{@{}l}{\textbf{Panel A. Two periods or block adoption}} \\
\addlinespace[3pt]
EM level; EM contrast; NC & None & --- \\
\addlinespace[5pt]
CM contrast & \textit{Either} (i) the moderator is jointly unrelated to history $H$ and period among treated observations, \newline
\textit{or} (ii) parallel bias holds without conditioning on $H$ and the treatment effect at each moderator value does not vary with $H$ or period. & (i) Yes \newline (ii) No \\
\midrule
\multicolumn{3}{@{}l}{\textbf{Panel B. Staggered or reversible treatment}} \\
\addlinespace[3pt]
EM level & The moderator group's average gap is constant across periods and cohorts. & Yes \\
\addlinespace[5pt]
EM contrast; NC & \textit{Either} the EM-level condition holds in both groups, \newline
\textit{or} both groups have the same cohort mix and their average gaps differ by the same amount in every period and cohort. & Yes \\
\addlinespace[5pt]
CM contrast & The EM-contrast condition holds, together with either (i) or (ii) above. & (i) Yes \newline (ii) No \\
\bottomrule
\end{tabularx}
\par\smallskip
\begin{minipage}{\textwidth}\footnotesize\textit{Notes:} All entries assume a balanced panel, a binary moderator, moderator-specific period fixed effects, and no covariates. A gap, the observed minus predicted outcome at a treated observation (Equation~\eqref{eq:panel-did-main}), equals the treatment effect plus the trend error. A cohort is the set of units sharing the same treatment periods, and the cohort mix includes never-treated units. For CM, parallel bias given $H$ is defined relative to comparison trends not adjusted for $H$. ``Yes'' means that the data can reject the condition but not confirm it; identifying assumptions, including the exclusion restriction that allows NC to share the EM-contrast condition, remain untestable. SM Table~\ref{tab:twfe} states these conditions formally and covers common period fixed effects and continuous moderators.
\end{minipage}
\end{table}

In a balanced panel, this weighting problem disappears with two periods or under block adoption (without any missing data), where all treated units within each moderator group share the same treatment periods. Table~\ref{tab:twfe-main} summarizes the additional sufficient conditions for these designs (Panel~A) and for the more common setting of staggered or reversible treatment (Panel~B).

Constant average gaps are plausible mainly when treatment effects and trend errors do not vary across periods or cohorts. Relying on an identical cohort mix across groups requires adoption timing to be unrelated to the moderator, as in randomized rollouts. Imputation, introduced in the next section, requires none of these extra conditions because it averages the same gaps using the target estimand's weights.

\section{Estimation}\label{sec:id-estimation}

To avoid the implicit weighting and common-trend restrictions of the TWFE interaction regression, we use counterfactual imputation \citep{xu2017, liu2024,borusyak2024}.

\subsection{Imputation}\label{sec:estimation}

Let $\Tset$ denote the set of treated observations $(i,t)$. The imputation estimator proceeds in four steps:
\begin{enumerate}[label=\textbf{Step \arabic*.},leftmargin=2.2cm]
\item Fit model~\eqref{v4:eq:first-stage-main} by least squares on untreated observations with moderator-specific period fixed effects, by including moderator-by-period indicators (or, for a continuous moderator, period effects linear in it) or by fitting each moderator group separately, which also allows covariate coefficients to differ across groups. For CM, if untreated trends vary with pre-moderator history $H$, interact period fixed effects with $H$, which differs from simply adding $H$ to $X_{it}$.
\item Impute each treated observation's untreated outcome from the fitted model,
\[
\widehat Y_{it}(0)=\widehat\alpha_i+\widehat\lambda_t(M_i)+X_{it}'\widehat\beta,
\qquad (i,t)\in\Tset.
\]
\item Compute each treated observation's gap,
\begin{equation}
\widehat\delta_{it}=Y_{it}-\widehat Y_{it}(0),
\qquad (i,t)\in\Tset.
\label{eq:gap-main}
\end{equation}
\item Aggregate the gaps to target the chosen estimand.
\end{enumerate}

With a binary moderator, Step~4 aggregates the gaps in four ways that differ only in how they weight observations across groups and strata:
\begin{align}
\widehat\tau_{em}^{CME}(m)
&=\frac{\sum_{(i,t)\in\Tset}\ind\{M_i=m\}\,\widehat\delta_{it}}
        {\sum_{(i,t)\in\Tset}\ind\{M_i=m\}},
\label{eq:em-discrete-main}\\
\widehat\tau_{em}^{CME}(1,0)
&=\widehat\tau_{em}^{CME}(1)-\widehat\tau_{em}^{CME}(0),
\label{v4:eq:ddd-hat-main}\\
\widehat\tau_{em}^{std}
&=\sum_{\kappa}\widehat p^{\,*}_\kappa\,\bigl(\bar\delta_{1\kappa}-\bar\delta_{0\kappa}\bigr),
\label{v4:eq:std-hat-main}\\
\widehat\tau_{cm}^{CME}(m)
&=\frac{\sum_{(i,t)\in\Tset}\ind\{M_i=m\}\,\widehat\delta_{it}/\widehat r_t(m\mid H_{it})}
        {\sum_{(i,t)\in\Tset}\ind\{M_i=m\}/\widehat r_t(m\mid H_{it})}.
\label{eq:cm-discrete-main}
\end{align}

For EM, Equation~\eqref{eq:em-discrete-main} targets EM levels, Equation~\eqref{v4:eq:ddd-hat-main} targets the overall contrast, and Equation~\eqref{v4:eq:std-hat-main} targets the standardized contrast of Proposition~\ref{v4:prop:contrast-main}. The standardized contrast compares mean gaps $\bar\delta_{1\kappa}$ and $\bar\delta_{0\kappa}$ within strata $\kappa$. Because the overall and standardized contrasts weight strata differently, they can diverge whenever treatment effects vary across periods or exposure durations, even when both parallel-bias assumptions hold. Reporting both shows sensitivity to stratum weights without treating disagreement as proof of bias. For NC, Equation~\eqref{v4:eq:std-hat-main} sets $\widehat p^{\,*}_\kappa$ to the target group's stratum shares, requiring stratum-level parallel bias and treated placebo observations in every target-group stratum.

For CM, Equation~\eqref{eq:cm-discrete-main} weights each gap by the inverse of the estimated generalized propensity score, $\widehat r_t(m\mid H_{it})$ \citep{hirano2004}. With a continuous moderator, we replace the group means with a local-linear kernel regression of the gaps on the moderator, incorporating inverse-GPS weights for CM (SM, Section~\ref{sec:si-est-detail}).

Because $\bar b(m)$ is defined as the average error of the untreated-outcome model Step~1 fits, each group's mean gap converges in large samples to its treatment effect plus that error. Apart from standard regularity, kernel-smoothness, and GPS-specification conditions, imputation adds no identifying assumption beyond those already stated (SM, Proposition~\ref{prop:cons-main}).

\subsection{Empirical applications}\label{sec:est-examples}\label{sec:case-lawall}

\begin{figure}[tp]
\caption{Lawall et al. (2025): Effect Modification and Causal Moderation Coincide}\label{fig:lawall-main}
\centering
\includegraphics[width=.92\linewidth]{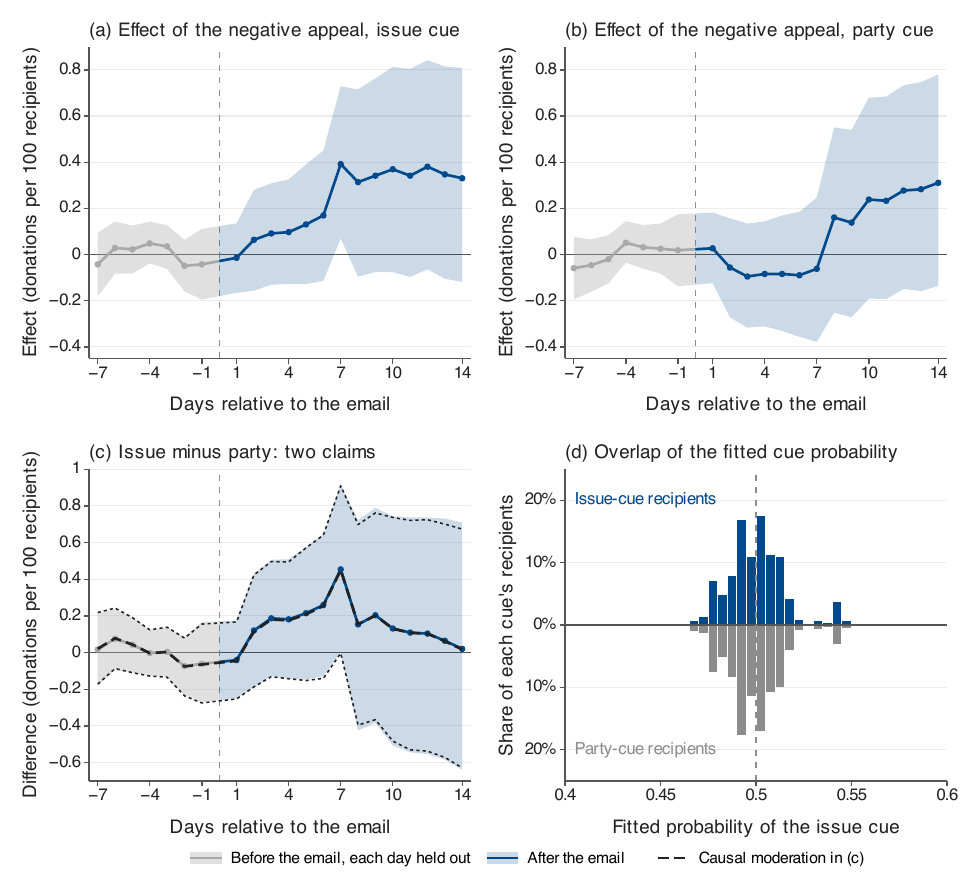}
\par\smallskip
\begin{minipage}{.97\linewidth}\footnotesize\textit{Notes:} Cumulative donations per 100 recipients from seven days before the email, holding out each pre-email day in turn. (a)--(b) Mean gap among negative-email recipients under each cue, using cue-specific day effects. (c) Issue minus party cue, showing effect modification (solid) and inverse-GPS causal moderation (dashed). (d) Fitted issue-cue probability given baseline covariates among the \lawallNegN{} negative-email recipients, as shares of each cue group. Shaded bands show 95\% percentile intervals from \lawallDiagDraws{} bootstrap draws.
\end{minipage}
\end{figure}

In \citet{lawall2025}, we construct a daily panel of cumulative donations from seven days before to 14 days after the fundraising email across the four cells of the $2\times2$ design, with \lawallCellN{} recipients per cell. Step~1 fits recipient fixed effects and cue-specific day fixed effects on all days for positive-email recipients and on pre-email days for negative-email recipients (SM, Section~\ref{sec:si-case-lawall}). At day seven, the imputation estimates for the negative appeal are \lawallHunParty{} ($[\lawallHunPartyLo{},\lawallHunPartyHi{}]$) donations per 100 recipients under the party cue and \lawallHunIssue{} ($[\lawallHunIssueLo{},\lawallHunIssueHi{}]$) under the issue cue, yielding an EM contrast of \lawallHunCon{} ($[\lawallHunConLo{},\lawallHunConHi{}]$) with a 95\% confidence interval that barely excludes zero. These intervals use a bootstrap that resamples recipients within each of the four assigned cells, a stratified scheme that falls outside the asymptotic coverage guarantee below (SM, Remark~\ref{rem:boot-scope}). Inverse-GPS reweighting gives a day-seven CM contrast of \lawallHunCM{}. As randomization implies, the EM and CM curves nearly coincide on every day and fade toward zero by day 14 (Figure~\ref{fig:lawall-main}(c)).

Imposing common day fixed effects, which the authors do not do, drops positive-email recipients from the contrast and shifts the day-seven imputation contrast to \lawallHunPool{} ($[\lawallHunPoolLo{},\lawallHunPoolHi{}]$; SM, Figure~\ref{fig:si-lawall-scatter}(b)). The shift of \lawallHunPos{} ($[\lawallHunPosLo{},\lawallHunPosHi{}]$) equals the cue difference among positive-email recipients, which common day fixed effects force to zero (Proposition~\ref{v4:prop:period-effects}). Randomization balances recipients across cues before treatment, yet it does not guarantee a zero difference afterward, because the cue itself can affect positive-email donations. As Proposition~\ref{v4:prop:interaction-main} implies, a two-period TWFE interaction regression on the pre-email baseline and day seven matches both contrasts, yielding interaction coefficients of \twfeLaCommon{} with common day fixed effects and \twfeLaSpecific{} with cue-specific ones. Randomization supports the cue-specific estimate.

In \citet{dorsch2019}, Step~1 fits country fixed effects, year effects linear in prior inequality, the moderator's main effect, and lagged log GDP per capita on untreated country-years, assuming no carryover as countries switch in and out of democracy (SM, Section~\ref{sec:si-case-dorsch}). Following the authors, we retain lagged income as a control, but we omit lagged Gini because democratization directly affects it. Because past democracy may also affect income, each gap between observed net Gini and its imputed untreated value is conditioned on lagged income and need not isolate the total or direct effect of democratization.

\subsection{Other estimators and inference}\label{sec:other-estimators}

Even with moderator-specific period fixed effects, the imputation estimator's parallel-bias condition can fail under staggered adoption if untreated trends drift before treatment. Because Step~1 benchmarks each treated observation against all of that unit's untreated periods, imputation errors vary with adoption timing, so groups with distinct adoption-time mixes can accumulate unequal average errors (SM, Section~\ref{sec:si-est-detail}). In that setting, the cohort-period DID estimator \citep{cs2021} compares each treated unit only against its last untreated period using never-treated units, avoiding the bias from pooling not-yet-treated units in triple differences \citep{ortiz2025}. It targets the standardized contrast under parallel bias within each cohort and period, alongside shared-strata and history-composition conditions (SM, Section~\ref{sec:si-id-matched}). As a rule of thumb, we recommend imputation when treatment reverses or pre-treatment estimates are flat, and cohort-period DID when adoption is staggered, pre-treatment trends drift, and cohort-period parallel bias is plausible. When NC relies on parallel bias conditional on covariates, the estimators of \citet{ortiz2025} average over the target group's covariate distribution, whereas simply differencing two separately adjusted DIDs does not.

For inference, we use a bootstrap that resamples whole independent units, or clusters when units share shocks, and re-estimates every stage, including the GPS model. With many independent units or clusters, its percentile intervals have asymptotically nominal coverage for the probability limits of the group mean gaps, their contrasts, and the inverse-GPS-weighted means. These intervals can still undercover in settings outside those guarantees, such as under kernel smoothing bias for continuous moderators, with few clusters, or when pooling across multiple imputations of an outcome series (SM, Section~\ref{sec:si-est-bootstrap}).

\section{Diagnostics}\label{sec:diagnostics}

Because the four uses rely on different identifying assumptions, no single diagnostic covers all of them. Even when an assumption has testable pre-treatment implications, extending that evidence to post-treatment periods requires an untestable link between pre- and post-treatment bias. Diagnostics can thus cast doubt on a claim, but they cannot establish identification.

Under the imputation estimator, pre-treatment checks use held-out periods rather than standard event-study leads \citep{liu2024}. Fitting a unit fixed effect to an untreated observation pulls its residual toward zero, so in-sample pre-treatment residuals can look flatter than the true gaps \citep{li2025}. Below, we introduce two diagnostics for parallel bias: the parallel bias plot using \citet{lawall2025} and the moderator-curve plot using \citet{dorsch2019}.

\subsection{The parallel bias plot}\label{sec:diag-pb}

For a binary or categorical moderator, the parallel bias plot compares the two groups' held-out gaps as treatment approaches. Define event time $s$ relative to each unit's switch-on into treatment, with $s=1$ for the first treated period and $s=-1$ for the last untreated period before it, omitting $s=0$; when treatment switches on and off, each spell counts from its own start. For a pre-treatment period $s$, or a held-out block of periods, the check withholds untreated observations at $s$ from Step~1, refits the first-stage model with moderator-specific period fixed effects, imputes those outcomes, and computes each observation's held-out gap between observed and imputed untreated outcomes. The plot displays the between-group difference in mean held-out gaps against event time alongside post-treatment contrasts from the standard fit. For a continuous moderator, it instead displays the least-squares slope of the held-out gaps on the moderator. If post-treatment trend bias resembles pre-treatment trend bias, parallel bias implies pre-treatment differences near zero.

To prevent post hoc interpretation, researchers should fix the number of held-out periods and the tests before inspecting the held-out gaps. Let $k=\min(3, T_{\text{pre}}-1)$ be the number of most recent pre-treatment periods held out together, where $T_{\text{pre}}$ counts untreated pre-treatment periods. A joint Wald test at the 5\% level summarizes these $k$ periods under the null hypothesis that all $k$ held-out differences equal zero. Rejecting the Wald null indicates unequal trend bias before treatment, casting doubt on parallel bias without refuting it, since the assumption concerns treated periods rather than earlier ones (SM, Proposition~\ref{prop:pb-relation}(c)), whereas failing to reject zero does not support parallel bias \citep{chiu2026}, because finite-sample imprecision can leave the test unable to rule out substantial bias. An accompanying equivalence test checks whether the pre-treatment data can rule out a trend bias as large as half the post-treatment contrast (SM, Section~\ref{sec:si-est-pretest}). Held-out differences speak to the overall contrast only when pre- and post-treatment trend biases are linked and, if the groups are treated at different times, their treated observations are spread similarly over calendar periods.

\begin{figure}[tp]
\caption{The Parallel Bias Plot in Three Applications}\label{fig:lawall-pb}
\centering
\includegraphics[width=.8\linewidth]{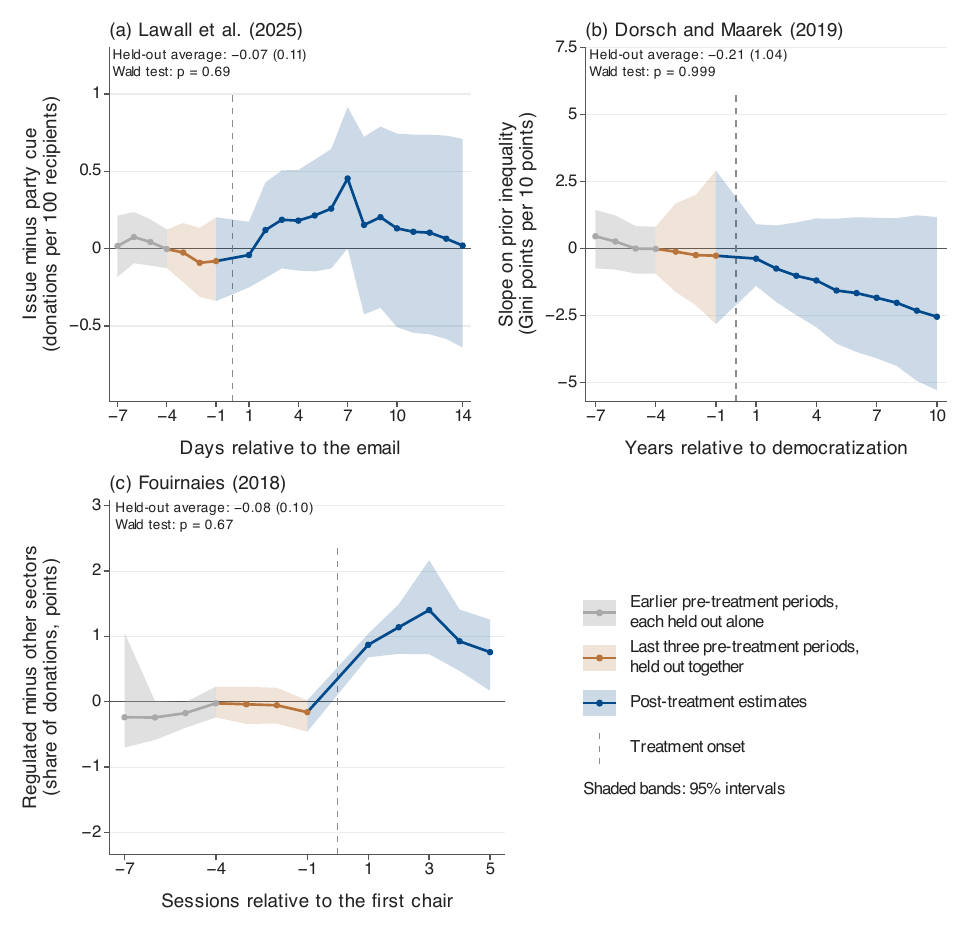}
\par\smallskip
\begin{minipage}{.97\linewidth}\footnotesize\textit{Notes:} (a) \citet{lawall2025}: issue- minus party-cue difference in mean donation gaps per 100 negative-email recipients by day, using recipient and cue-specific day fixed effects and \lawallDiagDraws{} cell-stratified bootstrap draws. (b) \citet{dorsch2019}: slope of net Gini gaps on prior net Gini per ten Gini points by year relative to the first democratic year, where $-1$ is the transition year, using \nw{\emcDraws} country-bootstrap draws across \nw{\dorNimp} imputations. (c) \citet{fouirnaies2018}: regulated- minus other-sector difference in mean donation-share gaps in points by session relative to first chairing, using the NC estimate's first stage, with sector-specific period fixed effects, and \nw{\foPbDraws} legislator-bootstrap draws. Parentheses report 95\% interval width divided by 3.92; Wald tests evaluate whether all three jointly held-out estimates equal zero, using \citet{li1991} in panel~b.
\end{minipage}
\end{figure}

Figure~\ref{fig:lawall-pb}(a) illustrates the plot on \citet{lawall2025}, where randomization guarantees parallel trends and thus parallel bias. Holding out the last $k=3$ pre-email days together gives held-out differences whose 95\% intervals all cover zero, and the Wald test returns $p=\lawallWaldP{}$.

\subsection{The moderator-curve plot}\label{sec:diag-curve}

Dichotomizing a continuous moderator can mask how treatment effects and pre-treatment trend bias vary across its range. The moderator-curve plot avoids this loss by fitting a local-linear kernel regression of held-out gaps on the moderator from its 5th to 95th percentile alongside the corresponding post-treatment curve, with both pointwise and simultaneous 95\% bootstrap bands; the simultaneous band covers the entire bootstrap curve in 95\% of draws. Here, the pre-treatment counterpart of parallel trends is a held-out curve at zero, whereas the counterpart of parallel bias is a flat held-out curve. The joint Wald test applies to the $k$ held-out linear slopes, while a \emph{flatness test} evaluates whether the entire held-out curve is flat from the 5th to 95th percentile to capture nonlinear variation in trend bias (SM, Section~\ref{sec:si-est-pretest}). A flat curve shifted away from zero is consistent with parallel bias, whereas a curve whose simultaneous band contains no flat line suggests a departure from parallel bias.

\begin{figure}[tp]
\caption{The Moderator-Curve Plot: Democratization and Inequality by Prior Inequality}\label{fig:dorsch-curve}
\centering
\includegraphics[width=.95\linewidth]{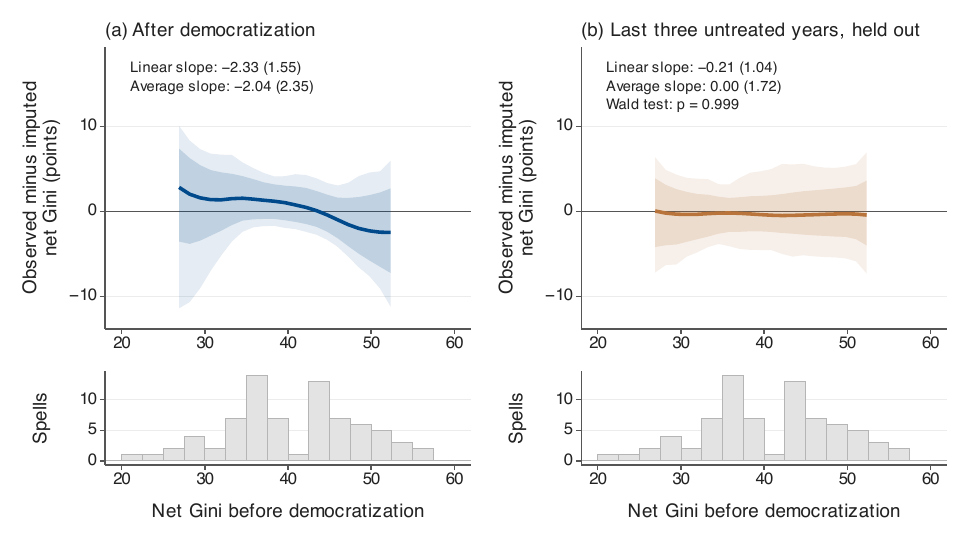}
\par\smallskip
\begin{minipage}{.97\linewidth}\footnotesize\textit{Notes:} Local-linear fits of net Gini gaps on prior net Gini from its 5th to 95th percentile in \citet{dorsch2019} for (a) democratic country-years and (b) the last three untreated years before each democratic spell, namely the transition year and two prior years, held out together. Inner and outer bands show pointwise and simultaneous 95\% intervals from \nw{\emcDraws} country-bootstrap draws pooled across \nw{\dorNimp} imputations. The linear slope is the least-squares slope of the gaps on prior inequality in (a) and the mean of the three held-out slopes in (b); the average slope averages the local slope over country-years in the window, both per ten Gini points, with 95\% interval width divided by 3.92 in parentheses. The Wald test checks whether all three held-out slopes equal zero using the statistic of \citet{li1991}. Lower panels show democratic spells by prior inequality.
\end{minipage}
\end{figure}

Figure~\ref{fig:dorsch-curve} applies the plot to \citet{dorsch2019} over prior net inequality from its 5th percentile at \nw{\dorGridLo} Gini points to its 95th at \nw{\dorGridHi}. After democratization (panel~a), the estimated effect declines from \dorCurveLow{} to \dorCurveHigh{} Gini points, matching the authors' pattern, though bands are wide throughout. Before treatment (panel~b), the last three untreated years are held out together; because treatment is democracy lagged one year, the last held-out year is the transition year, when inequality may already respond to democratization. The held-out slopes in Figure~\ref{fig:lawall-pb}(b) all have 95\% intervals covering zero, with a Wald $p=\dorWaldP{}$. The held-out curve stays within \dorHoCurveMax{} points of zero, both bands cover zero throughout, and the flatness test returns $p=\dorFlatP{}$, giving no sign that trend bias varies with prior inequality.

Both plots also share a structural limitation. Held-out gaps near zero, or a flat held-out curve, cannot rule out a departure from the untreated-outcome model that begins only after treatment, nor can pre-treatment data tell whether such post-treatment bias is equal across moderator groups. With bounded outcomes, for example, a linear two-way model can extrapolate untreated predictions beyond the feasible range, generating error that grows with time since treatment yet stays invisible in held-out periods. Checking whether imputed untreated outcomes cross the bound and tracking how estimated effects evolve after treatment can help expose this problem.

\subsection{Beyond parallel bias}\label{sec:diag-beyond}

Parallel bias suffices for the EM contrast, whereas the other three claims impose additional conditions requiring separate checks. For EM levels, each moderator group requires parallel trends on its own, so held-out gaps must sit near zero within each group separately.

\label{sec:case-nc}An NC claim adds exclusion to parallel bias, and in \citet{fouirnaies2018} the assumption of no carryover also requires checking. In that study, treatment is chairing one of \foSectors{} sector committees, the target group is the regulated sector, and the placebo group consists of the chair's other sectors. The outcome is a legislator's share of a sector's chamber donations, and our comparison units are legislators without a chair or leadership post. The published triple-difference estimate reproduces as \foPubDDD{} points \citep[Table~3]{fouirnaies2018}. Under imputation with sector-specific period fixed effects, the mean gap is \foImpT{} points ($[\foImpTLo{},\foImpTHi{}]$) for the regulated sector and \foImpP{} points ($[\foImpPLo{},\foImpPHi{}]$) for other sectors, a difference of \foImpDDD{}. Reweighting other sectors' gaps to the regulated sector's legislator-session mix, which the NC estimand retains, yields an NC estimate of \foNC{} points ($[\foNCLo{},\foNCHi{}]$).\footnote{Because the weights are defined at the legislator-session level and the moderator is session-specific, this reweighting falls outside our formal identification results, and its confidence interval outside our bootstrap's asymptotic guarantee.} Figure~\ref{fig:lawall-pb}(c) applies the parallel bias plot to the NC estimate's own first stage, holding out together the last three sessions before each legislator's first chair session. Every 95\% interval covers zero, and the Wald test returns $p=\foPbWaldP{}$.

Two conditions remain beyond pre-treatment checks. First, holding out the comparison session immediately after a legislator's first chair spell, as in the carryover test of \citet{liu2024}, yields a mean gap of \foCarryTOne{} points ($[\foCarryTOneLo{},\foCarryTOneHi{}]$) for the formerly regulated sector versus \foCarryPOne{} ($[\foCarryPOneLo{},\foCarryPOneHi{}]$) for other sectors. Regulated-sector donations remain higher in the session after a chair steps down, pointing to carryover unless post-spell untreated outcomes depart from the model for another reason. Omitting chairs' later untreated sessions raises the NC estimate to \foNCNoCarry{} ($[\foNCNoCarryLo{},\foNCNoCarryHi{}]$) on a smaller sample. Second, reading the NC contrast as the regulated sector's effect requires exclusion even under parallel bias. Under weighted parallel bias, where average trend bias is equal across groups at the regulated sector's session mix, that effect equals the NC estimate plus the chair's effect on other sectors at those weights (SM, Sections~\ref{sec:si-id-nc} and~\ref{sec:si-case-nc}). It is larger if chairing raises other sectors' giving, smaller if chairing lowers it, and zero only if chairing lowers other sectors' shares by \foTip{} points at those weights.

For CM, inverse-GPS-weighted held-out gaps check the conditional trend condition only on average across histories $H_t$, since departures of opposite sign can cancel across values of $h$; covariate balance on $H$ after weighting checks the GPS model. Exchangeability cannot be tested and calls for sensitivity analysis for unmeasured confounding of the moderator \citep{blackwell2014,vanderweele2011}, that is, for the possibility that units at one moderator value show extra treatment response for reasons other than the moderator itself (SM, Section~\ref{sec:si-sensitivity}). Within a stated family of violations, a tipping value is the degree of confounding that reduces an estimated contrast to zero, letting readers judge whether such confounding is plausible. In the binary case, if confounding adds a constant difference in extra treatment response between the two moderator groups, the contrast reaches zero when that difference equals the contrast itself (SM, Section~\ref{sec:si-sens-family}). In \citet{lawall2025}, randomizing the moderator makes sensitivity analysis unnecessary.

\section{Reviewing the Literature}\label{sec:current-practice}

We now examine how political scientists use moderator interactions in practice. Apart from the three motivating studies, we report results in aggregate; study-by-study results appear in the SM (Table~\ref{tab:si-em-census} and Section~\ref{sec:si-em-screen}).

\subsection{Claims and assumptions in published articles}\label{sec:audit-claims}

The \nw{\auditContrastArticles} articles with a treatment--moderator interaction yield \auditContrasts{} contrasts, including \nw{\auditBinaryN} with a binary moderator, \nw{\auditThreeWayN} of which use three-way specifications, and \nw{\auditContinuousN} with a continuous moderator. We exclude \nw{\auditSplitN} subgroup-split analyses across \nw{\auditSplitArticles} articles that run separate regressions by group without an interaction. Language models coded each article's main text for claimed purposes, reported checks, stated identifying assumptions, and EM targets. This coding captures only what authors state in the text (SM, Sections~\ref{sec:si-corpus-audit} and~\ref{sec:si-audit-recode}).

Of the \nw{\auditAOldEMN} EM contrasts, descriptive and mechanism claims together, \auditEMTLevelsShare\% target only EM in levels, \auditEMTContrastShare\% only the EM contrast, \auditEMTBothShare\% both, and \auditEMTNoneShare\% neither. The four uses cut across articles (Table~\ref{tab:current-practice}), and \auditArtShareMultiMixed\% of the \nw{\auditArtMulti} articles with multiple contrasts advance more than one type of claim.

\begin{table}[tp]
\centering
\caption{Checks and Stated Assumptions, by Type of Claim}
\label{tab:current-practice}
\small
\setlength{\tabcolsep}{3pt}
\begin{tabularx}{\textwidth}{@{}>{\raggedright\arraybackslash}X r r r r r r@{}}
\toprule
 & & & \multicolumn{4}{c}{Share of these contrasts whose authors} \\
\cmidrule(l){4-7}
Claim as coded & Contrasts & \begin{tabular}[b]{@{}r@{}}Articles\\(share of \auditContrastArticles{})\end{tabular} & \begin{tabular}[b]{@{}r@{}}State no\\assumption for\\the contrast\end{tabular} & \begin{tabular}[b]{@{}r@{}}Check pretrends\\of the pooled\\effect\end{tabular} & \begin{tabular}[b]{@{}r@{}}Check the\\contrast before\\treatment\end{tabular} & \begin{tabular}[b]{@{}r@{}}Check support\\or balance\end{tabular} \\
\midrule
EM, description & \auditTabEMdescN & \auditArtEMdesc{} (\auditArtShareEMdesc\%) & \auditAOldEMdescNoneOrPooled\% & \auditTabEMdescMainPre\% & \auditTabEMdescPre\% & \auditTabEMdescEither\% \\
\addlinespace[5pt]
EM, mechanism & \auditTabEMprocN & \auditArtEMproc{} (\auditArtShareEMproc\%) & \auditAOldEMprocNoneOrPooled\% & \auditTabEMprocMainPre\% & \auditTabEMprocPre\% & \auditTabEMprocEither\% \\
\addlinespace[5pt]
CM & \auditTabCMN & \auditArtCM{} (\auditArtShareCM\%) & \auditAOldCMNoneOrPooled\% & \auditTabCMMainPre\% & \auditTabCMPre\% & \auditTabCMEither\% \\
\addlinespace[5pt]
NC-labeled & \auditTabNCN & \auditArtNC{} (\auditArtShareNC\%) & \auditAOldNCNoneOrPooled\% & \auditTabNCMainPre\% & \auditTabNCPre\% & \auditTabNCEither\% \\
\midrule
All & \auditTabAllN & \auditContrastArticles & \auditAShareNoneOrPooled\% & \auditTabAllMainPre\% & \auditTabAllPre\% & \auditTabAllEither\% \\
\bottomrule
\end{tabularx}
\par\vspace{6pt}
\parbox{\textwidth}{\footnotesize \textit{Notes:} EM, CM, and NC denote effect modification, causal moderation, and negative control, respectively. \emph{Articles} counts articles with at least one contrast in that row; because an article can appear in multiple rows, the counts sum to more than \nw{\auditContrastArticles}. \emph{State no assumption for the contrast} means the authors state no identifying assumption or only parallel trends for the pooled effect (SM, Section~\ref{sec:si-audit-recode}). \emph{Check pretrends of the pooled effect} includes contrasts in articles reporting a pooled pretrend check, with or without a group-level check. \emph{Check the contrast before treatment} covers group-specific pretrend comparisons, interaction event-study leads, or pre-treatment placebo tests of the interaction. \emph{Check support or balance} adds support or covariate-balance checks by moderator group to the preceding column.}
\end{table}

Researchers rarely state the identifying assumption their contrast requires. Authors omit any contrast-specific assumption for \auditAShareNoneOrPooled\% of all \auditContrasts{} contrasts (95\% interval \auditAShareNoneOrPooledLo{} to \auditAShareNoneOrPooledHi), stating either no assumption at all or only parallel trends for the pooled treatment effect---which identifies none of these moderator-specific targets. Stronger claims bring more explicit assumptions, yet seldom the right ones. Only \nw{\auditEMTAnyLevelsWithinN} of the \nw{\auditEMTAnyLevelsN} contrasts claiming EM in levels state within-group parallel trends. Among the \nw{\auditAOldCMN} CM contrasts, just \auditAOldCMRandom\% state that the moderator is as good as random or adjusted for confounders. Likewise, among the \nw{\auditNCUseBiasN} contrasts whose authors argue that a placebo group removes bias, \nw{\auditNCUseBiasUnaffectedN} state that the group is unaffected, yet only \nw{\auditNCUseBiasEqualAndUnaffectedN} state both parallel bias and exclusion.

\begin{figure}[tp]
\caption{Period Fixed Effects and Pretrend Checks in Published Articles}\label{fig:audit-gap}
\centering
\includegraphics[width=.95\linewidth]{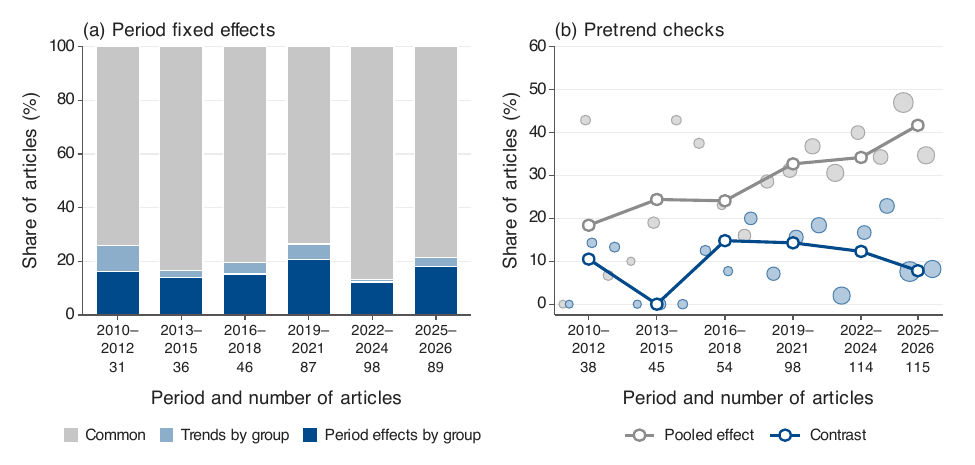}
\par\smallskip
\begin{minipage}{.97\linewidth}\footnotesize\textit{Notes:} Panel~(a) covers articles estimating a two-way interaction over time that include period fixed effects and report how they are specified. ``Common'' means all moderator groups share the same period fixed effects, ``Trends by group'' gives each group its own time trend, typically linear, and ``Period effects by group'' allows separate period fixed effects for each group. In panel~(b), circles show shares over three-year periods, with the last period ending in early 2026, and faint points show annual shares sized by article count. An article counts as reporting a contrast check if it checks at least one contrast.
\end{minipage}
\end{figure}

Most specifications also omit moderator-specific period fixed effects. Of the \nw{\pfxN} articles estimating a two-way interaction over time, \nw{\pfxPeriodTold} include period effects and report how they are specified. Among these, \nw{\pfxPooledN} (\pfxPooledPeriodShare\%) impose common period fixed effects, under which the interaction coefficient does not compare the groups' DIDs (SM, Table~\ref{tab:si-audit-periodfx}). This share remains between \figPfxMin\% and \figPfxMax\% in every three-year period since 2010 (Figure~\ref{fig:audit-gap}(a)).

Where authors report pre-treatment evidence, it usually targets the pooled treatment effect rather than the contrast they interpret (Table~\ref{tab:current-practice}). Only \auditSharePretrend\% of contrasts come with their own pre-treatment check, whereas \auditShareMainPretrend\% appear in articles that check pretrends of the pooled effect. Yet a pooled pretrend check can appear flat even when the two groups' trend biases differ, because opposite biases cancel each other out (SM, Section~\ref{sec:si-pretest-theory}).

The gap between pooled and contrast checks has widened (Figure~\ref{fig:audit-gap}(b)). Pooled checks rise from \auditPdAArtMainPre\% of articles in 2010--2012 to \auditPdFArtMainPre\% in 2025--2026, whereas contrast checks never exceed \figArtConMax\% in any period. Across all contrasts, these checks are no more common for mechanism and CM claims (\auditTabBeyondPre\%) than for descriptive EM claims (\auditTabEMdescPre\%).

Two further patterns point to mismatches between claims and assumptions. First, although every use requires an admissible moderator unaffected by treatment, \auditModTypeConcurrent\% of the moderators across \auditModTypeSample{} audited contrasts vary over time and are measured during or after treatment, and measurement timing is unspecified for another \auditModTypeUnclear\% (SM, Table~\ref{tab:si-audit-modtype}). Second, authors frequently invoke a placebo group to remove bias while still describing that group as affected by treatment. Among the \nw{\auditNC} NC-labeled contrasts, \nw{\auditNCUseBiasN} claim that the placebo group removes bias---including \nw{\auditNCUseBiasBothAffectedN} that nonetheless describe both groups as affected---whereas \nw{\auditNCUseLabelN} attach only the ``triple difference'' label without specifying the placebo group's role and \nw{\auditNCUseNoneN} does neither.
\FloatBarrier

\subsection{Reanalysis of published articles}\label{sec:census}

Next, we apply our pre-treatment diagnostics to the first qualifying contrast in every eligible audited article. A contrast qualifies if (1)~it interacts a binary treatment with a moderator, (2)~treatment switches on at known dates with untreated units in each moderator group, (3)~the same units are observed over at least two pre-treatment periods, (4)~the moderator is time-invariant or measured before treatment, and (5)~the authors base a substantive claim on it (SM, Section~\ref{sec:si-em-screen}). These criteria yield \nw{\emxU} eligible articles (\emxEmU{} EM, \nw{\emxCmU} CM, and \nw{\emxNcU} NC), of which \nw{\emxStatusOne} lack usable public data. Among the remaining \nw{\emxWithData} articles, \nw{\emxOutData} fail eligibility upon inspection, \nw{\emxNotRepro} have no estimate we could reproduce, and \nw{\emxNotComp} cannot be computed under the diagnostic estimator, leaving \nw{\emxComputed} completed checks (\emxCompBin{} binary or discrete and \emxCompCont{} continuous).

\begin{table}[tp]
\centering
\caption{Held-Out Checks of Published Claims, by Claim and Moderator Type}\label{tab:review-summary}
\small
\setlength{\tabcolsep}{4pt}
\begin{tabular}{@{}l r rr rr@{}}
\toprule
 & & \multicolumn{2}{c}{Share of checks} & \multicolumn{2}{c}{Continuous moderators} \\
\cmidrule(lr){3-4}\cmidrule(l){5-6}
 & Checks & \begin{tabular}[b]{@{}r@{}}Wald test\\rejects\end{tabular} & \begin{tabular}[b]{@{}r@{}}Equivalence test\\fails to reject\end{tabular} & \begin{tabular}[b]{@{}r@{}}Curve\\testable\end{tabular} & \begin{tabular}[b]{@{}r@{}}Flatness test\\rejects\end{tabular} \\
\midrule
\multicolumn{6}{@{}l}{\textit{Claim}} \\
EM & \rvwEMN & \rvwEMWald & \rvwEMEqNo & \rvwEMFlatN & \rvwEMFlat \\
CM & \rvwCMN & \rvwCMWald & \rvwCMEqNo & \rvwCMFlatN & \rvwCMFlat \\
NC & \rvwNCN & \rvwNCWald & \rvwNCEqNo & \rvwNCFlatN & \rvwNCFlat \\
\addlinespace[5pt]
\multicolumn{6}{@{}l}{\textit{Moderator}} \\
Binary or discrete & \rvwBinN & \rvwBinWald & \rvwBinEqNo & & \\
Continuous & \rvwContN & \rvwContWald & \rvwContEqNo & \rvwContFlatN & \rvwContFlat \\
\midrule
All & \rvwAllN & \rvwAllWald & \rvwAllEqNo & \rvwAllFlatN & \rvwAllFlat \\
\bottomrule
\end{tabular}
\par\vspace{6pt}
\parbox{\textwidth}{\footnotesize \textit{Notes:} Each article contributes one check, using its first qualifying contrast (SM, Table~\ref{tab:si-em-census}). Claims are as presented by the authors. \emph{Wald test rejects} reports the share where the joint Wald test of zero held-out contrasts or moderator slopes rejects. \emph{Equivalence test fails to reject} reports the share where the equivalence test cannot rule out a pre-treatment trend bias as large as half the post-treatment contrast, allowing for estimation error in the margin. \emph{Curve testable} counts continuous-moderator checks in which at least 95\% of bootstrap curves span the moderator's 5th to 95th percentiles, and \emph{Flatness test rejects} is the share of these rejecting a flat held-out curve. All tests use the 5\% significance level.}
\end{table}

\begin{figure}[tp]
\caption{Parallel Bias Plots for Published Claims with a Binary or Discrete Moderator}\label{fig:census-matrix-bin}
\centering
\includegraphics[width=.97\linewidth]{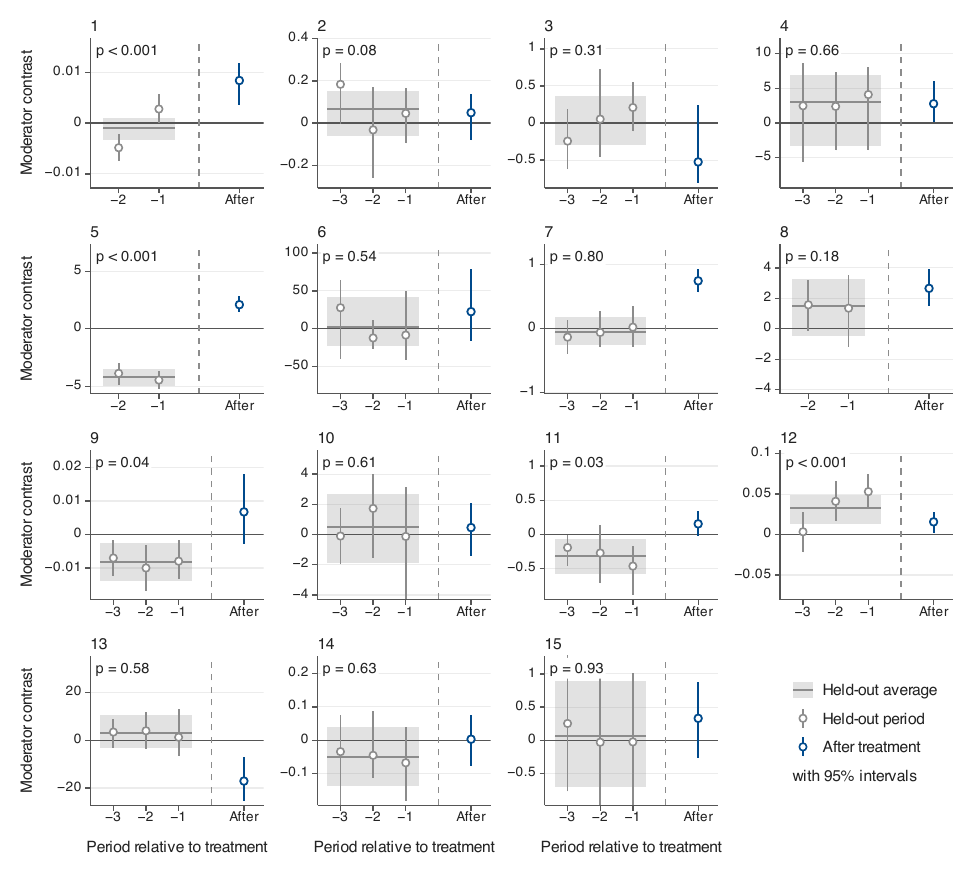}
\par\smallskip
\begin{minipage}{.97\linewidth}\footnotesize\textit{Notes:} One panel per computed check (\nw{\cenNBin} total), ordered alphabetically by first author and identified in Appendix Table~\ref{tab:studies}. Periods follow each study's treatment timing. Values of $p$ report the joint Wald test that all held-out differences equal zero. Long intervals are truncated at panel edges.
\end{minipage}
\end{figure}

\begin{figure}[tp]
\caption{Parallel Bias and Moderator-Curve Plots for Claims with a Continuous Moderator}\label{fig:census-matrix-cont}
\centering
\includegraphics[width=.97\linewidth]{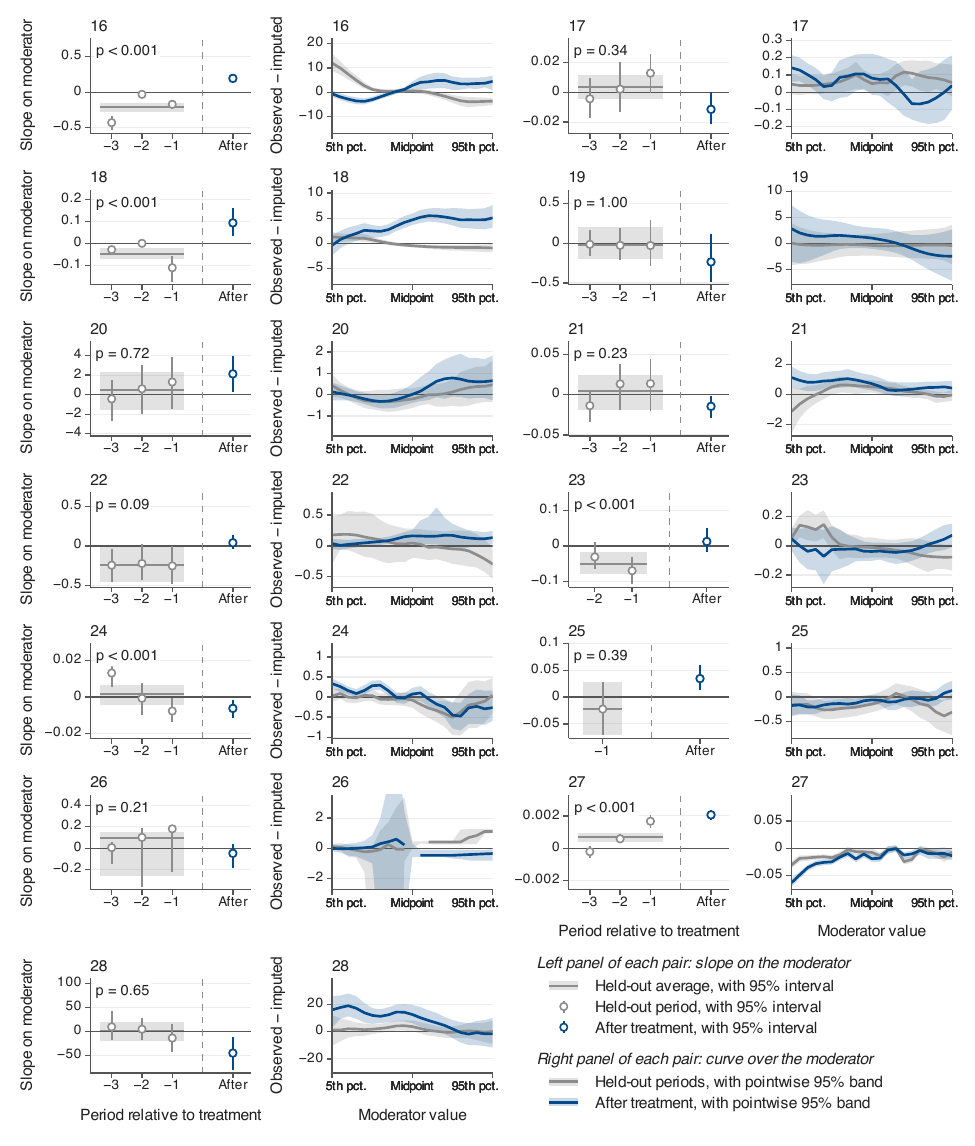}
\par\smallskip
\begin{minipage}{.97\linewidth}\footnotesize\textit{Notes:} Two panels per computed check (\nw{\cenNCont} total), numbered from Figure~\ref{fig:census-matrix-bin} and ordered alphabetically. Left panels show slopes of observed minus imputed outcomes on the moderator. Right panels show local-linear fits of these gaps from the moderator's 5th to 95th percentile, with bands truncated at panel edges. Left-panel $p$-values report the joint Wald test that all held-out slopes equal zero; flatness $p$-values appear in SM Table~\ref{tab:si-em-census}. First-stage period effects are linear in the moderator, with \nw{\emcDraws} cluster bootstrap draws.
\end{minipage}
\end{figure}

Aside from adding moderator-specific period fixed effects, we retain each study's specification where possible and cluster \nw{\emcDraws} bootstrap draws as in the original paper. Before running any checks, we fixed the number of held-out periods $k$ and set the equivalence margin to half the estimated contrast. In addition to the primary estimates, we added the joint Wald test, the flatness test, and an adjustment for sampling error in the margin. Minor specification departures are documented in SM Sections~\ref{sec:si-em-screen} and~\ref{sec:si-case-dorsch}. Table~\ref{tab:review-summary} summarizes the results across all \nw{\tstN} checks. The joint Wald test of zero held-out differences rejects at the 5\% level in \nw{\tstWaldRej} cases. An equivalence test reverses the null, so that rejection provides positive evidence of small pre-treatment bias. Allowing for estimation error in the margin, it rejects in only \nw{\tstEqTwoRej}, versus \nw{\tstEqRej} with the margin treated as known (SM, Section~\ref{sec:si-em-screen}); in \nw{\tstNeitherTwo} checks, neither test rejects. Among the \nw{\tstCont} continuous moderators, the held-out curve is testable across the 5th to 95th percentile in \nw{\tstCurveN} cases, and the flatness test rejects in \nw{\tstFlatRej}.

Figures~\ref{fig:census-matrix-bin} and~\ref{fig:census-matrix-cont} plot every check. Among binary and discrete moderators, most parallel bias plots show held-out intervals that are wide relative to the post-treatment contrast, or at least one held-out period whose 95\% interval excludes zero. Among continuous moderators, several held-out curves slope visibly across the moderator's range, as in panels~\cenPanelsFlatRej{}, where the flatness test rejects. The post-treatment contrast's 95\% interval covers zero in \nw{\revCover} checks, including \nw{\revCoverSig} with significant published estimates, although some published models use other covariates or trends.

Two caveats bear on these results. First, non-rejection in the Wald test cannot rule out bias, as reflected in the \nw{\tstEqNoRejOut} of \nw{\tstN} checks whose held-out average exceeds half the post-treatment contrast in magnitude (SM, Section~\ref{sec:si-em-screen}). Second, this reanalysis likely flatters applied practice because it is restricted to studies with public data, reproducible estimates, and at least two pre-treatment periods, and it leaves exclusion for NC claims and exchangeability for CM claims untested.

\section{Recommendations}\label{sec:recommendations}

Researchers should start by defining the target estimand rather than choosing a regression specification. For estimation, we recommend counterfactual imputation methods that avoid the extra restrictions of a TWFE interaction regression, and bootstrap inference should resample whole units or clusters across all estimation steps. 

\begin{enumerate}[leftmargin=1.5em,itemsep=2pt]
\item \emph{Specify the research question and estimand.} State explicitly whether the target is EM in levels, an EM contrast, NC, or CM, and justify the required assumptions: within-group parallel trends for EM in levels, parallel bias for an EM contrast, parallel bias and exclusion for NC, or conditional exchangeability, overlap, and conditional trend assumptions for CM.
\item \emph{Target EM or NC in most observational studies.} Conditional exchangeability and overlap of the moderator are rarely plausible unless the moderator is randomized, as in \citet{lawall2025}, or as good as randomly assigned. Likewise, NC is credible only when exclusion for the placebo group follows from the research design or domain knowledge.
\item \emph{Use predetermined moderators at fixed values.} Select an admissible moderator that treatment cannot affect. Time-varying moderators are difficult to defend because treatment or post-treatment dynamics can alter them; when a moderator varies over time, fix it at its last observed value before initial treatment.
\item \emph{Check parallel bias using held-out periods.} Use held-out placebo periods in a parallel bias plot, just as researchers inspect pretrends for parallel trends. Choose the held-out periods before inspecting the data and report the joint Wald and equivalence tests. When the Wald test fails to reject, as is common in finite samples, acknowledge that non-rejection does not establish parallel bias. A pooled pretrend test cannot substitute for this check of the contrast.
\item \emph{Model continuous moderators flexibly and construct moderator curves.} When the moderator is continuous, use a flexible estimator such as local-linear kernel regression rather than imposing a linear interaction. Construct the moderator-curve plot for both post-treatment and held-out periods to inspect support and assess whether pre-treatment gaps vary across the moderator's range.
\end{enumerate}

Three limitations remain even under these guidelines. First, our identification results assume no carryover into later untreated periods \citep{wang2026}. Second, contrast pretests often have low power, so pre-treatment gaps as large as the post-treatment contrast can go undetected (SM, Section~\ref{sec:si-simulation}). We therefore recommend pairing them with an equivalence test to check whether the data can rule out substantial bias. Third, pre-treatment checks cannot detect violations that emerge only after treatment begins.

By defining the estimand from domain knowledge, stating its identifying assumptions explicitly, and choosing an estimator and diagnostics to match, researchers can move beyond mechanical interaction regressions and answer the substantive questions they set out to ask.

\FloatBarrier

{\onehalfspacing
\bibliographystyle{apsr}
\bibliography{references,refs_census}
\par}

\section*{Appendix}
\vspace{-2em}
\begin{table}[H]
\singlespacing
\centering
\caption{Published Studies in Figures~\ref{fig:census-matrix-bin} and~\ref{fig:census-matrix-cont}}\label{tab:studies}
\footnotesize
\setlength{\tabcolsep}{8pt}\renewcommand{\arraystretch}{1.12}
\resizebox{\textwidth}{!}{%
\begin{tabular}{@{}rll@{}}
\toprule
Panel & Study & Key contrast \\
\midrule
\multicolumn{3}{@{}l}{\textit{Figure~\ref{fig:census-matrix-bin}: binary or discrete moderator}} \\
1 & \citet{benmenachem2023} & traffic stop $\times$ Black voter \\
2 & \citet{bisbee2025} & Yellen as chair $\times$ legislator's gender \\
3 & \citet{buenodemesquita2023} & concordats $\times$ diocesan wealth \\
4 & \citet{chen2025} & reform in stronghold $\times$ aristocrat \\
5 & \citet{cremaschi2025ajps} & 2010 reform $\times$ prior household income \\
6 & \citet{eubank2022} & Voting Rights Act Section 5 coverage $\times$ Black vs.\ white \\
7 & \citet{fouirnaies2018} & committee chair $\times$ regulated sector \\
8 & \citet{gallego2025} & party quota $\times$ nuclear family \\
9 & \citet{gulzar2020} & Scheduled Area after PESA $\times$ ST plurality \\
10 & \citet{hankinson2023} & district elections $\times$ low segregation \\
11 & \citet{mcgrath2025} & female legislator $\times$ professionalism \\
12 & \citet{moralesarilla2025} & opposition visit $\times$ focal parish \\
13 & \citet{paglayan2020} & democratization $\times$ prior primary enrollment \\
14 & \citet{rendleman2025} & state EITC $\times$ county exposure \\
15 & \citet{xu2015} & large clan's village chair $\times$ clan cohesion \\
\addlinespace[5pt]
\multicolumn{3}{@{}l}{\textit{Figure~\ref{fig:census-matrix-cont}: continuous moderator}} \\
16 & \citet{atkinson2014} & Democratic convention $\times$ county partisanship \\
17 & \citet{bokobza2022} & failed coup $\times$ minister's experience \\
18 & \citet{cremaschi2025apsr} & olive-tree disease $\times$ distance to public services \\
19 & \citet{dorsch2019} & democracy $\times$ pre-democracy inequality \\
20 & \citet{dreher2022} & Security Council seat $\times$ prior voting with the US \\
21 & \citet{fouirnaies2018ajps} & control of committee assignments $\times$ professionalization \\
22 & \citet{garfias2026} & mining technology $\times$ travel time to Mexico City \\
23 & \citet{gottlieb2019} & local government split $\times$ distance to old headquarters \\
24 & \citet{gulzar2024} & local elections $\times$ distance to mines \\
25 & \citet{kramon2022} & urban residence $\times$ age \\
26 & \citet{malesky2012} & web transparency $\times$ provincial Internet use \\
27 & \citet{morris2021} & Amendment Four (2018) $\times$ years since release \\
28 & \citet{sances2016} & appointed assessor $\times$ share aged 65+ \\
\bottomrule
\end{tabular}}
\par\vspace{6pt}
\parbox{\textwidth}{\footnotesize \textit{Notes:} Key contrast: treatment $\times$ moderator, the first qualifying contrast in each article. PESA, Panchayats (Extension to Scheduled Areas) Act; ST, Scheduled Tribes; EITC, earned income tax credit.}
\end{table}

\clearpage
\ifodd\ReadonlyShipoutCounter\null\thispagestyle{empty}\clearpage\fi

\appendix
\onehalfspacing   %
\setcounter{page}{1}
\renewcommand{\thepage}{S-\arabic{page}}
\renewcommand{\thesection}{A\arabic{section}}
\setcounter{secnumdepth}{3}%
\setcounter{equation}{0}\renewcommand{\theequation}{A\arabic{equation}}
\setcounter{table}{0}\renewcommand{\thetable}{A\arabic{table}}
\setcounter{figure}{0}\renewcommand{\thefigure}{A\arabic{figure}}
\setcounter{assum}{0}\renewcommand{\theassum}{A\arabic{assum}}\renewcommand{\theHassum}{SM.\arabic{assum}}
\setcounter{algocf}{0}\renewcommand{\thealgocf}{A\arabic{algocf}}
\etocdepthtag.toc{mtsm}
\begin{center}{\Large\bfseries Online Supplementary Materials}\end{center}
\makeatletter\def\@citex[#1][#2]#3{\global\let\@save@auxout\@auxout\let\@auxout\@auxoutSM\std@@citex[#1][#2]{#3}\let\@auxout\@save@auxout}%
\let\SMnatlink\hyper@natlinkstart\def\hyper@natlinkstart#1{\SMnatlink{SM.#1}}%
\let\SMnatanchor\hyper@natanchorstart\def\hyper@natanchorstart#1{\SMnatanchor{SM.#1}}\makeatother
\medskip
\bigskip

\providecommand{\ATT}{\mathrm{ATT}}
\providecommand{\DID}{\mathrm{DID}}
\providecommand{\DDD}{\mathrm{DDD}}
\providecommand{\Cov}{\operatorname{Cov}}
\providecommand{\pto}{\xrightarrow{p}}
\providecommand{\tbasis}{\gamma}     %
\renewcommand{\topfraction}{0.9}\renewcommand{\textfraction}{0.07}\renewcommand{\floatpagefraction}{0.8}
\setcounter{topnumber}{1}\setcounter{bottomnumber}{0}\setcounter{totalnumber}{1}
\makeatletter\setlength{\@fpsep}{\textheight}\makeatother
\renewenvironment{proof}{\par\noindent{\bf Proof}\hspace*{1em}}{\qed\par\smallskip}
\renewenvironment{proofof}[1]{\par\noindent{\bf Proof} of {#1}:\hspace*{1em}}{\qed\par\smallskip}
\providecommand{\auditDoiArchive}{746}
\providecommand{\auditDoiFilename}{16}
\providecommand{\auditNoExtraction}{2}
\providecommand{\auditOtherJournal}{0}

\vspace{-1em}
{\singlespacing\small
\etocsettocstyle{\noindent{\large\bfseries Contents}\par\smallskip}{}
\etocsettagdepth{mtmain}{none}
\etocsettagdepth{mtsm}{subsubsection}
\makeatletter\renewcommand{\numberline}[1]{\hb@xt@\@tempdima{#1.\hfil}}\makeatother
\let\SMaddvspace\addvspace\renewcommand{\addvspace}[1]{\SMaddvspace{0.25em}}%
\hypersetup{linkcolor=black}\tableofcontents}
\clearpage

\section{Framework and Estimators}\label{sec:si-details}

This section extends the causal diagram to the full panel and states the estimand and identifying conditions for each claim. It then details the imputation estimator, the cohort-period DID, the pretests, the equivalence test, the bootstrap, and the sensitivity analysis for causal moderation.
\subsection{Causal diagram and estimands}\label{sec:graphical-foundation}\label{sec:si-estimands}

A causal diagram fixes the causal ordering of treatment, moderator, covariates, and outcome without committing to a regression specification \citep{Pearl2009,imai2019}. The template in Figure~\ref{fig:compact-dag} applies to every period of the panel, with each unit's moderator fixed at one value $M_i$ throughout. The moderator may affect treatment ($M\to D$), but current or earlier treatment cannot affect the moderator (Assumption~\ref{ass:admissible}) or the covariates.

\begin{figure}[tp]
\caption{A Causal Diagram across Two Periods}
\label{fig:si-dag-panel}
\centering
\definecolor{dagblue}{HTML}{004a8c}\definecolor{dagred}{HTML}{a8003b}
\begin{tikzpicture}[>=Latex,scale=0.92,
  nd/.style={rectangle,rounded corners=2pt,draw,minimum width=13mm,minimum height=7mm,inner sep=2pt,font=\small},
  lat/.style={nd,dashed},
  ok/.style={->,line width=0.5pt},
  def/.style={->,dagred,line width=1.1pt},
  idn/.style={->,dagblue,dashed,line width=0.9pt},
  defc/.style={->,dagred,densely dotted,line width=1.2pt},
  lab/.style={font=\scriptsize,inner sep=2pt}]

\node[anchor=west,font=\small] at (-3.9,4.75) {(a) Moderator fixed at its baseline value, $M_t=M_i$};
\node[nd]  (Ma)  at (-3.0,1.3) {$M_t=M_i$};
\node[nd]  (D1a) at (0,2.6)    {$D_{t-1}$};
\node[nd]  (Y1a) at (0,0)      {$Y_{t-1}$};
\node[nd]  (D2a) at (5.6,2.6)  {$D_t$};
\node[nd]  (Y2a) at (5.6,0)    {$Y_t$};
\node[lat] (Ua)  at (8.3,1.3)  {$U_t$};
\draw[ok] (Ma) -- (D1a);
\draw[ok] (Ma) -- (Y1a);
\draw[ok] (Ma) to[out=75,in=160,looseness=0.95] (D2a.north west);
\draw[ok] (Ma) to[out=-75,in=-160,looseness=0.95] (Y2a.south west);
\draw[ok] (D1a) -- (Y1a);
\draw[ok] (D2a) -- (Y2a);
\draw[ok] (D1a) -- (D2a);
\draw[defc] (Y1a) -- (Y2a);
\draw[defc] (0.5,2.25) -- node[lab,pos=0.24,above,sloped]{carryover} (5.1,0.35);
\draw[idn] (0.5,0.35) -- node[lab,pos=0.64,above,sloped,text=dagblue]{feedback} (4.95,2.45);
\draw[def] (5.1,2.25) -- node[lab,pos=0.70,below,sloped]{anticipation} (0.65,0.15);
\draw[idn] (Ua) -- (D2a);
\draw[idn] (Ua) -- (Y2a);
\node[lab,text=dagblue,align=left,anchor=west] at (7.3,2.75) {time-varying\\confounding};

\begin{scope}[yshift=-7.1cm]
\node[anchor=west,font=\small] at (-3.9,4.75) {(b) Groups defined by the current value $M_t$: arrows into the moderator};
\node[nd]  (M1) at (-3.0,1.1) {$M_{t-1}$};
\node[nd]  (D1) at (-0.6,2.2) {$D_{t-1}$};
\node[nd]  (Y1) at (-0.6,0)   {$Y_{t-1}$};
\node[nd]  (M2) at (2.6,1.1)  {$M_t$};
\node[nd]  (D2) at (5.6,2.2)  {$D_t$};
\node[nd]  (Y2) at (5.6,0)    {$Y_t$};
\node[lat] (U)  at (2.6,3.75)  {$U_t$};
\draw[ok] (M1) -- (D1);
\draw[ok] (M1) -- (Y1);
\draw[ok] (D1) -- (Y1);
\draw[ok] (M2.20) -- (D2.west);
\draw[ok] (M2) -- (Y2);
\draw[ok] (D2) -- (Y2);
\draw[ok] (M1) -- (M2);
\draw[ok] (M1.north east) -- ([yshift=4pt]D2.west);
\draw[idn] (M1) to[out=-75,in=-160,looseness=0.95] (Y2.south west);
\draw[ok] (D1) to[out=12,in=168] (D2);
\draw[def] (D1) -- (M2);
\draw[defc] (Y1) -- (M2);
\draw[def] (D2.205) to[bend left=30] (M2.-8);
\draw[idn] (U) -- (M2);
\draw[idn] (U) -- (D2);
\draw[idn] (U.east) to[out=0,in=20,looseness=1.5] (Y2.east);
\node[lab,text=dagblue,anchor=west,align=left] at (6.75,2.9) {exchangeability\\(CM)};
\node[lab,text=dagred,align=center] at (1.75,-0.1) {treatment changes\\the moderator};
\end{scope}

\begin{scope}[yshift=-9.7cm]
\draw[ok]  (-3.7,0.5) -- (-2.6,0.5);  \node[anchor=west,font=\footnotesize] at (-2.45,0.5) {allowed};
\draw[def] (-3.7,0.0) -- (-2.6,0.0);  \node[anchor=west,font=\footnotesize,text=dagred] at (-2.45,0.0) {ruled out by the setup};
\draw[idn] (-3.7,-0.5) -- (-2.6,-0.5);\node[anchor=west,font=\footnotesize,text=dagblue] at (-2.45,-0.5) {allowed, but an identifying assumption may fail};
\draw[defc] (2.6,0.0) -- (3.7,0.0);\node[anchor=west,font=\footnotesize,text=dagred] at (3.85,0.0) {ruled out in some cases (see note)};
\end{scope}
\end{tikzpicture}
\par\medskip
\begin{minipage}{.97\linewidth}\footnotesize\textit{Notes:} Black arrows are allowed; solid red arrows are ruled out; dotted red arrows are ruled out only when they carry the effect of earlier treatment into an untreated outcome or, in (b), into the moderator; blue arrows are allowed but can violate an identifying assumption. Each red arrow is a separate departure that replaces any arrow it reverses. Covariates and arrows into $U_t$ are omitted, and (b) omits the carryover, outcome persistence, anticipation, and feedback arrows of (a).
\end{minipage}
\end{figure}
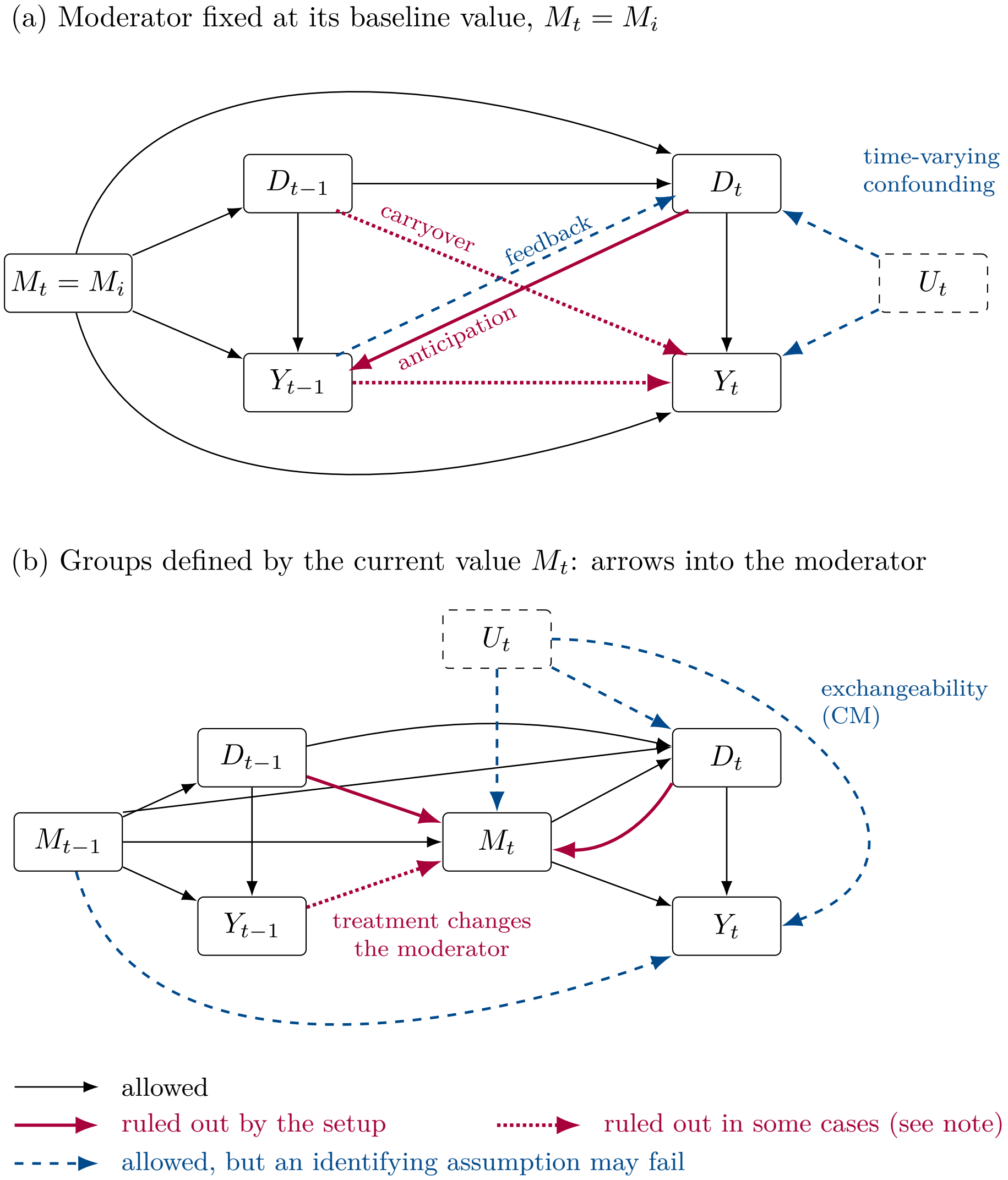

Figure~\ref{fig:si-dag-panel} extends the template across two periods. Panel (a) fixes the moderator at its baseline value, as in our formal results (Remark~\ref{rem:si-baseline}); panel (b) groups units by the moderator's current value (Remark~\ref{v4:rem:time-varying}). As in the main text, we rule out anticipation and carryover into untreated periods, whether direct or through past outcomes or later moderator values. Past moderators, covariates, and outcomes may otherwise affect the current outcome; this dependence does not change how the estimands are defined, but it may matter for identification. The template implies neither parallel trends nor the outcome model \eqref{eq:fect-main}.

\begin{rem}[Moderators fixed at a baseline value]\label{rem:si-baseline}
Let $G_i$ denote unit $i$'s first treated period, define $M_i$ as the moderator's last value before $G_i$, and set $M_{it}=M_i$ in every period. For never-treated units and units already treated in the first observed period, $M_i$ is fixed by a prespecified rule. Potential outcomes remain written as $Y_{it}(d,m)$, where $m$ indexes the baseline value rather than subsequent realizations of the moderator. Changes in the moderator that would occur without treatment enter both $Y_{it}(1,m)$ and $Y_{it}(0,m)$, altering $R_{it}(m)$ whenever treatment effects depend on the moderator's contemporaneous value. Treatment-induced changes in the moderator enter $Y_{it}(1,m)$ and therefore also enter $R_{it}(m)$. For CM, fixing the baseline value to $m$ includes any downstream effect of that baseline value on later moderator values. When treatment switches off, the no-carryover condition rules out treatment effects that persist through those later values.

By timing, $M_i$ satisfies Assumption~\ref{ass:admissible} provided units do not adjust the moderator in anticipation of treatment. Here the baseline group is defined at the realized adoption date $G_i$, and admissibility concerns moderator values prior to $G_i$. The EM levels, EM contrast, NC, and CM estimands retain their definitions at this baseline value, with $R_t(m)$ fixing the baseline value to $m$ for CM. Comparison support (Assumption~\ref{ass:em-overlap-main}) and parallel bias or parallel trends (Assumption~\ref{v4:ass:trends-main}) apply within baseline groups. For CM, exchangeability and overlap of the baseline value (Assumption~\ref{v4:ass:cm-main}) apply alongside parallel bias or parallel trends conditional on a pre-moderator history $H_t$ determined before period $G_i-1$.

Fixing the moderator at its baseline value avoids three complications of current-value grouping (Remark~\ref{v4:rem:time-varying}), where units switch groups over time, treatment must leave later moderator values unchanged, and unit effects cannot absorb the moderator's main effect. Under baseline grouping, each unit remains in a single group and the identification results in the main text apply directly. The trade-off is interpretive: the estimand describes how treatment effects vary with the baseline value rather than the contemporaneous value, and the two may differ because $R_{it}(m)$ reflects subsequent changes in the moderator.
\end{rem}

\begin{rem}[Repeated cross-sections]\label{rem:si-rcs}
A repeated cross-section draws new individuals in each period, so no individual is observed twice. Suppose treatment is assigned at the level of a group $g$, such as a state or district, that is observed in every period, and the moderator $M$ is a characteristic of the individual. Call a group and moderator value $(g,m)$ a cell, and let cells play the role of units, so that $Y_{ct}$ is the mean outcome of the individuals sampled in cell $c$ in period $t$, $D_{ct}=D_{gt}$, and the outcome model replaces the unit effect with a cell effect, or with a group effect plus the moderator's main effect, which unit effects no longer absorb. The estimands become averages over treated individuals, recovered by cell means weighted by cell size, and the identification results apply to cell means under two further conditions.

The first is stable composition: treatment does not change the population of individuals in each cell, whether through who moves, who is sampled, or who responds, and each period samples from that population. Without it, a change in who is observed in treated cells enters the gap between observed and predicted outcomes and cannot be distinguished from a treatment effect. The second concerns the moderator. A panel fixes a time-varying moderator at its value before treatment (Remark~\ref{rem:si-baseline}), whereas a repeated cross-section observes each individual once, possibly after treatment, so such a moderator may already reflect treatment and fail Assumption~\ref{ass:admissible}. The moderator must therefore be a trait that treatment cannot change, such as gender or birth cohort, or a characteristic of the group fixed before treatment. The held-out diagnostics then apply to cell means, and inference resamples groups, the level at which treatment is assigned.
\end{rem}

Table~\ref{tab:qoi} maps each claim to its estimand and to the conditions that identify it in both the two-period and multi-period settings.

\begin{table}[tp]
\centering
\caption{Each Claim's Estimand and the Condition That Identifies It}
\label{tab:qoi}\label{tab:quantities}
\setstretch{1}\scriptsize
\setlength{\tabcolsep}{4pt}
\begin{tabularx}{\textwidth}{@{}L{1.4cm}L{1.7cm}L{5.3cm}L{2.7cm}Y@{}}
\toprule
Claim & Question it answers & Estimand at period $t$ & Two periods & Many periods \\
\midrule
EM, levels & What was the effect in each group? & \mbox{$q_{em,t}(m)=\E[R_t(M_t)\mid D_t=1,M_t=m]$} & Parallel trends within each group: $b(m)=0$ & Parallel trends within each group: the two-way model of the group's untreated outcomes errs by zero on average at its treated observations, $\bar b(m)=0$ \\
\addlinespace[5pt]
EM, contrast & Does the effect differ between the groups? & $\tau_{em,t}(m,m')=q_{em,t}(m)-q_{em,t}(m')$ & Parallel bias: $b(1)=b(0)$ & Overall contrast: parallel bias, equal average model errors, $\bar b(1)=\bar b(0)$. Standardized contrast: equal average errors within each stratum given positive weight \\
\addlinespace[5pt]
Negative control & What was the effect in the target group? & $\tau_{nc,t}=q_{em,t}(1)$, the target group's EM level & Parallel bias, and exclusion: $\mathrm{ATT}(0)=0$ & Parallel bias and exclusion; for the comparison weighted to the target group's strata, both within each of those strata, each of which must contain treated observations of the placebo group \\
\addlinespace[5pt]
Causal moderation & Would changing the moderator change the effect? & $q_{cm,t}(m)=\E[R_t(m)\mid D_t=1]$;\newline $\tau_{cm,t}(m,m')=q_{cm,t}(m)-q_{cm,t}(m')$ & Exchangeability and overlap of the moderator given covariates $H$ set before it, plus parallel trends (levels) or parallel bias (contrasts) given $H$, measured against each group's comparison trend unless the model's period effects vary with $H$ & The same in each period, with the model's errors given $H_t$ (with $H_t$-by-period terms in the model if untreated trends vary with $H_t$); if effects build, it suffices that time since treatment and the responses are jointly exchangeable given $H_t$ \\
\midrule
\multicolumn{5}{@{}l}{\textit{Every claim requires an admissible moderator: the treatment does not affect it.}} \\
\bottomrule
\end{tabularx}
\par\smallskip
\begin{minipage}{\textwidth}\footnotesize\textit{Notes:} EM: effect modification. $R_t(m)$: the treatment effect in period $t$ at moderator value $m$. With many periods, each estimand is averaged over periods (Equations~\eqref{eq:em-aggregate-main} and~\eqref{eq:cm-aggregate-main}). $b(m)$: group $m$'s trend bias, how far the untreated trend of its treated units departs from that of its comparison units. $\bar b(m)$: the average error, at the group's treated observations, of the two-way model of its untreated outcomes \eqref{v4:eq:first-stage-main}. \emph{Strata} are cells of treated observations defined by period and treatment timing, such as period and time since treatment.
\end{minipage}
\end{table}
\subsection{Imputation and cohort-period DID}\label{sec:si-est-detail}\label{sec:si-cpdid-detail}

For a continuous moderator, Step~1 of the imputation estimator interacts the period indicators with the moderator, or more flexibly with bins or a polynomial in the moderator, provided the specification captures how untreated trends among comparison units vary with the moderator. Step~4 then replaces the group means with a local-linear kernel regression of the gaps on the moderator:
\makeatletter\providecommand{\secondlabel}[1]{\ltx@label{#1}}\makeatother
\begin{equation}
\bigl(\widehat a(m),\widehat\upsilon(m)\bigr)
=\argmin_{a,\upsilon}\sum_{(i,t)\in\Tset}w_{it}\,K_{\varsigma}(M_i-m)\,
\bigl\{\widehat\delta_{it}-a-\upsilon\,(M_i-m)\bigr\}^2,
\label{eq:em-estimator-main}\secondlabel{eq:cm-estimator-main}
\end{equation}
where $K_{\varsigma}$ is a kernel with bandwidth $\varsigma$, the fitted intercept $\widehat a(m)$ is the estimate at $m$, and the weight $w_{it}$ equals one for EM and $1/\widehat r_t(M_i\mid H_{it})$ for CM.

Under a drift in untreated trends that starts before treatment, units that adopt at different times accumulate different imputation errors because Step~1 compares each treated observation with all of its unit's untreated periods. If adoption times are distributed differently across moderator groups, the groups' average imputation errors diverge even under identical per-period drift. By contrast, the overall contrast remains unbiased, whereas standardized contrasts need not be, in block designs where treatment stays on once it starts, each group's treated units share a single adoption time, and treated units in both groups drift from their comparison units by the same constant per period from the first period onward (Remark~\ref{v4:rem:std-drift}). Designs D4(i)--(ii) (block adoption) and D4(iii) (staggered adoption) of Section~\ref{sec:si-simulation} show these two cases.

When identification relies on parallel trends or parallel bias given $H$ (Section~\ref{sec:si-id-cm}), the imputation model must allow period effects to vary with $H$ whenever untreated trends depend on $H$. Although unit effects absorb time-invariant differences associated with $H_i$, the baseline model fits only one period effect per moderator group and thus pools untreated observations across histories. For a discrete, fixed history $H_i$, this means adding to $X_{it}$ interactions between the period indicators and indicators for the values of $H_i$ (or a correctly specified function of $H_i$) within each moderator group. The same expanded model then serves the estimator.

The cohort-period DID computes $\sum_\kappa\widehat p^{\,*}_\kappa\{\widehat{\mathrm{DID}}_\kappa(1)-\widehat{\mathrm{DID}}_\kappa(0)\}$, where each stratum $\kappa$ is defined by period and time since treatment. Within stratum $\kappa$, $\widehat{\mathrm{DID}}_\kappa(m)$ averages the cell DIDs \eqref{v4:eq:history-bias-main} over group $m$'s treated observations. Each cell DID takes the treated unit's last untreated period as the reference and uses never-treated units as comparisons, because later-treated units may themselves drift before adoption. Section~\ref{sec:si-id-matched} presents what this estimator identifies.
\paragraph{Other estimators.} Other staggered-adoption DID estimators can likewise be applied within each moderator group and differenced. For CM, combining them with inverse-GPS reweighting as in Equation~\eqref{eq:cm-discrete-main} remains valid when Assumption~\ref{v4:ass:cm-main}, conditional parallel trends given $H_t$, and the GPS model hold.

\subsection{Pretests, the equivalence test, and the bootstrap}\label{sec:si-bootstrap-detail}\label{sec:si-est-pretest}\label{v4:sec:pretest}\label{v4:sec:remarks}\label{sec:si-equivalence}

To evaluate the trend conditions for the EM contrast and the negative control under imputation, we compare the mean held-out gaps of the two groups over their respective held-out observations (or period by period with common weights for a standardized contrast) and assess the difference both on average and jointly across periods. Because failing to reject zero does not confirm parallel trends or parallel bias \citep{chiu2026}, we supplement these checks with the equivalence test described below. We tie the equivalence margin to the post-treatment contrast because the default margin in \citet{liu2024}, 0.36 standard deviations of the residualized untreated outcome, can exceed the contrast itself.

Analysts should fix in advance whether the number of held-out periods $k$ is common to the study or set unit by unit. A unit-specific $k$ leaves every unit with at least one untreated observation in Step~1, whereas a common $k$ drops any unit that would be left with none from the held-out average. Each held-out difference compares the mean held-out gaps of the two groups at a single event time, averaging over whichever units and calendar periods reach that event time. This pre-treatment analog of parallel bias is informative about the overall contrast only when pre- and post-treatment trend biases are linked. If the groups are treated at different times, their treated observations must also be distributed similarly across calendar periods so that equal biases by period imply equal averages. For the joint Wald test of the null hypothesis that all $k$ held-out differences are zero, the covariance matrix of the $k$ differences is taken from the bootstrap draws. The parallel bias plot also displays a 95\% interval for each held-out difference; these pointwise intervals describe uncertainty at individual event times and do not constitute a joint test across all $k$ periods.

The equivalence test asks whether the held-out differences are small, which the joint Wald test cannot show. At the 5\% level, the null hypothesis is that the average of the $k$ held-out differences is at least half as large in magnitude as the post-treatment contrast from the same estimator, corresponding to a trend bias large enough to shift that contrast by half. The test rejects when the 90\% confidence interval for the held-out average lies within plus or minus half the estimated contrast (the margin). For a continuous moderator, the same test applies to the $k$ held-out linear slopes.

Rejecting the equivalence null provides evidence that the held-out average is smaller than the margin, whereas failing to reject means the pre-treatment data cannot rule out a trend bias as large as half the contrast. Two limitations apply. First, because this test treats the estimated margin as known, it can reject a true null more than 5\% of the time even in large samples (Section~\ref{sec:si-pretest-theory}). Second, even a rejection leaves post-treatment threats, such as extrapolation past an outcome's bound, unaddressed.

The applications and the tables in Section~\ref{sec:si-em-screen} report the fixed-margin version above at the 5\% level; the main text's summary of published articles (Table~\ref{tab:review-summary}) uses the second version below. To account for estimation uncertainty in the margin, Section~\ref{sec:si-pretest-theory} introduces a second version with asymptotic level 5\%, applying two one-sided tests to $\widehat\mu-s\widehat\tau/2$ and $\widehat\mu+s\widehat\tau/2$, with $s=\mathrm{sign}(\widehat\tau)$, using their joint bootstrap draws. At the two null boundaries in D6 (Section~\ref{sec:si-sim-main}), the reported version rejects in \simDSixKBPEqOne\% and \simDSixKBNEqOne\% of samples, compared with \simDSixKBPEqTwo\% and \simDSixKBNEqTwo\% for the second version. In the applications, the second version gives $p\eqTwoLawallP{}$ for \citet{lawall2025}, $p\eqTwoDorschP{}$ for \citet{dorsch2019}, and $p\eqTwoFouirnaiesP{}$ for \citet{fouirnaies2018}, compared with $p=\lawallTostP{}$, $p=\dorTostP{}$, and $p\foPbTostP{}$ for the reported version. For \citet{fouirnaies2018}, the reported margin comes from the reweighted estimate of \foNC{} points, whose bootstrap draws are not stored with the held-out draws. The second version therefore uses the unweighted contrast from fect's held-out check (\eqTwoFouirnaiesPost{} points), which equals the difference between the mean gap in regulated sectors and the mean gap in other sectors across all chair sessions and comes from the same fit and draws as the held-out average. Across the published articles, the second version rejects in \nw{\tstEqTwoRej} of the \nw{\tstN} checks, compared with \nw{\tstEqRej} for the reported version (Section~\ref{sec:si-em-screen}).

For a continuous moderator, the held-out curve is a local-linear fit, using the Epanechnikov kernel, of the held-out cell gaps on the moderator. The curve is evaluated at 21 equally spaced points from the 5th to the 95th percentile of the moderator among held-out cells, on a grid fixed from the full sample. The bandwidth equals $2.34$ times the standard deviation of the moderator among held-out cells, multiplied by the number of held-out cells to the power $-1/5$, and is recomputed in each bootstrap draw. To run the flatness test, we first center both the estimated curve and each bootstrap draw curve by subtracting each curve's mean over the grid. At each grid point, we then divide the centered estimate by the median absolute deviation of the centered draws at that point; the test statistic is the largest absolute value of this ratio over the grid. The $p$-value is the share of draws for which the same statistic, computed from the difference between the centered draw curve and the centered estimate, is at least as large. The test is computed only when two requirements are met: the estimated curve exists at every grid point (requiring at least three cells with positive kernel weight at each point), and at least 95\% of draws produce a curve at every grid point. The simultaneous band widens the pointwise percentile intervals until 95\% of the draw curves lie inside all of them at once, finding the required pointwise level by bisection. Because the evaluation grid depends on estimated percentiles of the moderator, the results of Section~\ref{sec:si-pretest-theory} do not cover the flatness test or the simultaneous band as computed (Remark~\ref{rem:boot-scope}(iii)).

Our bootstrap draws $N$ units with replacement (or clusters, when units are clustered), gives every drawn copy its own unit effect, and reruns Steps~1--4 on the drawn panel, including the GPS model and any estimated weights. Resampling must occur at the level of the independent units or clusters in the sampling frame. Resampling at the level of treatment assignment is appropriate when separately assigned units are independent, and need not be otherwise. For example, pupils assigned individually may share school-level shocks; their contributions to a group mean are then correlated within schools, and resampling pupils omits that covariance. Section~\ref{sec:si-est-bootstrap} states when this bootstrap is valid.
\subsection{Sensitivity analysis for causal moderation}\label{sec:si-sensitivity}

Assumption~\ref{ass:cm-exch-main} cannot be tested. This subsection shows how the CM estimate changes under a specified violation of conditional exchangeability, adapting the selection-bias functions of \citet{brumback2004} and \citet{blackwell2014} to the treatment response $R_t(m)$.

Sensitivity analysis is parameterized by the selection-bias function
\begin{equation}
\Delta_t(m,h)=\E[R_t(m)\mid D_t=1,M_t=m,H_t=h]-\E[R_t(m)\mid D_t=1,H_t=h],
\label{eq:delta-main}
\end{equation}
which equals zero under exchangeability (Assumption~\ref{ass:cm-exch-main}). In words, $\Delta_t(m,h)$ is how much treated units with moderator value $m$ differ in their average response $R_t(m)$ from all treated units with the same history $h$, for reasons other than the moderator itself.

\paragraph{The bias identity.}\label{sec:si-sens-identity}
The inverse-GPS estimator still targets the pooled version of $\psi_t(m)$ in Equation~\eqref{eq:cm-observed-standardized} even when Assumption~\ref{ass:cm-exch-main} fails: the proof of Proposition~\ref{prop:cm-consistency}(b) invokes exchangeability only to equate $\overline\psi(m)$ with the CM target. Without exchangeability, however, $\psi_t(m)$ no longer equals $q_{cm,t}(m)$. Their difference is governed by the selection-bias function in Equation~\eqref{eq:delta-main}, $\Delta_t(m,h)=q_t(m,h)-\E[R_t(m)\mid D_t=1,H_t=h]$. A positive value means that, among treated units with pre-moderator history $h$, those observed at $M_t=m$ respond more under $m$ than all treated units with history $h$ would under $m$. For any function $\Delta$ of $(t,m,h)$, define
\begin{equation}
q_{cm,t}(m;\Delta)=\psi_t(m)-\E[\Delta_t(m,H_t)\mid D_t=1],
\qquad
\tau_{cm}^{CME}(m;\Delta)=\sum_{t}\omega_t^{cm}\,q_{cm,t}(m;\Delta).
\label{eq:cm-sensitivity-period}
\end{equation}
By the definition of the selection-bias function, $\E[R_t(m)\mid D_t=1,H_t=h]=q_t(m,h)-\Delta_t(m,h)$. Integrating both sides over $F_t(h\mid D_t=1)$ yields $q_{cm,t}(m)=q_{cm,t}(m;\Delta)$ and $\tau_{cm}^{CME}(m)=\tau_{cm}^{CME}(m;\Delta)$ at the true $\Delta$. The bias of the curve computed under exchangeability is therefore $\psi_t(m)-q_{cm,t}(m)=\E[\Delta_t(m,H_t)\mid D_t=1]$. This identity requires consistency, Assumption~\ref{ass:cm-pos-main}, and identification of $q_t(m,h)$.

\paragraph{A two-parameter family.}\label{sec:si-sens-family}
Because the data cannot identify $\Delta_t$, sensitivity analysis varies it over a substantively defensible family of functions. Let $s_{R,t}>0$ be a prespecified scale for the response, such as the standard deviation of the imputed gaps among treated cells. This scale need not equal the standard deviation of the response $R_t(m)$ itself: when $T$ is fixed, imputation noise in the gaps does not vanish and can shift their variance in either direction. Let $z_t(m)=(m-\mu_{M,t})/s_{M,t}$ be the moderator in standard-deviation units, where $\mu_{M,t}$ and $s_{M,t}$ denote its mean and standard deviation among treated cells. A simple linear family is
\begin{equation}
\Delta_t(m,h;\eta)=s_{R,t}\{\eta_0+\eta_1z_t(m)\},\qquad\eta=(\eta_0,\eta_1)'.
\label{eq:cm-sensitivity-linear}
\end{equation}
The intercept parameter $\eta_0$ shifts the entire CM curve vertically, so it cancels from any contrast between two moderator values within the same period. The parameter $\eta_1$ changes the slope of the bias across $M$: when $\eta_1>0$, the assumed selection bias increases with $M$, and the curve computed under exchangeability overstates how strongly the response increases with $M$.

When $M$ is binary, one can instead specify $\Delta_t(0,h)$ and $\Delta_t(1,h)$ directly. Let $r(h)=\Prb(M_t=1\mid D_t=1,H_t=h)$, and let $g_m(h)$ be the mean of $R_t(m)$ among treated units with history $h$ observed at $M_t=1$ minus its mean among those observed at $M_t=0$. By iterated expectations, $\Delta_t(1,h)=\{1-r(h)\}g_1(h)$ and $\Delta_t(0,h)=-r(h)g_0(h)$, so the bias of the contrast is $\E[\{1-r(H_t)\}g_1(H_t)+r(H_t)g_0(H_t)\mid D_t=1]$. If this difference is a constant $g$ at both moderator values ($g_1=g_0=g$), the bias equals $g$, and the tipping value---the value of $g$ needed to reduce the contrast to zero---is the contrast itself. If selection bias operates at only one value of $M$, the tipping value is larger in absolute value.

\paragraph{Estimation and reporting.}\label{sec:si-sens-estimation}
To estimate $\widehat\tau_{cm}^{CME}(m;\eta)$ for a fixed $\eta$, first subtract the assumed bias from each gap, $\widehat\delta_{it}^{\,\eta}=\widehat\delta_{it}-\widehat\Delta_t(M_i,H_{it};\eta)$, and then rerun Step~4 for CM---Equation~\eqref{eq:cm-estimator-main} or \eqref{eq:cm-discrete-main}---with $\widehat\delta_{it}^{\,\eta}$ in place of $\widehat\delta_{it}$. Section~\ref{sec:si-est-consistency} gives the conditions under which $\widehat\tau_{cm}^{CME}(m;\eta)$ is consistent, and Section~\ref{sec:si-est-bootstrap} gives those for its bootstrap intervals.

In an application, fix the scale $s_{R,t}$, the bias family, and a grid of $\eta$ values containing $0$ in advance. At each grid value, report the contrast $\widehat\tau_{cm}^{CME}(m;\eta)-\widehat\tau_{cm}^{CME}(m';\eta)$ together with intervals from a bootstrap over independent units or clusters that reruns every estimation step. Along each prespecified direction in $\eta$, also report two tipping values: the smallest multiple of the direction at which the contrast changes sign, and the smallest multiple at which its interval contains zero. The second tipping value---read from the first grid value whose interval contains zero---is descriptive, because each interval is pointwise and gives no confidence statement for a grid value selected by the data. Interpreting the magnitude of $\eta$ requires a substantive benchmark, such as the scale $s_{R,t}$ itself or the shift in the curve when one strong admissible block of $H$ is omitted from the GPS. Finally, this exercise takes the first stage, the GPS model, and the absence of carryover as given.

\section{Proofs}\label{sec:si-proofs}\label{v4:sec:standing}

This section gives the proofs in three parts: identification (Section~\ref{sec:si-identification}), the interaction regression (Section~\ref{sec:si-twfe}), and estimation and inference (Section~\ref{sec:si-em}). Four standing regularity conditions are maintained throughout this section:
\begin{itemize}
  \item[(S1)] Potential outcomes and covariates have finite means, as well as finite second moments wherever a least-squares projection or a covariance appears.
  \item[(S2)] Conditional means given continuous variables are regular conditional expectations, ``every'' value means almost every value, and any statement at a point of a continuous moderator refers to a fixed version of each conditional mean. When the moderator is continuous and $\Mset_0$ is an interval, we impose a smoothness condition: versions exist such that, for almost every realization $h$ of the history $H_t$ (which may be empty), $\E[R_t(u)\mid D_t=1,M_t=u',H_t=h]$ is continuous in $(u,u')$ on $\Mset_0\times\Mset_0$ and equals $q_t(u',h)$ in Equation~\eqref{eq:q-surface-main} at $u=u'$. We use those versions throughout, which allows the proofs to replace $R_t(M_t)$ with $R_t(m)$ on the event $\{M_t=m\}$.
  \item[(S3)] Each moderator group has treated cells with positive probability, and in the two-period setting every cell $\{D=d,M=m\}$ has positive probability.
  \item[(S4)] Every history-level effect, bias, or contrast is integrable with respect to any distribution of periods and treatment histories over which it is integrated. Overlap alone does not imply this condition.
\end{itemize}

\subsection{Identification}\label{sec:si-identification}\label{sec:si-cm}

This section proves the identification statements in the main text, in the same order: two-period settings, panel datasets, negative control, and causal moderation. The cohort-period DID result appears immediately after panel datasets because the proof for negative control relies on it. Every condition below is stated for the outcome as measured: parallel bias, like parallel trends, can hold for an outcome and fail for its logarithm \citep{olden2022,liu2024}.

\subsubsection{Two periods and panel datasets}\label{sec:si-identity}\label{v4:sec:identity}\label{sec:si-id-contrast}\label{sec:si-id-levels}\label{v4:sec:panel}

We begin with the two-period case, proving Proposition~\ref{v4:prop:identity-main} and the
identifying conditions that the main text draws from it. No unit is
treated in period~1, $D_i$ indicates treatment in period~2, and the moderator
$M_i\in\{0,1\}$ is fixed and admissible (Assumption~\ref{ass:admissible}). Consistency
\eqref{eq:consistency} gives $Y_{i1}=Y_{i1}(0,M_i)$ and $Y_{i2}=Y_{i2}(D_i,M_i)$, ruling
out anticipation. The changes $\Delta Y_i$ and $\Delta Y_i(0,m)$, the effect $\ATT(m)$,
the contrast $\DID(m)$, and the trend bias $b(m)$ are as defined at
Equation~\eqref{v4:eq:bias-main}, and $\DDD=\DID(1)-\DID(0)$.

\begin{proofof}{Proposition~\ref{v4:prop:identity-main}}
By consistency, $\Delta Y=Y_2(1,m)-Y_1(0,m)$ on $\{D=1,M=m\}$ and
$\Delta Y=\Delta Y(0,m)$ on $\{D=0,M=m\}$. Adding and subtracting
$\E[Y_2(0,m)\mid D=1,M=m]$ in $\DID(m)$ gives $\DID(m)=\ATT(m)+b(m)$. Subtracting this
identity at $m=0$ from that at $m=1$ gives Equation~\eqref{v4:eq:ddd-main}.
\end{proofof}

The identifying conditions in the main text follow by rearranging
Equation~\eqref{v4:eq:ddd-main}. In general, $\DDD=\ATT(1)$ if and only if
$b(1)-b(0)=\ATT(0)$, of which parallel bias with exclusion is a special case.

We now turn to panel datasets and prove Proposition~\ref{v4:prop:contrast-main}.
Treatment may switch on and off over $T$ periods, the moderator is fixed and admissible,
and we assume consistency \eqref{eq:consistency} and no carryover. Let
$\Cset_i=\{r:D_{ir}=0\}$ denote the set of untreated periods for unit~$i$. In an
unbalanced panel where some unit-periods are missing, $\Cset_i$ collects the observed
untreated periods for unit~$i$, and the observation pattern is included in the treatment
path in every conditioning set below. Averages over treated cells then run over observed
treated cells, so the estimands apply to observed treated observations. These estimands
equal those for all treated observations if whether a cell is observed is unrelated to
its treatment effect and model error.

\paragraph{The model and its least-squares values.} Write
model~\eqref{v4:eq:first-stage-main} as
$Y_{it}(0)=\alpha_i+\tilde Z_{it}'\zeta+\epsilon_{it}$, where $\tilde Z_{it}$ is a
function of $(t,M_i,X_{it})$ that collects all regressors varying within units.
Specifically, $\tilde Z_{it}$ contains the period indicators interacted with the
moderator-group indicators (or, for a continuous moderator, with a prespecified function
of $M_i$), with one period dropped in each group as a normalization, together with the
covariates, possibly interacted with the group indicators. For $r\in\Cset_i$, let
$\ddot Y_{ir}$ and $\ddot Z_{ir}$ denote the deviations of $Y_{ir}$ and $\tilde Z_{ir}$
from their means over $\Cset_i$, noting that $Y_{ir}=Y_{ir}(0)$ on $\Cset_i$ by
consistency. The least-squares value is
\begin{equation}
\zeta^*=\argmin_{\zeta}\;\E\Bigl[\sum_{r\in\Cset_i}\bigl(\ddot Y_{ir}-\ddot Z_{ir}'\zeta\bigr)^2\Bigr]
=Q^{-1}\,\E\Bigl[\sum_{r\in\Cset_i}\ddot Z_{ir}\ddot Y_{ir}\Bigr],
\qquad
Q=\E\Bigl[\sum_{r\in\Cset_i}\ddot Z_{ir}\ddot Z_{ir}'\Bigr].
\label{eq:si-theta-star}
\end{equation}
Minimizing jointly over $\zeta$ and the unit effects yields the same $\zeta^*$,
because for any given $\zeta$ the minimizing unit effect is the mean of
$Y_{ir}-\tilde Z_{ir}'\zeta$ over $\Cset_i$. The rank condition in
Assumption~\ref{ass:em-overlap-main} is that $Q$ is nonsingular. In each group, this
requires untreated observations in every period from units with at least two untreated
periods. That condition is necessary rather than sufficient, because the periods must
also be connected through the untreated observations of those units. Model predictions do
not depend on the normalization, because shifting all period effects in a group by a
constant shifts every unit effect $\alpha_i$ in that group by the opposite amount.

For every cell of a unit with nonempty $\Cset_i$, define the unit effect and model error
as
\begin{equation}
\alpha_i=\frac{1}{|\Cset_i|}\sum_{r\in\Cset_i}\bigl\{Y_{ir}(0)-\tilde Z_{ir}'\zeta^*\bigr\},
\qquad
\epsilon_{it}=Y_{it}(0)-\alpha_i-\tilde Z_{it}'\zeta^*.
\label{eq:si-model-error}
\end{equation}
The errors sum to zero over $\Cset_i$ and satisfy the normal equations
$\E[\sum_{r\in\Cset_i}\ddot Z_{ir}\epsilon_{ir}]=0$. At a treated cell,
\begin{equation}
\epsilon_{it}=\frac{1}{|\Cset_i|}\sum_{r\in\Cset_i}
\Bigl\{\bigl[Y_{it}(0)-Y_{ir}(0)\bigr]-(\tilde Z_{it}-\tilde Z_{ir})'\zeta^*\Bigr\},
\label{eq:si-eps-change}
\end{equation}
which equals the untreated outcome change from each of the unit's untreated periods minus
the model-predicted change, averaged over $r\in\Cset_i$. All quantities in
Equation~\eqref{eq:si-theta-star}, together with $\alpha_i$ in
Equation~\eqref{eq:si-model-error}, are functionals of the observed data distribution.

\paragraph{Averages over treated cells.} For a discrete moderator and any random variable
$Z_{it}$ with finite mean,
$\bar\E_m[Z]=\sum_t\E[D_t\ind\{M=m\}Z_t]/\sum_t\Prb(D_t=1,M=m)=\sum_t\omega^{em}_t(m)\,\E[Z_t\mid D_t=1,M=m]$,
because $\Prb(D_t=1,M=m)=\pi_tf_t(m)$. For a continuous moderator, conditional
expectations $\E[\cdot\mid D_t=1,M=m]$ and densities $f_t(m)$ replace these
probabilities. A stratum is a value of $\kappa_{it}=\kappa(t,\vect D_i)$, a finitely
valued function of the period and the treatment path (for example, the period alone, or
the period and time since treatment). The stratum-specific average
$\bar\E_m[Z\mid\kappa]$ inserts $\ind\{\kappa_t=\kappa\}$ into both sums. Letting
$\mu_m(\kappa)$ denote the share of treated cells in group~$m$ belonging to
stratum~$\kappa$, we obtain $\bar\E_m[Z]=\sum_\kappa\mu_m(\kappa)\bar\E_m[Z\mid\kappa]$.
In this notation, $\mathrm{DID}(m)=\bar\E_m[Y_t-\alpha-\tilde Z_t'\zeta^*]$ and
$\bar b(m)=\bar\E_m[\epsilon_t]$, with stratum-specific counterparts
$\mathrm{DID}(m\mid\kappa)$, $\bar b(m\mid\kappa)$, and
$\tau_{em}(m\mid\kappa)=\bar\E_m[R_t(m)\mid\kappa]$. By iterated expectations,
$\tau_{em}^{CME}(m)=\bar\E_m[R_t(m)]=\sum_\kappa\mu_m(\kappa)\tau_{em}(m\mid\kappa)$,
where we use $R_t(M_t)=R_t(m)$ on $\{M=m\}$.

\begin{lem}[Two periods]\label{v4:lem:two-period-model}
Suppose there are two periods with no unit treated in period~1, a fixed binary moderator
such that every cell $\{D=d,M=m\}$ has positive probability, moderator-specific period
fixed effects, and no covariates. Then
$\lambda_2(m)-\lambda_1(m)=\chi_m=\E[\Delta Y\mid D=0,M=m]$, and $\mathrm{DID}(m)$ and
$\bar b(m)$ in Equation~\eqref{eq:panel-did-main} equal $\mathrm{DID}(m)$ and $b(m)$ in
Equation~\eqref{v4:eq:bias-main}.
\end{lem}

\begin{proof}
The least-squares problem separates by group. Fix group~$m$ and normalize
$\lambda_1(m)=0$, so that $\zeta=\lambda_2(m)$. A treated unit has $\Cset_i=\{1\}$,
so its deviations are zero and it does not enter Equation~\eqref{eq:si-theta-star}. A
comparison unit has $\Cset_i=\{1,2\}$, with $\ddot Y_{i2}=-\ddot Y_{i1}=\Delta Y_i/2$ and
$\ddot Z_{i2}=-\ddot Z_{i1}=1/2$; the objective therefore reduces to
$\E[\ind\{D=0,M=m\}(\Delta Y-\zeta)^2]/2$, giving $\zeta^*=\chi_m$. For a
treated unit, $\alpha_i=Y_{i1}(0)$, so $Y_{i2}-\alpha_i-\lambda_2(m)=\Delta Y_i-\chi_m$
and $\epsilon_{i2}=\Delta Y_i(0,m)-\chi_m$. Because only period~2 contains treated cells,
$\bar\E_m$ is the mean over $\{D=1,M=m\}$. Hence
$\mathrm{DID}(m)=\E[\Delta Y\mid D=1,M=m]-\E[\Delta Y\mid D=0,M=m]$ and
$\bar b(m)=\E[\Delta Y(0,m)\mid D=1,M=m]-\E[\Delta Y(0,m)\mid D=0,M=m]=b(m)$, where the
last equality uses $\Delta Y=\Delta Y(0,m)$ on $\{D=0,M=m\}$.
\end{proof}

\begin{proofof}{Proposition~\ref{v4:prop:contrast-main}}
On a treated cell of group~$m$, consistency gives
$Y_{it}=Y_{it}(1,m)=R_{it}(m)+Y_{it}(0,m)$, so
$Y_{it}-\alpha_i-\tilde Z_{it}'\zeta^*=R_{it}(m)+\epsilon_{it}$ by
Equation~\eqref{eq:si-model-error}. Applying $\bar\E_m$ gives
$\mathrm{DID}(m)=\tau_{em}^{CME}(m)+\bar b(m)$, and applying $\bar\E_m[\cdot\mid\kappa]$
gives $\mathrm{DID}(m\mid\kappa)=\tau_{em}(m\mid\kappa)+\bar b(m\mid\kappa)$. Subtracting
across groups gives Equation~\eqref{v4:eq:pooled-main}, and taking the $p^*$-weighted
average across strata gives
\begin{equation}
\sum_\kappa p^*_\kappa\bigl\{\mathrm{DID}(1\mid\kappa)-\mathrm{DID}(0\mid\kappa)\bigr\}
=\tau_{em}^{std}(1,0;p^*)
+\sum_\kappa p^*_\kappa\bigl\{\bar b(1\mid\kappa)-\bar b(0\mid\kappa)\bigr\}.
\label{v4:eq:std-main}
\end{equation}
Parts~(a) and~(b) follow because each left-hand side equals its target estimand if and
only if the corresponding remainder is zero. Both left-hand sides are identified because
$\alpha_i$ and $\zeta^*$ are functionals of the observed untreated cells and
$Y_{it}$ is observed on treated cells. For the last statement of~(b), the example in the main text, with early and late periods as strata, has
$\bar b(1\mid\kappa)=\bar b(0\mid\kappa)$ in both strata yet $\bar b(1)-\bar b(0)=0.6$.
Conversely, suppose group~1 has average errors of $0$ and $1$ across the two strata, with
half of its treated cells in each, while group~0 has an average error of $0.5$ in both
strata. Then $\bar b(1)=\bar b(0)=0.5$, even though parallel bias fails in every stratum;
the remainder in Equation~\eqref{v4:eq:std-main} is zero when $p^*_\kappa=1/2$ for both
strata, but equals $-0.5$ when $p^*=(1,0)$.
\end{proofof}

Assumption~\ref{ass:admissible} enters through the potential-outcome notation: because
the moderator does not respond to treatment, $M_i$ remains fixed when $D_{it}$ is set to
$0$ or $1$, so $Y_{it}(0,M_i)$ represents the untreated outcome of the same unit in the
same moderator group.

\begin{rem}[How the contrasts relate, and a continuous moderator]\label{v4:rem:strata}\label{v4:rem:composition}\label{v4:rem:continuous}
With a single stratum, the standardized contrast reduces to the overall contrast. In
general, as the proof above shows, neither parallel bias nor parallel bias by stratum
implies the other. Parallel bias by stratum implies parallel bias under either of two
conditions: within each group, the average model error is constant across strata; or both
groups share the same distribution of treated cells across strata and $p^*_\kappa>0$ in
every stratum that contains treated cells. Conversely, parallel bias implies parallel
bias by stratum if, within each group, the average model error is constant across strata.
The estimator~\eqref{v4:eq:std-hat-main} targets $\tau_{em}^{std}$; parallel bias by
stratum is sufficient for identification, while what is needed is that the remainder in
Equation~\eqref{v4:eq:std-main} equal zero.

For a continuous moderator, $\tilde Z_{it}$ interacts the period indicators with a
prespecified function of $M_i$. Regardless of that functional form, the proof above
yields $\mathrm{DID}(m)=\tau_{em}^{CME}(m)+\bar b(m)$ at every $m$ in an interval
$\Mset_0$ where treated cells have positive density. If $\bar b(m)=b^\circ$ is constant
on $\Mset_0$, then $\mathrm{DID}(m)-\mathrm{DID}(m')=\tau_{em}^{CME}(m)-\tau_{em}^{CME}(m')$
for any two values in $\Mset_0$. Consequently, the two curves have the same derivative
wherever they are differentiable, and their linear projections on $M$ have the same slope
under any distribution on $\Mset_0$ with positive variance. The level of $\tau_{em}^{CME}(m)$ is not identified unless $b^\circ$ is known or the effect is known at some $m_0\in\Mset_0$. Finally, the average bias $\bar b(m)$ can vary with $m$
through differences in the timing of treated cells across values of $m$, even when the
period-specific model error does not vary with $m$.
\end{rem}
\paragraph{Events that reach every unit at once.} When an event reaches every unit at once, as in the factorial DID design of \citet{xu2026factorial}, parallel bias identifies the EM contrast but not EM levels. Further assuming mean independence of potential outcome trends from the moderator suffices to identify the CM contrast. Under parallel bias, adding exclusion restores canonical DID with the placebo group as the comparison group.

\subsubsection{Cohort-period DID}\label{sec:si-id-matched}

The cohort-period DID compares each treated cell with comparison cells from the same moderator group over a single reference period. Its identifying condition is parallel bias cell by cell, rather than the parallel bias condition in Assumption~\ref{v4:ass:pb-main}.

For a treated cell in period $t$, the \emph{treatment history} $L_{it}=(\vect D_{i,-t},\vect X_i)$ collects the unit's treatment statuses in all other periods together with its covariates. Let $\ell$ denote a realization of $L_{it}$, and let $s=s(t,\ell)\neq t$ be a prespecified reference period in which units with history $\ell$ are untreated. Within moderator group $m$, the treated cells and their comparison cells are defined by the events
\[
\mathcal A_1(t,s)=\{D_t=1,\;L_t=\ell,\;M=m\},
\qquad
\mathcal A_0(t,s)\subseteq\{D_t=0,\;D_s=0,\;M=m\}.
\]
Under exact matching, $\mathcal A_0(t,s)=\{D_t=0,\,L_t=\ell,\,M=m\}$, though other comparison events are also permitted (Remark~\ref{v4:rem:comparison-rules}). For each period $t$ and treatment history $\ell$, the conditional treatment effect, the DID estimand, and the trend bias in group $m$ are
\begin{align}
q_{em,t}(m\mid\ell)&=\E\!\left[R_t(m)\mid\mathcal A_1(t,s)\right],\nonumber\\
\mathrm{DID}_t(m,\ell)&=\E\!\left[Y_t-Y_s\mid\mathcal A_1(t,s)\right]
-\E\!\left[Y_t-Y_s\mid\mathcal A_0(t,s)\right],\nonumber\\
b_t(m,\ell)&=\E\!\left[Y_t(0,m)-Y_s(0,m)\mid\mathcal A_1(t,s)\right]
-\E\!\left[Y_t(0,m)-Y_s(0,m)\mid\mathcal A_0(t,s)\right].
\label{v4:eq:history-bias-main}
\end{align}

\begin{assum}[Support for the cohort-period DID]\label{ass:mc-overlap}
In each moderator group $m$, comparison cells exist for almost every period and treatment history
$(t,\ell)$ that occurs among the group's treated cells: $\mathcal A_0(t,s)$ has positive conditional probability
given $M=m$ and the covariates in $\ell$.
\end{assum}

\begin{assum}[Cell-by-cell parallel bias and parallel trends]\label{ass:pb-cell}
(a) Wherever both moderator groups have treated and comparison cells,
$b_t(1,\ell)=b_t(0,\ell)$. Let $b_t(\ell)$ denote this common value, and write $b_t(\ell)$ for $b_t(m,\ell)$ at pairs $(t,\ell)$ where only group $m$ has treated cells; the assumption imposes no restriction on those cells. (b) In group $m$,
$b_t(m,\ell)=0$ at every pair $(t,\ell)$ that occurs among its treated cells.
\end{assum}

\begin{lem}[History-level identity]\label{v4:lem:history-identity}
Under consistency, wherever group $m$ has treated and comparison cells,
\begin{equation}
\mathrm{DID}_t(m,\ell)=q_{em,t}(m\mid\ell)+b_t(m,\ell).
\label{v4:eq:history-identity}
\end{equation}
\end{lem}

\begin{proof}
On $\mathcal A_1(t,s)$, consistency implies $Y_t=Y_t(1,m)$ and $Y_s=Y_s(0,m)$; on
$\mathcal A_0(t,s)$, it implies $Y_t=Y_t(0,m)$ and $Y_s=Y_s(0,m)$. Adding and subtracting
$\E[Y_t(0,m)\mid\mathcal A_1(t,s)]$ in $\mathrm{DID}_t(m,\ell)$ yields Equation~\eqref{v4:eq:history-identity}.
\end{proof}

Notice that the proof of Lemma~\ref{v4:lem:history-identity} relies on only two properties of the comparison event $\mathcal A_0(t,s)$: it lies within $\{M=m\}$ and satisfies $D_t=D_s=0$. To aggregate these history-level quantities to the group and stratum levels, let $\mu_m$ denote the joint distribution of the period and treatment history across treated cells in group $m$, where period $t$ has probability $\omega_t^{em}(m)$ and $\mu_m(\cdot\mid t)$ is the distribution of $L_t$ among treated cells in group $m$ at period $t$. By the law of iterated expectations, $\tau_{em}^{CME}(m)=\int q_{em,t}(m\mid\ell)\,d\mu_m$. Let $\mathrm{DID}^{cp}(m)$ and $\bar b^{cp}(m)$ denote the integrals of $\mathrm{DID}_t(m,\ell)$ and $b_t(m,\ell)$ with respect to $\mu_m$. Similarly, let $\mathrm{DID}^{cp}(m\mid\kappa)$ and $\bar b^{cp}(m\mid\kappa)$ denote their averages over treated cells in group $m$ within stratum $\kappa$, where $\kappa_{it}$ is a function of $(t,L_{it})$ on treated cells.

\begin{prop}[What the cohort-period DID identifies]\label{v4:prop:mc}
Let the moderator be fixed, and let consistency and Assumption~\ref{ass:mc-overlap} hold. Then
Equation~\eqref{v4:eq:history-identity} holds wherever group $m$ has treated and comparison cells,
$\mathrm{DID}^{cp}(m)=\tau_{em}^{CME}(m)+\bar b^{cp}(m)$, and
\begin{equation}
\sum_\kappa p^*_\kappa\bigl\{\mathrm{DID}^{cp}(1\mid\kappa)-\mathrm{DID}^{cp}(0\mid\kappa)\bigr\}
=\tau_{em}^{std}(1,0;p^*)
+\sum_\kappa p^*_\kappa\bigl\{\bar b^{cp}(1\mid\kappa)-\bar b^{cp}(0\mid\kappa)\bigr\}.
\label{v4:eq:std-mc}
\end{equation}
\begin{enumerate}[label=(\alph*),leftmargin=2em,itemsep=0pt,topsep=2pt]
\item Under Assumption~\ref{ass:pb-cell}(b), $\mathrm{DID}^{cp}(m)=\tau_{em}^{CME}(m)$ and
$q_{em,t}(m)=\int\mathrm{DID}_t(m,\ell)\,d\mu_m(\ell\mid t)$.
\item Under Assumption~\ref{ass:pb-cell}(a), the remainder in Equation~\eqref{v4:eq:std-mc} is
$\sum_\kappa p^*_\kappa\{\int b_t(\ell)\,d\mu_1(\cdot\mid\kappa)-\int b_t(\ell)\,d\mu_0(\cdot\mid\kappa)\}$. This remainder is zero if
$b_t(\ell)$ (defined as in Assumption~\ref{ass:pb-cell}(a) across all histories appearing in either group) is constant within each stratum, or if
the two moderator groups share the same distribution of $(t,\ell)$ within each stratum. Histories occurring in only one
group enter with their own unrestricted trend bias. Without stratification, the
\emph{history-standardized} contrast
$\int\{q_{em,t}(1\mid\ell)-q_{em,t}(0\mid\ell)\}\,d\mu^*$ is identified for any distribution $\mu^*$ that is absolutely
continuous with respect to both $\mu_1$ and $\mu_0$, regardless of how the trend bias varies across histories.
\item Under Assumption~\ref{ass:pb-cell}(a), suppose $q_{em,t}(0\mid\ell)=0$ at all treated cells in the placebo group and $\mu_1$ is absolutely continuous with respect to $\mu_0$. Then
$\int\{\mathrm{DID}_t(1,\ell)-\mathrm{DID}_t(0,\ell)\}\,d\mu_1=\tau_{em}^{CME}(1)$.
\end{enumerate}
\end{prop}

\begin{proof}
The first statement is Lemma~\ref{v4:lem:history-identity}. Integrating
Equation~\eqref{v4:eq:history-identity} with respect to $\mu_m$ yields the second identity. Integrating instead over treated cells in group $m$ within
stratum $\kappa$, differencing across groups, and averaging over
strata yields Equation~\eqref{v4:eq:std-mc}. (a) Setting $b_t(m,\ell)=0$ and integrating Equation~\eqref{v4:eq:history-identity}
with respect to $\mu_m$ and $\mu_m(\cdot\mid t)$ gives both identities. (b) Under Assumption~\ref{ass:pb-cell}(a), $b_t(m,\ell)=b_t(\ell)$
wherever both groups have treated and comparison cells. If $b_t$ is constant within stratum $\kappa$, or if the two conditional
distributions agree, the two integrals are equal. For the history-standardized contrast,
integrating Equation~\eqref{v4:eq:history-identity} for each group with respect to $\mu^*$ and taking the difference cancels the bias terms $\mu^*$-almost everywhere. (c) Applying Lemma~\ref{v4:lem:history-identity} to both groups together with Assumption~\ref{ass:pb-cell}(a) and $q_{em,t}(0\mid\ell)=0$ gives
$\mathrm{DID}_t(1,\ell)-\mathrm{DID}_t(0,\ell)=q_{em,t}(1\mid\ell)-q_{em,t}(0\mid\ell)=q_{em,t}(1\mid\ell)$
$\mu_1$-almost everywhere; integrating with respect to $\mu_1$ completes the proof.
\end{proof}

The cohort-period DID estimator of Section~\ref{sec:si-cpdid-detail} weights strata using common weights and therefore targets the standardized contrast in Equation~\eqref{v4:eq:std-mc}. When treatment never switches off and there are no covariates, each stratum uniquely fixes the treatment history of its treated observations; the estimator then converges to that contrast under cell-by-cell parallel bias relative to its comparison units and reference period. Whenever a stratum pools multiple histories, the estimator converges to that contrast under cell-by-cell parallel bias together with either history-invariant trend bias within the stratum or the same mix of histories across the two moderator groups.

\begin{rem}[Other comparison events, staggered adoption, and a moderator that varies over time]
\label{v4:rem:comparison-rules}\label{v4:rem:time-varying}
The results of this subsection hold word for word if $\mathcal A_0(t,s)$ is replaced by any
event determined by the treatment, covariate, and moderator paths that lies in
$\{M=m\}$ and satisfies $D_t=D_s=0$, provided $b_t(m,\ell)$, $\mathrm{DID}_t(m,\ell)$, and Assumption~\ref{ass:mc-overlap} are defined relative
to that event. This flexibility matters when treatment never switches off. Let
$G_i$ denote unit $i$'s first treated period. At any period $t>g$, a unit with $G_i=g$ has a treatment
path in the other periods that no unit untreated at $t$ shares; consequently, the exact-match
event is empty, and Assumption~\ref{ass:mc-overlap} does not hold for any treated cell
after a unit's first treated period. The standard alternative is
$\{D_t=0,\,M=m,\,\vect X=\vect h_X\}$ with reference period $s=g-1$, where $\vect h_X$ is the covariate path in $\ell$: units in the same moderator group
with the same covariates that are not yet treated at $t$, as in \citet{cs2021}, who condition on pre-treatment covariates. Support then requires
$\Prb(D_t=0\mid M=m,\vect X=\vect h_X)>0$ for almost every covariate path in cohort $g$ of group
$m$. Because this event pools the not-yet-treated cohorts, the trend bias relative to it averages the biases relative to each comparison cohort, weighted by each cohort's share of the comparison pool in group $m$. When those shares differ across moderator groups, parallel bias against each cohort does not imply parallel bias against the pool unless the bias is identical across cohorts \citep{ortiz2025}. Using never-treated units within the moderator group, as the cohort-period DID does, avoids this pooling.

If the moderator varies over time, moderator groups are defined by $M_t=m$, the events $\mathcal A_1(t,s)$ and $\mathcal A_0(t,s)$ also fix the moderator path in all other periods, and the untreated outcome at $s$ is
$Y_s(0,M_s)$ in place of $Y_s(0,m)$. The preceding results then
hold for biases averaged over each group's distribution of moderator paths;
path-by-path parallel bias does not imply parallel bias for those averages.

For the two-way
model, the identities of Proposition~\ref{v4:prop:contrast-main} hold word for word when $M_i$ is replaced by $M_{it}$
in $\tilde Z_{it}$ and treated cells are grouped by $M_{it}=m$, because their
proof relies only on consistency at each treated cell; Assumption~\ref{ass:admissible} must then hold
for the current value. Three features change under a time-varying moderator: unit effects no longer absorb the main
effect of the moderator, so $\tilde Z_{it}$ includes it; $\alpha_i$, and with it $\bar b(m)$, pools a unit's untreated
periods across different moderator values; and Lemma~\ref{v4:lem:two-period-model} no longer applies.
\end{rem}

\begin{prop}[How the two forms of parallel bias relate]\label{prop:pb-relation}
Let the moderator be binary and fixed, and let consistency, Assumption~\ref{ass:em-overlap-main}, and
Assumption~\ref{ass:mc-overlap} (restated for the comparison events used) hold.
\begin{enumerate}[label=(\alph*),leftmargin=2em,itemsep=0pt,topsep=2pt]
\item \emph{Two periods.} Under the conditions of Lemma~\ref{v4:lem:two-period-model}, the only
treatment history is an untreated first period with $s=1$. Under exact matching,
$\mathcal A_0(2,1)=\{D_2=0,M=m\}$ and $\bar b(m)=b(m)=b_2(m,\ell)$, so the two forms of parallel bias coincide.
\item \emph{Treated units within a group share the same treated periods.} Suppose the panel is balanced
without covariates. In each group $m$, suppose every unit is either never treated or treated in the exact
set of periods $\mathcal P_1(m)$, with the remaining periods $\mathcal P_0(m)$ nonempty and both types of
units present. Take the never-treated units in group $m$ as the comparison event and choose a reference period
$s\in\mathcal P_0(m)$. Let $b_{t,r}(m)$ denote the difference between ever-treated and
never-treated units in group $m$ in the mean of $Y_t(0)-Y_r(0)$. Then, for each $t\in\mathcal P_1(m)$,
\begin{equation}
\bar b(m\mid t)=\frac{1}{|\mathcal P_0(m)|}\sum_{r\in\mathcal P_0(m)}b_{t,r}(m)
=b_t(m,\ell)+\frac{1}{|\mathcal P_0(m)|}\sum_{r\in\mathcal P_0(m)}b_{s,r}(m),
\qquad b_t(m,\ell)=b_{t,s}(m),
\label{eq:si-block-relation}
\end{equation}
where periods serve as strata. The pre-period biases $b_{s,r}(m)$ for $r\in\mathcal P_0(m)$ are
identified. If $\mathcal P_0$ and $\mathcal P_1$ are common across both groups and
$b_{s,r}(1)=b_{s,r}(0)$ for every $r\in\mathcal P_0$, then at each $t\in\mathcal P_1$ parallel bias
by stratum holds if and only if cell-by-cell parallel bias holds, and
$\bar b(1)-\bar b(0)=|\mathcal P_1|^{-1}\sum_{t\in\mathcal P_1}\{b_{t,s}(1)-b_{t,s}(0)\}$.
\item \emph{In general, neither condition implies the other.} Suppose $T=3$,
$\mathcal P_1(m)=\{3\}$ and $\mathcal P_0(m)=\{1,2\}$ in both groups, and $s=2$. Let
$Y_{it}(0)=a_i+\lambda_t(M_i)+E_i\,g_{M_i}(t)+e_{it}$, where $E_i$ indicates ever-treated
units, $e_{it}$ has mean zero given $(E_i,M_i,a_i)$, $g_0\equiv0$, and $\delta\neq0$. If
$g_1=(0,\delta,\delta)$, cell-by-cell parallel bias holds ($b_3(1,\ell)=b_3(0,\ell)=0$), whereas
$\bar b(1)=\delta/2\neq0=\bar b(0)$. Conversely, if $g_1=(0,\delta,\delta/2)$, parallel bias holds
($\bar b(1)=\bar b(0)=0$), whereas $b_3(1,\ell)=-\delta/2\neq0=b_3(0,\ell)$.
\end{enumerate}
\end{prop}

\begin{proof}
(a) Lemma~\ref{v4:lem:two-period-model} gives $\bar b(m)=b(m)$. With no covariates and no unit
treated in period~1, every treated cell has $\ell$ equal to the untreated first period,
$s=1$, and $\mathcal A_0(2,1)=\{D_2=0,M=m\}$, so $b_2(m,\ell)=b(m)$ by Equation~\eqref{v4:eq:bias-main}.

(b) Fix group $m$, let $\mathcal N$ denote its never-treated units and $\mathcal E$ its ever-treated
units, and normalize one period effect in $\mathcal P_0$ (which leaves predictions unchanged). Minimizing over $\lambda$ and the unit effects, the
first-order condition for $\lambda_t$ with $t\in\mathcal P_1$ involves only $\mathcal N$, whose units
are untreated in every period: $\lambda_t=\E[Y_t\mid\mathcal N]-\E[\alpha\mid\mathcal N]$. For a unit in
$\mathcal N$, $\alpha_i=T^{-1}\sum_{r=1}^T(Y_{ir}-\lambda_r)$. Substituting the first-order condition for terms with $r\in\mathcal P_1$ gives
$T\,\E[\alpha\mid\mathcal N]=\sum_{r\in\mathcal P_0}(\E[Y_r\mid\mathcal N]-\lambda_r)+|\mathcal P_1|\,\E[\alpha\mid\mathcal N]$. Hence
$\E[\alpha\mid\mathcal N]=|\mathcal P_0|^{-1}\sum_{r\in\mathcal P_0}(\E[Y_r\mid\mathcal N]-\lambda_r)$ and, for
$t\in\mathcal P_1$, $\lambda_t-\bar\lambda_{\mathcal P_0}=\E[Y_t-\bar Y_{\mathcal P_0}\mid\mathcal N]$, where
bars denote means over $\mathcal P_0$. For a unit in $\mathcal E$, $\Cset_i=\mathcal P_0$, so
$\alpha_i=\bar Y_{i\mathcal P_0}(0)-\bar\lambda_{\mathcal P_0}$. Using $Y=Y(0)$ on $\mathcal N$, it follows that at $t\in\mathcal P_1$,
$\epsilon_{it}=Y_{it}(0)-\bar Y_{i\mathcal P_0}(0)-\E[Y_t(0)-\bar Y_{\mathcal P_0}(0)\mid\mathcal N]$. Because every unit in $\mathcal E$ is treated at $t$, $\bar b(m\mid t)$ is the
mean of $\epsilon_{it}$ over $\mathcal E$, which yields the first equality in
Equation~\eqref{eq:si-block-relation}. The second equality follows from $b_{t,r}(m)=b_{t,s}(m)+b_{s,r}(m)$. The common treatment history of the treated
cells is the path of $\mathcal E$, so $\mathcal A_1(t,s)$ is $\mathcal E$ and
$\mathcal A_0(t,s)$ is $\mathcal N$, giving $b_t(m,\ell)=b_{t,s}(m)$. Because both $s$ and $r$ lie in $\mathcal P_0$, all units in the group are untreated in both periods, so $b_{s,r}(m)$ is a difference of observed means.
Under the stated conditions, the final sums in Equation~\eqref{eq:si-block-relation} are equal across
groups, giving the equivalence. Finally, each unit in $\mathcal E$ has one treated cell in each period
of $\mathcal P_1$, so $\bar b(m)$ is the mean of $\bar b(m\mid t)$ over $\mathcal P_1$.

(c) This panel is a special case of (b), with $b_{t,r}(m)=g_m(t)-g_m(r)$ because $e_{it}$ has mean zero given
$(E_i,M_i,a_i)$ and $a_i$ cancels in differences. By Equation~\eqref{eq:si-block-relation} with $s=2$,
$\bar b(m)=b_{3,2}(m)+\tfrac12\{b_{2,1}(m)+b_{2,2}(m)\}=g_m(3)-g_m(2)+\tfrac12\{g_m(2)-g_m(1)\}$. In group~1, this yields $0+\delta/2$ when
$g_1=(0,\delta,\delta)$ and $-\delta/2+\delta/2=0$ when $g_1=(0,\delta,\delta/2)$, whereas $b_3(1,\ell)=b_{3,2}(1)$ equals $0$ and $-\delta/2$, respectively. In group~0,
$\bar b(0)=b_3(0,\ell)=0$.
\end{proof}

The first counterexample in (c) represents a pre-treatment shift in one group: the cohort-period DID uses only the last untreated period and is unaffected, whereas the two-way model averages over all untreated periods and absorbs half of the shift. In the second counterexample, the two shifts offset each other in the two-way model, whereas the cohort-period DID reflects the post-treatment shift. In both cases, the discrepancy appears in the pre-period biases, which differ across moderator groups. Because the two conditions impose different restrictions on the same untreated potential outcomes, researchers should choose the estimator whose identifying condition fits the design and test its pre-period counterpart (Remark~\ref{v4:rem:pretest}).
\subsubsection{Negative control}\label{sec:si-id-nc}\label{v4:sec:nc}

This subsection proves Proposition~\ref{v4:prop:nc-main} and shows why exclusion cannot be tested
with the DDD alone. The target group has $M=1$ and the placebo group has $M=0$. The period-specific
estimand in Equation~\eqref{eq:nc-period} is $\tau_{nc,t}=q_{em,t}(1)$, which pools over periods to
$\tau_{em}^{CME}(1)$. Assumption~\ref{v4:ass:exclusion-main} sets $\tau_{em}(0\mid\kappa)$ to zero
in every stratum with $\mu_0(\kappa)>0$. The pooled results rely only on two weighted averages of
these stratum-specific placebo effects, which we call the placebo-weighted and target-weighted forms
of exclusion:
\begin{equation}
\tau_{em}^{CME}(0)=\sum_\kappa\mu_0(\kappa)\,\tau_{em}(0\mid\kappa)=0,
\qquad
\sum_\kappa\mu_1(\kappa)\,\tau_{em}(0\mid\kappa)=0.
\label{v4:eq:excl-0}
\end{equation}
Assumption~\ref{v4:ass:exclusion-main} implies the placebo-weighted form directly, and it implies
the target-weighted form whenever the placebo group has treated cells in every stratum where the
target group does. Neither weighted form implies the other.

\begin{proofof}{Proposition~\ref{v4:prop:nc-main}}
Under consistency and Assumption~\ref{ass:em-overlap-main}, Proposition~\ref{v4:prop:contrast-main}
gives $\mathrm{DID}(m\mid\kappa)=\tau_{em}(m\mid\kappa)+\bar b(m\mid\kappa)$ and
$\mathrm{DID}(m)=\tau_{em}^{CME}(m)+\bar b(m)$. For the first statement, setting
$\tau_{em}(0\mid\kappa)=0$ under Assumption~\ref{v4:ass:exclusion-main} yields
$\mathrm{DID}(0\mid\kappa)=\bar b(0\mid\kappa)$ in every stratum with $\mu_0(\kappa)>0$. Pooling
over strata via the placebo-weighted form of Equation~\eqref{v4:eq:excl-0} then gives
$\mathrm{DID}(0)=\bar b(0)$. For the second statement, Equation~\eqref{v4:eq:pooled-main} and
Assumption~\ref{v4:ass:pb-main} yield
$\mathrm{DID}(1)-\mathrm{DID}(0)=\tau_{em}^{CME}(1)-\tau_{em}^{CME}(0)$, which equals
$\tau_{em}^{CME}(1)$ under the placebo-weighted form of Equation~\eqref{v4:eq:excl-0}. For the third
statement, suppose that $\mu_0(\kappa)>0$ wherever $\mu_1(\kappa)>0$ and that parallel bias by
stratum is satisfied in those strata. Weighting the stratum-level identities by $\mu_1(\kappa)$,
taking the difference between groups, canceling the bias terms, and substituting
$\sum_\kappa\mu_1(\kappa)\tau_{em}(1\mid\kappa)=\tau_{em}^{CME}(1)$ gives
\begin{equation}
\sum_\kappa\mu_1(\kappa)\bigl\{\mathrm{DID}(1\mid\kappa)-\mathrm{DID}(0\mid\kappa)\bigr\}
=\tau_{em}^{CME}(1)-\sum_\kappa\mu_1(\kappa)\,\tau_{em}(0\mid\kappa),
\label{v4:eq:nc-std}
\end{equation}
which equals $\tau_{em}^{CME}(1)$ because, under the stated support condition,
Assumption~\ref{v4:ass:exclusion-main} implies the target-weighted form of
Equation~\eqref{v4:eq:excl-0}. Without Assumption~\ref{v4:ass:exclusion-main}, the placebo-weighted
form of Equation~\eqref{v4:eq:excl-0} is necessary and sufficient for $\mathrm{DID}(0)=\bar b(0)$
and for the pooled difference $\mathrm{DID}(1)-\mathrm{DID}(0)$ to recover $\tau_{em}^{CME}(1)$
under parallel bias (or $\tau_{em}^{CME}(1)+\{\bar b(1)-\bar b(0)\}$ without parallel bias).
Likewise, the target-weighted form of Equation~\eqref{v4:eq:excl-0} is necessary and sufficient for
the target-weighted comparison in Equation~\eqref{v4:eq:nc-std} to recover $\tau_{em}^{CME}(1)$.
Proposition~\ref{v4:prop:mc}(c) provides the cell-by-cell counterpart of the third statement for the
cohort-period DID.
\end{proofof}

\emph{Weighted parallel bias.} The third statement of Proposition~\ref{v4:prop:nc-main} needs parallel bias by stratum only through its target-weighted average, $\sum_\kappa\mu_1(\kappa)\{\bar b(1\mid\kappa)-\bar b(0\mid\kappa)\}=0$, which we call weighted parallel bias. Under weighted parallel bias and the support condition of the third statement, the left-hand side of Equation~\eqref{v4:eq:nc-std} equals $\tau_{em}^{CME}(1)-\sum_\kappa\mu_1(\kappa)\,\tau_{em}(0\mid\kappa)$. The target-weighted form of Equation~\eqref{v4:eq:excl-0} sets the second term to zero, leaving $\tau_{em}^{CME}(1)$. Parallel bias by stratum (the by-stratum form of Assumption~\ref{v4:ass:pb-main}) implies weighted parallel bias, whereas weighted parallel bias neither implies nor is implied by $\bar b(1)=\bar b(0)$. The formal results above define strata as functions of the period and treatment path taking finitely many values. The application in Section~\ref{sec:si-case-nc} instead treats each chair's legislator-session as its own stratum; it therefore invokes weighted parallel bias outside the scope of these results and outside the consistency and bootstrap results of Section~\ref{sec:si-estimation}, which also take strata to be finitely many. When parallel bias holds only within covariate cells, the same argument averages the placebo group's gaps over the target group's covariate distribution. \citet{ortiz2025} develop regression-adjustment, inverse-probability-weighting, and doubly robust estimators for this case and show that differencing two covariate-adjusted DIDs, each averaged over its own group, is generally invalid.

\begin{rem}[Exclusion cannot be tested with the DDD]
\label{v4:rem:exclusion-untestable}
In the two-period setting under parallel bias, the data identify $\ATT(1)-\ATT(0)$ but restrict
$\ATT(0)$ only through the outcome's bounds. Specifically, let $\tau_0$ be any number for which
$\E[Y_2\mid D=1,M=0]-\tau_0$ and $\E[Y_2\mid D=1,M=1]-\DDD-\tau_0$ lie within the outcome's bounds
(any real number if the outcome is unbounded). The parameter values $\ATT(0)=\tau_0$,
$b(0)=b(1)=\DID(0)-\tau_0$, and $\ATT(1)=\DDD+\tau_0$ satisfy the identity of
Proposition~\ref{v4:prop:identity-main} in both groups and differ only in the unobserved means of
$Y_2(0,m)$ among treated units.

The same conclusion applies with multiple periods. For any shift $\tau_0(\kappa)$ that keeps the
mean untreated potential outcome on treated cells in stratum $\kappa$, lowered by $\tau_0(\kappa)$,
within the outcome's bounds for both groups, replace the distribution of untreated potential
outcomes on those cells with another distribution within the bounds whose mean is lower by
$\tau_0(\kappa)$ (for an unbounded outcome, simply subtract $\tau_0(\kappa)$), while leaving treated
outcomes unchanged. Every observed outcome remains unchanged, and so do the model's least-squares
values, which depend only on untreated cells. In stratum $\kappa$, both groups' treatment effects
increase by $\tau_0(\kappa)$ while both groups' bias terms $\bar b(m\mid\kappa)$ decrease by
$\tau_0(\kappa)$, preserving parallel bias by stratum. A shift $\tau_0$ common to all strata
likewise preserves parallel bias, because both $\bar b(m)$ decrease by $\tau_0$. Because
pre-treatment periods consist solely of untreated cells, they do not restrict exclusion either.

By contrast, exclusion becomes testable once the placebo bias is known: in its placebo-weighted form
when $\bar b(0)$ is known (for instance, under parallel trends in the placebo group), and stratum by
stratum when each $\bar b(0\mid\kappa)$ is known.
\end{rem}
\subsubsection{Causal moderation}\label{sec:si-id-cm}\label{v4:sec:cm}

This subsection proves Proposition~\ref{prop:cm-id-main}, derives the difference between EM and CM, and states the conditions a DID-type contrast must satisfy to identify CM. Let $q_t(m,h)$ be the response surface in Equation~\eqref{eq:q-surface-main} and let $f_t(m)$ be the density or probability of $M_t=m$ among treated units.

\begin{proofof}{Proposition~\ref{prop:cm-id-main}(a)}
Applying iterated expectations to Equation~\eqref{eq:em-period} yields Equation~\eqref{eq:em-mixing-main} for every $m$ with $f_t(m)>0$. When the distribution of $M_t$ given $\{D_t=1,H_t=h\}$ has a density or probability function $r_t(\cdot\mid h)$, Bayes' rule gives $dF_t(h\mid D_t=1,M_t=m)=r_t(m\mid h)\,dF_t(h\mid D_t=1)/f_t(m)$, which implies
\begin{equation}
q_{em,t}(m)=\E[q_t(m,H_t)\,r_t(m\mid H_t)\mid D_t=1]/f_t(m).
\label{v4:eq:em-mixing}
\end{equation}
\end{proofof}

Part~(a) imposes no assumptions on untreated trends or on the moderator. The function $r_t$ always exists for a discrete moderator; for a continuous moderator, it fails to exist if $H_t$ determines $M_t$.

\begin{proofof}{Proposition~\ref{prop:cm-id-main}(b)}
By iterated expectations,
\[
q_{cm,t}(m)=\E[R_t(m)\mid D_t=1]=\int\E[R_t(m)\mid D_t=1,H_t=h]\,dF_t(h\mid D_t=1).
\]
Under Assumption~\ref{ass:cm-exch-main}, the inner expectation is unchanged when we also condition on $M_t=m$. On that event, $R_t(m)=R_t(M_t)$, so the inner expectation equals $q_t(m,h)$ in Equation~\eqref{eq:q-surface-main}. Assumption~\ref{ass:cm-pos-main} ensures that $q_t(m,h)$ is defined for almost every $h$ in the integral, yielding Equation~\eqref{eq:cm-gformula-main}.
\end{proofof}

Write
\begin{equation}
\psi_t(m)=\int q_t(m,h)\,dF_t(h\mid D_t=1)
\label{eq:cm-observed-standardized}
\end{equation}
for the right-hand side of Equation~\eqref{eq:cm-gformula-main}. This functional of the response surface is well-defined under Assumption~\ref{ass:cm-pos-main} and equals $q_{cm,t}(m)$ under Assumption~\ref{ass:cm-exch-main}. Equation~\eqref{eq:cm-observed-standardized} therefore identifies CM once $q_t(m,h)$ is identified, which depends on assumptions about untreated trends.

\begin{prop}[CM levels and contrasts from the two-way model]
\label{v4:prop:cm-contrasts}\label{v4:lem:surface}
Let the moderator be fixed, and let consistency and Assumption~\ref{ass:em-overlap-main} hold for a
specification of $\tilde Z_{it}$ with or without $H$-by-period terms, whether or not the comparison trend is
adjusted for $H$. With $\alpha_i$, $\zeta^*$ and $\epsilon_{it}$ as in Equation~\eqref{eq:si-model-error}, let
$\DID^H_t(m,h)=\E[Y_t-\alpha-\tilde Z_t'\zeta^*\mid D_t=1,M=m,H_t=h]$ and
$b^H_t(m,h)=\E[\epsilon_t\mid D_t=1,M=m,H_t=h]$. Then $\DID^H_t(m,h)=q_t(m,h)+b^H_t(m,h)$ wherever
the conditioning event has positive probability or density. If
Assumptions~\ref{ass:cm-exch-main} and \ref{ass:cm-pos-main} hold at $m$ and $m'$, then
$\int\DID^H_t(m,h)\,dF_t(h\mid D_t=1)=q_{cm,t}(m)+\int b^H_t(m,h)\,dF_t(h\mid D_t=1)$ and
\begin{align}
&\int\bigl\{\DID^H_t(m,h)-\DID^H_t(m',h)\bigr\}\,dF_t(h\mid D_t=1)
\nonumber\\
&\qquad=\tau_{cm,t}(m,m')+\int\bigl\{b^H_t(m,h)-b^H_t(m',h)\bigr\}\,dF_t(h\mid D_t=1).
\label{v4:eq:cm-contrast-id}
\end{align}
The integral of $\DID^H_t(m,h)$ equals the CM level if and only if the integrated bias is zero. Parallel trends given the pre-moderator history, $b^H_t(m,h)=0$ for almost every $h$, is sufficient for this condition. Likewise, the integral in Equation~\eqref{v4:eq:cm-contrast-id} equals the CM contrast if and only if the integrated difference in biases is zero. Parallel bias given the pre-moderator history, $b^H_t(m,h)=b^H_t(m',h)$ for almost every $h$, is sufficient for this contrast, though it identifies neither CM level.
\end{prop}

\begin{proof}
On $\{D_t=1,M=m\}$, consistency gives $Y_t-\alpha-\tilde Z_t'\zeta^*=R_t(m)+\epsilon_t$, as in the
proof of Proposition~\ref{v4:prop:contrast-main}, with $R_t(m)=R_t(M_t)$. Taking the conditional
expectation given $H_t=h$ yields the first identity via Equation~\eqref{eq:q-surface-main}. By
Assumption~\ref{ass:cm-pos-main}, $dF_t(h\mid D_t=1,M_t=m)=r_t(m\mid h)\,dF_t(h\mid D_t=1)/f_t(m)$ with
$r_t(m\mid h)\ge c>0$. Consequently, any statement that holds for almost every $h$ under $F_t(h\mid D_t=1,M_t=m)$ also holds for almost every $h$ under $F_t(h\mid D_t=1)$, ensuring that the integrals are well-defined. Integrating the identity with respect to $F_t(h\mid D_t=1)$, applying Proposition~\ref{prop:cm-id-main}(b) to the integral of $q_t(m,h)$, and subtracting the corresponding expression at $m'$ yields Equation~\eqref{v4:eq:cm-contrast-id}.
\end{proof}

Because $b^H_t(m,h)$ is defined on the errors of model~\eqref{v4:eq:first-stage-main}, its meaning depends on whether the model's period effects vary with $H_t$ (Section~\ref{sec:si-est-detail}). Moreover, Assumption~\ref{v4:ass:pb-main} does not imply parallel bias given the pre-moderator history: $\bar b(m)$ averages $b^H_t(m,h)$ over the distribution of periods and of $H_t$ within group $m$, and both distributions can differ across moderator groups.

The same results apply to the cohort-period DID of Section~\ref{sec:si-id-matched} when $H_t$, the pre-moderator history, is a function of the covariates $\vect X_i$ in the treatment history $L_t$. In that case, $\DID^H_t(m,h)$ and $b^H_t(m,h)$ are the conditional means of $\DID_t(m,L_t)$ and $b_t(m,L_t)$ given $\{D_t=1,M=m,H_t=h\}$, and the proof follows by taking the conditional mean of Equation~\eqref{v4:eq:history-identity}.

\begin{cor}[EM and CM]\label{v4:cor:em-vs-cm}
Under Assumptions~\ref{ass:cm-exch-main} and \ref{ass:cm-pos-main}, for every $m\in\Mset_0$,
\begin{equation}
q_{em,t}(m)-q_{cm,t}(m)
=\Cov\!\left(q_t(m,H_t),\,r_t(m\mid H_t)\mid D_t=1\right)/f_t(m).
\label{v4:eq:em-minus-cm}
\end{equation}
The two coincide at $m$ if and only if this covariance is zero. A zero covariance obtains if either
$r_t(m\mid h)$ or $q_t(m,h)$ does not vary with $h$, though neither condition is necessary.
\end{cor}

\begin{proof}
Equation~\eqref{v4:eq:em-mixing} gives $q_{em,t}(m)$. By Proposition~\ref{prop:cm-id-main} and $\E[r_t(m\mid H_t)\mid D_t=1]=f_t(m)$,
$q_{cm,t}(m)=\E[q_t(m,H_t)\mid D_t=1]\,\E[r_t(m\mid H_t)\mid D_t=1]/f_t(m)$. Subtracting the second expression from the first yields Equation~\eqref{v4:eq:em-minus-cm}.
\end{proof}

\begin{rem}[What exchangeability among treated units asks for]\label{v4:rem:exch-selection}
Assumption~\ref{ass:cm-exch-main} conditions on $D_t=1$. Because of this conditioning, if the moderator affects treatment assignment and treatment assignment depends on unobserved determinants of the response, treated units with different moderator values can differ in those determinants even when the moderator is as good as random given $H_t$. Two sets of conditions are each sufficient for Assumption~\ref{ass:cm-exch-main} at $m$, and both include $R_t(m)\perp M_t\mid H_t$. The first adds that treatment is independent of the response given the moderator and the pre-moderator history, $D_t\perp R_t(m)\mid(M_t,H_t)$. The second adds that treatment is independent of the moderator given the response and the pre-moderator history, $D_t\perp M_t\mid(R_t(m),H_t)$. Under either set, provided $\Prb(D_t=1\mid M_t,H_t)>0$, Bayes' rule implies that the conditional distribution of $R_t(m)$ given $\{D_t=1,M_t=u,H_t=h\}$ does not depend on $u$, which yields Equation~\eqref{eq:cm-exch-main}. Both sets apply when treatment effects do not depend on time since treatment. If effects build, $R_t(m)$ is not defined for units untreated at $t$; it then suffices that the joint distribution of time since treatment and the responses does not depend on $M_t$ given $\{D_t=1,H_t\}$. Formally, Assumption~\ref{ass:cm-exch-main} is a mean-independence version of conditional ignorability among treated units, $R_t(m)\perp M_t\mid D_t=1,H_t$. Conditional ignorability implies Assumption~\ref{ass:cm-exch-main} but is stronger than needed for average effects.
\end{rem}

\subsection{Interaction regression}\label{sec:si-twfe}

This section proves Proposition~\ref{v4:prop:interaction-main}. It also states and proves the propositions on covariates, a continuous moderator, and many periods summarized in the main text, along with the conditions behind Table~\ref{tab:twfe}.

All results below are stated in terms of population least squares, and they differ in when they carry over exactly to a sample. The residualization and accounting identities rely only on the least-squares normal equations and consistency: Proposition~\ref{v4:prop:interaction-main}, Proposition~\ref{prop:si-twfe-covariates}(a)--(b), the weighted-sum representations in Proposition~\ref{prop:twfe-many}, and the decomposition in Proposition~\ref{prop:twfe-cm-many}(a). Each identity therefore remains exact in a sample, with sample means replacing expectations, whenever every regression fit it involves is identified, every required cell mean exists, and every normalizing denominator is nonzero. By contrast, other results also invoke restrictions on population conditional means or distributions, such as exchangeability, parallel bias given $H$, independence of the moderator from the history or treatment paths, or equal treatment-path distributions across groups. Those statements are guaranteed to be exact in a sample if the empirical counterpart of each restriction is exact there. Otherwise, sample equality need not follow, and the statement applies to population coefficients.
\subsubsection{Two periods, with and without covariates}\label{sec:si-twfe-two}\label{sec:si-twfe-cov}

We begin with the two-period case, initially without covariates. Consider a balanced two-period panel with a fixed binary admissible moderator, where no unit is treated in period~1, $D_i$ denotes treatment in period~2, and each cell $\{D=d,M=m\}$ has positive probability. Write $\mu_{dm}=\E[\Delta Y\mid D=d,M=m]$ for the mean outcome change in each cell, so that $\chi_m=\mu_{0m}$ and $\bar\chi=\E[\Delta Y\mid D=0]=\varpi_0\chi_0+\varpi_1\chi_1$. By consistency, $\Delta Y=R_2(m)+\Delta Y(0,m)$ on $\{D=1,M=m\}$, which gives
\begin{equation}
\mu_{1m}=\ATT(m)+\theta_m=\ATT(m)+b(m)+\chi_m .
\label{eq:si-twfe-mu}
\end{equation}

\begin{proofof}{Proposition~\ref{v4:prop:interaction-main}}
With two periods, least squares with unit effects is equivalent to least squares on first differences: within each unit, the demeaned observations are $\pm\Delta/2$, so the two objective functions are proportional. Because $D_{i1}=0$ and $M_i$ is fixed, the differenced regressors are $1$ (from the change in $\lambda_t$), $D_i$, and $D_iM_i$ under common period fixed effects, plus $M_i$ (from the change in $\lambda_t(M_i)$) under moderator-specific period fixed effects. (a) The regressors $1$, $D$, and $DM$ are a nonsingular linear transformation of the indicators for $\{D=0\}$, $\{D=1,M=0\}$, and $\{D=1,M=1\}$. The fitted change therefore equals the mean of $\Delta Y$ on each set: the intercept is $\bar\chi$, the intercept plus $\beta_D$ is $\mu_{10}$, and the intercept plus $\beta_D+\tau$ is $\mu_{11}$. Substituting Equation~\eqref{eq:si-twfe-mu} and $\chi_m-\bar\chi=\varpi_{1-m}(\chi_m-\chi_{1-m})$ yields the stated expressions. The comparison units enter only through the intercept. (b) The four regressors span the four cell indicators, so the intercept is $\chi_0$, the coefficient on $M$ is $\chi_1-\chi_0$, $\beta_D=\mu_{10}-\chi_0=\DID(0)$, and $\beta_D+\tau=\mu_{11}-\chi_1=\DID(1)$. By Proposition~\ref{v4:prop:identity-main}, $\tau=\DDD$. When fitted separately in group $m$, the differenced regression of $\Delta Y$ on $(1,D)$ has slope $\DID(m)$. Because the objective function with moderator-specific period fixed effects is the sum of the two group-specific objectives with disjoint parameters, the pooled and separate parameterizations yield the same fitted values. Subtracting (b) from (a) gives the final statement.
\end{proofof}

With unit effects, a three-way interaction specification including $\mathrm{Post}_t\times\mathrm{Treated}_i\times\mathrm{Group}_i$ and all lower-order interactions is equivalent to Equation~\eqref{eq:linear-interaction} with moderator-specific period fixed effects. In the two-period case, its three-way interaction coefficient therefore equals the DDD by part (b) of Proposition~\ref{v4:prop:interaction-main}.

To characterize when the two-period interaction coefficient identifies the causal moderation contrast, we first express the difference between the EM and CM contrasts.

\begin{lem}[When the EM and CM contrasts coincide]\label{lem:twfe-emcm}
Let the moderator be binary, and let Assumptions~\ref{ass:cm-exch-main} and~\ref{ass:cm-pos-main} hold at period $t$ for $\Mset_0=\{0,1\}$. With $r(h)=r_t(1\mid h)$ and $f(1)=f_t(1)=1-f(0)$,
\[
\tau_{em,t}(1,0)-\tau_{cm,t}(1,0)=\frac{\Cov(q_t(1,H_t),r(H_t)\mid D_t=1)}{f(1)}+\frac{\Cov(q_t(0,H_t),r(H_t)\mid D_t=1)}{f(0)}.
\]
It is zero if $r(h)$ does not vary with $h$, or if neither $q_t(1,h)$ nor $q_t(0,h)$ does; neither condition is necessary.
\end{lem}

\begin{proof}
By Corollary~\ref{v4:cor:em-vs-cm}, $q_{em,t}(m)-q_{cm,t}(m)=\Cov(q_t(m,H_t),r_t(m\mid H_t)\mid D_t=1)/f_t(m)$. Because $r_t(0\mid h)=1-r(h)$, the covariance at $m=0$ equals $-\Cov(q_t(0,H_t),r(H_t)\mid D_t=1)$. Subtracting the expression for $m=0$ from that for $m=1$ yields the result.
\end{proof}

The two sufficient conditions in Lemma~\ref{lem:twfe-emcm} differ in whether they can be checked in the data. Researchers can assess whether $r(h)$ varies with $h$ among treated units by estimating $\Prb(M=1\mid D=1,H)$ with a specification flexible enough to detect nonlinear dependence. By contrast, whether $q_t(m,h)$ varies with $h$ can be checked only under conditional parallel trends given $H$, because parallel bias given $H$ identifies only the difference $q_t(1,h)-q_t(0,h)$.

To formalize the identification conditions in Table~\ref{tab:twfe} for the two-period case, let $A=\tau_{em}-\tau_{cm}$, $B=b(1)-b(0)$, and $C=\chi_1-\chi_0$, where $\tau_{em}=\ATT(1)-\ATT(0)$ and $\tau_{cm}=\E[R_2(1)-R_2(0)\mid D=1]$.

\begin{cor}[The conditions in Table~\ref{tab:twfe}, two periods]\label{cor:twfe-two}
In the two-period case:
\begin{enumerate}[label=(\alph*),leftmargin=2em,itemsep=0pt,topsep=2pt]
\item \emph{EM levels.} With moderator-specific period fixed effects, $\beta_D=\ATT(0)$ if and only if $b(0)=0$, and $\beta_D+\tau=\ATT(1)$ if and only if $b(1)=0$. With common ones, $\beta_D=\ATT(0)$ if and only if $\theta_0=\bar\chi$; given $b(0)=0$, if and only if $\chi_1=\chi_0$. The same holds for $\beta_D+\tau$ and group~1.
\item \emph{EM contrast.} With moderator-specific period fixed effects, $\tau=\tau_{em}$ if and only if $B=0$. With common ones, if and only if $\theta_1=\theta_0$, that is $B+C=0$; given parallel bias, if and only if $\chi_1=\chi_0$.
\item \emph{Negative control.} Under exclusion, $\ATT(0)=0$, and parallel bias, the coefficient with moderator-specific period fixed effects is $\ATT(1)$, its $\beta_D$ is $b(0)$, and the coefficient with common ones is $\ATT(1)+C$.
\item \emph{Causal moderation.} The coefficient minus $\tau_{cm}$ is $A+B$ with moderator-specific and $A+B+C$ with common period fixed effects. Under exchangeability, overlap and parallel bias given $H$, with $b^H(m,h)=\E[\Delta Y(0,m)\mid D=1,M=m,H=h]-\chi_m$, $A+B=0$ if $M$ is independent of $H$ among treated units, and also if $B=0$ and neither $q(1,h)$ nor $q(0,h)$ varies with $h$.
\end{enumerate}
\end{cor}

\begin{proof}
(a)--(c) Each part follows by rearranging Proposition~\ref{v4:prop:interaction-main} and using $b(m)=\theta_m-\chi_m$, $\chi_0-\bar\chi=\varpi_1(\chi_0-\chi_1)$, $\chi_1-\bar\chi=\varpi_0(\chi_1-\chi_0)$, and $\varpi_0,\varpi_1>0$. (d) The first statement follows from Proposition~\ref{v4:prop:interaction-main} after adding and subtracting $\tau_{em}$. Under parallel bias given $H$, $b^H(1,h)=b^H(0,h)=k(h)$, so $b(m)=\E[k(H)\mid D=1,M=m]$ by the law of iterated expectations. If $M$ is independent of $H$ among treated units, the conditional distributions of $H$ coincide across the two moderator groups, which gives $B=0$, and Lemma~\ref{lem:twfe-emcm} gives $A=0$. If neither $q(1,h)$ nor $q(0,h)$ varies with $h$, then $A=0$ by the same lemma.
\end{proof}

Parallel bias given $H$ does not imply unconditional parallel bias ($B=0$). To see why, consider a binary covariate $H$ with mean $3/4$ among treated units with $M=1$ and mean $1/4$ among treated units with $M=0$. Suppose treatment has no effect, outcomes do not change among comparison units, and the untreated outcome change among treated units equals $H$. In this example, exchangeability, overlap, and parallel bias given $H$ are all satisfied and $\tau_{cm}=\tau_{em}=0$, yet both interaction coefficients equal $1/2$. Moreover, the conditions in part (d) of Corollary~\ref{cor:twfe-two} are sufficient rather than necessary, because the three terms can cancel.

A natural response to covariate imbalance across moderator groups is to enter covariates linearly into the TWFE regression. Proposition~\ref{prop:twfe-covariates} characterizes the resulting interaction coefficient and its difference from the CM contrast.

\begin{prop}[Covariates entered linearly]\label{prop:twfe-covariates}\label{prop:si-twfe-covariates}
\begin{enumerate}[label=(\alph*),leftmargin=2em,itemsep=0pt,topsep=2pt]
\item In any TWFE regression in which the interaction coefficient is unique with and without covariates $W_{it}$, $\tau_W=\tau-\Pi_W'\gamma_W$, with $\gamma_W$ the covariates' coefficient in the long regression and $\Pi_W$ the interaction coefficient in the regression of $W_{it}$ on the short design. A covariate fixed over time lies in the span of the unit effects and leaves $\tau$ unchanged.
\item In the two-period case let $W_{it}=H_i\ind\{t=2\}$. Let the cells $c$ be the four cells of $(D,M)$ with moderator-specific and the three sets $\{D=0\}$, $\{D=1,M=0\}$, $\{D=1,M=1\}$ with common period fixed effects; $p_c$ their probabilities, $h_c=\E[H\mid c]$ and $\Sigma_c=\Var{H\mid c}$. If $Q_H=\sum_cp_c\Sigma_c$ is positive definite, then $\tau_W=\tau-\Delta_H'\gamma$ with $\gamma=Q_H^{-1}\sum_cp_c\Cov(H,\Delta Y\mid c)$, where $\Delta_H=h_{11}-h_{01}-h_{10}+h_{00}$ with moderator-specific and $\Delta_H=h_{11}-h_{10}$ with common period fixed effects.
\item In the two-period case, under exchangeability, overlap and parallel bias given $H$ as in Corollary~\ref{cor:twfe-two}(d), with $a_{dm}(h)=\E[\Delta Y\mid D=d,M=m,H=h]$,
\begin{equation}
\tau_{cm}=\E\bigl[a_{11}(H)-a_{10}(H)\mid D=1\bigr]-(\chi_1-\chi_0).
\label{eq:si-twfe-cm-gform}
\end{equation}
If, in addition, $Q_H$ is positive definite and $a_{dm}(h)=c_{dm}+h'\gamma_{dm}$ in each cell, then with moderator-specific period fixed effects
\begin{equation}
\tau_W-\tau_{cm}=\bigl\{h_{11}'\gamma_{11}-h_{10}'\gamma_{10}-\E[H\mid D=1]'(\gamma_{11}-\gamma_{10})\bigr\}-\Delta_H'\gamma,
\qquad \gamma=Q_H^{-1}\textstyle\sum_cp_c\Sigma_c\gamma_c,
\label{eq:si-twfe-cov-gap}
\end{equation}
and $\tau-\tau_{cm}$ is the brace alone. With a common slope $\gamma_c=\gamma$, Equation~\eqref{eq:si-twfe-cov-gap} equals $(h_{01}-h_{00})'\gamma$.
\end{enumerate}
\end{prop}

\begin{proof}
(a) The residual from the long regression is orthogonal to the short design. Projecting the long fitted equation onto the short design gives $\tau=\tau_W+\Pi_W'\gamma_W$. A covariate fixed over time is a linear combination of the unit indicators, so it leaves $\tau$ unchanged. (b) As in the proof of Proposition~\ref{v4:prop:interaction-main}, estimation reduces to least squares on first differences, and the short design spans the cell indicators. By the Frisch--Waugh--Lovell theorem, residualizing $H$ and $\Delta Y$ on these indicators subtracts cell means, so $\gamma$ is the pooled within-cell slope and is unique if and only if $Q_H$ is positive definite. In cell $c$, the fitted value of the long regression evaluated at $H=h_c$ is $\mu_c$, so the cell intercept is $\mu_c-h_c'\gamma$. Thus, $\tau_W$ applies the same contrast to these cell intercepts that $\tau$ applies to the cell means $\mu_c$. (c) By consistency, $a_{1m}(h)=q(m,h)+\E[\Delta Y(0,m)\mid D=1,M=m,H=h]=q(m,h)+b^H(m,h)+\chi_m$. Under parallel bias given $H$, $a_{11}(h)-a_{10}(h)-(\chi_1-\chi_0)=q(1,h)-q(0,h)$. Under exchangeability and overlap, Proposition~\ref{prop:cm-id-main}(b) applied at $m=1$ and $m=0$ then yields $\tau_{cm}=\E[q(1,H)-q(0,H)\mid D=1]$. Under linear cell means, $\mu_c=c_c+h_c'\gamma_c$, $\Cov(H,\Delta Y\mid c)=\Sigma_c\gamma_c$, and $\chi_m=c_{0m}+h_{0m}'\gamma_{0m}$. Substituting these expressions into $\tau_W=\sum_cs_c(\mu_c-h_c'\gamma)$ (with signs $s_{11}=s_{00}=1$ and $s_{10}=s_{01}=-1$) and into Equation~\eqref{eq:si-twfe-cm-gform} cancels the cell intercepts and yields Equation~\eqref{eq:si-twfe-cov-gap}. With a common slope, the term in braces reduces to $(h_{11}-h_{10})'\gamma$.
\end{proof}

Entering $H$ linearly therefore does not in general identify the CM contrast, even when all four cells share a common slope on $H$. If $H$ has the same mean across moderator groups among both treated and comparison units, the right-hand side of Equation~\eqref{eq:si-twfe-cov-gap} is zero. In that case, however, the term in braces is also zero, so the regression without $H$ already has no CM gap.

These results depend on how parallel bias given $H$ is benchmarked. Proposition~\ref{prop:twfe-covariates}, Corollary~\ref{cor:twfe-two}(d), and condition~(*) of Table~\ref{tab:twfe} define parallel bias given $H$ relative to the unadjusted comparison trend $\chi_m$, matching the two-way model without covariates. If the untreated-outcome model instead allows period effects to vary with $H$---measuring the comparison trend at $h$ from comparison units with that $H$---then parallel bias given $H$ becomes a different condition. Under that alternative benchmark, linear cell means and a common slope across all four cells make $\tau_W$ equal to the CM contrast. By contrast, independence of $M$ and $H$ among treated units no longer suffices for $\tau$ to equal the CM contrast, because comparison units in the two moderator groups can still differ in $H$.
\subsubsection{Continuous moderator}\label{sec:si-twfe-cont}

In the two-period setting with a continuous fixed moderator, the two-way model in Equation~\eqref{v4:eq:first-stage-main} with linear moderator-specific period fixed effects fits a linear comparison trend across moderator values. Assume $\Var{M\mid D=d}>0$ for $d=0,1$, and define $\ATT(m)=\E[R_2(m)\mid D=1,M=m]$ and $\chi(m)=\E[\Delta Y\mid D=0,M=m]$. For any function $g$, let $S_d[g]$ and $L_d[g]$ denote the slope and the linear projection of $g(M)$ on $(1,M)$ among units with $D=d$. With moderator-specific period fixed effects that are linear in $M$, the two-way model takes the comparison trend at $m$ to be $L_0[\chi](m)$. Its trend bias among treated units with $M=m$ is therefore
\[
\bar b(m)=\E[\Delta Y(0,m)\mid D=1,M=m]-L_0[\chi](m).
\]
This quantity differs from the bias relative to comparison units at the same moderator value, $\E[\Delta Y(0,m)\mid D=1,M=m]-\chi(m)$, by $\chi(m)-L_0[\chi](m)$. That difference is zero when $\chi$ is linear.

\begin{prop}[A continuous moderator]\label{prop:twfe-continuous}
Consider the two-period setting with a continuous fixed moderator that has positive variance among both treated and comparison units. Let the moderator-specific period fixed effects be linear in $M$, and let $S_d[g]$ denote the slope of the linear projection of $g(M)$ on $M$ among units with $D=d$. Let $\mathrm{ATT}(m)$ be the treatment effect at moderator value $m$, $\chi(m)$ the mean trend among comparison units at $m$, and $\bar b(m)$ the trend bias of the two-way model in Equation~\eqref{v4:eq:first-stage-main} among treated units with $M=m$: the mean untreated trend among those units minus the comparison trend fitted by the model at $m$. Then $\tau=S_1[\mathrm{ATT}]+S_1[\bar b]$. With common period fixed effects, $\tau=S_1[\mathrm{ATT}]+S_1[\bar b]+S_0[\chi]$. Moreover, $S_1[\mathrm{ATT}]$ is a weighted average of the derivative of $\mathrm{ATT}(m)$ with nonnegative weights that integrate to one, provided that $\mathrm{ATT}$ is absolutely continuous on an interval containing the support of $M$ among treated units and satisfies the integrability condition stated in the proof.
\end{prop}

\begin{proofof}{Proposition~\ref{prop:twfe-continuous}}
With moderator-specific period fixed effects linear in $M$, the differenced regression regresses $\Delta Y$ on $(1,M,D,DM)$. Because this specification is fully interacted in $D$, least squares separates into the linear projections of $\Delta Y$ on $(1,M)$ among units with $D=1$ and among units with $D=0$. Let $a_d(m)=\E[\Delta Y\mid D=d,M=m]$. Then $\tau=S_1[a_1]-S_0[a_0]$ and $\beta_D+\tau m=L_1[a_1](m)-L_0[a_0](m)$. By consistency, $a_1(m)=\ATT(m)+\bar b(m)+L_0[\chi](m)$ and $a_0=\chi$. Because $L_0[\chi]$ is linear with slope $S_0[\chi]$, we have $S_1[L_0[\chi]]=S_0[\chi]$ and $L_1[L_0[\chi]]=L_0[\chi]$. Since $S_d$ and $L_d$ are linear in $g$, it follows that $\tau=S_1[\ATT]+S_1[\bar b]$ and $\beta_D+\tau m=L_1[\ATT](m)+L_1[\bar b](m)$.

With common period fixed effects, the differenced regression regresses $\Delta Y$ on $(1,D,DM)$. Comparison units determine only the intercept, $\E[\Delta Y\mid D=0]$, while the intercept and slope for treated units equal their linear projection on $(1,M)$. Thus $\tau=S_1[a_1]=S_1[\ATT]+S_1[\bar b]+S_0[\chi]$.

To derive the weighted-average representation \citep{yitzhaki1996}, let $X$ follow the distribution of $M$ among treated units, with mean $\mu$. Suppose $\ATT$ is absolutely continuous on an interval containing the support of $X$ and satisfies $\int|\ATT'(u)|\,\E[|X-\mu|\,|\ind\{X>u\}-\ind\{a>u\}|]\,du<\infty$ for some $a$ in that interval. For this $a$, $\ATT(X)-\ATT(a)=\int\ATT'(u)[\ind\{X>u\}-\ind\{a>u\}]\,du$. Multiplying by $X-\mu$, taking expectations, and exchanging the order of integration gives $\Cov(\ATT(X),X)=\int\ATT'(u)\,\E[(X-\mu)\ind\{X>u\}]\,du$, where the term involving $a$ drops out because $\E[X-\mu]=0$. The weighting kernel equals $\Prb(X>u)\Prb(X\le u)\{\E(X\mid X>u)-\E(X\mid X\le u)\}\ge0$. Applying the same integral to $\ATT(x)=x$---which satisfies the integrability condition because $\E[|X-\mu||X-a|]<\infty$ whenever $X$ has finite variance---shows that the integral equals $\Var{X}$. Therefore, $S_1[\ATT]=\int\ATT'(u)w_1(u)\,du$ with $w_1(u)=\E[(X-\mu)\ind\{X>u\}]/\Var{X}\ge0$ and $\int w_1=1$.
\end{proofof}

The weighted-average representation in Proposition~\ref{prop:twfe-continuous} requires the absolute continuity and integrability conditions stated in the proof and can fail without them. For example, if $M$ is uniform on $[-1,1]$ among treated units and $\ATT(m)=\ind\{m>0\}$, then $S_1[\ATT]=3/4$ even though the derivative of $\ATT$ is zero almost everywhere.

Under a constant trend bias, $\bar b(m)=\bar b^\circ$, the interaction coefficient with moderator-specific period fixed effects equals $S_1[\ATT]$ regardless of the comparison trend, and $\beta_D+\tau m=L_1[\ATT](m)+\bar b^\circ$. In this case, $\tau$ equals the slope of $\ATT$, and $\tau(m-m')$ equals the EM contrast for every pair of values in the support of $M$ among treated units, if and only if $\ATT$ is affine on that support. A linear projection coincides with the function across its support only when the function is affine. With common period fixed effects, recovering $S_1[\ATT]$ also requires $S_0[\chi]=0$, a condition that can be checked using comparison units alone. If constant bias is instead stated relative to comparison units at the same moderator value, recovering the slope requires the extra condition $S_1[\chi]=S_0[\chi]$, and recovering the levels requires $L_1[\chi]-L_0[\chi]=-c$, where $c$ is that constant bias. Unlike $S_0[\chi]=0$, these conditions can be checked only where comparison units cover the support of $M$ among treated units.
\subsubsection{Many periods}\label{sec:si-twfe-many}

We extend the many-period TWFE decomposition to a balanced panel with $T$ fixed periods and independent and identically distributed units. We omit covariates, fix a binary moderator, allow arbitrary treatment paths, and assume consistency, no carryover, and Assumption~\ref{ass:em-overlap-main}. Let $\lambda_t(m)$, $\alpha_i$, and $\epsilon_{it}$ be the population least-squares values and error of the two-way model in Equation~\eqref{v4:eq:first-stage-main} without covariates, so that $Y_{it}(0)=\alpha_i+\lambda_t(M_i)+\epsilon_{it}$ at every observation. The normal equations of that fit give, for every unit $i$ with untreated periods $\Cset_i$ and every period $t$,
\begin{equation}
\textstyle\sum_{r\in\Cset_i}\epsilon_{ir}=0,
\qquad
\E\bigl[(1-D_t)\epsilon_t\mid M=m\bigr]=0.
\label{eq:si-twfe-normal}
\end{equation}

Within moderator group $m$, let $\ddot D_{it}=D_{it}-\bar D_i-e_t(m)+\bar e(m)$, where $\bar D_i$ is unit $i$'s mean treatment, $e_t(m)=\E[D_t\mid M=m]$, and $\bar e(m)=T^{-1}\sum_te_t(m)$. Define $\Upsilon_m=\E[\sum_tD_t\ddot D_t\mid M=m]$, which we assume is positive in both groups so that treatment varies beyond what unit and period effects explain (the additional condition in Proposition~\ref{prop:twfe-many}). The weight on a treated observation is $w_{it}=\ddot D_{it}/\Upsilon_m$, which depends only on the period $t$ and the unit's treatment path. We write $\widehat{\ddot D}$ and $\widehat\epsilon$ for their sample counterparts.

\begin{prop}[Many periods]\label{prop:twfe-many}
Consider a balanced panel with a fixed number of periods, independent and identically distributed units, no covariates, a fixed binary moderator, and arbitrary treatment paths. Let Assumption~\ref{ass:em-overlap-main} hold, and in each moderator group let treatment vary beyond what unit and period effects explain.
\begin{enumerate}[label=(\alph*),leftmargin=2em,itemsep=2pt,topsep=2pt]
\item With moderator-specific period fixed effects, $\tau=\beta(1)-\beta(0)$, where $\beta(m)$ is the coefficient on $D_{it}$ in the TWFE regression fitted to group $m$ alone. In the limit, $\beta(m)$ is a weighted average of $R_{it}+\epsilon_{it}$ over treated observations in group $m$, with weights proportional to the treatment indicator after removing unit and period means within the group. The weights sum to one, may be negative, and depend only on the period and the treatment path. The mean imputed gap of group $m$ averages the same terms with the estimand's weights.
\item With common period fixed effects, $\tau$ equals a weighted sum of $R_{it}+\epsilon_{it}$ over treated observations plus an additional term that is zero when the untreated period effects are parallel across the two groups. The weights depend only on the period, the treatment path, and the group, and they sum to one in group~1 and to minus one in group~0.
\end{enumerate}
\end{prop}

\emph{Block adoption.} Suppose all treated units in a moderator group are treated in the same periods. Let $p_m$ be the share of treated units in group~$m$, and let $T_m$ be the number of treated periods. Then $\ddot D_{it}=(1-p_m)(1-T_m/T)$ at every treated observation in the group. The within-group weights are therefore equal. With moderator-specific period fixed effects, $\beta(m)$ equals the group's mean imputed gap with no further condition, as in the two-period case. With common period fixed effects, the analogous result holds when, in addition, the two groups share the same treated periods and their untreated period effects are parallel.

\begin{proofof}{Proposition~\ref{prop:twfe-many}(a)}
With moderator-specific period fixed effects, the unit effects, the period effects of each group, and the coefficients $\beta(0)=\beta_D$ and $\beta(1)=\beta_D+\tau$ involve disjoint sets of observations, so the least-squares problem separates by group and $\tau=\beta(1)-\beta(0)$. In a balanced panel, projecting onto unit and period indicators within group $m$ reduces to two-way demeaning. By the Frisch--Waugh--Lovell theorem, $\widehat\beta(m)=\sum\widehat{\ddot D}_{it}Y_{it}/\sum\widehat{\ddot D}_{it}D_{it}$ whenever the denominator is positive, and this denominator equals $\sum\widehat{\ddot D}^2_{it}$ because the residual is orthogonal to the fitted component. Write $Y_{it}=Y_{it}(0)+D_{it}R_{it}$ and decompose $Y_{it}(0)=\widehat\alpha_i+\widehat\lambda_t(m)+\widehat\epsilon_{it}$ using the sample fit of the two-way model on the untreated observations in group $m$. The unit effects drop out because $\sum_t\widehat{\ddot D}_{it}=0$ for every unit, and the period effects drop out because $\sum_i\widehat{\ddot D}_{it}=0$ for every period within the group. At an untreated observation, $\widehat{\ddot D}_{it}=-\bar D_i-\widehat e_t(m)+\widehat{\bar e}(m)$. The first term multiplies $\sum_{r\in\Cset_i}\widehat\epsilon_{ir}=0$, while the remaining terms are constant across units in period $t$ and multiply the sum of untreated residuals in period $t$, which is also zero. Hence, exactly,
\[
\widehat\beta(m)=\sum_{(i,t):\,M_i=m,\,D_{it}=1}\widehat w_{it}\bigl(R_{it}+\widehat\epsilon_{it}\bigr),
\qquad
\widehat w_{it}=\frac{\widehat{\ddot D}_{it}}{\sum_{(j,s):\,M_j=m,\,D_{js}=1}\widehat{\ddot D}_{js}},
\]
with weights that sum to one. Because $T$ is fixed, $\widehat{\ddot D}_{it}-\ddot D_{it}=o_p(1)$ uniformly, and under Assumption~\ref{ass:em-overlap-main} the fitted unit and period effects converge to their population values. The law of large numbers and Slutsky's theorem therefore give $\widehat\beta(m)\pto\E[\sum_tD_tw_t(R_t+\epsilon_t)\mid M=m]$. The same steps apply directly in the population via Equation~\eqref{eq:si-twfe-normal}, using $\E[\ddot D_t\mid M=m]=0$. Finally, the gap of the imputation estimator at a treated observation is $Y_{it}-\widehat\alpha_i-\widehat\lambda_t(m)=R_{it}+\widehat\epsilon_{it}$, so its group mean averages the same terms with equal weights across treated observations, that is, with the estimand's weights.
\end{proofof}

\begin{proofof}{Proposition~\ref{prop:twfe-many}(b)}
Let $Z_{it}=D_{it}M_i$, and let $\widehat{\tilde Z}_{it}$ denote the residual from regressing $Z_{it}$ on $D_{it}$ along with unit and common period indicators. By the Frisch--Waugh--Lovell theorem, $\widehat\tau=\sum\widehat{\tilde Z}Y/\sum\widehat{\tilde Z}Z$. Because $Z=1$ on $\{D=1,M=1\}$ and $Z=0$ elsewhere, $\sum_{D=1,M=1}\widehat{\tilde Z}=\sum\widehat{\tilde Z}Z$. Moreover, orthogonality of the residual to $D$ implies $\sum_{D=1}\widehat{\tilde Z}=0$, so the weights $\widehat\omega=\widehat{\tilde Z}/\sum\widehat{\tilde Z}Z$ sum to one over treated observations in group~1 and to minus one over treated observations in group~0. Substitute $Y=Y(0)+DR$ and the group-specific decomposition of $Y(0)$. In a balanced panel, $\widehat{\tilde Z}=\ddot Z-c\,\ddot D$, where two-way demeaning is taken over all units and $c$ is the slope of $\ddot Z$ on $\ddot D$. Consequently, $\sum_t\widehat{\tilde Z}_{it}=0$ eliminates the unit effects, $\sum_i\widehat{\tilde Z}_{it}=0$ eliminates $\widehat\lambda_t(0)$, and at untreated observations $\widehat{\tilde Z}_{it}$ reduces to a unit term plus a period term, which the two normal equations eliminate from the untreated residuals. With $\widehat{\Delta\lambda}_t=\widehat\lambda_t(1)-\widehat\lambda_t(0)$,
\[
\widehat\tau=\sum_{D_{it}=1}\widehat\omega_{it}\bigl(R_{it}+\widehat\epsilon_{it}\bigr)+\frac{\sum_{i,t}\widehat{\tilde Z}_{it}M_i\widehat{\Delta\lambda}_t}{\sum\widehat{\tilde Z}Z}.
\]
If $\widehat{\Delta\lambda}_t$ does not vary with $t$, then $M_i\widehat{\Delta\lambda}_t$ is constant within each unit and the final term vanishes. This condition is sufficient but not necessary, as the term is zero whenever $\sum_{i,t}\widehat{\tilde Z}_{it}M_i\widehat{\Delta\lambda}_t=0$. The probability limit follows by the same argument as in part~(a). Under Assumption~\ref{ass:em-overlap-main}, each group has untreated observations in every period, so $\Delta\lambda_t$ is identified and whether it varies with $t$ can be checked.
\end{proofof}

With common period fixed effects, the interaction coefficient differs from the moderator-specific specification in two ways: the weights of part~(b) can differ from those of part~(a), and the coefficient adds the final term of part~(b) rather than being a weighted sum of $R_{it}+\epsilon_{it}$ alone. Suppose first that the two groups have the same distribution of treatment paths, so that $M$ is independent of $\vect D$, and let $p=\Prb(M=1)$. The population residual is then $\tilde Z_{it}=(M_i-p)(D_{it}-\bar D_i)$. Indeed, it sums to zero over $t$ for each unit; by independence, $\E[(M-p)(D_t-\bar D)]=\E[M-p]\,\E[D_t-\bar D]=0$ for every $t$ and $\E[(M-p)\sum_tD_t(D_t-\bar D)]=0$; and $Z-\tilde Z=pD+(M_i-p)\bar D_i$ lies in the span of $D$ and the unit indicators. On treated observations, the weights are therefore proportional to $1-\bar D_i$ in group~1 and to $-(1-\bar D_i)$ in group~0, normalized to sum to one and minus one. In general, these weights differ from the within-group weights $\ddot D_{it}/\Upsilon_m$, which also depend on $t$, though the two coincide in special cases such as when every treated unit follows the same treatment path. If, in addition, the untreated period effects are parallel across groups and $\E[R_t+\epsilon_t\mid\vect D,M=1]-\E[R_t+\epsilon_t\mid\vect D,M=0]$ is constant across all treated $(t,\vect D)$, then $\tau$ converges to that constant, as in Remark~\ref{rem:twfe-many}(ii).

Without assuming identical treatment-path distributions across groups, the population residual remains the two-way demeaned $Z$ minus a multiple of the two-way demeaned $D$. Because this residual is a function of $(t,\vect D,M)$, the weights of part~(b) depend only on $(t,\vect D,M)$ and sum to one in group~1 and to minus one in group~0. Under parallel untreated period effects, if $\E[R_t+\epsilon_t\mid\vect D,M=m]$ equals a constant $c_m$ at every treated observation in group $m$, then $\tau$ converges to $c_1-c_0$, which equals the overall contrast under parallel bias.

Both results above require the final term of part~(b) to vanish. Parallel untreated period effects are sufficient for this, but equality of the weights across the two specifications is not. To see why, let $M$ be independent of the treatment paths with $\Prb(M=1)=1/2$, let the paths 0000 and 0011 be equally likely, let every response be zero, and set $Y_{it}(0,m)=m\,\ind\{t\ge3\}$. Each group's two-way model fits its untreated outcomes exactly, so $R_{it}+\epsilon_{it}=0$ at every treated observation and the two sets of weights coincide. Yet the interaction coefficient is $0$ with moderator-specific period fixed effects and $1$ with common period fixed effects, with the entire discrepancy coming from the final term of part~(b).

In the two-period special case, Proposition~\ref{prop:twfe-many}(b) reduces to Proposition~\ref{v4:prop:interaction-main}(a): the weights on treated units are $1/n_{11}$ in group~1 and $-1/n_{10}$ in group~0, the mean error among treated observations in group $m$ is $b(m)$, and the final term is $\chi_1-\chi_0$.

\begin{rem}[What Proposition~\ref{prop:twfe-many} implies for each estimand]\label{rem:twfe-many}
Let $\rho$ denote the estimand's weights, which are equal across all treated observations in a group. Parts~(ii)--(iv) concern $\tau$ with moderator-specific period fixed effects; the discussion following the proof of Proposition~\ref{prop:twfe-many} addresses common period fixed effects.

(i) \emph{EM levels.} Under parallel trends within group $m$, $\beta(m)=\tau_{em}^{CME}(m)$ if and only if $\E[\sum_tD_t(w_t-\rho_t)(R_t+\epsilon_t)\mid M=m]=0$. This holds for every pattern of effects and errors if and only if the two weightings coincide, as they do in the two-period case (when no unit is treated in period~1) and when all treated units in group $m$ share the same treated periods (in which case $\ddot D$ is constant on treated observations). For a given pattern, it suffices that $\E[R_t+\epsilon_t\mid\vect D,M=m]$ is the same at every treated observation. Because some weights can be negative \citep{dcdh2020,goodman2021}, $\beta(m)$ can have the opposite sign of every effect in the group.

(ii) \emph{EM contrast.} Under parallel bias, $\tau$ equals the overall contrast if and only if the TWFE-weighted and estimand-weighted averages of $R_t+\epsilon_t$ differ by the same amount in the two groups. When the two groups have the same distribution of treatment paths (never-treated units included), their weights are the same function of $(t,\vect D)$; otherwise, $\tau$ can be nonzero even when $\E[R_t+\epsilon_t\mid\vect D,M]$ is the same in both groups at every treated observation. When the treatment-path distributions match, it suffices that $\E[R_t+\epsilon_t\mid\vect D,M=1]-\E[R_t+\epsilon_t\mid\vect D,M=0]$ is constant across all treated $(t,\vect D)$, because both weightings then return that constant.

(iii) \emph{Negative control.} Under exclusion at every treated observation of the placebo group, $\E[R_t(0)\mid D_t=1,\vect D,M=0]=0$, the placebo group's effects drop out of $\tau$ because its weights depend only on $(t,\vect D)$. Exclusion on average over the placebo group is not enough, because the weights differ across its treated observations. The coefficient $\tau$ then equals the target group's CME if, in addition, the two groups have equal TWFE-weighted errors and either the target group's TWFE weights coincide with its estimand weights or its mean effects $\E[R_t\mid\vect D,M=1]$ are the same at every treated observation. These conditions are sufficient but not necessary. The EM levels condition in part~(i), which is stated in terms of effects plus errors, does not replace the final condition on mean effects alone. For example, take the treatment paths from part~(iv) with zero untreated errors, treated errors $(x,y,z)=(0,1,0)$ in both groups, $R_t=-\epsilon_t$ at treated observations in group~1, and $R_t=0$ in group~0. Then exclusion and parallel bias hold ($\bar b(1)=\bar b(0)=1/3$), the TWFE-weighted errors are equal across groups, and $R_t+\epsilon_t$ is constant in group~1, yet $\tau=0$ while the target group's CME is $-1/3$.

(iv) \emph{Parallel bias under the TWFE weights.} Equal estimand-weighted errors, $\bar b(1)=\bar b(0)$, neither imply nor are implied by equal TWFE-weighted errors. Consider $T=3$ with treatment paths 000, 001, and 011 each occurring with probability $1/3$ in both groups. Set every untreated error and all treated errors in group~0 to zero, and let the errors at treated observations in group~1 (path 011 in periods 2 and 3, and path 001 in period 3) be $x$, $y$, and $z$. At these observations, $\ddot D$ takes values $1/3$, $0$, and $1/3$, yielding a TWFE-weighted mean error of $(x+z)/2$ and $\bar b(1)=(x+y+z)/3$. With $(x,y,z)=(0,1,0)$, the TWFE-weighted errors are equal but parallel bias fails; with $(1,-2,1)$, parallel bias holds but the TWFE-weighted errors differ. If $\E[\epsilon_t\mid\vect D,M]=0$ at treated observations, both hold.

(v) \emph{Reversible treatment.} The proof uses only a balanced panel and no carryover, so the representation holds when treatment switches on and off \citep{dcdh2020}.
\end{rem}
\subsubsection{Causal moderation with many periods}\label{sec:si-twfe-cm-many}

With many periods, the interaction coefficient departs from the CM contrast for four reasons: the regression weights, the difference in trend biases, the gap between the EM and CM contrasts, and, under common period fixed effects, the difference between the untreated period effects of the two groups. Unlike in the two-period case of Section~\ref{sec:si-twfe-two}, where no unit is treated in period~1, the gap between the EM and CM contrasts also includes a timing component because treated observations in the two groups can occur in different periods.

We adopt the setting of Proposition~\ref{prop:twfe-many}, with an observed pre-moderator history $H_t$ as in Assumption~\ref{v4:ass:cm-main}. Write $\tau_S$ and $\tau_C$ for the limits of the interaction coefficient under moderator-specific period fixed effects and under common period fixed effects, respectively. By Proposition~\ref{prop:twfe-many},
\begin{equation}
\tau_S=\beta(1)-\beta(0),\qquad
\beta(m)=\E\Bigl[\sum_tD_tw_t(R_t+\epsilon_t)\Bigm|M=m\Bigr],\qquad
\tau_C=\E\Bigl[\sum_tD_t\omega_t(R_t+\epsilon_t)\Bigr]+\Lambda,
\label{eq:si-twfe-cm-limits}
\end{equation}
where $w_{it}=\ddot D_{it}/\Upsilon_m$ and $\omega_{it}=\tilde Z_{it}/\E[\sum_t\tilde Z_tZ_t]$, with $\tilde Z_{it}$ the population residual from projecting $Z_{it}=D_{it}M_i$ on $D_{it}$, unit indicators, and common period indicators, and $\Lambda=\E[\sum_t\tilde Z_tM\Delta\lambda_t]/\E[\sum_t\tilde Z_tZ_t]$ with $\Delta\lambda_t=\lambda_t(1)-\lambda_t(0)$, which equals zero when the untreated period effects of the two groups are parallel. Because the two-way model includes no covariates, the conditional error $b^H_t(m,h)$ of Proposition~\ref{v4:prop:cm-contrasts} is measured against period effects not adjusted for $H$, as in Corollary~\ref{cor:twfe-two}(d).

\paragraph{Notation.} Let $\Pi=\sum_t\pi_t$, and let sums over $t$ of quantities defined conditional on $D_t=1$ run over periods with $\pi_t>0$. For a variable $g_{it}$ with finite mean, $\bar\E[g]=\E[\sum_tD_tg_t]/\Pi=\sum_t\omega^{cm}_t\E[g_t\mid D_t=1]$ denotes its average over all treated observations, and $\bar\E_m[g]$ denotes the corresponding average over the treated observations of group $m$. The covariance over all treated observations is $\overline{\Cov}(g,g')=\bar\E[gg']-\bar\E[g]\,\bar\E[g']$. Let $\bar f(m)=\bar\E[\ind\{M=m\}]=\sum_t\omega^{cm}_tf_t(m)$ be the share of treated observations in group $m$, so that $\omega^{em}_t(m)=\omega^{cm}_tf_t(m)/\bar f(m)$. For group~1, write $\bar f=\bar f(1)$, $f_t=f_t(1)$, and $r_t(h)=r_t(1\mid h)$. The estimand weight on each treated observation in group $m$ (denoted $\rho$ in Remark~\ref{rem:twfe-many}) is $\rho_m=1/\E[\sum_tD_t\mid M=m]$, which gives $\bar\E_m[g]=\E[\sum_tD_t\rho_mg_t\mid M=m]$. The target estimands and the decomposition terms are
\begin{align}
\tau_{cm}&=\tau_{cm}^{CME}(1)-\tau_{cm}^{CME}(0),\qquad
\tau_{em}=\tau_{em}^{CME}(1)-\tau_{em}^{CME}(0),\nonumber\\
A&=\tau_{em}-\tau_{cm},\qquad B=\bar b(1)-\bar b(0),\nonumber\\
\mathcal W_S&=\sum_{m\in\{0,1\}}s_m\,\E\Bigl[\sum_tD_t\,(w_t-\rho_m)(R_t+\epsilon_t)\Bigm|M=m\Bigr],\nonumber\\
\mathcal W_C&=\E\Bigl[\sum_tD_t\omega_t(R_t+\epsilon_t)\Bigr]-\bigl[\DID(1)-\DID(0)\bigr],
\label{eq:si-twfe-cm-terms}
\end{align}
with $s_1=1$ and $s_0=-1$. The terms $A$ and $B$ are the many-period analogs of $A$ and $B$ in Corollary~\ref{cor:twfe-two}, and $\Lambda$ is the analog of $C$. The weighting terms $\mathcal W_S$ and $\mathcal W_C$ equal zero in the two-period case; with many periods, they measure how far the regression weights on $R_{it}+\epsilon_{it}$ depart from the estimand weights and absorb any negative weights.

For the conditional analysis, let $\DID^H_t(m,h)=q_t(m,h)+b^H_t(m,h)$ denote the conditional DID of Proposition~\ref{v4:prop:cm-contrasts}, and let $\Psi(m)=\bar\E[\DID^H_t(m,H_t)]=\sum_t\omega^{cm}_t\int\DID^H_t(m,h)\,dF_t(h\mid D_t=1)$ be its average over the periods and histories of all treated observations. Below, \emph{overlap} refers to Assumption~\ref{ass:cm-pos-main} for $m=0,1$ at every $t$ with $\pi_t>0$, \emph{exchangeability} refers to Assumption~\ref{ass:cm-exch-main} at those same periods, and \emph{parallel bias given $H$} refers to $b^H_t(1,h)=b^H_t(0,h)=k_t(h)$ for every $t$ with $\pi_t>0$ and almost every $h$ under $F_t(h\mid D_t=1)$. We refer to these three conditions together as the CM conditions.

\begin{lem}[Group averages and the GPS]\label{lem:twfe-gps-avg}
Let overlap hold, and let $g_t(h)$ be a function of the period and the history with $\bar\E|g_t(H_t)|<\infty$. For $m=0,1$,
\[
\bar\E_m[g_t(H_t)]-\bar\E[g_t(H_t)]=\frac{\overline{\Cov}\bigl(g_t(H_t),r_t(m\mid H_t)\bigr)}{\bar f(m)},
\]
and, with $\bar g_t=\E[g_t(H_t)\mid D_t=1]$,
\begin{align*}
\overline{\Cov}\bigl(g_t(H_t),r_t(m\mid H_t)\bigr)
&=\sum_t\omega^{cm}_t\Cov\bigl(g_t(H_t),r_t(m\mid H_t)\mid D_t=1\bigr)\\
&\quad+\sum_t\omega^{cm}_t\bigl(\bar g_t-\bar\E[g]\bigr)\bigl(f_t(m)-\bar f(m)\bigr).
\end{align*}
\end{lem}

\begin{proof}
By iterated expectations conditional on $\{D_t=1,H_t\}$, $\E[D_t\ind\{M=m\}g_t(H_t)]=\pi_t\,\E[r_t(m\mid H_t)g_t(H_t)\mid D_t=1]$. Summing over $t$ and dividing by $\E[\sum_tD_t\ind\{M=m\}]=\Pi\bar f(m)$ gives $\bar\E_m[g]=\bar\E[g\,r(m\mid\cdot)]/\bar f(m)$; setting $g\equiv1$ yields $\bar\E[r_t(m\mid H_t)]=\bar f(m)$. Hence $\bar\E_m[g]-\bar\E[g]=\{\bar\E[g\,r(m\mid\cdot)]-\bar\E[g]\,\bar\E[r(m\mid\cdot)]\}/\bar f(m)$, which gives the first display. The second display follows from the law of total covariance with the period as the conditioning variable (drawn with probabilities $\omega^{cm}_t$), using the conditional means $\bar g_t$ and $\E[r_t(m\mid H_t)\mid D_t=1]=f_t(m)$.
\end{proof}

Because $r_t(0\mid h)=1-r_t(h)$ and $f_t(0)=1-f_t$, both covariances in Lemma~\ref{lem:twfe-gps-avg} change sign for $m=0$ when written in terms of $r_t(h)$ and $f_t$.

\begin{prop}[Causal moderation with many periods]\label{prop:twfe-cm-many}
Let the conditions of Proposition~\ref{prop:twfe-many} and overlap hold, with outcomes of finite mean.
\begin{enumerate}[label=(\alph*),leftmargin=2em,itemsep=2pt,topsep=2pt]
\item \emph{Decomposition.} With no identifying condition,
\begin{equation}
\tau_S-\tau_{cm}=\mathcal W_S+A+B,
\qquad
\tau_C-\tau_{cm}=\mathcal W_C+A+B+\Lambda .
\label{eq:si-twfe-cm-decomp}
\end{equation}
\item \emph{The gap between the EM and CM contrasts.} Under exchangeability,
\begin{equation}
A=\frac{\mathcal C_H(1)+\mathcal C_T(1)}{\bar f}+\frac{\mathcal C_H(0)+\mathcal C_T(0)}{1-\bar f},
\label{eq:si-twfe-cm-gap}
\end{equation}
where $\mathcal C_H(m)=\sum_t\omega^{cm}_t\Cov(q_t(m,H_t),r_t(H_t)\mid D_t=1)$ is the \emph{history covariance} (the within-period covariance between the response surface and the GPS), and $\mathcal C_T(m)=\sum_t\omega^{cm}_t\{q_{cm,t}(m)-\tau_{cm}^{CME}(m)\}(f_t-\bar f)$ is the \emph{timing covariance} (the across-period covariance between the CM level at $m$ and group~1's share of treated units). With one treated period, $\mathcal C_T(m)=0$ and Equation~\eqref{eq:si-twfe-cm-gap} reduces to Lemma~\ref{lem:twfe-emcm}.
\item \emph{Combined discrepancy under the CM conditions.} Under the CM conditions,
\begin{align}
A+B&=G,\qquad
G=\frac{\overline{\Cov}\bigl(\DID^H_t(1,H_t),r_t(H_t)\bigr)}{\bar f}
+\frac{\overline{\Cov}\bigl(\DID^H_t(0,H_t),r_t(H_t)\bigr)}{1-\bar f},\nonumber\\
B&=\frac{\overline{\Cov}\bigl(k_t(H_t),r_t(H_t)\bigr)}{\bar f(1-\bar f)},
\label{eq:si-twfe-cm-G}
\end{align}
so $\tau_S-\tau_{cm}=\mathcal W_S+G$ and $\tau_C-\tau_{cm}=\mathcal W_C+G+\Lambda$, where $G$ is a functional of the observed data. Without the CM conditions, $A+B=G+\bar\E[b^H_t(1,H_t)-b^H_t(0,H_t)]+\{\bar\E[q_t(1,H_t)-q_t(0,H_t)]-\tau_{cm}\}$; the second term vanishes under parallel bias given $H$, and the third vanishes under exchangeability.
\end{enumerate}
\end{prop}

\begin{proofof}{Proposition~\ref{prop:twfe-cm-many}}
(a) Proposition~\ref{v4:prop:contrast-main} gives $\DID(m)=\tau_{em}^{CME}(m)+\bar b(m)$, so $\DID(1)-\DID(0)=\tau_{em}+B=\tau_{cm}+A+B$. By Equation~\eqref{eq:si-twfe-cm-limits} and the identity $\DID(m)=\bar\E_m[R_t+\epsilon_t]=\E[\sum_tD_t\rho_m(R_t+\epsilon_t)\mid M=m]$, it follows that $\tau_S=[\DID(1)-\DID(0)]+\mathcal W_S$ and $\tau_C=[\DID(1)-\DID(0)]+\mathcal W_C+\Lambda$.

(b) By iterated expectations conditional on $\{D_t=1,M=m,H_t\}$, $\tau_{em}^{CME}(m)=\bar\E_m[R_t]=\bar\E_m[q_t(m,H_t)]$, where overlap ensures that $q_t(m,h)$ is defined for almost every $h$ under $F_t(h\mid D_t=1)$. Under exchangeability and overlap, $\bar\E[q_t(m,H_t)]=\sum_t\omega^{cm}_tq_{cm,t}(m)=\tau_{cm}^{CME}(m)$ by Proposition~\ref{prop:cm-id-main}(b). Applying Lemma~\ref{lem:twfe-gps-avg} with $g_t(h)=q_t(m,h)$ (for which $\bar g_t=q_{cm,t}(m)$) expresses $\tau_{em}^{CME}(m)-\tau_{cm}^{CME}(m)$ as the sum of a within-period and an across-period covariance divided by $\bar f(m)$. For $m=0$, both covariances change sign when written in terms of $r_t(h)$ and $f_t$, and $\bar f(0)=1-\bar f$. Subtracting the expression for $m=0$ from that for $m=1$ yields Equation~\eqref{eq:si-twfe-cm-gap}.

(c) By iterated expectations, $\DID(m)$ is the average of $\DID^H_t(m,H_t)$ over the treated observations of group $m$, $\bar\E_m[\DID^H_t(m,H_t)]$, and likewise $\bar b(m)=\bar\E_m[b^H_t(m,H_t)]$. Applying Lemma~\ref{lem:twfe-gps-avg} with $g_t(h)=\DID^H_t(m,h)$ gives
\[
\DID(m)-\Psi(m)=\overline{\Cov}\bigl(\DID^H_t(m,H_t),r_t(m\mid H_t)\bigr)/\bar f(m),
\]
so $\DID(1)-\DID(0)=\Psi(1)-\Psi(0)+G$. Averaging Proposition~\ref{v4:prop:cm-contrasts} over periods with weights $\omega^{cm}_t$ yields $\Psi(m)=\bar\E[q_t(m,H_t)]+\bar\E[b^H_t(m,H_t)]$, so
\[
\Psi(1)-\Psi(0)=\tau_{cm}+\bigl\{\bar\E[q_t(1,H_t)-q_t(0,H_t)]-\tau_{cm}\bigr\}+\bar\E\bigl[b^H_t(1,H_t)-b^H_t(0,H_t)\bigr].
\]
Combining this identity with part~(a) gives the decomposition without the CM conditions; under the CM conditions, the two extra terms equal zero. For $B$, parallel bias given $H$ implies $\bar b(m)=\bar\E_m[k_t(H_t)]$. Applying Lemma~\ref{lem:twfe-gps-avg} with $g=k$ gives $\bar b(1)-\bar\E[k]=\overline{\Cov}(k,r)/\bar f$ and $\bar b(0)-\bar\E[k]=-\overline{\Cov}(k,r)/(1-\bar f)$, and subtracting the second identity from the first yields the expression for $B$.
\end{proofof}

\begin{rem}[When the terms in Proposition~\ref{prop:twfe-cm-many} vanish]\label{rem:twfe-cm-many}
Under the CM conditions, $\tau_S=\tau_{cm}$ if and only if $\mathcal W_S+G=0$, and $\tau_C=\tau_{cm}$ if and only if $\mathcal W_C+G+\Lambda=0$. First, $\mathcal W_S=0$ under either sufficient condition for the EM contrast in Remark~\ref{rem:twfe-many}(i)--(ii). Similarly, $\mathcal W_C=0$ if $\E[R_t+\epsilon_t\mid\vect D,M]$ is constant across the treated observations of each group, or if the two groups share the same distribution of treatment paths and $\E[R_t+\epsilon_t\mid\vect D,M=1]-\E[R_t+\epsilon_t\mid\vect D,M=0]$ is constant across all treated periods and paths (see the discussion following the proof of Proposition~\ref{prop:twfe-many}).

Second, $G=0$ if the GPS is constant over all treated observations, meaning $r_t(h)=\bar f$ for every $t$ with $\pi_t>0$ and almost every $h$. This condition has two parts, both of which can be checked in the data: among the units treated in each period, $H_t$ does not predict the moderator, and the moderator's share of treated units is constant across periods. This is condition~(*) of Table~\ref{tab:twfe} with the period added to $H$. The second branch of condition~(*) carries over in the same way: $B=0$ under parallel bias without conditioning, and $A=0$ under exchangeability if $q_t(m,h)$ varies with neither $h$ nor $t$ for $m=0,1$. Finally, $\Lambda=0$ if the untreated period effects of the two groups are parallel. Each of these conditions is sufficient rather than necessary, because nonzero terms can cancel.
\end{rem}

\paragraph{Example.} The following example isolates the timing covariance under moderator-specific period fixed effects, where it is the only nonzero discrepancy term. Let $T=5$ and $\Prb(M=1)=1/2$, with no history. In group~1, 40\% of units are treated in period~2 only, 20\% in periods~3 and~4, and 40\% never; in group~0, 40\% are treated in period~4 only, 20\% in periods~2 and~3, and 40\% never. Untreated outcomes are zero, so every error of the two-way model is zero, and $R_{it}(0)=t$ and $R_{it}(1)=t+1/4$ for every unit: the moderator raises every unit's response by $1/4$ in every period. The CM conditions are satisfied. In each group, $\ddot D_{it}=0.56$ on every treated observation, so the TWFE weights match the estimand weights, no weight is negative, and $\mathcal W_S=0$. Across periods~2 through~4, group~1's share of treated units is $f_t=2/3$, $1/2$, and $1/3$, with period weights $\omega^{cm}_t=3/8$, $1/4$, and $3/8$ and overall share $\bar f=1/2$. These shares yield $\tau_{em}^{CME}(1)=3$ and $\tau_{em}^{CME}(0)=3.25$, so $\tau_S=-1/4$ (which also equals the overall EM contrast of the imputation estimator), whereas $\tau_{cm}=1/4$. Here $\mathcal C_H(m)=0$, $\mathcal C_T(1)=\mathcal C_T(0)=-1/8$, $A=-1/2$, and $B=0$. The interaction coefficient has the opposite sign of every unit's moderation effect because group~0 is treated later, when treatment effects are larger. Under common period fixed effects, $\mathcal W_C=-1/54$ and $\tau_C=-29/108$.

\begin{rem}[A continuous moderator with many periods]\label{rem:twfe-cont-many}
Consider the setting of Proposition~\ref{prop:twfe-many}, except that the moderator $M_i$ may take any real values, with positive variance and, like the outcomes, a finite second moment. The regression includes the interaction $D_{it}M_i$ together with period effects linear in the moderator, $\lambda_t+\gamma_tM_i$, and $\epsilon_{it}$ denotes the error from fitting the two-way model with the same period effects to the untreated observations. In place of $\Upsilon_m>0$, assume that this untreated-observation fit has full rank and that $\E[\sum_t\tilde Z_t^2]>0$ for the residual $\tilde Z_{it}$ defined next. Following the steps of Proposition~\ref{prop:twfe-many} gives $\tau=\E[\sum_tD_t\omega_t(R_t+\epsilon_t)]$, where $\omega_{it}=\tilde Z_{it}/\E[\sum_t\tilde Z_tZ_t]$ and $\tilde Z_{it}$ is the population residual from projecting $D_{it}M_i$ on $D_{it}$, unit indicators, period indicators, and period indicators interacted with $M_i$. These weights depend only on the period, the treatment path, and the moderator, and they satisfy $\E[\sum_tD_t\omega_t]=0$ and $\E[\sum_tD_t\omega_tM]=1$. With common period fixed effects, $\tilde Z_{it}$ is instead the residual from projecting $D_{it}M_i$ on $D_{it}$, unit indicators, and period indicators, and the limit adds the term $\E[\sum_t\tilde Z_tM\gamma_t]/\E[\sum_t\tilde Z_tZ_t]$, which equals zero when $\gamma_t$ does not vary with $t$.

When $M$ is independent of the treatment path $\vect D$, the residuals simplify. Under period effects linear in the moderator, $\tilde Z_{it}=(M_i-\E[M])\ddot D_{it}$, where $\ddot D_{it}$ is the treatment indicator demeaned by unit and period over all units; under common period fixed effects, the residual is $(M_i-\E[M])(D_{it}-\bar D_i)$. For the first specification,
\[
\tau=\E\Bigl[\sum_tD_t\,w_t\,S_t(\vect D)\Bigr],
\qquad
S_t(\vect d)=\frac{\Cov\bigl(M,\E[R_t+\epsilon_t\mid\vect D=\vect d,M]\bigr)}{\operatorname{Var}(M)},
\]
where $w_{it}=\ddot D_{it}/\E[\sum_tD_t\ddot D_t]$ are the single-group TWFE weights of Proposition~\ref{prop:twfe-many}(a). Thus, the interaction coefficient is a weighted average, across periods and treatment paths, of each cell's linear-projection slope of $R_t+\epsilon_t$ on $M$, with weights that can be negative. Under common period fixed effects, $\tau=\E[\sum_tD_tw^C_tS_t(\vect D)]+\sum_t(e_t-\bar e)\gamma_t/\{T\,\E[\bar D(1-\bar D)]\}$, where $w^C_{it}=(1-\bar D_i)/(T\,\E[\bar D(1-\bar D)])$, $e_t=\E[D_t]$, and $\bar e=T^{-1}\sum_te_t$.

When the moderator predicts the treatment path $\vect D$, the weights need not factor in this way. Differences in the level of effects across periods and paths can then enter $\tau$ even when the effect has the same slope in the moderator in every cell; these level differences drop out regardless of their values if and only if $\tilde Z$ has mean zero in every treated period-by-path cell.
\end{rem}
\subsubsection{What the regression needs and what the data can check}\label{sec:si-twfe-needs}\label{sec:si-twfe-checks}

Table~\ref{tab:twfe} states in full what the no-covariate interaction regression requires beyond identification across all four estimands, expanding Table~\ref{tab:twfe-main} in the main text. For a negative control with many periods, the condition for the EM contrast is also sufficient. It ensures that $\tau$ equals $\mathrm{DID}(1)-\mathrm{DID}(0)$, which yields the target group's effect under parallel bias and exclusion. Adding $H$ interacted with period does not supply condition~(*), nor is condition~(*) sufficient for the adjusted coefficient $\tau_W$. Under Proposition~\ref{prop:si-twfe-covariates}(c) with a shared slope $\gamma$, $\tau_W$ misses the CM contrast by $(h_{01}-h_{00})'\gamma$ regardless of the histories of treated units. For example, suppose $\gamma=1$ and a binary $H$ has mean $1/2$ in both treated groups, but means $3/4$ and $1/4$ among the comparison units of groups~1 and~0. Then condition~(*) is satisfied and the unadjusted $\tau$ equals the CM contrast, whereas $\tau_W$ misses it by $1/2$.

In many-period panels, the last column of Table~\ref{tab:twfe} lists sufficient conditions under moderator-specific period fixed effects. These conditions govern either the TWFE weights or the constancy of treatment effects and model errors; for CM, they also add condition~(*) with the period added to $H$ so that $G=0$ in Equation~\eqref{eq:si-twfe-cm-G}. Under common period fixed effects, parallel untreated period effects remove the extra term in Proposition~\ref{prop:twfe-many}(b), yet the remaining weights still come from a single regression on both groups. Consequently, only the two constancy conditions for the EM contrast carry over; for CM, either constancy condition must also be paired with condition~(*) with the period added to $H$.

Under staggered or reversible treatments, constant outcome gaps are plausible mainly when treatment effects and trend errors do not evolve over time or across cohorts. Alternatively, relying on the same mix of cohorts across groups requires adoption timing to be unrelated to the moderator, as in randomized rollouts, along with a constant cross-group gap difference.

The table's conditions for a continuous moderator apply only to two periods. With many periods and $M$ independent of treatment paths, the coefficient averages cell-level projection slopes. Under linear-in-$M$ period effects, the weights in this average can be negative; under common period fixed effects, the weights are nonnegative, but an extra term in the period slopes enters. When $M$ predicts treatment paths, level differences across periods and paths can enter as well (Remark~\ref{rem:twfe-cont-many}).

Across all four estimands, observable checks can reject conditions governed by comparison outcomes, covariates, or treatment paths, yet failing to reject does not confirm that the regression recovers the estimand. With two periods, researchers can test $\chi_1=\chi_0$ by comparing the interaction coefficients from the two specifications; with many periods, they can test parallel untreated period effects, which are supported by untreated observations in every period under Assumption~\ref{ass:em-overlap-main}. In multi-period panels, researchers can also inspect whether the TWFE weights are negative, match the estimand's weights, or come from a shared distribution of treatment paths across groups. In addition, they can check whether $H$ predicts the moderator among treated units using a model flexible enough to detect nonlinear dependence; in multi-period panels, this check runs within each period alongside a check for constant shares of treated units across periods. For a continuous moderator, they can test whether the comparison trend has zero linear slope ($S_0[\chi]=0$) and use binning or kernel estimates to detect departures from linearity under parallel bias \citep{HMX2019}.

By contrast, no observed comparison can verify counterfactual untreated trends among treated units ($\theta_1=\theta_0$), parallel bias ($b(1)=b(0)$, or $S_1[\bar b]=0$), equal TWFE-weighted model errors, or placebo-group exclusion at every treated observation. Likewise, the data cannot separately verify the constancy of treatment effects alone, model errors alone, or effects across $H$. The sum of treatment effects and model errors is checkable, however: at a treated observation, $R_{it}+\epsilon_{it}$ equals the imputed gap $Y_{it}-\alpha_i-\lambda_t(M_i)$. Researchers can therefore test whether each group's mean gap is constant across its treated period--path cells and whether the difference between groups is constant across cells represented in both groups. Finally, pre-treatment diagnostics test only the pre-treatment counterparts of these trend conditions, and they do not test exclusion or effect heterogeneity. Those pre-treatment counterparts are not implications of the trend conditions themselves, because a condition on treated observations restricts nothing before treatment (Remark~\ref{v4:rem:pretest}).

\begin{table}[tp]
\centering
\caption{What the Interaction Regression Needs beyond Identification}
\label{tab:twfe}
\setstretch{1}\footnotesize
\setlength{\tabcolsep}{4pt}
\begin{tabularx}{\textwidth}{@{}L{1.7cm}L{1.6cm}L{3.3cm}L{2.3cm}Y@{}}
\toprule
 & & \multicolumn{2}{c}{Two periods} & Many periods \\
\cmidrule(lr){3-4}\cmidrule(l){5-5}
Estimand & Coefficient & Common period fixed effects & Moderator-specific & Moderator-specific \\
\midrule
EM, levels & $\beta_D$; $\beta_D+\tau$ & Parallel comparison trends, $\chi_1=\chi_0$ \textit{(checkable)} & None & Sufficient: TWFE weights equal to the estimand's \textit{(checkable)}, or a mean of effects plus model errors that is the same at every period and treatment path of the group's treated observations \textit{(checkable: it is the mean imputed gap)} \\
\addlinespace[5pt]
EM, contrast & $\tau$ & $\chi_1=\chi_0$ \textit{(checkable)} & None & Sufficient: the condition for levels in each group, or the same distribution of treatment paths in both groups, never-treated units included \textit{(checkable)}, and mean effects and errors whose group difference is the same at every period and treatment path of the treated observations \textit{(checkable in the same way)} \\
\addlinespace[5pt]
Negative control & $\tau$ & $\chi_1=\chi_0$ \textit{(checkable)} & None & Sufficient: (1)~the condition for the EM contrast; or (2)~exclusion at every treated observation of the placebo group and equal TWFE-weighted model errors \textit{(not checkable)}, together with \textit{either} target-group TWFE weights equal to the estimand's \textit{(checkable)} \textit{or} target-group mean effects that are the same at every period and treatment path \textit{(not checkable)} \\
\addlinespace[5pt]
Causal moderation & $\tau$ & Sufficient: $\chi_1=\chi_0$ \textit{(checkable)} and condition (*) & Sufficient: condition (*) & Sufficient: the condition for the EM contrast, and condition (*) with the period added to $H$ (Proposition~\ref{prop:twfe-cm-many}) \\
\midrule
\multicolumn{5}{@{}p{\dimexpr\textwidth-0pt}@{}}{\textit{Condition (*)}, sufficient: the moderator is unrelated to the pre-moderator history $H$ among treated units \textit{(checkable)}; or parallel bias holds without conditioning on $H$ and the effect at each moderator value does not vary with $H$ \textit{(not checkable)}. Parallel bias given $H$ is measured against comparison trends not adjusted for $H$. No column's regression includes covariates: with $H$ interacted with period, condition (*) is neither supplied nor sufficient (Proposition~\ref{prop:si-twfe-covariates}(c)). \textit{Continuous moderator, two periods (many periods: Remark~\ref{rem:twfe-cont-many}), linear interaction, moderator-specific period effects:} a trend bias $\bar b(m)$ with no linear slope in the moderator among treated units, $S_1[\bar b]=0$, as when it is constant over the whole treated support, not only on an interval \textit{(not checkable)}, and an effect linear in the moderator \textit{(partly checkable)}; with common period fixed effects, also a comparison trend with no linear slope in the moderator \textit{(checkable)}.}\\
\bottomrule
\end{tabularx}
\par\smallskip
\begin{minipage}{\textwidth}\footnotesize\textit{Notes:} Each cell lists what the coefficient needs beyond the identifying condition in Table~\ref{tab:quantities}. $\chi_m$: the untreated trend of group $m$'s comparison units; with many periods and common period fixed effects, see the text above the table. TWFE weights: with moderator-specific period fixed effects, weights proportional to the treatment indicator after removing unit and period means within the group; with common ones, proportional to the interaction after removing unit and period means and its projection on the treatment indicator after removing unit and period means. Either can be negative. Proposition~\ref{v4:prop:interaction-main} and Propositions~\ref{prop:si-twfe-covariates}--\ref{prop:twfe-many}.
\end{minipage}
\end{table}

\FloatBarrier

\subsection{Estimation and inference}\label{sec:si-lean}\label{sec:si-em}\label{sec:si-estimation}\label{v4:sec:estimation}

This section states and proves Proposition~\ref{prop:cons-main}, proves the main text's statements about period effects, derives what the pretests check, states when the bootstrap is valid, and reports a machine check of the main proofs. Throughout this section, the moderator is fixed, consistency is maintained, and every unit with a treated cell also has an untreated cell. Units need not be independent; they may belong to independent and identically distributed clusters of bounded size. Unit effects, treatment paths, and moderators remain at the unit level, and every law of large numbers and M-estimation step below is applied to cluster sums divided by the number of clusters.

Steps 1--3 assign each treated cell a gap $\widehat\delta_{it}=R_{it}+\xi_{it}$, where $\xi_{it}=Y_{it}(0)-\widehat Y_{it}(0)$ is the imputation error and $Y_{it}(0)$ stands for $Y_{it}(0,M_i)$. From these gaps, we study three estimators: the group mean of gaps $\widehat\tau_{em}^{CME}(m)$ in Equation~\eqref{eq:em-discrete-main}, the difference $\widehat\tau_{em}^{CME}(1,0)=\widehat\tau_{em}^{CME}(1)-\widehat\tau_{em}^{CME}(0)$, and $\widehat\tau_{em}^{std}=\sum_\kappa\widehat p^{\,*}_\kappa(\bar\delta_{1\kappa}-\bar\delta_{0\kappa})$. Here, $\bar\delta_{m\kappa}$ denotes the mean gap among treated cells in group $m$ and stratum $\kappa$, and the weights satisfy $\widehat p^{\,*}_\kappa\pto p^*_\kappa$. The last estimator targets the standardized contrast $\tau_{em}^{std}(1,0;p^*)$ in Section~\ref{sec:si-id-contrast}.

\subsubsection{What the estimators converge to}\label{sec:si-est-cons}

\begin{prop}[What the estimators converge to]\label{prop:cons-main}
Suppose that units---or clusters of bounded size, within which units may be dependent---are independent and identically distributed, that the potential outcomes and the model's regressors have finite second moments, and that $T$ is fixed as $N\to\infty$. Suppose further that Assumption~\ref{ass:em-overlap-main} holds and that Step~1 fits model~\eqref{v4:eq:first-stage-main} using the specification that defines the bias in each statement below (with or without $H$-by-period terms). For a discrete moderator and each value $m$ whose treated observations have positive probability, let $\nu(m)$ be the limit of the mean error of the imputed untreated outcome, $Y_{it}(0)-\widehat Y_{it}(0)$, over the treated observations in moderator group $m$. Then $\nu(m)=\bar b(m)$, and
\begin{equation}
\widehat\tau_{em}^{CME}(m)\xrightarrow{p}\tau_{em}^{CME}(m)+\bar b(m),
\qquad
\widehat\tau_{em}^{CME}(1,0)\xrightarrow{p}
\bigl[\tau_{em}^{CME}(1)-\tau_{em}^{CME}(0)\bigr]+\bigl[\bar b(1)-\bar b(0)\bigr].
\label{v4:eq:gap-limit-main}
\end{equation}
\begin{enumerate}[label=(\alph*),leftmargin=2em]
\item The mean gap in group $m$ is consistent for $\tau_{em}^{CME}(m)$ under Assumption~\ref{ass:em-pt-main}. The difference in mean gaps is consistent for the overall contrast under Assumption~\ref{v4:ass:pb-main}. The standardized difference is consistent for $\tau_{em}^{std}(1,0;p^*)$ under parallel bias by stratum, provided its weights converge. When weighted by the target group's stratum distribution, this standardized difference is consistent for $\tau_{em}^{CME}(1)$ if Assumption~\ref{v4:ass:exclusion-main} also holds and the placebo group has treated observations in every stratum in which the target group does.
\item For a continuous moderator, \eqref{v4:eq:gap-limit-main} does not apply because any single moderator value has probability zero. Under Assumption~\ref{ass:kernel-regularity}---which includes the bandwidth conditions $\varsigma\to0$ and $N\varsigma\to\infty$---the kernel estimator at an interior value $m$ is consistent for $\tau_{em}^{CME}(m)$ if $\bar b(u)=0$ for $u$ near $m$. The difference between the kernel estimates at interior values $m$ and $m'$ is consistent for $\tau_{em}^{CME}(m)-\tau_{em}^{CME}(m')$ if Assumption~\ref{ass:kernel-regularity} also holds at $m'$ and $\bar b(u)$ takes the same value at every $u$ near $m$ and every $u$ near $m'$. Under Assumption~\ref{ass:kernel-regularity} together with Assumptions~\ref{ass:cm-exch-main}, \ref{ass:cm-pos-main}, and~\ref{ass:gps-estimation}, the reweighted kernel estimator at an interior value $m$ is consistent for $\tau_{cm}^{CME}(m)$ if conditional parallel trends given $H_t$ hold ($b^H_t(u,h)=0$ for every $t$, almost every $h$, and $u$ near $m$). Under these same assumptions, the difference between the reweighted kernel estimates at $m$ and an interior value $m'$ is consistent for $\tau_{cm}^{CME}(m)-\tau_{cm}^{CME}(m')$ if Assumptions~\ref{ass:kernel-regularity} and~\ref{ass:gps-estimation}(iv) also hold at $m'$ and parallel bias given $H_t$ holds ($b^H_t(u,h)$ takes the same value at every $u$ near $m$ and every $u$ near $m'$, for every $t$ and almost every $h$).
\item For a discrete moderator under Assumptions~\ref{ass:cm-exch-main}, \ref{ass:cm-pos-main}, and~\ref{ass:gps-estimation}(ii)--(iii), the weighted group mean~\eqref{eq:cm-discrete-main} is consistent for $\tau_{cm}^{CME}(m)$ if $b^H_t(m,h)=0$ for every $t$ and almost every $h$. The difference between two such weighted group means is consistent for $\tau_{cm}^{CME}(m)-\tau_{cm}^{CME}(m')$ if $b^H_t(m,h)=b^H_t(m',h)$ for every $t$ and almost every $h$.
\end{enumerate}
\end{prop}
\begin{proof}
The limits in~\eqref{v4:eq:gap-limit-main} follow from Lemma~\ref{v4:lem:gap-limit} together with Lemma~\ref{v4:lem:first-stage-limit}, which gives $\nu(m)=\bar b(m)$. Part~(a) follows from Proposition~\ref{v4:prop:gaps-pb} and Lemma~\ref{v4:lem:first-stage-limit}, and parts~(b) and~(c) follow from Proposition~\ref{prop:cm-consistency}. Assumptions~\ref{ass:kernel-regularity} and~\ref{ass:gps-estimation}---the kernel smoothness conditions and correct specification of the GPS model---are stated in Section~\ref{sec:si-est-consistency}.
\end{proof}
\subsubsection{Group means of gaps}\label{sec:si-est-gaps}

\begin{lem}[Limit of a mean of imputed gaps]\label{v4:lem:gap-limit}\label{v4:prop:gaps-general}
Assume consistency, finite first moments, fixed $T$ as $N\to\infty$, and independent and identically distributed units (or clusters of bounded size, with averages taken over clusters). Suppose also that every unit with a treated cell has at least one untreated cell. In the first stage, fit a least-squares regression on untreated cells with unit effects and regressors $\tilde Z_{it}$ that vary within units; as in Section~\ref{sec:si-id-contrast}, $\tilde Z_{it}$ includes the covariates and period indicators (interacted with the moderator groups when using moderator-specific period fixed effects). Suppose the first-stage coefficient estimate $\widehat{\zeta}$ converges in probability to some limit $\zeta^*$, which need not equal the population least-squares value in Section~\ref{sec:si-id-contrast}. Let $\epsilon^*_{it}=Y_{it}(0)-\tilde Z_{it}'\zeta^*$ and $\Cset_i=\{r:D_{ir}=0\}$ (if some unit-periods are missing, $\Cset_i$ is the set of observed untreated periods and every conditioning set includes the observation pattern). For each treated cell, define
\begin{equation}
v^*_{it}=\epsilon^*_{it}-\frac{1}{|\Cset_i|}\sum_{r\in\Cset_i}\epsilon^*_{ir}
=\frac{1}{|\Cset_i|}\sum_{r\in\Cset_i}
\Bigl\{\bigl[Y_{it}(0)-Y_{ir}(0)\bigr]-(\tilde Z_{it}-\tilde Z_{ir})'\zeta^*\Bigr\}.
\label{v4:eq:v-star}
\end{equation}
For any indicator $A_{it}\in\{0,1\}$ that is a function of $(t,\vect D_i,M_i,\vect X_i)$ with
$p_A=\sum_t\Prb(A_tD_t=1)>0$,
\begin{equation}
\frac{\sum_{i,t}A_{it}D_{it}\widehat\delta_{it}}{\sum_{i,t}A_{it}D_{it}}
\;\pto\;
\frac{1}{p_A}\sum_{t=1}^T\E\!\left[A_tD_tR_t\right]
+\frac{1}{p_A}\sum_{t=1}^T\E\!\left[A_tD_tv^*_t\right].
\label{v4:eq:gap-limit}
\end{equation}
In particular, $\widehat\tau_{em}^{CME}(m)\pto\tau_{em}^{CME}(m)+\nu(m)$, where $\nu(m)$ is
the mean of $v^*_{it}$ over the treated cells in group $m$. Hence, $\widehat\tau_{em}^{CME}(1,0)$ is
consistent for the overall EM contrast if and only if $\nu(1)=\nu(0)$.
\end{lem}

\begin{proof}
Because $Y_{ir}=Y_{ir}(0)$ on untreated cells, the first-order condition for the unit effect yields
$\widehat\alpha_i=|\Cset_i|^{-1}\sum_{r\in\Cset_i}\{Y_{ir}-\tilde Z_{ir}'\widehat{\zeta}\}$.
Letting $\bar Z_i^C$ denote the mean of $\tilde Z_{ir}$ over $\Cset_i$, we obtain for each treated cell
\[
\xi_{it}
=v^*_{it}-(\tilde Z_{it}-\bar Z_i^C)'(\widehat{\zeta}-\zeta^*).
\]
Summing over the selected treated cells and dividing by $N$, the second term is bounded in magnitude by
$\|\widehat{\zeta}-\zeta^*\|$ times
$N^{-1}\sum_{i,t}A_{it}D_{it}\|\tilde Z_{it}-\bar Z_i^C\|$, which is $o_p(1)O_p(1)$ because $\tilde Z_{it}$ has finite first moments. By the law of large numbers,
$N^{-1}\sum_{i,t}A_{it}D_{it}(R_{it}+v^*_{it})\pto\sum_t\E[A_tD_t(R_t+v^*_t)]$ and
$N^{-1}\sum_{i,t}A_{it}D_{it}\pto p_A$. Taking the ratio yields Equation~\eqref{v4:eq:gap-limit}. Setting
$A_{it}=\ind\{M_i=m\}$ gives the final statement.
\end{proof}

Equation~\eqref{v4:eq:v-star} gives $v^*_{it}$ a direct interpretation: it is the average, across unit $i$'s untreated periods, of the actual untreated outcome change minus the change predicted by the fitted model. Its group mean $\nu(m)$ is therefore the estimator's trend bias, which Lemma~\ref{v4:lem:first-stage-limit} equates to $\bar b(m)$ when Step~1 fits the specification that defines $\bar b(m)$.

Lemma~\ref{v4:lem:gap-limit} also applies beyond group averages. Because $A_{it}$ can be any indicator function of $(t,\vect D_i,M_i,\vect X_i)$, the result covers event-time averages---such as cells in the $j$th treated period of a treatment spell---which yield the probability limits of the estimates by time since treatment in Section~\ref{sec:si-cases}. Moreover, the same proof extends to any real-valued weight that is a function of $(t,\vect D_i,M_i,\vect X_i)$, provided the weighted terms are integrable and the population denominator is nonzero. Because the least-squares slope of the gaps on $M_i$ is a ratio of such weighted averages, it converges in probability to the slope of the responses plus the slope of $v^*_{it}$ whenever the relevant cross-moments are finite and $M_i$ has positive variance among treated cells.

\begin{lem}[The first stage converges to the model's least-squares values]\label{v4:lem:first-stage-limit}
Assume the sampling conditions of Lemma~\ref{v4:lem:gap-limit} (without assuming convergence of the first stage), together with $\E\sum_t\{Y_t(0)^2+\|\tilde Z_t\|^2\}<\infty$ and Assumption~\ref{ass:em-overlap-main}. Suppose Step~1 fits by least squares on the untreated cells the specification $\tilde Z_{it}$ from model~\eqref{v4:eq:first-stage-main} that defines $\bar b(m)$ (Section~\ref{sec:si-id-contrast}). Then the first-stage estimates converge in probability to $\zeta^*$ in Equation~\eqref{eq:si-theta-star}, $v^*_{it}=\epsilon_{it}$ in Equation~\eqref{eq:si-model-error} for every treated cell, and the second term in Equation~\eqref{v4:eq:gap-limit} equals the mean of $\epsilon_{it}$ over the selected treated cells. In particular, $\nu(m)=\bar b(m)$ and, within each stratum $\kappa$, $\nu(m\mid\kappa)=\bar b(m\mid\kappa)$.
\end{lem}

\begin{proof}
For any $\zeta$, the least-squares unit effect is the mean of $Y_{ir}-\tilde Z_{ir}'\zeta$ over $\Cset_i$. The first-stage estimate therefore minimizes $N^{-1}\sum_i\sum_{r\in\Cset_i}(\ddot Y_{ir}-\ddot Z_{ir}'\zeta)^2$ and equals
$\widehat Q^{-1}\widehat g$ whenever $\widehat Q$ is nonsingular, where $\widehat Q=N^{-1}\sum_i\sum_{r\in\Cset_i}\ddot Z_{ir}\ddot Z_{ir}'$ and
$\widehat g=N^{-1}\sum_i\sum_{r\in\Cset_i}\ddot Z_{ir}\ddot Y_{ir}$.
Because $T$ is fixed and second moments are finite, both $\widehat Q$ and $\widehat g$ are sample averages of independent and identically distributed unit-level terms (or cluster sums under clustering) with finite expectations. By the law of large numbers, $\widehat Q\pto Q$ and
$\widehat g\pto g=\E[\sum_{r\in\Cset_i}\ddot Z_{ir}\ddot Y_{ir}]$. Because $Q$ is
nonsingular, $\widehat Q$ is nonsingular with probability approaching one, and the continuous mapping theorem gives
$\widehat Q^{-1}\widehat g\pto Q^{-1}g=\zeta^*$. Thus, the limit $\zeta^*$ in Lemma~\ref{v4:lem:gap-limit} equals the population least-squares value. It follows that $\epsilon^*_{it}=Y_{it}(0)-\tilde Z_{it}'\zeta^*$ and, by
Equations~\eqref{v4:eq:v-star} and \eqref{eq:si-model-error},
$v^*_{it}=\epsilon^*_{it}-|\Cset_i|^{-1}\sum_{r\in\Cset_i}\epsilon^*_{ir}=Y_{it}(0)-\alpha_i-\tilde Z_{it}'\zeta^*=\epsilon_{it}$.
Setting $A_{it}=\ind\{M_i=m\}$, the second term of Equation~\eqref{v4:eq:gap-limit} becomes
$\sum_t\E[D_t\ind\{M=m\}\epsilon_t]/\sum_t\Prb(D_t=1,M=m)=\bar\E_m[\epsilon_t]=\bar b(m)$; setting
$A_{it}=\ind\{M_i=m,\kappa_{it}=\kappa\}$ yields $\bar b(m\mid\kappa)$.
\end{proof}

If Step~1 instead fits a different specification---for example, common period fixed effects when the defining model includes moderator-specific period fixed effects---the first-stage estimates converge to the population least-squares values of the fitted specification, and $\nu(m)$ equals the average error of that fitted specification rather than $\bar b(m)$ (Proposition~\ref{v4:prop:period-effects}).

\begin{prop}[What the gaps estimate]\label{v4:prop:gaps-pb}\label{v4:prop:consistency}
Under the conditions of Lemma~\ref{v4:lem:first-stage-limit},
$\widehat\tau_{em}^{std}\pto\tau_{em}^{std}(1,0;p^*)
+\sum_\kappa p^*_\kappa\{\bar b(1\mid\kappa)-\bar b(0\mid\kappa)\}$. Suppose further that the placebo
group has treated cells in every stratum with $\mu_1(\kappa)>0$, and that
$p^*_\kappa=\mu_1(\kappa)$. Under exclusion in each stratum ($\tau_{em}(0\mid\kappa)=0$) and
parallel bias by stratum, this limit equals $\tau_{em}^{CME}(1)$.
\end{prop}

\begin{proof}
By Lemmas~\ref{v4:lem:gap-limit} and~\ref{v4:lem:first-stage-limit}, the average of imputed gaps over any set of selected
treated cells converges in probability to the mean of $R_{it}+\epsilon_{it}$ over those cells. Setting
$A_{it}=\ind\{M_i=m\}$ yields $\tau_{em}^{CME}(m)$ for the first term, and setting
$A_{it}=\ind\{M_i=m,\kappa_{it}=\kappa\}$ yields $\tau_{em}(m\mid\kappa)$. Because the standardized estimator is a
continuous function of these stratum means and of the weights $\widehat p^{\,*}_\kappa\pto p^*_\kappa$, differencing the stratum limits and weighting by $p^*_\kappa$ gives the first limit. Under the stated
weights, exclusion, and parallel bias by stratum, this limit simplifies to
$\sum_\kappa\mu_1(\kappa)\{\tau_{em}(1\mid\kappa)-0+0\}=\tau_{em}^{CME}(1)$.
\end{proof}

The sample cohort-period DID estimator replaces each population cell DID and each stratum weight with its sample counterpart. Assume independent and identically distributed units (or clusters of bounded size), finite first moments, finitely many strata and histories $\ell$, and weights satisfying $\widehat p^{\,*}_\kappa\pto p^*_\kappa$. Assume also that for every cell $(t,\ell)$ in a stratum with $p^*_\kappa>0$, group $m$ has positive probability both of treated observations with history $\ell$ and of never-treated units with the same covariates. By the law of large numbers, each sample cell mean converges in probability to its population counterpart. Because $\widehat{\mathrm{DID}}_\kappa(m)$ is a ratio of such means with a strictly positive limit denominator, it converges in probability to $\mathrm{DID}^{cp}(m\mid\kappa)$. The continuous mapping theorem then implies that the sample cohort-period DID estimator converges in probability to the left-hand side of Equation~\eqref{v4:eq:std-mc}.
\subsubsection{Period fixed effects}\label{sec:si-est-period}

The mean error of the imputation estimator equals the trend bias $\bar b(m)$ in any design under the model in Equation~\eqref{v4:eq:first-stage-main} (Lemma~\ref{v4:lem:first-stage-limit}). Replacing the first stage with common period fixed effects breaks this equivalence. Both versions admit closed-form expressions when all treated units in each moderator group share the same treated periods (Proposition~\ref{v4:prop:period-effects}). These closed forms also link $\bar b(m)$ to the bias of the cohort-period DID, $\bar b^{cp}(m)$ (Proposition~\ref{prop:pb-relation}(b)).

\begin{prop}[Common or moderator-specific period fixed effects in the imputation estimator]
\label{v4:prop:period-effects}\label{v4:prop:block}
Consider a balanced panel without covariates and with independent and identically
distributed units. In each moderator group $m$, every unit is either never treated or
treated in the same periods $\mathcal P_1(m)$. Assume that the remaining untreated
periods $\mathcal P_0(m)$ are nonempty and that both treated and never-treated units are
present in each group. For a unit $i$ in group $m$, define
$\breve Y_{it}=Y_{it}-|\mathcal P_0(m)|^{-1}\sum_{r\in\mathcal P_0(m)}Y_{ir}$. With two
periods, $\breve Y_{i2}=\Delta Y_i$.
\begin{enumerate}[label=(\alph*),leftmargin=2em,itemsep=0pt,topsep=2pt]
\item \emph{Common period fixed effects, with the same treated periods in both groups.} In
every sample, the gap for a treated observation is $\breve Y_{it}$ minus the sample mean of
$\breve Y_{jt}$ across all never-treated units, so the comparison units cancel from the
difference between the mean gaps of the two groups. With two periods, the mean gap in
group $m$ converges to $\ATT(m)+b(m)+(\chi_m-\bar\chi)$. The difference between the two
groups converges to $[\ATT(1)-\ATT(0)]+[b(1)-b(0)]+[\chi_1-\chi_0]$, which matches the
limit of the interaction coefficient in Proposition~\ref{v4:prop:interaction-main}(a).
\item \emph{Moderator-specific period fixed effects, or separate fits.} In every sample, the
gap for a treated observation in group $m$ is $\breve Y_{it}$ minus the sample mean of
$\breve Y_{jt}$ among the never-treated units in group $m$. At each $t\in\mathcal P_1(m)$, the mean gap in group $m$ is the sample DID between period $t$ and the average untreated period. For $t\in\mathcal P_1(0)\cap\mathcal P_1(1)$, the difference between the mean gaps of the two groups is the sample analog of the DDD, with each group using its own untreated periods as baseline. The mean gap converges to $q_{em,t}(m)+\bar b(m\mid t)$, where
$\bar b(m\mid t)$ is given by Equation~\eqref{eq:si-block-relation} of
Proposition~\ref{prop:pb-relation}(b). With two periods, this limit reduces to
$\DID(m)=\ATT(m)+b(m)$, which matches the limits of $\beta_D$ and $\beta_D+\tau$ in
Proposition~\ref{v4:prop:interaction-main}(b).
\end{enumerate}
With two periods, parts~(a) and~(b) have the same limits if and only if $\chi_1=\chi_0$.
\end{prop}

\begin{proof}
(b) The least-squares problem separates by moderator group. Fix a group, let $\mathcal N$
denote its never-treated units, let a bar with superscript $\mathcal N$ denote the sample
mean over $\mathcal N$, and let $\widehat\alpha_i$ and $\widehat\lambda_t$ denote a
solution to the normal equations. For $t\in\mathcal P_1$, only units in $\mathcal N$ have
untreated observations, so $\widehat\lambda_t=\bar Y^{\mathcal N}_t-\bar\alpha^{\mathcal N}$.
The first-order conditions for the unit effects in $\mathcal N$ imply
$\bar\alpha^{\mathcal N}=T^{-1}\sum_{t=1}^T(\bar Y^{\mathcal N}_t-\widehat\lambda_t)$,
where each term with $t\in\mathcal P_1$ equals $\bar\alpha^{\mathcal N}$. Hence
$\bar\alpha^{\mathcal N}$ equals the mean of $\bar Y^{\mathcal N}_r-\widehat\lambda_r$
over $r\in\mathcal P_0$. Substituting this expression into
$\widehat\lambda_t=\bar Y^{\mathcal N}_t-\bar\alpha^{\mathcal N}$ shows that
$\widehat\lambda_t$ minus the mean of $\widehat\lambda_r$ over $\mathcal P_0$ equals
$\bar Y^{\mathcal N}_t$ minus the mean of $\bar Y^{\mathcal N}_r$ over $\mathcal P_0$.
For a treated unit, $\widehat\alpha_i$ equals the mean of $Y_{ir}-\widehat\lambda_r$ over
$r\in\mathcal P_0$, so its gap $Y_{it}-\widehat\alpha_i-\widehat\lambda_t$ takes the
stated form. By the law of large numbers and consistency, the two sample means converge
to the population means of $Y_t(1,m)-|\mathcal P_0|^{-1}\sum_{r}Y_r(0,m)$ among treated
units and of $Y_t(0,m)-|\mathcal P_0|^{-1}\sum_{r}Y_r(0,m)$ among never-treated units.
Adding and subtracting the mean of $Y_t(0,m)$ among treated units and applying
$b_{t,r}(m)=b_{t,s}(m)+b_{s,r}(m)$ yields the stated limit; by
Lemma~\ref{v4:lem:first-stage-limit}, the limit of the mean gap minus $q_{em,t}(m)$
equals $\bar b(m\mid t)$.

(a) The regression with common period fixed effects is identical to the regression in
part~(b) fit on the full sample, with $\mathcal N$ denoting all never-treated units. The
two-period limits follow from Equation~\eqref{eq:si-twfe-mu} together with the identities
$\chi_1-\bar\chi=\varpi_0(\chi_1-\chi_0)$ and $\chi_0-\bar\chi=-\varpi_1(\chi_1-\chi_0)$.
\end{proof}

In these designs, the fitted gap is a DID whose baseline is the average of all untreated
periods. Its bias $\bar b(m\mid t)$ equals the bias of the cohort-period DID,
$b_{t,s}(m)$, if and only if the pre-period contrasts $b_{s,r}(m)$ average to zero
(Proposition~\ref{prop:pb-relation}(b)). In other designs, neither form of parallel bias
implies the other (Proposition~\ref{prop:pb-relation}(c)).

\begin{rem}[Standardizing can add bias when a drift predates treatment]\label{v4:rem:std-drift}
Consider the designs of Proposition~\ref{v4:prop:period-effects}(b), and suppose that
treatment stays on once it begins and that treated units in both groups drift from their
comparison units by $\varrho$ per period starting in period~1. By
Equation~\eqref{eq:si-block-relation}, $\bar b(m\mid t)$ equals $\varrho$ times the
distance from $t$ to the mean untreated period. Averaging over treated periods gives
$\bar b(m)=\varrho T/2$ regardless of when treatment begins, so the overall contrast has
no bias. By contrast, suppose $T=8$, with group~0 treated from period~4 onward and
group~1 treated from period~7 onward. Then the contrast standardized by calendar period
has bias $-1.5\varrho$, whereas the contrast standardized by time since treatment has
bias $+1.5\varrho$ ($-0.12$ and $+0.12$ at the drift in design D4 of
Section~\ref{sec:si-simulation}). Standardization protects against a bias that arrives
with treatment and has the same mean in both groups within each stratum
(Proposition~\ref{v4:prop:gaps-pb}). Under a drift that predates treatment, however,
neither contrast is protected in general (design D4(iii)).
\end{rem}
\subsubsection{Kernel and inverse-GPS estimators}\label{sec:si-est-consistency}

This subsection establishes the consistency results summarized in Proposition~\ref{prop:cons-main}(b)--(c), covering the kernel estimator in Equation~\eqref{eq:em-estimator-main} for a continuous moderator and the CM estimators. The CM estimators weight the same gaps by the inverse of the moderator's generalized propensity score (GPS), $r_t(u\mid h)$, defined in Assumption~\ref{ass:cm-pos-main}. For a continuous moderator, the period effects $\lambda_t(M_i)$ in Equation~\eqref{v4:eq:first-stage-main} are a prespecified function of the moderator with finitely many coefficients, such as its interaction with the period indicators. The vector $\tilde Z_{it}$ in Section~\ref{sec:si-id-contrast} contains that function. Write $\Hset_t$ for the support of $H_t$ among units treated at $t$.

\begin{assum}[Moments and smoothing]\label{ass:kernel-regularity}
(i) For moderator values near $m$, the moments used below are uniformly bounded. These include the conditional second moments of the model error $\epsilon_{it}$ from Equation~\eqref{eq:si-model-error} and of the response $R_{it}$ at treated cells given $(D_{it}=1,M_i,H_{it})$, as well as the kernel-weighted averages of $|\tilde Z_{it}-\bar Z_i^C|$, of the responses, and of the gaps.
(ii) For a continuous moderator $M$ and an interior target $m$, the pooled treated density $g(u)=\sum_{t}\pi_tf_t(u)$ is continuous and positive at $m$, and the pooled curve $\tau_{em}^{CME}(u)$ has two continuous derivatives near $m$. The kernel $K$ is nonnegative, bounded, symmetric, and compactly supported; it integrates to one and has a nonsingular second-moment matrix $\Omega_K=\int K(x)\rho(x)\rho(x)'\,dx$, where $\rho(x)=(1,x)'$. With $K_{\varsigma}(v)=K(v/\varsigma)/\varsigma$, the bandwidth satisfies $\varsigma\to0$ and $N\varsigma\to\infty$.
\end{assum}

\begin{assum}[Parametric GPS]\label{ass:gps-estimation}
Let $\tbasis(t)$ be a prespecified basis in calendar time of fixed dimension, such as a low-order polynomial or spline.
(i) For a continuous moderator $M$ (on the scale used in the analysis), the conditional distribution of $M_{i}$ given $\{D_{it}=1,H_{it}=h\}$ is normal with mean $\vartheta_{01}+\tbasis(t)'\vartheta_{02}+h'\vartheta_{03}$ and variance $\sigma_0^2>0$, and $r_t(u\mid h)$ is its density at $u$. The mean parameters are estimated by pooled least squares on the treated cells, and $\sigma_0^2$ is estimated from the pooled squared residuals.
(ii) For a discrete moderator $M$ with values $\{0,1,\ldots,J\}$, $r_t(k\mid h)$ follows a pooled multinomial logit model with reference category $0$ and linear index $\vartheta_{01k}+\tbasis(t)'\vartheta_{02k}+h'\vartheta_{03k}$ for $k=1,\ldots,J$, estimated by maximum likelihood.
(iii) The design has full rank, the parameter is identified and interior to its parameter space, and the standard regularity conditions for M-estimation with independent units (or clusters of bounded size) and fixed $T$ hold. On the target region, the fitted GPS is uniformly consistent: $\sup_{(u,h)\in\Mset_0\times\Hset_t}|\widehat r_t(u\mid h)-r_t(u\mid h)|=o_p(1)$ for every $t$. Consequently, $\widehat r_t\ge c/2$ on that region with probability approaching one, where $c$ is the bound in Assumption~\ref{ass:cm-pos-main}.
(iv) For a continuous moderator $M$, each $\psi_t(u)$ has two continuous derivatives near $m$.
\end{assum}

Under the normal model in Assumption~\ref{ass:gps-estimation}(i), both the uniform bound in part~(iii) and the bound $c$ require the index $h'\vartheta_{03}$ to be bounded on $\Hset_t$. Trimming at any threshold below $c/2$ then removes no cell in the target region with probability approaching one. Conversely, if such trimming continues to remove cells in large samples, the bound $c$ fails; trimming changes the reference population and can alter the value of the CM estimand.

The consistency proofs for the CM estimators rely on the following inverse-GPS weighting identity. Under Assumption~\ref{ass:cm-pos-main}, for any integrable function $\phi_t(u,h)$ that is zero for $u$ outside $\Mset_0$,
\begin{equation}
\E\!\left[D_t\,\frac{\phi_t(M_t,H_t)}{r_t(M_t\mid H_t)}\right]
=\pi_t\int\!\!\int\phi_t(u,h)\,dF_t(h\mid D_t=1)\,du,
\label{eq:gps-identity}
\end{equation}
because, conditional on $D_t=1$, the joint distribution of $(M_t,H_t)$ is $r_t(u\mid h)\,du\,dF_t(h\mid D_t=1)$, so the inverse-GPS weight cancels $r_t$. For a discrete moderator $M$, the integral over $u$ is replaced by a sum over the values in $\Mset_0$.

\begin{assum}[A two-way model]
\label{v4:ass:first-stage}\label{v4:ass:departure}
$Y_{it}(0)=\alpha^C_i+\tilde Z_{it}'\zeta^C+\epsilon^C_{it}$ with
$\E[\epsilon^C_{it}\mid\vect D_i,M_i,\vect X_i,\alpha^C_i]=0$ for every $t$, and the rank condition of
Assumption~\ref{ass:em-overlap-main} holds.
\end{assum}

\begin{prop}[Consistency of the kernel and inverse-GPS estimators]\label{prop:em-consistency}\label{prop:cm-consistency}\label{cor:cm-discrete-consistency}
Suppose the conditions of Lemma~\ref{v4:lem:first-stage-limit} hold, and in parts~(a) and~(b) suppose also that Assumption~\ref{ass:kernel-regularity} holds.

(a) \emph{EM kernel estimator.} For a continuous moderator $M$ and an interior point $m$ with $g(m)>0$, if $\bar b(u)=0$ for all $u$ in a neighborhood of $m$, then the EM estimator in Equation~\eqref{eq:em-estimator-main} satisfies $\widehat\tau_{em}^{CME}(m)\pto\tau_{em}^{CME}(m)$. If instead $\bar b(u)$ takes the same value at every $u$ in neighborhoods of two interior points $m$ and $m'$ with $g(m),g(m')>0$, and Assumption~\ref{ass:kernel-regularity} holds at both points, then $\widehat\tau_{em}^{CME}(m)-\widehat\tau_{em}^{CME}(m')\pto\tau_{em}^{CME}(m)-\tau_{em}^{CME}(m')$.

(b) \emph{CM kernel estimator.} For a continuous moderator $M$, if Assumptions~\ref{ass:cm-exch-main}, \ref{ass:cm-pos-main}, and~\ref{ass:gps-estimation} also hold and $m$ is interior to $\Mset_0$, then the CM estimator in Equation~\eqref{eq:cm-estimator-main} satisfies $\widehat\tau_{cm}^{CME}(m)\pto\tau_{cm}^{CME}(m)$.

(c) \emph{CM discrete estimator.} For a discrete moderator $M$, under Assumptions~\ref{ass:cm-exch-main}, \ref{ass:cm-pos-main}, and~\ref{ass:gps-estimation}(ii)--(iii), the weighted group mean in Equation~\eqref{eq:cm-discrete-main} converges in probability to $\tau_{cm}^{CME}(m)$ for every $m\in\Mset_0$.

In parts~(b) and~(c), we additionally assume that parallel trends hold given the pre-moderator history in the model form of Proposition~\ref{v4:prop:cm-contrasts}: $b^H_t(u,h)=0$ for every $t$, almost every $h$, and every $u$ in a neighborhood of $m$ in~(b) or $u=m$ in~(c). Under Assumption~\ref{v4:ass:first-stage}, this condition holds when $H_{it}$, the pre-moderator history, is a function of $\vect X_i$. Specifically, because $\Cset_i$ and $\ddot Z_{ir}$ are functions of $(\vect D_i,M_i,\vect X_i)$ and $\sum_{r\in\Cset_i}\ddot Z_{ir}=0$, we have $\E[\sum_{r\in\Cset_i}\ddot Z_{ir}\ddot Y_{ir}]=Q\zeta^C+\E[\sum_{r\in\Cset_i}\ddot Z_{ir}\epsilon^C_{ir}]=Q\zeta^C$, so $\zeta^*=\zeta^C$ in Equation~\eqref{eq:si-theta-star}. Equation~\eqref{eq:si-model-error} then gives $\epsilon_{it}=\epsilon^C_{it}-|\Cset_i|^{-1}\sum_{r\in\Cset_i}\epsilon^C_{ir}$, whose conditional mean given $(\vect D_i,M_i,\vect X_i)$ is zero, and therefore its conditional mean given $D_{it}=1$, $M_i=u$, and $H_{it}=h$ is also zero. Otherwise, untreated trends can vary with $H$ in ways that average to zero within moderator groups but not after inverse-GPS weighting. This proof does not cover cases in which $H$ includes lagged outcomes.

(d) \emph{CM contrasts under parallel bias given $H$.} Maintain the conditions of~(b) or~(c), but replace parallel trends given $H$ with parallel bias given $H$: $b^H_t(u,h)$ does not depend on $u$ for every $t$, almost every $h$, and every $u$ in neighborhoods of $m$ and $m'$ in~(b), or $u\in\{m,m'\}$ in~(c). In~(b), suppose also that $m'$ is interior to $\Mset_0$ with $g(m')>0$, and that Assumptions~\ref{ass:kernel-regularity} and~\ref{ass:gps-estimation}(iv) hold at $m'$ as well as at $m$. Then the difference between the estimates at $m$ and $m'$ converges in probability to $\tau_{cm}^{CME}(m)-\tau_{cm}^{CME}(m')$.
\end{prop}

\begin{proof}
Let $\widehat w_{it}$ denote the weight on a treated cell---equal to $1$ for EM and $1/\widehat r_t(M_{i}\mid H_{it})$ for CM---let $w_{it}^0$ denote the corresponding weight evaluated at the true GPS, and define $\rho_{it}=\rho((M_{i}-m)/\varsigma)$. Because rescaling the slope by $\varsigma$ leaves the intercept of a local-linear regression unchanged, each kernel estimator equals the first element of $\widehat S_N^{-1}\widehat T_N$, where $\widehat S_N$ and $\widehat T_N$ are the sums over treated cells, divided by $N$, of $\widehat w_{it}K_{\varsigma}(M_{i}-m)\rho_{it}\rho_{it}'$ and $\widehat w_{it}K_{\varsigma}(M_{i}-m)\rho_{it}\widehat\delta_{it}$, respectively. Let $S_N^o$ and $T_N^o$ denote the corresponding oracle moments obtained by replacing $\widehat w_{it}$ with $w_{it}^0$ and the gap $\widehat\delta_{it}$ with the response $R_{it}$.

\emph{Oracle limits.} For EM, the definition of the pooled target in Equation~\eqref{eq:em-aggregate-main} gives $\sum_t\pi_tf_t(u)q_{em,t}(u)=g(u)\tau_{em}^{CME}(u)$. Substituting $u=m+\varsigma x$, the expectations of $S_N^o$ and $T_N^o$ are $\int K(x)\rho(x)\rho(x)'g(m+\varsigma x)\,dx$ and $\int K(x)\rho(x)\tau_{em}^{CME}(m+\varsigma x)g(m+\varsigma x)\,dx$, respectively. For CM, write $\Pi=\sum_t\pi_t$ and $\overline\psi(u)=\sum_t\omega_t^{cm}\psi_t(u)$. For a sufficiently small bandwidth, the support of $K_{\varsigma}(\cdot-m)$ lies in $\Mset_0$. Applying Equation~\eqref{eq:gps-identity} directly to $S_N^o$, and to $T_N^o$ after conditioning on $(D_t,M_t,H_t)$, gives the expectations $\Pi\,\Omega_K$ and $\Pi\int K(x)\rho(x)\overline\psi(m+\varsigma x)\,dx$. In both cases, a second-order Taylor expansion shows that the first element of $\E[S_N^o]^{-1}\E[T_N^o]$ equals $a^{*}(m)+O(\varsigma^2)$, with $a^{*}(m)=\tau_{em}^{CME}(m)$ for EM and $\overline\psi(m)$ for CM. Moreover, because $T$ is fixed and $w_{it}^0\le1/c$, each entry of $S_N^o$ and $T_N^o$ has variance $O((N\varsigma)^{-1})$. Up to this point, Assumption~\ref{ass:cm-exch-main} has not been used; invoking it together with Proposition~\ref{prop:cm-id-main} and Equation~\eqref{eq:cm-aggregate-main} yields $\overline\psi(m)=\tau_{cm}^{CME}(m)$.

\emph{Feasible estimators.} Because $\widehat\delta_{it}=R_{it}+\xi_{it}$, the difference $\widehat T_N-T_N^o$ decomposes into two kernel averages over the treated cells: one of $w_{it}^0\rho_{it}\xi_{it}$ and one of $(\widehat w_{it}-w_{it}^0)\rho_{it}\widehat\delta_{it}$. For the first average, let $\zeta^*$ denote the least-squares parameter from Lemma~\ref{v4:lem:first-stage-limit}. The display in the proof of Lemma~\ref{v4:lem:gap-limit} writes $\xi_{it}$ as the model error $v^*_{it}=\epsilon_{it}$ of Equation~\eqref{eq:si-model-error} plus a term linear in the first-stage estimation error. The latter term contributes an $o_p(1)$ factor multiplying an $O_p(1)$ kernel average of $|\tilde Z_{it}-\bar Z_i^C|$. The model error $\epsilon_{it}$ does not vanish when $T$ is fixed. However, both $w_{it}^0$ and the kernel are functions of $(t,M_i,H_{it})$, and conditional on $\{D_{it}=1,M_i=u,H_{it}=h\}$, the model error has mean $b^H_t(u,h)$. For CM, once the bandwidth is sufficiently small, this mean is zero wherever the kernel puts positive weight, so the kernel average of $w^0_{it}\rho_{it}\epsilon_{it}$ has mean zero. For EM, the weight is one, and because $\sum_t\pi_tf_t(u)\,\E[\epsilon_t\mid D_t=1,M=u]=g(u)\bar b(u)$, the same average has mean $\int K(x)\rho(x)\,g(m+\varsigma x)\,\bar b(m+\varsigma x)\,dx$, which is zero once the bandwidth is sufficiently small. If instead $\bar b(u)=\bar b_0$ near $m$, this mean equals $\bar b_0$ times the first column of $\E[S_N^o]$, so the estimate at $m$ converges to $\tau_{em}^{CME}(m)+\bar b_0$. The same holds at $m'$ with the same $\bar b_0$, and the difference of the limits is $\tau_{em}^{CME}(m)-\tau_{em}^{CME}(m')$. In both cases, the summands are independent across units (or across clusters, after summing each cluster's summands). By Assumption~\ref{ass:kernel-regularity}(i), the Cauchy--Schwarz inequality over the fixed number of periods, and the bound $w^0_{it}\le1/c$, each unit's summand has second moment $O(\varsigma^{-1})$, so the kernel average has variance $O((N\varsigma)^{-1})$.

For the second average, treated cells with positive kernel weight satisfy $r_t\ge c$, and Assumption~\ref{ass:gps-estimation}(iii) implies that $\widehat r_t\ge c/2$ uniformly over these cells with probability approaching one. Together with the uniform consistency of $\widehat r_t$, this yields $\sup|\widehat w_{it}-w_{it}^0|\le(2/c^2)\sup|\widehat r_t-r_t|=o_p(1)$, which multiplies an $O_p(1)$ kernel average. The same bound gives $\widehat S_N-S_N^o=o_p(1)$, so parts~(a) and~(b) follow.

(c) Divide the numerator and denominator of Equation~\eqref{eq:cm-discrete-main} by $N$. With the true GPS and the response $R_{it}$ in place of the gap, the discrete case of Equation~\eqref{eq:gps-identity} gives the limits $\sum_t\pi_t\psi_t(m)$ and $\Pi$, respectively, whose ratio is $\overline\psi(m)=\tau_{cm}^{CME}(m)$. The imputation error and estimated GPS weights are handled as in part~(b), without the kernel.

(d) Without parallel trends given $H$, the kernel average of $w^0_{it}\rho_{it}\epsilon_{it}$ need not have mean zero. Applying Equation~\eqref{eq:gps-identity} to $\phi_t(u,h)=K_\varsigma(u-m)\rho\,b^H_t(u,h)$ shows that its mean adds $\Pi\int K(x)\rho(x)\bar\beta(m+\varsigma x)\,dx$ to the mean of $T_N^o$, where $\bar\beta(u)=\sum_t\omega_t^{cm}\E[b^H_t(u,H_t)\mid D_t=1]$. Consequently, the estimate at $m$ converges in probability to $\tau_{cm}^{CME}(m)+\bar\beta(m)$, and the same limit holds in part~(c) without the kernel. Under parallel bias given $H$, $b^H_t(u,h)$ is the same function of $(t,h)$ at every $u$ in the stated sets, so $\bar\beta(m)=\bar\beta(m')$ and the difference between the limits is $\tau_{cm}^{CME}(m)-\tau_{cm}^{CME}(m')$.
\end{proof}

\paragraph{Sensitivity analysis.} Consider the adjusted estimates of Section~\ref{sec:si-sensitivity}, and suppose that $\Delta_t(m,h;\eta)$ is bounded and twice continuously differentiable in $m$ on the trimmed support, with estimation error from estimated scales that is $o_p(1)$ uniformly on that support. Under the assumptions of Proposition~\ref{prop:cm-consistency}(b)---or part~(c) for a discrete moderator---without Assumption~\ref{ass:cm-exch-main}, repeating the proof with $q_t(u,h)-\Delta_t(u,h;\eta)$ in place of $q_t(u,h)$ yields $\widehat\tau_{cm}^{CME}(m;\eta)\pto\tau_{cm}^{CME}(m;\Delta_\eta)$, where $\Delta_\eta=\Delta(\cdot;\eta)$. In particular, when $\Delta_\eta$ is the selection-bias function of Equation~\eqref{eq:delta-main}, this limit is the CM target.
\subsubsection{Pretests and the bootstrap}\label{sec:si-pretest-theory}\label{sec:si-est-bootstrap}

\begin{rem}[The pre-period counterpart of each claim's condition]\label{v4:rem:pretest}
To construct the pre-period counterpart for the cohort-period DID (Section~\ref{sec:si-id-matched}), consider a treated cell type $(t,\ell)$ of group $m$ and two periods $t'\neq s'$ at which the path $\ell$ is untreated. Taking the two events $\mathcal A_1(t,s)$ and $\mathcal A_0(t,s)$ of Section~\ref{sec:si-id-matched} and replacing the outcomes with $Y_{t'}-Y_{s'}$ gives
\begin{equation}
\E\!\left[Y_{t'}-Y_{s'}\mid\mathcal A_1(t,s)\right]
-\E\!\left[Y_{t'}-Y_{s'}\mid\mathcal A_0(t,s)\right]
=b^{pre}_{t',s'}(m,\ell),
\label{v4:eq:pre-identity}
\end{equation}
the difference in untreated trends from $s'$ to $t'$ between the units compared in the main contrast. The comparison cells must also be untreated at $t'$ and $s'$. Exact matching on $\ell$ ensures this, whereas another comparison event (Remark~\ref{v4:rem:comparison-rules}) must be restricted to such cells, which alters the comparison units. No treatment-effect term appears in Equation~\eqref{v4:eq:pre-identity}, because the potential-outcome notation $Y_{it}(d,m)$ rules out anticipation and carryover. For the imputation estimator, the pre-period counterpart of parallel bias (Assumption~\ref{v4:ass:pb-main}) is the mean gap across the cells held out of the first stage. By the argument of Lemmas~\ref{v4:lem:gap-limit} and~\ref{v4:lem:first-stage-limit}, this mean converges to $\nu^{pre}(m)$, the average prediction error on those cells from the first-stage model fitted without them, provided each unit retains at least one untreated cell in the fit and the first stage remains identified.

These pre-period quantities are counterparts of the identifying conditions, not implications of them: a condition on treated cells restricts nothing before treatment, so a pre-period check informs it only through an auxiliary assumption linking pre-treatment and post-treatment biases. EM levels requires $\bar b(m)=0$—that is, $\nu(m)=0$ for the imputation estimator (Lemma~\ref{v4:lem:first-stage-limit})—so its counterpart is zero pre-period bias in each group separately. The EM contrast and the negative control require $\bar b(1)=\bar b(0)$—that is, $\nu(1)=\nu(0)$—so their counterpart is a zero \emph{difference} between the two groups' pre-period biases, with held-out cells weighted in the same way the contrast weights treated cells. For the negative control, which weights to the target group's strata, equal biases within those strata suffice. By contrast, a pooled pretest examines a weighted average of the two groups' biases, which can equal zero even when the two biases differ.
\end{rem}

The equivalence test of Section~\ref{sec:si-equivalence} sets its margin at half the estimated contrast, $|\widehat\tau|/2$, and treats that margin as known. Its null hypothesis, $|\mu|\ge|\tau|/2$, however, concerns the population average $\mu$ and population contrast $\tau\neq0$, and $\widehat\tau$ has sampling error of the same order as $\widehat\mu$. Treating the estimated margin as fixed therefore leads to over-rejection at one or both null boundaries. To see this, suppose $\tau>0$, and let $\sigma_\mu$, $\sigma_\tau$, and $\sigma_\mp$ denote the asymptotic standard deviations of the $\sqrt N$-scaled estimation errors for $\mu$, $\tau$, and $\mu\mp\tau/2$, respectively, with $\sigma_\mu,\sigma_-,\sigma_+>0$. At the boundary points $\mu=\tau/2$ and $\mu=-\tau/2$, the large-sample rejection rates are $\Phi(-z_{0.95}\sigma_\mu/\sigma_-)$ and $\Phi(-z_{0.95}\sigma_\mu/\sigma_+)$, respectively. Because $\sigma_-^2+\sigma_+^2=2\sigma_\mu^2+\sigma_\tau^2/2$, at least one of these two rates exceeds 5\% whenever $\sigma_\tau>0$. Holding $s=\mathrm{sign}(\widehat\tau)$ fixed across draws, we apply the two one-sided tests to $\widehat\mu-s\widehat\tau/2$ and $\widehat\mu+s\widehat\tau/2$, using the same resampled units or clusters for both estimates. For each fixed $\tau\neq0$, this paired bootstrap test has pointwise asymptotic level 5\% when both combinations have positive asymptotic variance.

We next state conditions under which the bootstrap of Section~\ref{sec:si-bootstrap-detail} is asymptotically valid. The asymptotic framework matches Proposition~\ref{prop:cons-main}: $T$ is fixed, the resampled units or clusters are independent and identically distributed, and their number $N$ grows. Under cluster resampling, $i$ indexes clusters and every sum over a unit's cells below runs over all cells in cluster $i$. Each result establishes inference for an estimator's probability limit, which is a functional of the data distribution; Proposition~\ref{prop:cons-main} gives sufficient conditions under which that limit equals the target. Proposition~\ref{prop:boot-discrete} covers group means of gaps, their contrasts, and inverse-GPS-weighted means. Proposition~\ref{prop:boot-kernel} covers kernel curves at a fixed interior point: the percentile interval achieves nominal coverage for the smoothed curve (the population local-linear fit at a shrinking reference bandwidth), achieves nominal coverage for the limit curve under undersmoothing, and undercovers the limit curve at the standard $N^{-1/5}$ rate whenever the curve's second derivative at that point is nonzero. Remark~\ref{rem:boot-scope} catalogs the cases not covered.

\paragraph{Notation.} Let $W_i$ collect everything observed for unit $i$ and let $N_i^\dagger$ denote the number of times unit $i$ is drawn, so that $(N_1^\dagger,\ldots,N_N^\dagger)$ follows a multinomial distribution with $N$ trials and equal probabilities, independent of the data. The operators $\Prb^\dagger$, $\E^\dagger$, and $\mathbb{V}^\dagger$ are taken over the bootstrap draw conditional on the data, and a dagger marks a statistic recomputed on the resampled panel. A sequence of recomputed statistics converges in distribution \emph{conditionally in probability} to a limit $Z$ if $\sup_f|\E^\dagger f(\cdot)-\E f(Z)|\pto0$, where the supremum runs over functions $f$ bounded by one with Lipschitz constant one; for a scalar normal limit with positive variance, this is equivalent to uniform convergence in probability of the conditional distribution function. For any recomputed statistic, $\op$ and $O_p$ refer to the joint distribution of the data and the bootstrap draw; adding an $\op$ term does not alter a conditional limit. For numbers $a_1,\ldots,a_N$,
\begin{equation}
\E^\dagger\Bigl[\frac1N\sum_iN_i^\dagger a_i\Bigr]=\frac1N\sum_ia_i,
\qquad
\mathbb{V}^\dagger\Bigl[\sum_i(N_i^\dagger-1)a_i\Bigr]=\sum_ia_i^2-\frac1N\Bigl(\sum_ia_i\Bigr)^2\le\sum_ia_i^2 .
\label{eq:boot-mult}
\end{equation}
For a treated cell, let $\check Y_{it}=Y_{it}-\bar Y_i^C$ and $\check Z_{it}=\tilde Z_{it}-\bar Z_i^C$ be deviations from unit $i$'s means over $\Cset_i$. Because $\widehat\alpha_i=\bar Y_i^C-\bar Z_i^{C\prime}\widehat{\zeta}$, the gap is linear in the first-stage estimate,
\begin{equation}
\widehat\delta_{it}=\check Y_{it}-\check Z_{it}'\widehat{\zeta},
\qquad
\delta_{it}=\check Y_{it}-\check Z_{it}'\zeta^*=R_{it}+\epsilon_{it},
\label{eq:boot-gap}
\end{equation}
where $\delta_{it}$ is the gap evaluated at the population least-squares parameter $\zeta^*$, by Equation~\eqref{eq:si-model-error}. With $q_i=\sum_{r\in\Cset_i}\ddot Z_{ir}\ddot Z_{ir}'$ and $s_i^{\zeta}=\sum_{r\in\Cset_i}\ddot Z_{ir}\epsilon_{ir}$, the first stage satisfies $\widehat{\zeta}-\zeta^*=\widehat Q^{-1}N^{-1}\sum_is_i^{\zeta}$ and $\E[s_i^{\zeta}]=0$. Each resampled copy receives its own unit fixed effect, so its demeaned variables $\ddot Z$, $\ddot Y$, $\check Y$, and $\check Z$ coincide with those of the original unit. Every recomputed statistic therefore equals the corresponding statistic on the original panel with unit $i$ weighted by $N_i^\dagger$: $\widehat Q^\dagger=N^{-1}\sum_iN_i^\dagger q_i$, $\widehat{\zeta}^\dagger=(\widehat Q^\dagger)^{-1}\widehat g^\dagger$, each copy's gap is $\check Y_{it}-\check Z_{it}'\widehat{\zeta}^\dagger$, and the GPS log-likelihood and every aggregate are $N_i^\dagger$-weighted sums.

\begin{lem}[The bootstrap for smooth estimating equations]\label{lem:boot-ee}
Let $W_1,\ldots,W_N$ be independent and identically distributed, $\Xi_0\in\mathbb{R}^k$, $\mathcal B$ an open ball around $\Xi_0$, and $\varphi(w;\Xi)\in\mathbb{R}^k$ measurable in $w$ and continuously differentiable in $\Xi$ on $\mathcal B$ with Jacobian $\dot\varphi(w;\Xi)$. Suppose (i) $\E\varphi(W;\Xi_0)=0$ and $V=\E[\varphi(W;\Xi_0)\varphi(W;\Xi_0)']$ is finite; (ii) $\E\sup_{\Xi\in\mathcal B}\|\dot\varphi(W;\Xi)\|^2<\infty$; (iii) $G=\E\dot\varphi(W;\Xi_0)$ is nonsingular; (iv) $\widehat{\Xi}$ is a measurable function of the data and $\widehat{\Xi}^\dagger$ is a measurable function of the data and the draw, $N^{-1}\sum_i\varphi(W_i;\widehat{\Xi})$ and $N^{-1}\sum_iN_i^\dagger\varphi(W_i;\widehat{\Xi}^\dagger)$ are $o_p(N^{-1/2})$ (as when both are exact roots with probability approaching one), and $\widehat{\Xi}\pto\Xi_0$, $\widehat{\Xi}^\dagger\pto\Xi_0$. Then
\begin{align}
\sqrt N(\widehat{\Xi}-\Xi_0)&=-G^{-1}N^{-1/2}\sum_i\varphi(W_i;\Xi_0)+\op,\nonumber\\
\sqrt N(\widehat{\Xi}^\dagger-\widehat{\Xi})&=-G^{-1}N^{-1/2}\sum_i(N_i^\dagger-1)\varphi(W_i;\Xi_0)+\op,
\label{eq:boot-linear}
\end{align}
the first converges in distribution to $\mathcal N(0,G^{-1}VG^{-1\prime})$, and the second converges to the same limit conditionally in probability. If $h$ is continuously differentiable near $\Xi_0$ with Jacobian $\dot h$ at $\Xi_0$, the same holds for $\sqrt N\{h(\widehat{\Xi})-h(\Xi_0)\}$ and $\sqrt N\{h(\widehat{\Xi}^\dagger)-h(\widehat{\Xi})\}$ with limit $\mathcal N(0,\dot hG^{-1}VG^{-1\prime}\dot h')$; the influence function of $h(\widehat{\Xi})$ is $-\dot hG^{-1}\varphi(W;\Xi_0)$.
\end{lem}

\begin{proof}
Write $\varphi_i(\Xi)=\varphi(W_i;\Xi)$, $L_i=\sup_{\mathcal B}\|\dot\varphi_i\|$, and $\omega_i(\rho)=\sup_{\|\Xi-\Xi_0\|\le\rho}\|\dot\varphi_i(\Xi)-\dot\varphi_i(\Xi_0)\|$ for $\rho$ small enough that the closed ball of radius $\rho$ lies in $\mathcal B$; by continuity, both suprema can be taken over a countable dense set and are therefore measurable. We write the argument for exact roots, since a residual of order $o_p(N^{-1/2})$ adds only an $\op$ term to each scaled expansion. Because $\omega_i(\rho)\le2L_i$ and $\omega_i(\rho)\to0$ as $\rho\to0$, dominated convergence gives $\E\omega(\rho)\to0$.

\emph{Sample.} On $\{\widehat{\Xi}\in\mathcal B\}$, the mean-value expansion along the line segment yields $0=N^{-1}\sum_i\varphi_i(\Xi_0)+\widehat G_N(\widehat{\Xi}-\Xi_0)$, where $\widehat G_N=N^{-1}\sum_i\int_0^1\dot\varphi_i(\Xi_0+s(\widehat{\Xi}-\Xi_0))\,ds$. On $\{\|\widehat{\Xi}-\Xi_0\|\le\rho\}$, $\|\widehat G_N-N^{-1}\sum_i\dot\varphi_i(\Xi_0)\|\le N^{-1}\sum_i\omega_i(\rho)\pto\E\omega(\rho)$, so $\widehat G_N\pto G$. The central limit theorem then yields the first line of Equation~\eqref{eq:boot-linear}.

\emph{Bootstrap.} On $\{\widehat{\Xi},\widehat{\Xi}^\dagger\in\mathcal B\}$, $0=N^{-1}\sum_iN_i^\dagger\varphi_i(\widehat{\Xi})+\widehat G_N^\dagger(\widehat{\Xi}^\dagger-\widehat{\Xi})$, where $\widehat G_N^\dagger=N^{-1}\sum_iN_i^\dagger\int_0^1\dot\varphi_i(\widehat{\Xi}+s(\widehat{\Xi}^\dagger-\widehat{\Xi}))\,ds$. First, $\widehat G_N^\dagger\pto G$: when both estimates lie within $\rho$ of $\Xi_0$, $\|\widehat G_N^\dagger-N^{-1}\sum_iN_i^\dagger\dot\varphi_i(\Xi_0)\|\le N^{-1}\sum_iN_i^\dagger\omega_i(\rho)$, a nonnegative variable with mean $\E\omega(\rho)$ because $N_i^\dagger$ is independent of the data with mean one; moreover, $N^{-1}\sum_i(N_i^\dagger-1)\dot\varphi_i(\Xi_0)$ has conditional mean zero and conditional variance $O_p(N^{-1})$ by Equation~\eqref{eq:boot-mult}. Second, because $\sum_i\varphi_i(\widehat{\Xi})=0$, we have $N^{-1/2}\sum_iN_i^\dagger\varphi_i(\widehat{\Xi})=N^{-1/2}\sum_i(N_i^\dagger-1)\varphi_i(\Xi_0)+r_N$ with $r_N=N^{-1/2}\sum_i(N_i^\dagger-1)\{\varphi_i(\widehat{\Xi})-\varphi_i(\Xi_0)\}$. Conditional on the data, $\widehat{\Xi}$ is fixed, so $r_N$ has mean zero and, by Equation~\eqref{eq:boot-mult}, $\E^\dagger\|r_N\|^2\le\|\widehat{\Xi}-\Xi_0\|^2N^{-1}\sum_iL_i^2=\op$; hence $r_N=\op$. Third, $N^{-1/2}\sum_i(N_i^\dagger-1)\varphi_i(\Xi_0)$ is $\sqrt N$ times the bootstrap mean of $\varphi_i(\Xi_0)$ minus their sample mean. Conditional on the data, it is the sum of the $N$ independent terms $N^{-1/2}\{\varphi_{I_b}(\Xi_0)-\bar\varphi_N\}$, where $I_1,\ldots,I_N$ are independent uniform draws from $\{1,\ldots,N\}$ and $\bar\varphi_N$ is the sample mean of $\varphi_i=\varphi_i(\Xi_0)$; the conditional covariance of this sum converges almost surely to $V$. The Lindeberg condition holds almost surely: because $\bar\varphi_N$ tends to zero, for large $N$ a term exceeds $\varepsilon$ in norm only if $\|\varphi_{I_b}\|>\varepsilon\sqrt N/2$, in which case $\|\varphi_{I_b}-\bar\varphi_N\|^2\le4\|\varphi_{I_b}\|^2$; for every $K$ and large $N$, $N^{-1}\sum_i\|\varphi_i\|^2\ind\{\|\varphi_i\|>\varepsilon\sqrt N/2\}\le N^{-1}\sum_i\|\varphi_i\|^2\ind\{\|\varphi_i\|>K\}$, whose limit is arbitrarily small for large $K$. Thus the sum converges conditionally to $\mathcal N(0,V)$, the classical bootstrap of a mean (\citealp[Theorem~2.2]{bickel1981}; \citealp[Theorem~23.4]{vandervaart1998}). Combining the three steps yields the second line of Equation~\eqref{eq:boot-linear}. For $h$, applying the mean-value expansion to $h(\widehat{\Xi}^\dagger)-h(\widehat{\Xi})$ and to $h(\widehat{\Xi})-h(\Xi_0)$ gives the stated limit and influence function.
\end{proof}

\begin{assum}[Bootstrap regularity]\label{ass:boot-regularity}
(i) The conditions of Lemma~\ref{v4:lem:first-stage-limit} hold, and $\E\sum_t\{Y_{it}^4+\|\tilde Z_{it}\|^4\}<\infty$. (ii) Each selection of treated cells that is averaged has positive probability, strata are finitely many, and the weights of the standardized estimator are $\widehat p^{\,*}_\kappa=w_\kappa(\widehat P)$, where $\widehat P$ collects the shares $\widehat P_{m\kappa}=N^{-1}\sum_i\sum_tD_{it}\ind\{M_i=m,\kappa_{it}=\kappa\}$ over the strata in which both groups have treated cells in the sample, and $w$ is continuously differentiable near the population value $P$; the target group's stratum shares, $w_\kappa=P_{1\kappa}/\sum_{\kappa'}P_{1\kappa'}$, are of this form. (iii) For the inverse-GPS-weighted mean of a discrete moderator: Assumption~\ref{ass:cm-pos-main} holds at the moderator values used; the GPS is the multinomial logit of Assumption~\ref{ass:gps-estimation}(ii), fitted by maximum likelihood on the treated cells; its regressors $x_{it}=(1,\tbasis(t)',H_{it}')'$ are bounded; and its information matrix $\mathcal I_\vartheta=\E\sum_tD_t\{\operatorname{diag}(r_t)-r_tr_t'\}\otimes x_tx_t'$ is nonsingular, where $r_t$ stacks $r_t(k\mid H_t)$ over $k=1,\ldots,J$. With clusters, $Q$, $\Pi$, $\mathcal I_\vartheta$, and the probabilities and expectations defined next are per cluster, of sums over the cluster's cells; $\pi_t$ is then the expected number of a cluster's treated cells in period $t$.
\end{assum}

To state the influence functions for discrete-moderator estimators, let $A^j_{it}\in\{0,1\}$ be a selection rule as in Lemma~\ref{v4:lem:gap-limit}, such as $\ind\{M_i=m\}$ or $\ind\{M_i=m,\kappa_{it}=\kappa\}$. Write $P_j=\E\sum_tA^j_tD_t$, $\bar\delta_j$ for the mean gap over the selected treated cells, $\bar\delta_j^\infty=P_j^{-1}\E\sum_tA^j_tD_t\delta_t$ for its probability limit—the mean of $R_{it}+\epsilon_{it}$ over those cells (Lemmas~\ref{v4:lem:gap-limit} and~\ref{v4:lem:first-stage-limit})—and $\Lambda_j=\E\sum_tA^j_tD_t\check Z_t$. For $A^j=\ind\{M=m\}$, $\bar\delta_j=\widehat\tau_{em}^{CME}(m)$ and $\bar\delta_j^\infty=\tau_{em}^{CME}(m)+\bar b(m)$. For the inverse-GPS-weighted group mean \eqref{eq:cm-discrete-main}, write $\Pi=\sum_t\pi_t$, $c_m^\infty=\Pi^{-1}\E\sum_tD_t\ind\{M=m\}\delta_t/r_t(m\mid H_t)$ for its probability limit, $s_i^\vartheta$ for unit $i$'s logit score at the true parameter, $\Lambda^{cm}_m=\E\sum_tD_t\ind\{M=m\}\check Z_t/r_t(m\mid H_t)$, and
\[
\Gamma_m=-\E\sum_tD_t\ind\{M=m\}\frac{\delta_t-c_m^\infty}{r_t(m\mid H_t)}\Bigl[\bigl(\ind\{k=m\}-r_t(k\mid H_t)\bigr)x_t\Bigr]_{k=1,\ldots,J},
\]
the derivative of the weighted sum with respect to the logit parameter. In the notation of the proof of Proposition~\ref{prop:cm-consistency}(d), this limit equals $\overline\psi(m)+\bar\beta(m)$, where $\overline\psi(m)$ equals $\tau_{cm}^{CME}(m)$ under exchangeability (Assumption~\ref{ass:cm-exch-main}, which is not assumed here) and the weighted bias $\bar\beta(m)$ equals zero under conditional parallel trends given $H_t$.

\begin{prop}[The bootstrap for group means of gaps, contrasts, and inverse-GPS-weighted means]\label{prop:boot-discrete}
Let Assumption~\ref{ass:boot-regularity}(i)--(ii) hold.
\begin{enumerate}[label=(\alph*),leftmargin=2em,itemsep=2pt,topsep=2pt]
\item \emph{Group means.} For each selection rule, $\sqrt N(\bar\delta_j-\bar\delta_j^\infty)=N^{-1/2}\sum_i\mathrm{IF}_j(W_i)+\op$ with
\begin{equation}
\mathrm{IF}_j(W_i)=\frac{1}{P_j}\Bigl\{\sum_tA^j_{it}D_{it}\bigl(\delta_{it}-\bar\delta_j^\infty\bigr)-\Lambda_j'Q^{-1}\sum_{r\in\Cset_i}\ddot Z_{ir}\epsilon_{ir}\Bigr\},
\label{eq:boot-if-mean}
\end{equation}
jointly over finitely many rules, so $\sqrt N(\bar\delta-\bar\delta^\infty)$ converges in distribution to $\mathcal N(0,\E[\mathrm{IF}\,\mathrm{IF}'])$, and $\sqrt N(\bar\delta^\dagger-\bar\delta)$ converges to the same limit conditionally in probability. The same holds for every continuously differentiable function of the mean gaps and the shares $\widehat P$: the overall contrast $\widehat\tau_{em}^{CME}(1,0)$, with influence function $\mathrm{IF}_1-\mathrm{IF}_0$, the standardized contrast $\widehat\tau_{em}^{std}$, and its weighting by the target group's stratum shares for the negative control. The influence function of $\widehat\tau_{em}^{std}$ is
\begin{equation}
\sum_\kappa p^*_\kappa\bigl(\mathrm{IF}_{1\kappa}-\mathrm{IF}_{0\kappa}\bigr)
+\sum_\kappa\bigl(\bar\delta^\infty_{1\kappa}-\bar\delta^\infty_{0\kappa}\bigr)\sum_{m',\kappa'}\frac{\partial w_\kappa}{\partial P_{m'\kappa'}}\Bigl\{\sum_tD_t\ind\{M=m',\kappa_t=\kappa'\}-P_{m'\kappa'}\Bigr\}.
\label{eq:boot-if-std}
\end{equation}
\item \emph{Inverse-GPS-weighted means.} Under Assumption~\ref{ass:boot-regularity}(iii) as well, $\sqrt N\{\widehat\tau_{cm}^{CME}(m)-c_m^\infty\}=N^{-1/2}\sum_i\mathrm{IF}^{cm}_m(W_i)+\op$ with
\begin{equation}
\mathrm{IF}^{cm}_m(W_i)=\frac1\Pi\Bigl\{\sum_tD_{it}\ind\{M_i=m\}\frac{\delta_{it}-c_m^\infty}{r_t(m\mid H_{it})}-\Lambda^{cm\prime}_mQ^{-1}\sum_{r\in\Cset_i}\ddot Z_{ir}\epsilon_{ir}+\Gamma_m'\mathcal I_\vartheta^{-1}s_i^\vartheta\Bigr\},
\label{eq:boot-if-cm}
\end{equation}
jointly over the moderator values used and with (a), and $\sqrt N\{\widehat\tau_{cm}^{CME\dagger}(m)-\widehat\tau_{cm}^{CME}(m)\}$ converges to the same normal limit conditionally in probability. The same holds for the difference of two such means, with the difference of their influence functions.
\item \emph{Intervals.} Let $\widehat\tau$ be a scalar estimator in (a) or (b), $\tau^\infty$ its limit, and suppose its influence function has variance $\sigma^2>0$. For $\iota\in(0,1)$, the percentile interval, from the $\iota/2$ to the $1-\iota/2$ quantile of the distribution of $\widehat\tau^\dagger$ given the data, contains $\tau^\infty$ with probability tending to $1-\iota$. It contains the estimand with that probability whenever $\tau^\infty$ equals the estimand. Proposition~\ref{prop:cons-main} gives sufficient conditions: $\bar b(m)=0$ for a level, $\bar b(1)=\bar b(0)$ for the overall contrast, and, for CM, exchangeability with conditional parallel trends given $H_t$. If $\tau^\infty$ differs from the estimand, the probability that the interval contains the estimand tends to zero, because both of its endpoints converge to $\tau^\infty$.
\end{enumerate}
\end{prop}

\begin{proof}
(a) Stack $\Xi=(\zeta,(\bar\delta_j,P_j)_j)$ and $\varphi=(\varphi^{\zeta},(\varphi^{\delta_j},\varphi^{P_j})_j)$ with $\varphi^{\zeta}=\sum_{r\in\Cset}\ddot Z_r(\ddot Y_r-\ddot Z_r'\zeta)$, $\varphi^{\delta_j}=\sum_tA^j_tD_t(\check Y_t-\check Z_t'\zeta-\bar\delta_j)$, and $\varphi^{P_j}=\sum_tA^j_tD_t-P_j$. By Equation~\eqref{eq:boot-gap}, the sample root is $(\widehat{\zeta},\bar\delta_j,\widehat P_j)$, the weighted root is its recomputed bootstrap value, and the population root is $(\zeta^*,\bar\delta_j^\infty,P_j)$. We verify the conditions of Lemma~\ref{lem:boot-ee}. Because $\varphi$ is affine in $\Xi$, its Jacobian is constant, with blocks $-q$, $-\sum_tA^j_tD_t\check Z_t'$, $-\sum_tA^j_tD_t$, and $-1$, all of which are square integrable by Assumption~\ref{ass:boot-regularity}(i); the same moment conditions make $V$ finite, since $\varphi^{\zeta}(\zeta^*)=s^{\zeta}$. The expected Jacobian $G$ is block lower triangular with diagonal blocks $-Q$, $-P_j$, and $-1$, and is therefore nonsingular. Consistency of the sample root follows from Lemmas~\ref{v4:lem:gap-limit} and~\ref{v4:lem:first-stage-limit}. For the weighted root, Equation~\eqref{eq:boot-mult} gives $\widehat Q^\dagger-\widehat Q=O_p(N^{-1/2})$ and the same rate for every other weighted mean, so $\widehat Q^\dagger$ is nonsingular with probability approaching one and the weighted root converges in probability to the population root. Solving $-G^{-1}\varphi$ block by block gives $Q^{-1}s^{\zeta}$ for $\zeta$ and Equation~\eqref{eq:boot-if-mean} for $\bar\delta_j$. For the standardized contrast, a cell with positive probability is nonempty with probability approaching one in both the sample and the resampled panel, while a cell with probability zero is always empty. With probability approaching one, both therefore use the population set of strata in which both groups have treated cells, so the estimator is a fixed continuously differentiable function of the roots for the rules $\ind\{M=m,\kappa_t=\kappa\}$; Equation~\eqref{eq:boot-if-std} is its derivative. With the target group's shares, that set must contain every stratum with target-group treated cells, which is the support condition of Proposition~\ref{v4:prop:nc-main}.

(b) Augment the system with the logit parameter $\vartheta$, its score $\varphi^\vartheta=\sum_tD_t[(\ind\{M=k\}-r_t(k\mid H_t;\vartheta))x_t]_k$, and $c_m$ with $\varphi^{c_m}=\sum_tD_t\ind\{M=m\}(\check Y_t-\check Z_t'\zeta-c_m)/r_t(m\mid H_t;\vartheta)$, whose sample root is Equation~\eqref{eq:cm-discrete-main}. Let $\|x_{it}\|\le C_x$. For $\|\vartheta-\vartheta_0\|\le\rho$, every logit index shifts by at most $C_x\rho$, so $1/r_t(m\mid h;\vartheta)\le e^{2C_x\rho}/c$ with $c$ the bound of Assumption~\ref{ass:cm-pos-main}, and $\partial(1/r_t(m))/\partial\vartheta_k=-(\ind\{k=m\}-r_t(k))x/r_t(m)$ is bounded on this ball. Hence $\varphi$ is continuously differentiable on a ball around the population root, with a Jacobian bounded by $\|q\|$ plus a constant times $1+\sum_tD_t(|\check Y_t|+\|\check Z_t\|)$, which is square integrable. The matrix $G$ is block lower triangular in $(\zeta,\vartheta,c_m)$ with diagonal blocks $-Q$, $-\mathcal I_\vartheta$, and $-\E\sum_tD_t\ind\{M=m\}/r_t(m\mid H_t)=-\Pi$ by Equation~\eqref{eq:gps-identity}. For the resampled panel, the weighted log-likelihood $\ell^\dagger_N(\vartheta)=N^{-1}\sum_iN_i^\dagger\ell_i(\vartheta)$, where $\ell_i$ is the log-likelihood of unit $i$'s treated cells, is concave and twice continuously differentiable. Because the regressors are bounded and each unit or cluster has a bounded number of cells, its Hessian is Lipschitz in $\vartheta$ with a fixed constant; by Equation~\eqref{eq:boot-mult}, its score at $\vartheta_0$ is $\op$ and its Hessian at $\vartheta_0$ converges in probability to $-\mathcal I_\vartheta$. Setting $\lambda$ to half the smallest eigenvalue of $\mathcal I_\vartheta$, there is a fixed $\rho_0>0$ such that, for every $\rho\le\rho_0$, with probability approaching one $-\partial^2\ell^\dagger_N\ge\lambda I$ on the ball of radius $\rho$ and $\|\partial\ell^\dagger_N(\vartheta_0)\|<\lambda\rho/2$. It follows that $\ell^\dagger_N(\vartheta)<\ell^\dagger_N(\vartheta_0)$ on the sphere of radius $\rho$, so $\ell^\dagger_N$ attains a maximizer inside the ball, which by concavity is its unique global maximizer: $\widehat\vartheta^\dagger$ exists, solves the weighted score equation, and lies within $\rho$ of $\vartheta_0$. Hence $\widehat\vartheta^\dagger\pto\vartheta_0$; the same argument with unit weights yields $\widehat\vartheta\pto\vartheta_0$. The estimate \eqref{eq:cm-discrete-main} and its recomputed bootstrap value are ratios of means (weighted by $N_i^\dagger$ in the resampled panel) of terms that are Lipschitz in $(\zeta,\vartheta)$ near $(\zeta^*,\vartheta_0)$ with integrable constants. At $(\zeta^*,\vartheta_0)$, the numerator and denominator means converge in probability to $\Pi c_m^\infty$ and $\Pi>0$, respectively, by the law of large numbers and Equations~\eqref{eq:boot-mult} and~\eqref{eq:gps-identity}. Both ratios therefore converge in probability to $c_m^\infty$. Lemma~\ref{lem:boot-ee} applies, and solving $-G^{-1}\varphi$ gives $\mathcal I_\vartheta^{-1}s^\vartheta$ for $\vartheta$ and Equation~\eqref{eq:boot-if-cm} for $c_m$.

(c) Let $q^\dagger_p$ be the $p$-quantile of $\widehat\tau^\dagger$ given the data. Uniform convergence of the conditional distribution function of $\sqrt N(\widehat\tau^\dagger-\widehat\tau)$ to that of $\mathcal N(0,\sigma^2)$ gives $\sqrt N(q^\dagger_p-\widehat\tau)\pto\sigma z_p$, where $z_p$ is the standard normal quantile. Therefore $\Prb(q^\dagger_{\iota/2}\le\tau^\infty\le q^\dagger_{1-\iota/2})=\Prb\{\sqrt N(q^\dagger_{\iota/2}-\widehat\tau)\le-\sqrt N(\widehat\tau-\tau^\infty)\le\sqrt N(q^\dagger_{1-\iota/2}-\widehat\tau)\}\to1-\iota$ by the symmetry of the normal limit.
\end{proof}

The second term in Equation~\eqref{eq:boot-if-mean} captures first-stage estimation uncertainty from the untreated cells used to estimate period effects and covariate coefficients, and the third term in Equation~\eqref{eq:boot-if-cm} captures estimation uncertainty from the GPS model. Either term can alter the first-order asymptotic variance, although a term can also cancel—as the GPS term does when the GPS model includes only an intercept. A bootstrap that holds the first stage or the GPS model fixed across draws omits that step's influence-function contribution, which is why every estimation step is rerun in each draw.

Proposition~\ref{prop:boot-discrete} covers continuously differentiable functions of the means, so functions with a kink at the limit—such as an absolute value at zero—are excluded. The same proof extends to three additional cases, each under a corresponding condition. First, the selection rule may be replaced by any real-valued weight that is a function of $(t,\vect D_i,M_i,\vect X_i)$ with finite fourth moments, provided every normalizing denominator has a nonzero limit. In particular, the least-squares slope of the gaps on the moderator is a function of such weighted means and is covered whenever the moderator has a finite fourth moment and positive variance among treated cells. Second, for the mean gap across cells held out of the first stage (Remark~\ref{v4:rem:pretest}), let the held-out cells be selected by a prespecified rule depending only on a unit's own record that selects cells with positive probability in every reported group. Form $q_i$, $\bar Y_i^C$, $\bar Z_i^C$, and the population least-squares parameter $\zeta^*$ from the untreated cells retained in the fit, and replace $A^j_{it}D_{it}$ with the indicator of a held-out cell; the result then applies provided each unit with a held-out cell retains an untreated cell in the fit and $Q$ remains nonsingular. Third, the difference between two first-stage specifications—such as common minus moderator-specific period fixed effects—is covered by stacking both first stages when each satisfies the moment and rank conditions of Assumption~\ref{ass:boot-regularity}(i). Each specification has its own probability limit (Proposition~\ref{v4:prop:period-effects}), the bootstrap is paired because both are recomputed on the same draw, and part~(c) applies to the difference whenever its influence function has positive variance. More generally, Lemma~\ref{lem:boot-ee} covers any estimator that is a continuously differentiable function of finitely many means of unit-level terms with finite second moments.

For a continuous moderator, we retain the notation of the proof of Proposition~\ref{prop:cm-consistency}: $\rho(x)=(1,x)'$, $\rho_i=\rho((M_i-m)/\varsigma)$, and $w^0_{it}$ denotes the weight evaluated at the true GPS (equal to one for EM). For a deterministic bandwidth $\varsigma=\varsigma_N$, define the unit-level terms
\[
\mathsf S_{Ni}=\sum_tD_{it}w^0_{it}K_\varsigma(M_i-m)\rho_i\rho_i',\qquad
\mathsf T_{Ni}=\sum_tD_{it}w^0_{it}K_\varsigma(M_i-m)\rho_i\delta_{it},\qquad
\mathsf U_{Ni}=\mathsf T_{Ni}-\mathsf S_{Ni}\mathsf a_\varsigma,
\]
with $\mathsf a_\varsigma=(\E\mathsf S_{N})^{-1}\E\mathsf T_{N}$, so that $\E\mathsf U_{N}=0$. The first element of $\mathsf a_\varsigma$, written $a_\varsigma(m)$, is the \emph{smoothed curve}: the population local-linear fit at bandwidth $\varsigma$. The \emph{limit curve} is $a^\infty(u)=\tau_{em}^{CME}(u)+\bar b(u)$ for EM and $a^\infty(u)=\overline\psi(u)+\bar\beta(u)$ for CM, matching the probability limits in Proposition~\ref{prop:cm-consistency}. For EM, $a^\infty$ equals the target curve under parallel trends and equals the target curve plus a constant under parallel bias on the neighborhoods used there; for CM, the same holds conditional on $H_t$ once exchangeability (Assumption~\ref{ass:cm-exch-main}) identifies $\overline\psi$ as the CM curve. The results below apply to the exact local-linear estimator \eqref{eq:em-estimator-main}.

\begin{assum}[Kernel bootstrap]\label{ass:boot-kernel}
Assumptions~\ref{ass:boot-regularity}(i) and~\ref{ass:kernel-regularity} hold at an interior point $m$, and: (i) $a^\infty(u)$ has two continuous derivatives near $m$. (ii) $K$ has support $[-L,L]$, and $\E\sum_tD_t\ind\{|M-m|\le2L\varsigma\}(1+|\delta_t|^4+\|\check Z_t\|^2)=O(\varsigma)$ as $\varsigma\to0$, the sum running over a unit's cells (a cluster's, with clusters); this holds when $M_i$ has a bounded density near $m$ and the fourth moment of $\delta_{it}$ and the second moment of $\check Z_{it}$ given $\{D_{it}=1,M_i=u\}$ are bounded for $u$ near $m$. (iii) $\Sigma_{\mathsf U}=\lim\varsigma\,\E[\mathsf U_N\mathsf U_N']$ exists and $V(m)=e_1'S_0^{-1}\Sigma_{\mathsf U}S_0^{-1}e_1>0$, where $e_1=(1,0)'$ and $S_0=\lim\E\mathsf S_N$, equal to $g(m)\Omega_K$ for EM and $\Pi\,\Omega_K$ for CM. (iv) $K$ is Lipschitz, and the bandwidths used in the sample and in each draw satisfy $\widehat\varsigma/\varsigma_N-1=O_p(N^{-1/2})$ and $\widehat\varsigma^\dagger/\varsigma_N-1=O_p(N^{-1/2})$ for a deterministic sequence with $\varsigma_N\to0$ and $N\varsigma_N\to\infty$; a rule equal to a constant times the standard deviation of the moderator among treated cells times $n^{-a}$, with $n$ their number and $0<a<1$, recomputed in each draw, is of this form when the moderator has a finite fourth moment and a positive variance among treated cells. (v) For CM: $H_{it}$ is bounded; the GPS is a correctly specified parametric model whose estimates in the sample and in each draw are within $O_p(N^{-1/2})$ of the true parameter; and for $u$ near $m$ and $h\in\Hset_t$, $r_t(u\mid h)\ge c$ and $1/r_t(u\mid h;\vartheta)$ is Lipschitz in $\vartheta$ near the true value, uniformly. The normal model of Assumption~\ref{ass:gps-estimation}(i) satisfies (v) when $H_{it}$ is bounded, its design has full rank, and the moderator has finite fourth moments among treated cells, by Lemma~\ref{lem:boot-ee}.
\end{assum}

\begin{prop}[The bootstrap for kernel curves]\label{prop:boot-kernel}
Let Assumption~\ref{ass:boot-kernel} hold, and let $\widehat a(m)$ be the kernel estimate \eqref{eq:em-estimator-main} and $\widehat a^\dagger(m)$ its recomputed value.
\begin{enumerate}[label=(\alph*),leftmargin=2em,itemsep=2pt,topsep=2pt]
\item $\sqrt{N\varsigma_N}\{\widehat a(m)-a_\varsigma(m)\}$ converges in distribution to $\mathcal N(0,V(m))$, and $\sqrt{N\varsigma_N}\{\widehat a^\dagger(m)-\widehat a(m)\}$ converges to the same limit conditionally in probability.
\item $a_\varsigma(m)-a^\infty(m)=\tfrac12\varsigma^2\mu_2(K)\,a^{\infty\prime\prime}(m)+o(\varsigma^2)$, with $\mu_2(K)=\int x^2K(x)\,dx$.
\item The percentile interval of Proposition~\ref{prop:boot-discrete}(c) contains the smoothed curve $a_\varsigma(m)$ with probability tending to $1-\iota$. If $N\varsigma_N^5\to C\in[0,\infty)$, it contains the limit curve $a^\infty(m)$ with probability tending to
\begin{equation}
\Phi\bigl(z_{1-\iota/2}-\mathcal B/\sqrt{V(m)}\bigr)-\Phi\bigl(-z_{1-\iota/2}-\mathcal B/\sqrt{V(m)}\bigr),
\qquad
\mathcal B=\tfrac12\sqrt C\,\mu_2(K)\,a^{\infty\prime\prime}(m),
\label{eq:boot-kernel-coverage}
\end{equation}
where $\Phi$ is the standard normal distribution function. This equals $1-\iota$ if $C=0$ (undersmoothing) or if $a^{\infty\prime\prime}(m)=0$, and is strictly smaller otherwise.
\item Part (a) holds jointly at finitely many interior points when the joint limit covariance exists. For the difference of the estimates at two points, (c) holds with $V(m)$ replaced by the limit variance of the difference, provided it is positive, and $\mathcal B$ replaced by the difference of its values at the two points.
\end{enumerate}
\end{prop}

\begin{proof}
\emph{Reduction.} Let $\bar{\mathsf S}_N$, $\bar{\mathsf T}_N$, and $\bar{\mathsf U}_N$ be the sample means of $\mathsf S_{Ni}$, $\mathsf T_{Ni}$, and $\mathsf U_{Ni}$. The moments $\widehat S_N$ and $\widehat T_N$ from the proof of Proposition~\ref{prop:cm-consistency} differ from them in the bandwidth, the weights, and the gaps, and each replacement costs $O_p(N^{-1/2})$. For the bandwidth, $F(x)=K(x)\rho(x)\rho(x)'$ is Lipschitz with support $[-L,L]$, so for $\varsigma'=\varsigma(1+\varepsilon)$ with $|\varepsilon|\le1/2$, $\|F(v/\varsigma')/\varsigma'-F(v/\varsigma)/\varsigma\|\le C|\varepsilon|\varsigma^{-1}\ind\{|v|\le2L\varsigma\}$. By Assumption~\ref{ass:boot-kernel}(ii), the averages of $\varsigma^{-1}\sum_tD_{it}\ind\{|M_i-m|\le2L\varsigma\}(1+|\delta_{it}|+\|\check Z_{it}\|)$—which bound those with $\widehat\delta_{it}$ once $\|\widehat{\zeta}-\zeta^*\|\le1$—are $O_p(1)$; with clusters, the indicator refers to the cell's own unit. For the weights, $|\widehat w_{it}-w^0_{it}|\le C\|\widehat\vartheta-\vartheta_0\|$ on the window by (v). For the gaps, $\widehat\delta_{it}-\delta_{it}=-\check Z_{it}'(\widehat{\zeta}-\zeta^*)$ by Equation~\eqref{eq:boot-gap}, and the kernel average of $\|\check Z_{it}\|$ is $O_p(1)$. Since $\E\mathsf S_N\to S_0$ and $\mathbb{V}[\bar{\mathsf S}_N]=O((N\varsigma)^{-1})$, we obtain $\widehat S_N\pto S_0$ and
\begin{equation}
\widehat S_N^{-1}\widehat T_N-\mathsf a_\varsigma=\widehat S_N^{-1}\bar{\mathsf U}_N+O_p(N^{-1/2}).
\label{eq:boot-kernel-reduction}
\end{equation}
The same reduction holds in the resampled panel, with $N_i^\dagger$-weighted means replacing sample means. Specifically, Lemma~\ref{lem:boot-ee} gives $\widehat{\zeta}^\dagger-\zeta^*=O_p(N^{-1/2})$, while parts~(iv) and~(v) give the same rate for the bandwidth and the GPS. Once $\|\widehat{\zeta}^\dagger-\zeta^*\|\le1$, the recomputed GPS parameter lies in a fixed neighborhood of the true value, and $|\widehat\varsigma^\dagger/\varsigma_N-1|\le1/2$, each remainder term is bounded by a nonnegative function of the data alone whose $N_i^\dagger$-weighted average has the same mean as its sample average.

(a) For each $N$, the variables $\mathsf U_{Ni}$ are independent and identically distributed with mean zero, $\varsigma\,\E[\mathsf U_N\mathsf U_N']\to\Sigma_{\mathsf U}$, and $\sum_i\E\|(\varsigma/N)^{1/2}\mathsf U_{Ni}\|^4=N^{-1}\varsigma^2\,\E\|\mathsf U_N\|^4=O((N\varsigma)^{-1})$ by (ii). Lyapunov's central limit theorem gives $\sqrt{N\varsigma}\,\bar{\mathsf U}_N\to\mathcal N(0,\Sigma_{\mathsf U})$ in distribution, and the remainder of Equation~\eqref{eq:boot-kernel-reduction} is $O_p(\sqrt\varsigma)$ after scaling. For the resampled panel, subtracting Equation~\eqref{eq:boot-kernel-reduction} from its weighted counterpart yields
\[
\widehat a^\dagger(m)-\widehat a(m)=e_1'(\widehat S_N^\dagger)^{-1}\frac1N\sum_i(N_i^\dagger-1)\mathsf U_{Ni}+e_1'\bigl\{(\widehat S_N^\dagger)^{-1}-\widehat S_N^{-1}\bigr\}\bar{\mathsf U}_N+O_p(N^{-1/2}).
\]
By Equation~\eqref{eq:boot-mult}, $\widehat S_N^\dagger-\widehat S_N\pto0$, so the second term is $o_p((N\varsigma)^{-1/2})$. Conditional on the data, $\sqrt{N\varsigma}\,N^{-1}\sum_i(N_i^\dagger-1)\mathsf U_{Ni}$ is a sum of $N$ independent draws from the empirical distribution of $(\varsigma/N)^{1/2}(\mathsf U_{Ni}-\bar{\mathsf U}_N)$. Its conditional covariance converges in probability to $\Sigma_{\mathsf U}$, because $\varsigma N^{-1}\sum_i\mathsf U_{Ni}\mathsf U_{Ni}'$ has mean tending to $\Sigma_{\mathsf U}$ and variance $O((N\varsigma)^{-1})$, and its conditional Lyapunov sum is at most $16\varsigma^2N^{-2}\sum_i\|\mathsf U_{Ni}\|^4$, which has mean $O((N\varsigma)^{-1})$. Along any subsequence there is a further subsequence on which both converge almost surely, and on that subsequence the Lindeberg--Feller theorem gives conditional convergence to $\mathcal N(0,\Sigma_{\mathsf U})$; hence the convergence holds conditionally in probability.

(b) Setting $\mathsf g=g$ for EM and $\mathsf g=\Pi$ for CM, the expectations in the proof of Proposition~\ref{prop:cm-consistency} (with $\delta_{it}$ in place of $R_{it}$) yield $\E\mathsf T_N-\E\mathsf S_N\,(a^\infty(m),\varsigma a^{\infty\prime}(m))'=\int K(x)\rho(x)\{a^\infty(m+\varsigma x)-a^\infty(m)-\varsigma xa^{\infty\prime}(m)\}\mathsf g(m+\varsigma x)\,dx=\tfrac12\varsigma^2a^{\infty\prime\prime}(m)\mathsf g(m)(\mu_2(K),0)'+o(\varsigma^2)$ by the symmetry of $K$, together with $\E\mathsf S_N\to\mathsf g(m)\operatorname{diag}(1,\mu_2(K))$.

(c) As in Proposition~\ref{prop:boot-discrete}(c), $\sqrt{N\varsigma}(q^\dagger_p-\widehat a(m))\pto\sqrt{V(m)}z_p$, so the interval contains a point $a$ with the probability that $-\sqrt{N\varsigma}(\widehat a(m)-a)$ lies between $\pm\sqrt{V(m)}z_{1-\iota/2}$, up to $o(1)$. For $a=a_\varsigma(m)$, the limit is $1-\iota$ by (a). For $a=a^\infty(m)$, parts~(a) and~(b) give $\sqrt{N\varsigma}(\widehat a(m)-a^\infty(m))\to\mathcal N(\mathcal B,V(m))$ in distribution, yielding Equation~\eqref{eq:boot-kernel-coverage}; a unit-variance normal random variable places less mass on $[-z,z]$ the farther its mean is from zero.

(d) Stacking the $\mathsf U_{Ni}$ across the evaluation points and applying the Cram\'er--Wold device shows that the difference is asymptotically normal around the difference of the smoothed curves, after which the argument of (c) applies whenever the limit variance is positive.
\end{proof}

Proposition~\ref{prop:boot-kernel} has three implications for inference on kernel curves. First, a bandwidth proportional to $N^{-1/5}$ yields $C>0$: the bootstrap band achieves nominal pointwise coverage for the smoothed curve, but it undercovers the limit curve at every point where that curve's second derivative is not zero. Choosing a smaller-order bandwidth—such as one proportional to $N^{-1/3}$—restores nominal coverage at the cost of a wider band. Second, if the limit curve is linear on a neighborhood of $m$, smoothing bias vanishes and the interval achieves nominal pointwise coverage at any bandwidth rate permitted by Assumption~\ref{ass:boot-kernel}. The pre-treatment counterparts of parallel trends (a curve identically equal to zero) and parallel bias (a flat curve) are linear in this sense, although this guarantee is pointwise rather than uniform over the entire curve.

Third, suppose the bandwidth is held fixed across both $N$ and bootstrap draws. Then $\widehat S_N$ and $\widehat T_N$ are ordinary means of unit-level terms, and the kernel estimate is a continuously differentiable function of the roots of the stacked estimating equations for the first stage, the GPS parameter, and these two means. Lemma~\ref{lem:boot-ee} then applies at the $\sqrt N$ rate, targeting the population local-linear fit at that fixed bandwidth, provided the stacked equations satisfy its regularity conditions over the entire kernel window: $\E\mathsf S_N$ must be nonsingular and the stacked equations must have finite second moments. For CM, the GPS estimator must also solve a smooth estimating equation with a nonsingular Jacobian (as in the normal model fitted by least squares), and the derivatives of the weighted equations—the derivative of the inverse weight with respect to the GPS parameter, alone and multiplied by the gap, together with the weight multiplied by $\check Z_{it}$—must admit square-integrable envelopes. Under these conditions, the percentile interval achieves nominal coverage for the fixed-bandwidth target whenever the resulting influence function has positive variance. Unlike the shrinking-bandwidth regime, where first-stage and GPS estimation errors vanish in the limit, both steps can contribute to the first-order variance when the bandwidth is fixed.

\begin{rem}[Intervals from bootstrap standard errors]\label{rem:boot-se}
Some intervals use the estimate plus or minus $z_{1-\iota/2}$ bootstrap standard errors in place of percentiles. Let $\widehat\tau$ be a scalar estimator as in Proposition~\ref{prop:boot-discrete}(c) whose influence function has variance $\sigma^2>0$. With the exact bootstrap standard deviation, such an interval is at worst conservative in large samples, because convergence of the bootstrap distribution bounds its variance from below \citep{hahn2021}. With a fixed number $B\ge2$ of bootstrap draws, as in the simulations of Section~\ref{sec:si-simulation}, no convergence of variances is needed: by Proposition~\ref{prop:boot-discrete}, $\sqrt N(\widehat\tau-\tau^\infty)$ and the $B$ conditionally independent values of $T^\dagger=\sqrt N(\widehat\tau^\dagger-\widehat\tau)$ converge jointly to $B+1$ independent $\mathcal N(0,\sigma^2)$ variables. Because the sample standard deviation of the $B$ draws (with divisor $B-1$) is a continuous function of those draws, the interval's coverage converges to $\Prb(|t_{B-1}|\le z_{1-\iota/2})$, where $t_{B-1}$ follows a $t$ distribution with $B-1$ degrees of freedom. This limit lies below $1-\iota$ and approaches $1-\iota$ as $B$ grows.

Next, consider $p$ estimates covered by Proposition~\ref{prop:boot-discrete} or the extensions listed after it, whose influence functions have a nonsingular covariance matrix $\Sigma$ and whose limits $\tau^\infty$ are all zero, so that $\sqrt N\,\widehat\tau$ converges in distribution to $\mathcal N(0,\Sigma)$ and $T^\dagger=\sqrt N(\widehat\tau^\dagger-\widehat\tau)$ has the same limit conditionally. A joint Wald statistic built from the sample covariance matrix (with divisor $B-1$) of a fixed number $B>p$ of draws, as in the joint tests of Section~\ref{sec:si-case-nc}, converges in distribution to $p(B-1)/(B-p)$ times an $F$ variable with $p$ and $B-p$ degrees of freedom. For any positive cutoff, a chi-squared critical value with $p$ degrees of freedom is too small for this limit, so the test rejects more often than its nominal level. With $B=19$ and $p=2$, for example, a nominal 5\% test rejects about 8.7\% of the time in the limit; the two limits are close when $B$ is large relative to $p$.

If draws in which an estimate is undefined are dropped, both statements above—as well as Propositions~\ref{prop:boot-discrete} and~\ref{prop:boot-kernel}—continue to apply to the remaining draws provided the conditional probability of such a draw converges to zero in probability. This condition holds for the estimators of Proposition~\ref{prop:boot-discrete}, whose recomputed values exist with probability approaching one.
\end{rem}

\begin{rem}[What the results do not cover]\label{rem:boot-scope}
Several practically relevant settings lie outside the scope of the results above:
\begin{enumerate}[label=(\roman*),leftmargin=2em,itemsep=2pt,topsep=2pt]
\item \emph{Few clusters.} $N$ is the number of resampled units or clusters, which must be mutually independent. In Proposition~\ref{prop:boot-discrete}, each group and stratum retains a fixed positive share of them as $N$ grows, and in Proposition~\ref{prop:boot-kernel}, the number inside the kernel window grows. No result here covers a small number of clusters or of treated clusters.
\item \emph{The GPS.} The proof relies on the lower bound $c$ of Assumption~\ref{ass:cm-pos-main}, bounded GPS regressors, and a correctly specified, prespecified GPS model of fixed dimension. Without a positive lower bound on the GPS, the weighted gaps can have infinite variance and the argument fails. Although $c$ may be small, the results give no guarantee uniform as $c$ tends to zero. For fixed-threshold trimming, a gap in the support of the GPS around the threshold suffices for trimming decisions to stabilize asymptotically, so that trimming acts as a fixed selection rule provided each reported mean retains a positive share of cells; the target and influence function are then those of the retained cells. We do not analyze estimated trimming boundaries in general, and trimming that removes cells in large samples can change the target (Section~\ref{sec:si-est-consistency}). A GPS model whose dimension grows with $N$ and data-driven selection among GPS specifications are likewise not covered.
\item \emph{Kernel curves.} At the $N^{-1/5}$ rate, the interval achieves nominal coverage for the smoothed curve but undercovers the limit curve at points where that curve's second derivative is not zero. For a fixed finite grid of interior points, Proposition~\ref{prop:boot-kernel}(d) gives the joint limit at the grid points, so the flatness test and the simultaneous band of the moderator-curve plot (defined in Section~\ref{sec:si-est-pretest}) have asymptotically correct level for the smoothed curve at those points, provided the limiting distribution is continuous at the critical value and, for the flatness test, the centered limits are nondegenerate with consistent scale estimates; under a flat null, the smoothed curve coincides with the limit curve because a local-linear fit reproduces a constant. We provide no bias correction, no simultaneous band uniform over a continuum of points, and no result for evaluation points or samples defined by estimated quantiles of the moderator, for a moderator supported on a grid with a shrinking bandwidth, or for an implementation that falls back from a local-linear fit to a local-constant fit when the design is nearly singular.
\item \emph{Estimated cutoffs.} Splitting the moderator at an estimated cutoff is not covered.
\item \emph{Resampling within cells.} A bootstrap that resamples units within the cells of a randomized design, as in Section~\ref{sec:si-case-lawall}, treats cell sizes as fixed. Analyzing it requires a version of Lemma~\ref{lem:boot-ee} with independent multinomial draws across a fixed number of cells, which we do not state or prove.
\item \emph{Other cases.} First stages other than least squares with unit fixed effects, time-varying moderators, dependence across resampled units, and multiply imputed outcomes all lie outside this framework. Pooling the draws of $M$ imputations, each centered on its own estimate, yields a spread of about $\bar U+(1-1/M)B_M$ around their mean, where $\bar U$ is the average within-imputation variance and $B_M$ is the between-imputation variance; this approximates Rubin's total variance $\bar U+(1+1/M)B_M$ when $M$ is large, but we prove no result for it. Finally, we state no result for the cohort-period DID or the other DID estimators in the main text. For any such estimator, the conditions of Lemma~\ref{lem:boot-ee} must be verified directly; being a continuously differentiable function of finitely many means of unit-level terms with finite second moments is one sufficient case.
\end{enumerate}
\end{rem}

Finally, for the sensitivity analysis of Section~\ref{sec:si-sensitivity} with sensitivity scales fixed in advance, Propositions~\ref{prop:boot-discrete} and~\ref{prop:boot-kernel} apply to the adjusted gaps for discrete and continuous moderators, respectively, provided the adjusted gaps satisfy the same moment, smoothness, and variance conditions and the adjustment is recomputed in each bootstrap draw.

\subsection{Formal verification of proofs}\label{sec:si-lean}

We also machine-checked formal versions of the main theoretical results in Lean~4 using its mathematics library, Mathlib. The formalization covers Propositions~\ref{v4:prop:identity-main}--\ref{prop:cm-id-main} and~\ref{v4:prop:interaction-main} in the main text, together with selected identification, regression, estimation, and inference results in the supplement, including Propositions~\ref{prop:cons-main}, \ref{v4:prop:gaps-pb}, \ref{prop:em-consistency}, \ref{prop:boot-discrete}, and~\ref{prop:boot-kernel}, along with their supporting lemmas, in this section. Lean verifies all 966 theorem declarations, including auxiliary lemmas, with no unproven steps and no axioms beyond its three standard ones. The bootstrap results are established as finite-dimensional joint limits for group means, inverse-GPS-weighted estimates, and kernel estimates evaluated at finitely many fixed interior points. Relative to the proofs above, the formal versions take two inputs as given: conditional distributions of a continuous moderator are entered as primitives rather than constructed, and the moment, covariance, and rate conditions of Assumption~\ref{ass:boot-kernel} are imposed directly. This verification covers only the formal mathematical claims under their stated assumptions, not the numerical code. The Lean code is available at \url{https://yiqingxu.org/papers/2027_tripleDD/tripleDD_lean.zip} \citep{zhang2026lean}.

\section{Simulations}\label{sec:si-simulation}

The simulations evaluate each claim against known truths (Table~\ref{tab:sim}). We use the imputation estimator of \citet{borusyak2024} and \citet{liu2024}. Unless noted otherwise, its first stage includes moderator-specific period fixed effects. All designs and evaluation criteria were specified before any simulation was run. The only exceptions, added later, are D4(iii), the contrasts standardized by time since treatment, the cohort-period DID, and, in D6, the tests on three held-out periods, the second version of the equivalence test, and scenarios BP and BN.
\subsection{Simulation designs D1 to D6}\label{sec:si-sim-main}

In designs D1--D6, unit $i$'s untreated outcome in periods $t=1,\ldots,8$ is
\begin{equation}
Y_{it}(0)=\alpha_i+\lambda_t+\gamma_tM_i+b_{it}+e_{it},
\label{eq:si-sim-dgp}
\end{equation}
where $\gamma_t$ is the additional period effect for group~1 and $b_{it}$ is the trend bias, measuring how much a treated unit's untreated outcome departs from the trend of comparison units in its group. Table~\ref{tab:sim-dgp} specifies $\gamma_t$, $b_{it}$, treatment timing, and treatment effects for each design. All remaining components are held fixed across designs, with random terms drawn independently. Except in D5, the moderator $M_i$ equals $1$ with probability $0.5$. The common period effects are $(\lambda_1,\ldots,\lambda_8)=(0, 0.15, 0.35, 0.40, 0.60, 0.70, 0.85, 1)$, and the error $e_{it}$ follows a stationary $\mathrm{AR}(1)$ process with coefficient $0.3$ and a standard normal marginal distribution in every period. Letting $E_i=1$ indicate ever-treated units, we set the unit fixed effect $\alpha_i$ to $0.3E_i+0.2M_i$ plus a standard normal draw, adding $0.1E_i(G_i-5)$ under staggered adoption, where $G_i$ is the first treated period, and $0.3H_i$ in D5. In each treated period, treatment adds $\tau(M_i)+u_i$ to the outcome, where $u_i$ is normal with mean $0$ and standard deviation $0.5$.

\begin{table}[tp]
\caption{Settings of Simulation Designs D1 to D6}\label{tab:sim-dgp}
\centering
\footnotesize
\setlength{\tabcolsep}{3.2pt}
\begin{tabular}{@{}llrlccll@{}}
\toprule
 & & & 1st treated & \multicolumn{2}{c}{Ever-treated share} & & Effects \\
\cmidrule(lr){5-6}
Design & Scenario & Units & period & Group 0 & Group 1 & Planted term & $\tau(0),\ \tau(1)$ \\
\midrule
D1 & (i) & 1,000 & 5 & 0.40 & 0.40 & $b_{it}=0.15(t-4)D_{it}$ & 0.2, 0.5 \\
   & (ii) & 1,000 & 5 & 0.40 & 0.40 & $b_{it}=0.15(t-4)D_{it}$ & 0, 0.5 \\
\addlinespace[4pt]
D2 & & 1,000 & 5 & 0.50 & 0.30 & $\gamma_t=0.06(t-1)$ & 0.2, 0.5 \\
\addlinespace[4pt]
D3 & & 2,000 & 3 to 8 & 0.70 & 0.70 & $b_{it}=0.1(t-2)D_{it}$ & 0.2, 0.5 \\
\addlinespace[4pt]
D4 & (i) & 1,000 & 5 & 0.40 & 0.40 & $b_{it}=0.08\,t\,E_i$ & 0.2, 0.5 \\
   & (ii) & 1,000 & 5 & 0.60 & 0.25 & $b_{it}=0.08\,t\,E_i$ & 0.2, 0.5 \\
   & (iii) & 2,000 & 3 to 8 & 0.70 & 0.70 & $b_{it}=0.08\,t\,E_i$ & 0.2, 0.5 \\
\addlinespace[4pt]
D5 & (i), (ii) & 2,000 & 5 & 0.50 & 0.50 & none & $\tau(m)=0.2+0.3m+0.4H_i$ \\
\addlinespace[4pt]
D6 & C & 400 & 6 & 0.40 & 0.40 & $b_{it}=0.15(t-5)D_{it}$ & 0.2, 0.5 \\
   & PT & 400 & 6 & 0.40 & 0.40 & none & 0.2, 0.5 \\
   & PB & 400 & 6 & 0.40 & 0.40 & $b_{it}=0.3\,\mathbf{1}\{t\ge4\}E_i$ & 0.2, 0.5 \\
   & UB & 400 & 6 & 0.40 & 0.40 & $b_{it}=0.3\,\mathbf{1}\{t\ge4\}E_iM_i$ & 0.2, 0.5 \\
   & BP & 400 & 6 & 0.40 & 0.40 & $b_{it}=(9/22)\,\mathbf{1}\{t\ge4\}E_iM_i$ & 0.2, 0.5 \\
   & BN & 400 & 6 & 0.40 & 0.40 & $b_{it}=-(9/58)\,\mathbf{1}\{t\ge4\}E_iM_i$ & 0.2, 0.5 \\
\bottomrule
\end{tabular}
\par\smallskip
\begin{minipage}{.97\linewidth}\footnotesize\textit{Notes:} Terms of Equation~\eqref{eq:si-sim-dgp}. $D_{it}$ is treatment in period $t$; $E_i=1$ if unit $i$ is ever treated. A planted term not listed is zero. In D3 and D4(iii), the first treated period is drawn from 3 to 8 with the group-specific probabilities given in the text under D3. In D5, $H_i$ equals 0, 1, or 2 with equal probability, and $\Prb(M_i=1\mid H_i)$ is 0.2, 0.5, and 0.8 in scenario~(i) and 0.5 in scenario~(ii).
\end{minipage}
\end{table}

\begin{table}[tp]
\caption{Simulation Results by Design and Estimator}\label{tab:sim}
\centering
\footnotesize
\setlength{\tabcolsep}{4pt}
\begin{tabular}{@{}l@{\hspace{2pt}}llrrrrr@{}}
\toprule
& Estimator & Target & True & Mean & Bias & MC SE & Cover. \\
\midrule
\multicolumn{8}{l}{\textit{D1. Parallel bias holds; parallel trends hold in neither group}} \\
& (i) Group 1 mean gap & ATT(1) & 0.50 & 0.88 & 0.375 & 0.004 &  \\
& (i) Group 0 mean gap & ATT(0) & 0.20 & 0.57 & 0.371 & 0.004 &  \\
& (i) Difference of group means & Contrast & 0.30 & 0.30 & 0.004 & 0.005 &  \\
& (i) Difference used as negative control & ATT(1) & 0.50 & 0.30 & $-$0.196 & 0.005 &  \\
& (ii) Group 0 mean gap & ATT(0) = 0 & 0.00 & 0.37 & 0.371 & 0.004 &  \\
& (ii) Difference used as negative control & ATT(1) & 0.50 & 0.51 & 0.007 & 0.005 &  \\
\addlinespace[5pt]
\multicolumn{8}{l}{\textit{D2. Comparison units' trends differ by group}} \\
& Interaction, common period fixed effects & Contrast & 0.30 & 0.53 & 0.235 & 0.004 &  \\
& Interaction, moderator-by-period effects & Contrast & 0.30 & 0.29 & $-$0.006 & 0.005 &  \\
& Imputation, common period fixed effects & Contrast & 0.30 & 0.53 & 0.235 & 0.004 &  \\
& Imputation, moderator-specific period fixed effects & Contrast & 0.30 & 0.29 & $-$0.006 & 0.005 &  \\
\addlinespace[5pt]
\multicolumn{8}{l}{\textit{D3. Staggered adoption; bias varies by period}} \\
& Difference of group means (pooled) & Contrast & 0.30 & 0.40 & 0.097 & 0.003 &  \\
& Standardized by period & Standardized contrast & 0.30 & 0.31 & 0.008 & 0.004 &  \\
& Standardized by period and time treated & Standardized contrast & 0.30 & 0.31 & 0.008 & 0.004 &  \\
& Cohort-period DID & Standardized contrast & 0.30 & 0.31 & 0.007 & 0.004 &  \\
\addlinespace[5pt]
\multicolumn{8}{l}{\textit{D4. Diverging pretrend common to both groups}} \\
& (i) Difference of group means & Contrast & 0.30 & 0.30 & 0.001 & 0.006 &  \\
& (ii) Difference of group means & Contrast & 0.30 & 0.31 & 0.010 & 0.006 &  \\
& (iii) Difference of group means & Contrast & 0.30 & 0.27 & $-$0.030 & 0.003 &  \\
& (iii) Standardized by period & Standardized contrast & 0.30 & 0.20 & $-$0.103 & 0.004 &  \\
& (iii) Standardized by period and time treated & Standardized contrast & 0.30 & 0.24 & $-$0.062 & 0.004 &  \\
& (iii) Cohort-period DID & Standardized contrast & 0.30 & 0.30 & 0.002 & 0.004 &  \\
\addlinespace[5pt]
\multicolumn{8}{l}{\textit{D5. Causal moderation}} \\
& (i) Group means of gaps (EM) & EM contrast & 0.62 & 0.62 & $-$0.004 & 0.004 &  \\
& (i) Group means of gaps (EM) & CM contrast & 0.30 & 0.62 & 0.316 & 0.004 &  \\
& (i) Propensity-reweighted gaps (CM) & CM contrast & 0.30 & 0.30 & $-$0.003 & 0.004 &  \\
& (ii) Group means of gaps (EM) & EM = CM contrast & 0.30 & 0.30 & 0.005 & 0.004 &  \\
& (ii) Propensity-reweighted gaps (CM) & EM = CM contrast & 0.30 & 0.31 & 0.005 & 0.004 &  \\
\addlinespace[5pt]
\multicolumn{8}{l}{\textit{D6. Small panels, unit bootstrap}} \\
& C: Difference of group means & Contrast & 0.30 & 0.30 & $-$0.004 & 0.008 & 95.0\% \\
& PT: Difference of group means & Contrast & 0.30 & 0.29 & $-$0.005 & 0.008 & 94.2\% \\
& PB: Difference of group means & Contrast & 0.30 & 0.30 & $-$0.003 & 0.009 & 95.4\% \\
& UB: Difference of group means & Contrast & 0.30 & 0.48 & 0.183 & 0.008 & 85.2\% \\
\bottomrule
\end{tabular}
\par\smallskip
\begin{minipage}{.97\linewidth}\footnotesize\textit{Notes:} Each row summarizes 500 simulated panels. True: the planted value of the target. Mean: the average estimate. MC SE: Monte Carlo standard error of the bias (standard deviation of the estimates over the square root of 500). Cover.: share of 500 nominal 95\% intervals (estimate $\pm1.96$ unit-bootstrap standard errors, 200 draws that rerun every step) that contain the true contrast. Remark~\ref{rem:boot-se} gives the large-sample coverage of intervals built from a fixed number of bootstrap draws. Contrast: $\mathrm{ATT}(1)-\mathrm{ATT}(0)$. Standardized contrasts use group 1's shares of periods, or of periods by time treated. Negative control: the difference of group means taken as an estimate of $\mathrm{ATT}(1)$. Interaction: two-way fixed effects regression of $Y$ on $D$ and $D\times M$. Imputation: two-way fixed effects on untreated cells; common or moderator-specific period fixed effects. Cohort-period DID: difference-in-differences against never-treated units from the last untreated period, with group 1's weights. D1 (i) $\mathrm{ATT}(0)=0.2$; (ii) $\mathrm{ATT}(0)=0$. D4 (i) block adoption, equal treated shares in the two groups; (ii) block adoption, treated shares 0.6 in group 0 and 0.25 in group 1; (iii) staggered adoption with the timing of D3. D5 (i) $H$ predicts $M$; (ii) $H$ independent of $M$. D6 scenarios: C, bias after treatment equal in both groups; PT, no bias; PB, equal bias from two periods before treatment; UB, the same bias in group 1 only.
\end{minipage}
\end{table}

\paragraph{D1: parallel bias without parallel trends.}
Design D1 illustrates Proposition~\ref{prop:cons-main}(a), where parallel trends fail in both groups while parallel bias is satisfied. In both groups, the untreated outcomes of treated units depart from the trends of comparison units by 0.15 per post-treatment period. In scenario~(i), $\mathrm{ATT}(1)=0.5$ and $\mathrm{ATT}(0)=0.2$, so the true contrast is 0.3. Using the difference of group mean gaps as a negative control for $\mathrm{ATT}(1)$ yields a bias of \simDOneNCWrongBias{}. In scenario~(ii), exclusion is satisfied, yet the mean gap in group~0 still averages \simDOneNCLevZeroMean{}. A nonzero gap in group~0 therefore says nothing about exclusion (Remark~\ref{v4:rem:exclusion-untestable}).

\begin{figure}[tp]
\caption{Contrasts over Time in Simulation Designs D2 and D3}\label{fig:sim-contrasts}
\centering
\includegraphics[width=.8\linewidth]{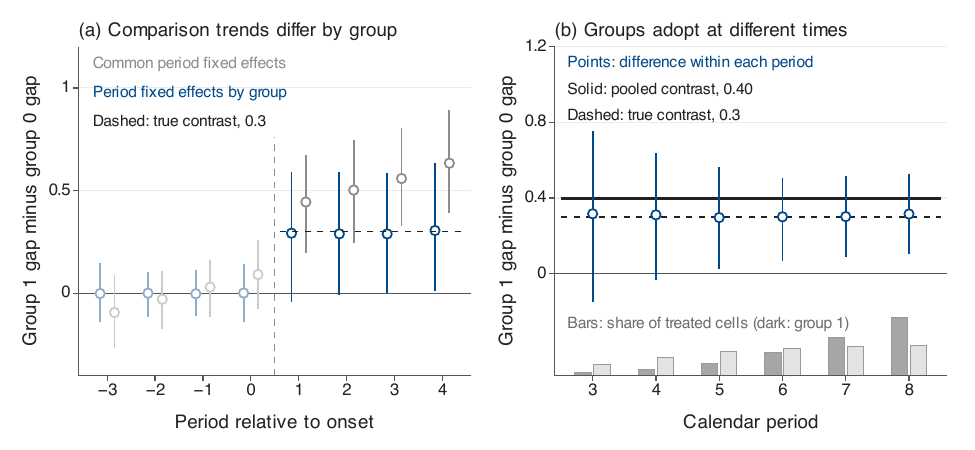}
\par\smallskip
\begin{minipage}{.97\linewidth}\footnotesize\textit{Notes:} Averages over \nw{\simR} simulated panel datasets; bars: 2.5th to 97.5th percentiles across datasets; dashed lines: the true contrast, 0.3. (a) Design D2, treatment from period 5. Grey: imputation with period fixed effects common to the two groups; blue: period fixed effects specific to each group. (b) Design D3, with 2,000 units, group 1 mostly treated late and group 0 mostly early. Points: the difference of the two groups' mean gaps within each calendar period. Solid line: the overall contrast, the difference of the two groups' overall mean gaps. Bars at the bottom: each group's share of its treated cells in each period (dark grey: group 1; light grey: group 0).
\end{minipage}
\end{figure}

\paragraph{D2: comparison trends that differ by group.}
Design D2 illustrates Proposition~\ref{v4:prop:period-effects}, where parallel trends are satisfied within each group but baseline trends differ across groups. Comparison units in group~1 trend upward by 0.06 per period faster than comparison units in group~0, with a true contrast of 0.3. The interaction regression and the imputation estimator with common period fixed effects produce identical estimates in every sample, averaging \simDTwoTWFEPooledMean{} (bias \simDTwoTWFEPooledBias{}). In Figure~\ref{fig:sim-contrasts}(a), the contrast estimated with common period fixed effects drifts upward with the trend difference, whereas the contrast estimated with moderator-specific period fixed effects remains at 0.3.

\paragraph{D3: staggered adoption.}
Design D3 illustrates Proposition~\ref{v4:prop:contrast-main}(b), where staggered adoption and time-varying trend bias combine to bias the overall contrast. Adoption is staggered over periods 3 to 8, with 30\% of units in each group never treated. Among adopters, group~1 adopts later than group~0: adoption probabilities across periods 3 to 8 are 0.05, 0.05, 0.10, 0.20, 0.25, and 0.35 in group~1, and the reverse in group~0. In treated cells, untreated outcomes depart equally in both groups by 0.1 times (period minus 2). Constant group-mean effects set both the overall EM contrast and the standardized contrasts to 0.3. Because treated cells in group~1 occur later on average, the mean bias in group~1 exceeds that in group~0 by \simDThreeBbarDiff{}. The standardized contrast compares the two groups period by period using the treated-cell weights of group~1, reducing the bias from \simDThreePooledBias{} to \simDThreeStdBias{}. In Figure~\ref{fig:sim-contrasts}(b), the within-period differences remain near 0.3, whereas the overall contrast lies above them.

\paragraph{D4: a diverging pretrend.}
Design D4 examines a common diverging pretrend by giving every ever-treated unit an additional untreated trend of 0.08 per period both before and after treatment onset, with a true contrast of 0.3. Under block adoption, the bias of the contrast is \simDFourAContrastBias{} when treated shares are equal across groups in scenario~(i), and \simDFourBContrastBias{} (Monte Carlo standard error \simDFourBContrastMCSE) when treated shares differ in scenario~(ii). Scenario~(iii) combines this diverging trend with the staggered timing of D3. Here, the bias is \simDFourCPooledBias{} for the overall contrast, \simDFourCStdBias{} for the contrast standardized by period, and \simDFourCStdTEBias{} for the contrast standardized by period and time since treatment. None of these three contrasts recovers 0.3 because differences in adoption timing produce unequal imputation errors $\nu(m)$ across groups (Lemma~\ref{v4:lem:gap-limit}; Remark~\ref{v4:rem:std-drift} explains why standardization does not remove this bias). By contrast, the cohort-period DID estimator, which uses never-treated comparison units, recovers the target with a bias of \simDFourCMatchBias{}.

\paragraph{D5: causal moderation.}
Design D5 illustrates the distinction between effect modification and causal moderation (Corollary~\ref{v4:cor:em-vs-cm}). Treatment is randomized independently of $M$. A pre-moderator covariate $H$, equally likely to equal 0, 1, or 2, shifts both the unit effect and the treatment response, $R_{it}(m)=0.2+0.3m+0.4H_i$ plus unit-level noise. In scenario~(i), $H$ predicts $M$, with $\Prb(M=1\mid H)$ equal to 0.2, 0.5, and 0.8. The true CM contrast is therefore 0.3, whereas the EM contrast is $0.3+0.4\{\E(H\mid M=1)-\E(H\mid M=0)\}=0.62$. We estimate the CM contrast by H\'ajek inverse-propensity reweighting, fitting a logit regression of $M$ on indicators for the values of $H$ among treated units. Because treatment timing is unrelated to $M$ in this design, the EM and CM contrasts differ only when $H$ both predicts $M$ and shifts the treatment effect, as in scenario~(i); when $H$ is independent of $M$ in scenario~(ii), the two contrasts coincide.

\paragraph{D6: bootstrap coverage and pretests.}
Design D6 evaluates unit-bootstrap coverage and held-out pretests in small panels of 400 units over eight periods, with treatment beginning in period 6 for 40\% of units in each group. Four main scenarios vary the untreated trend bias: scenario~C applies the post-treatment departure of D1; scenario~PT has no bias; scenario~PB adds 0.3 to treated units in both groups starting in period 4; and scenario~UB adds 0.3 to treated units in group~1 only starting in period 4. Coverage of the 95\% unit-bootstrap interval for the contrast is \simDSixCovC\% in C (percentile interval: \simDSixCovPctC\%), \simDSixCovPT\% in PT, and \simDSixCovPB\% in PB, all within the prespecified 93 to 97\% band. Under UB, where parallel bias fails, the contrast has bias \simDSixUBContrastBias{} and coverage drops to \simDSixCovUB\%.

We next evaluate the held-out placebo tests under the protocol in the main text, holding out $k=\min(3,T_{\text{pre}}-1)=3$ pre-treatment periods (periods 3 to 5) together. At the 5\% level, the tests of the held-out average in group~1, the held-out average in group~0, and their difference reject in \simDSixKPTRejOne\%, \simDSixKPTRejZero\%, and \simDSixKPTRejDiff\% of samples under PT, and in \simDSixKPBRejOne\%, \simDSixKPBRejZero\%, and \simDSixKPBRejDiff\% under PB, where only the levels claims are false. Under UB, where parallel bias fails, the three tests reject in \simDSixKUBRejOne\%, \simDSixKUBRejZero\%, and only \simDSixKUBRejDiff\% of samples. The joint Wald test of the three held-out differences rejects in \simDSixKPTRejWald\%, \simDSixKPBRejWald\%, and \simDSixKUBRejWald\% of samples under PT, PB, and UB, respectively. Failing to reject a zero held-out difference is therefore weak evidence of parallel bias. We also evaluate the equivalence test with the margin set to half the estimated contrast (\simDSixKMargin{} on average). Under C, PT, and PB, where the true held-out difference is zero, the test rejects its null of non-equivalence in \simDSixKCEqOne\%, \simDSixKPTEqOne\%, and \simDSixKPBEqOne\% of samples. Under UB, the held-out difference tends to 0.2 and half the contrast tends to 0.24, so the held-out difference lies inside the margin even though parallel bias fails; the test rejects in \simDSixKUBEqOne\% of samples. To evaluate the size of the test, two additional scenarios, BP and BN, follow the structure of UB with the departure in group~1 set to $9/22$ and $-9/58$. At these values, the held-out difference tends to plus and minus half the contrast, placing the design on the two null boundaries, where the test rejects in \simDSixKBPEqOne\% and \simDSixKBNEqOne\% of samples. The version with asymptotic level 5\% (Section~\ref{sec:si-pretest-theory}) rejects in \simDSixKBPEqTwo\% and \simDSixKBNEqTwo\% of samples at the boundaries, and in \simDSixKCEqTwo\%, \simDSixKPTEqTwo\%, and \simDSixKPBEqTwo\% under C, PT, and PB. With 400 units, the half-width of the 90\% interval for the held-out average (\simDSixKHalfWidth{} on average) is about twice the margin, so both versions rarely reject even when the held-out difference lies inside the margin.
\subsection{Interaction-regression simulations}\label{sec:si-twfe-sim}

Table~\ref{tab:twfe-sim} reports the bias of the interaction regression across \nw{\twfeSimReps} replications in six designs, each violating a single condition. Designs T1 and T4 violate the identifying condition, whereas T2, T3, T5, and T6 violate a condition from Table~\ref{tab:twfe} (unequal comparison trends are already covered by D2 above). We define bias as the mean across replications of the difference between each estimate and that replication's estimand, computed from the simulated potential outcomes. Designs T1--T4 have two periods and \twfeSimN{} units, with no unit treated in the first. In T1, parallel bias fails even though treated units in both groups share the same untreated trend. In T2, a binary history $H$ predicts $M$ among treated units (with overlap bounded away from zero), and the treatment effect varies with $H$ rather than $M$, so the CM contrast is zero whereas the EM contrast is nonzero. Designs T3 and T4 use a continuous moderator. In T3, the treatment effect is quadratic in $M$; in T4, the effect is linear in $M$, but the comparison trend is quadratic. As a result, the linear model's trend bias $\bar b(m)$ varies with $M$, and under unequal moderator distributions across treated and comparison units, its slope among treated units, $S_1[\bar b]=S_1[\chi]-S_0[\chi]$, is nonzero.

Designs T5 and T6 span eight periods with half as many units under staggered adoption, where group~1 adopts earlier on average. In both designs, treatment effects grow equally with time since treatment in both groups, so the standardized contrast by time since treatment is zero. Design T5 includes never-treated units, whereas T6 does not.

Across all six designs, every normal random term has mean $0$ and is drawn independently. In T1 and T2, the binary moderator $M_i$ equals $1$ with probability $0.5$, and outcomes follow
\begin{equation}
\Delta Y_i=\chi(M_i)+b(M_i)D_i+D_iR_i(M_i)+e_i,
\label{eq:si-twfe-dgp}
\end{equation}
where $e_i$ is standard normal and $\Prb(D_i=1\mid M_i,H_i)=1/\{1+\exp(-0.4M_i-0.3H_i)\}$. In T1, we set $\chi(0)=0$, $\chi(1)=0.5$, $b(0)=0.3$, and $b(1)=-0.2$, draw $H_i$ as standard normal, and give $R_i(m)$ mean $m$. In T2, we set $\chi=b=0$, draw $H_i$ with $\Prb(H_i=1\mid M_i)=0.25+0.5M_i$, and give $R_i(m)$ mean $0.5+0.5H_i$. In both designs, $R_i(m)$ equals its mean plus a normal term with standard deviation $0.3$.

Designs T3 and T4 use Equation~\eqref{eq:si-twfe-dgp} with a continuous moderator $M_i$ drawn uniformly on $[0,1]$, treatment probability $\Prb(D_i=1\mid M_i)=1/\{1+\exp(1.25-2.5M_i)\}$, and constant trend bias $b(m)=0.2$. Treatment effects are deterministic, with $\chi(m)=0.4m$ and $R_i(m)=2m^2$ in T3, and $\chi(m)=1.5m^2$ and $R_i(m)=m$ in T4.

In T5 and T6, $M_i$ equals $1$ with probability $0.5$, period fixed effects are $0.1t$ in group~0 and $0.3t$ in group~1, and both unit fixed effects and period errors are standard normal. The treatment effect is $0.5(t-G_i)$ plus a normal term with standard deviation $0.2$, where $G_i$ denotes unit $i$'s first treated period. In T5, units are never treated, first treated in period~3, or first treated in period~7 with probabilities $0.2$, $0.6$, and $0.2$ in group~1 and $0.2$, $0.2$, and $0.6$ in group~0. In T6, units are first treated in period~2 or period~7 with probabilities $0.8$ and $0.2$ in group~1 and $0.2$ and $0.8$ in group~0.

\begin{table}[tp]
\centering
\caption{Bias of the Interaction Regression When a Condition Fails}
\label{tab:twfe-sim}
\setstretch{1}\footnotesize
\setlength{\tabcolsep}{4pt}
\begin{tabularx}{\textwidth}{@{}l Y l r r r r@{}}
\toprule
 & & & & \multicolumn{2}{c}{Interaction regression} & \\
\cmidrule(lr){5-6}
Design & Condition that fails & Estimand & Value & Common & Mod.-specific & Imputation \\
\midrule
T1 & Parallel bias; treated units share a trend & EM contrast & \twfeSimBTargetContrast & \twfeSimBTauCContrast & \twfeSimBTauSContrast & \\
 & & EM level, group 1 & \twfeSimBTargetLevel & \twfeSimBLevCLevel & \twfeSimBLevSLevel & \\
\addlinespace[3pt]
T2 & $H$ predicts $M$; effect varies with $H$ & EM contrast & \twfeSimCTargetContrast & \twfeSimCTauCContrast & \twfeSimCTauSContrast & \\
 & & CM contrast & \twfeSimCTargetCM & \twfeSimCTauCCM & \twfeSimCTauSCM & \\
 & & CM contrast, $H$ entered & & & \twfeSimCTauSHCM & \\
\addlinespace[3pt]
T3 & Effect not linear in $M$ & EM contrast, quartiles & \twfeSimDOneTargetContrast & & \twfeSimDOneTauSContrast & \\
T4 & Bias of the linear model varies with $M$ & EM contrast, quartiles & \twfeSimDTwoTargetContrast & & \twfeSimDTwoTauSContrast & \\
\addlinespace[3pt]
T5 & Timing differs by group & Overall EM contrast & \twfeSimEOneTargetContrast & & \twfeSimEOneTauSContrast & \twfeSimEOneImpContrast \\
 & & Standardized contrast & zero & & \twfeSimEOneTauSStd & \\
 & & EM level, group 1 & \twfeSimEOneTargetLevel & & \twfeSimEOneLevSLevel & \twfeSimEOneImpLevLevel \\
\addlinespace[3pt]
T6 & As T5, no never-treated units & Overall EM contrast & \twfeSimETwoTargetContrast & & \twfeSimETwoTauSContrast & \\
 & & EM level, group 1 & \twfeSimETwoTargetLevel & & \twfeSimETwoLevSLevel & \\
\bottomrule
\end{tabularx}
\par\smallskip
\begin{minipage}{\textwidth}\footnotesize\textit{Notes:} Value: the estimand's mean over replications. Other columns: bias, the mean over replications of the estimate minus that replication's estimand. Contrasts use $\tau$; levels use $\beta_D+\tau$ (two periods) or the group's own TWFE coefficient (many periods). Quartiles: $\tau$ times the distance between the first and third quartiles of the moderator among treated units, against the effect difference between them. Imputation: moderator-specific period effects; not identified in T6, where no unit is untreated in the last periods. In T6, \twfeSimETwoNegShare\% of group~1's treated observations have negative weight. Monte Carlo standard errors are about 0.005 or smaller.
\end{minipage}
\end{table}

The simulation results in Table~\ref{tab:twfe-sim} match the propositions above. In T1, a failure of parallel bias passes into every moderator-specific coefficient, whereas the coefficient with common period fixed effects happens to be unbiased because the two errors cancel. In T2, no specification recovers the CM contrast, and entering $H$ linearly leaves the bias nearly unchanged. With a continuous moderator, the linear interaction regression is biased both when the treatment effect is nonlinear (T3) and when a nonlinear comparison trend produces a trend bias that varies with $M$ (T4). Under staggered adoption with never-treated units (T5), the interaction regression is biased for both the overall contrast and the standardized contrast, whereas the imputation estimator is unbiased for the overall contrast because it applies the overall contrast's own weights. Without never-treated units (T6), the coefficient for group~1 is negative even though the mean treatment effect is nonnegative at every time since treatment. This design falls outside Proposition~\ref{prop:twfe-many}, which requires untreated observations in every period, and illustrates the sign reversal of \citet{goodman2021} directly in the interaction regression.

\section{Applications}\label{sec:si-cases}

This section documents the data, specifications, and checks for the three applications, following their order in the main text: \citet{lawall2025}, \citet{dorsch2019}, and \citet{fouirnaies2018}. It concludes with the interaction coefficient in two of these studies.
\subsection{Lawall et al. (2025)}\label{sec:si-case-lawall}

We use the data file from \citet{lawall2025}, which covers \lawallEmailedN{} emailed recipients distributed equally across the four experimental cells (\lawallCellN{} per cell, crossing negative versus positive appeal with issue versus party cue). We omit the \lawallNoEmailN{} recipients who received no email because they were assigned neither an appeal nor a cue. The panel spans \nw{\lawallDays} daily periods from day $-7$ through day $14$ (with no day $0$); in each period, the outcome is the recipient's cumulative number of donations starting from day $-7$.

We first reproduce the published interaction and reconcile it with our day-seven EM contrast (Table~\ref{tab:si-lawall}). Among emailed recipients, ordinary least squares regression of a seven-day donation indicator on the negative appeal, the issue cue, and their product yields \lawallPubSix{} (HC2 standard error \lawallPubSESix{}, $p=\lawallPubP{}$), or \lawallHunPub{} donors per 100 recipients. This estimate differs from our day-seven EM contrast (\lawallHunCon{} per 100 recipients) primarily because our outcome tracks cumulative donations rather than a binary indicator and subtracts each recipient's pre-email mean.

\begin{figure}[tp]
\caption{Lawall et al. (2025): Two Claims by Day and Cue, and Common Day Effects}\label{fig:si-lawall-scatter}
\centering
\includegraphics[width=.72\linewidth]{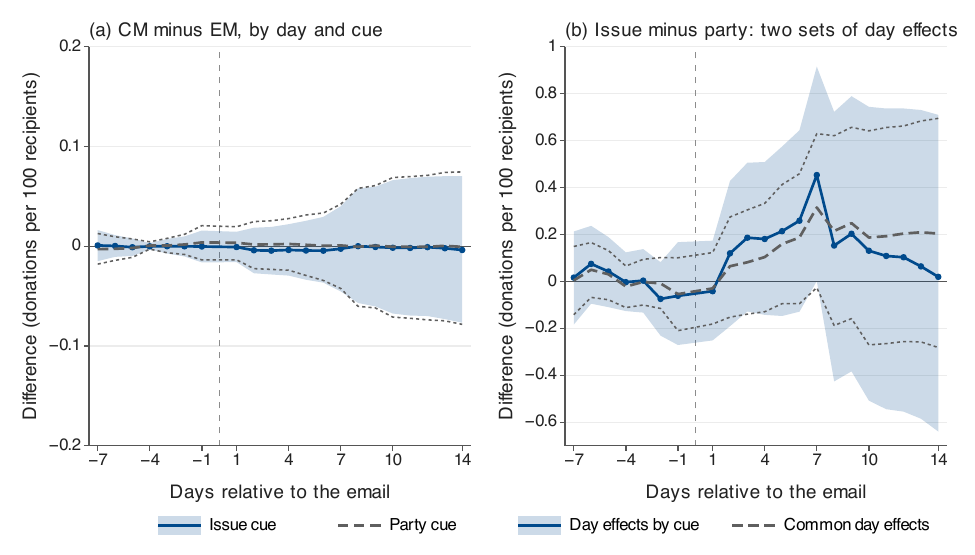}
\par\smallskip
\begin{minipage}{.97\linewidth}\footnotesize\textit{Notes:} (a) CM estimate minus EM estimate of the negative appeal's effect for the issue cue (solid line and band) and the party cue (dashed line and dashed interval limits), with each cue's own day effects. Because the cue was randomized, weighting by its fitted probability barely changes the estimates. In both panels, each day before the email is held out of the first stage. (b) Issue cue minus party cue, effect modification with each cue's own day effects (solid line and band) and with day effects common to both cues (dashed line and dashed interval limits). Both panels show 95\% percentile intervals from 2,000 bootstrap draws that resample recipients within the four assigned cells. The fitted probabilities of the cue (Figure~\ref{fig:lawall-main}(d)) all lie between \lawallGPSLo{} and \lawallGPSHi{}, so no recipient carries a large weight.
\end{minipage}
\end{figure}

To estimate the CM contrast, we fit a logistic regression of the issue cue among the \lawallNegN{} recipients of negative emails, conditioning on the blocking variable, membership, fundraiser status, membership amount, past volunteering, past-year donation, double-ask arm, and region. Figure~\ref{fig:lawall-main}(d) plots the resulting fitted probabilities. Weighting by the inverse of the fitted probability yields a day-seven CM contrast of \lawallHunCM{} per 100 recipients ($[\lawallHunCMLo{},\lawallHunCMHi{}]$), close to the EM contrast of \lawallHunCon{}. Figure~\ref{fig:lawall-main}(c) compares the EM and CM contrasts by day under moderator-specific period fixed effects (cue-specific day effects), the specification used for our reported estimates. Figure~\ref{fig:si-lawall-scatter}(a) plots the CM estimate minus the EM estimate for each cue and day under the same specification; the difference stays within 0.005 donations per 100 recipients.

\begin{table}[tp]
\caption{Lawall et al. (2025): From the Published Interaction to Imputation Contrasts}
\label{tab:si-lawall}
\centering
\small
\begin{tabularx}{\textwidth}{@{}Y c c c@{}}
\toprule
 & Estimate & 95\% interval & Change \\
\midrule
Published interaction; outcome: donating in days 1 to 7
& \lawallQzero{} & $[\lawallQzeroLo{},\ \lawallQzeroHi{}]$ & \\
\addlinespace[5pt]
The same four cells; outcome: donations in days 1 to 7
& \lawallQone{} & $[\lawallQoneLo{},\ \lawallQoneHi{}]$ & \lawallStepOne{} \\
\addlinespace[5pt]
The same; outcome: donations minus the pre-email mean (EM, moderator-specific period fixed effects)
& \lawallQthree{} & $[\lawallQthreeLo{},\ \lawallQthreeHi{}]$ & \lawallStepTwo{} \\
\addlinespace[5pt]
The same outcome, negative emails only (EM, common period fixed effects)
& \lawallQfour{} & $[\lawallQfourLo{},\ \lawallQfourHi{}]$ & \lawallStepThree{} \\
\bottomrule
\end{tabularx}
\vspace{2pt}
\parbox{\textwidth}{\footnotesize \textit{Notes:} \lawallEmailedN{} emailed recipients. Four cells: negative minus positive emails under the issue cue, minus the same difference under the party cue. Row one is in the probability of donating, the others in donations per recipient. The third outcome runs from day $-7$ to day $+7$, minus the recipient's mean over days $-7$ to $-1$. Percentile intervals from \lawallNboot{} bootstrap draws of recipients within cells. Change: from the row above.}
\end{table}

Despite randomization, the equivalence test of Section~\ref{sec:si-equivalence} does not reject ($p=\lawallTostP{}$; Figure~\ref{fig:lawall-pb}(a)). The held-out average is \lawallHoAvg{} (90\% interval $[\lawallHoAvgLo{},\lawallHoAvgHi{}]$). Against an equivalence margin of plus or minus \lawallHalf{} (half the day-seven EM contrast of \lawallHunCon{}), the lower bound falls \lawallHoMiss{} outside the band. This non-rejection reflects imprecision: because the day-seven EM contrast barely excludes zero, half of it sets a tight margin, while the held-out average has a standard error of \lawallHoAvgSE{} (compared with \lawallPostSE{} for the day-seven contrast).
\subsection{Dorsch and Maarek (2019)}\label{sec:si-case-dorsch}

We use the replication archive of \citet{dorsch2019} on Harvard Dataverse (doi:\nolinkurl{10.7910/DVN/D64FNB}), under its terms of use. The outcome is the net Gini coefficient (0 to 100) from the Standardized World Income Inequality Database, provided as \nw{\dorNimp} multiple imputations. The treatment is a one-year lagged indicator of democracy, so the transition year itself is the last held-out year before each democratic spell. The moderator is the net Gini measured about five years before each transition, or in a later year up to the transition year when earlier values are missing. In spells with missing pre-transition values, the moderator can therefore be measured as late as the transition year; in spells that began before the sample period or before the country's Gini series (our fourth implementation choice below), it is measured during democracy, which may already have affected inequality. This raises the admissibility concern discussed in the main text. Their Table~3, column~2, reports an interaction coefficient of \dorPub{} (standard error \dorPubSE{}) from a regression of the net Gini on its lag, lagged democracy, the lagged interaction, and lagged log GDP per capita, with country and year fixed effects, combined across the imputations. We reproduce this estimate as \dorOurs{}.

Our estimation sample comprises \dorRows{} country-years across \nw{\dorNCountries} countries, including \nw{\dorNever} countries that are never democratic; countries that are democratic in every sample year contribute no untreated observations and drop out. The sample contains \nw{\dorNTreated} democratic country-years and \nw{\dorHeldout} held-out untreated country-years. Because countries move into and out of democracy, event time is counted separately from the start of each democratic spell.

We make four implementation choices. First, because the published moderator is defined only for democratic years, we assign values to untreated observations as follows: autocratic years preceding a democratic spell take that spell's moderator value, autocratic years following a reversal take the preceding spell's value, and never-democratic countries take their sample-mean net Gini. Because this assignment causes the moderator to vary within countries across spells, we include its main effect in the first stage. A moderator that varies across spells within the same country falls outside our identification and bootstrap results, which treat the moderator as fixed for each unit (Remark~\ref{rem:boot-scope}(vi)). As with any continuous moderator, the first stage also interacts the year indicators with the moderator, modeling year effects as linear in prior inequality. Second, we omit the lagged Gini because democratization affects it; including it would change the estimand to a one-year effect conditional on prior-year inequality. Following the authors, we retain lagged log GDP per capita, although earlier democracy may affect it as well. Third, we average the point estimates across the imputations, matching the published estimator, and pool the bootstrap draws across them (Section~\ref{sec:si-em-screen}, paragraph ``Multiple imputations''). Fourth, for the \nw{\dorPreStart} democratic country-years belonging to spells that began before the sample period and the \nw{\dorLateGini} in spells whose Gini series starts only after the transition (together \dorLagDem{} of \dorNTreated{}), we retain the published moderator, the lagged current Gini.
\subsection{Fouirnaies (2018)}\label{sec:si-case-nc}

\paragraph{Data, reproduction, and estimation.} We use the data archive of \citet{fouirnaies2018} on Harvard Dataverse (doi:10.7910/DVN/GTXZ4J), which records \foLegYears{} legislator-sessions for \foLegislators{} state legislators across \nw{\foChambers} chambers from 1988 to 2012, along with committee chairs, leadership posts, and donations from \foSectors{} sectors (the article lists eight; the archive also includes law). The outcome is a legislator's percentage share of all donations that a sector gave to candidates in the same chamber and election; these shares sum across candidates rather than across a legislator's sectors (median sum across the nine sectors: \foNineSumMedian{}). Estimating the published specification---which includes legislator-session, legislator-sector, and sector-chamber-session fixed effects with legislator-clustered standard errors---reproduces the published estimates of \foPubDDD{} (\foPubDDDSE{}) in donation shares \citep[Table~3]{fouirnaies2018} and \foPubDDDLog{} (\foPubDDDLogSE{}) in logs of donations.

In our analysis, a legislator-session is treated if the legislator chairs at least one of the \foSectors{} sector committees (\foTreatedLY{} legislator-sessions). For each treated legislator-session, the regulated sector(s) form the target group and the chair's other sectors form the placebo group. Legislator-sessions with neither a committee chair nor a leadership post serve as comparisons (\foCompLY{}), and the remaining \foLeftOutLY{} legislator-sessions---where the legislator chairs only a non-sector committee or holds a leadership post---are dropped. Group membership can change within a spell: among \foSpellTwoPlus{} spells lasting two or more sessions, \nw{\foSpellChange} (\foSpellChangeShare\%) change the set of sectors chaired. Treated observations take their group assignment from their own session, whereas pre-treatment checks take their assignment from the legislator's first session as chair. Treatment switches off while the legislator remains observed in \foSpellsEnd{} of \foSpells{} chair spells. Because legislators without a chair have no regulated sector, period effects vary by sector, chamber, and session. The first stage fits legislator-sector pair effects and sector-chamber-session period effects to comparison observations. The NC estimate then averages, over regulated-sector observations, the regulated sector's gap minus the mean gap of the chair's other sectors within the same treated legislator-session. Because a treated observation has a gap only if its legislator-sector pair has at least one comparison observation (\foNTgap{} do; \foNTnogap{} do not), all estimates and checks cover observations with a gap. Confidence intervals are 95\% percentile intervals from \nw{\foDraws} bootstrap draws that resample legislators and rerun every step.

Alternative specifications yield similar NC estimates. Dropping placebo sectors that the legislator previously chaired yields \foNCNoFormer{} ($[\foNCNoFormerLo{},\foNCNoFormerHi{}]$), restricting to treated observations with an earlier untreated session yields \foNCEarly{} ($[\foNCEarlyLo{},\foNCEarlyHi{}]$), and weighting legislator-sessions equally yields \foNCLY{} ($[\foNCLYLo{},\foNCLYHi{}]$). When the outcome is the log of one plus donations, the regulated sector's mean gap is \foImpTLog{} ($[\foImpTLogLo{},\foImpTLogHi{}]$), other sectors' mean gap is \foImpPLog{} ($[\foImpPLogLo{},\foImpPLogHi{}]$), and the NC estimate is \foNCLog{} ($[\foNCLogLo{},\foNCLogHi{}]$); under common period fixed effects, it is \foNCPoolLog{} ($[\foNCPoolLogLo{},\foNCPoolLogHi{}]$).

\paragraph{Weighted parallel bias and exclusion.} The NC estimator in this application relies on weighted parallel bias (Section~\ref{sec:si-id-nc}), with each chair's legislator-session as a stratum, because the ratio of regulated sectors to other sectors varies across chairs' sessions. Under this condition, the average model error across other sectors within each chair's session---weighted by that session's number of regulated-sector observations---equals the average model error across regulated-sector observations. Under weighted parallel bias and no anticipation or carryover, the causal effect on the regulated sector equals the NC estimate plus the chair's effect on other sectors at the regulated sector's session mix. These strata are unit-sessions, whereas our formal results take strata to be functions of the period and the treatment path with finitely many values. In addition, the moderator---which sectors a legislator chairs---is taken from each session and can therefore change within a spell. Because this application uses a weighting outside the results stated in the main text and Sections~\ref{sec:si-identification} and~\ref{sec:si-estimation}, its bootstrap intervals also lack the coverage result from those sections.

\paragraph{Alternative held-out checks.} Under the NC estimate's own first stage (Figure~\ref{fig:lawall-pb}(c)), the held-out average of \foPbHoAvg{} (90\% interval $[\foPbHoAvgLo{},\foPbHoAvgHi{}]$) lies within plus or minus \foPbHalf{} points (half the NC estimate), so the equivalence test rejects ($p\foPbTostP{}$). The cross-article check uses a simpler specification and is documented in Section~\ref{sec:si-em-screen}. Its units, counted in Table~\ref{tab:si-em-census-data}, are legislator-sector pairs rather than legislator-sessions, and it retains only legislator-sessions with a recorded outcome and no other treatment (a non-sector chair or a leadership post). Its clusters---legislators---are therefore fewer than the archive's \foLegislators{}.

\begin{figure}[tp]
\caption{Fouirnaies (2018): Other Sectors Also Give More to a New Chair}\label{fig:nc-main}
\centering
\includegraphics[width=.92\linewidth]{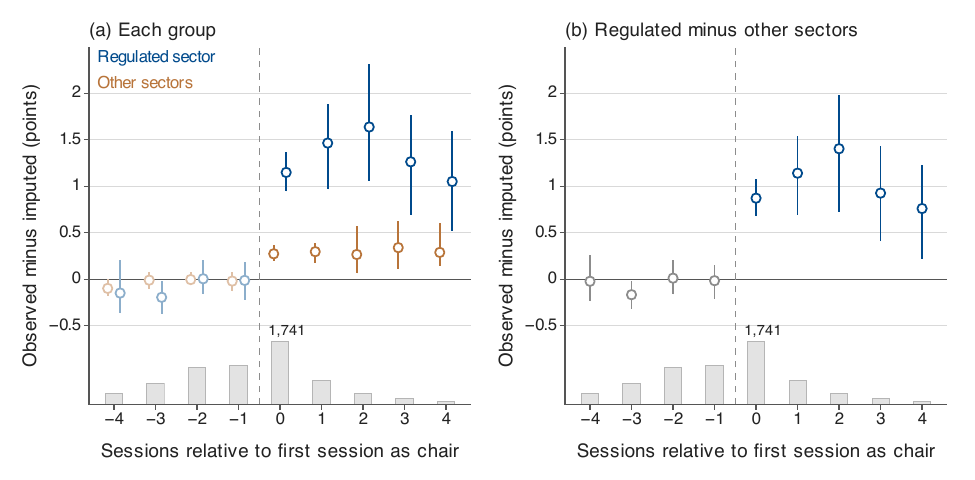}
\par\smallskip
\begin{minipage}{.97\linewidth}\footnotesize\textit{Notes:} A legislator's share of a sector's donations in the chamber, observed minus imputed, by session relative to the legislator's first session as chair of a sector committee. The first stage fits pair effects and sector-by-chamber-by-session effects to comparison observations, legislator-sessions with no chair or leadership post. Sessions $-4$ to $-1$ are held out: each is left out of the first stage in turn and imputed. Sessions 0 to 4: treated observations of chairs whose first session as chair is observed. (a) The sector the chair's committee regulates (before the first chair, the sectors chaired in the first session as chair) and the chair's other sectors. (b) Their difference within each legislator-session, averaged over regulated-sector observations. Lines: 95\% percentile intervals from \nw{\foDraws} bootstrap draws of legislators. Bars: chairs with a gap in each session.
\end{minipage}
\end{figure}

Here we report a third check \citep{liu2024} that holds out each of the four sessions before a legislator's first chair in turn, refits the first stage without it, and imputes the held-out observations; unlike the cross-article check, it retains post-spell comparison sessions of former chairs who later chair again. Specifically, for each $k \in \{1,\dots,4\}$, we hold out all nine sectors of the comparison legislator-session $k$ sessions before the first sector-chair session of every chair whose first such session is observed, keeping pairs that retain another comparison observation (\nw{\foLooChairsFour}, \nw{\foLooChairsThree}, \foLooChairsTwo{}, and \foLooChairsOne{} chairs four to one sessions before; Figure~\ref{fig:nc-main}). Four to one sessions before the first chair, the differences between the two groups' held-out gaps are \foLooDiffFour{}, \foLooDiffThree{}, \foLooDiffTwo{}, and \foLooDiffOne{} points, averaging \foLooAvg{} points (90\% interval $[\foLooAvgLo{},\foLooAvgHi{}]$). Only the difference three sessions before excludes zero ($[\foLooDiffThreeLo{},\foLooDiffThreeHi{}]$). An asymptotic joint Wald test that all four differences are zero---the quadratic form in the inverse bootstrap covariance across \nw{\foDraws} draws, referred to $\chi^2_4$---does not reject at the 5\% level ($p=\foLooP{}$; $p=\foLooPS{}$ for simple differences of group means; $p=\foLooPLog{}$ in logs). These $p$-values are nominal because, with \nw{\foDraws} draws, the large-sample null distribution is a scaled $F$, for which the $\chi^2$ reference rejects slightly too often (Remark~\ref{rem:boot-se}); referring to the scaled $F$ raises each $p$-value slightly without changing any 5\% decision. Each test checks session-by-session equality, which is stronger than weighted parallel bias requires, and informs post-chair bias only if pre- and post-chair biases are linked. For the regulated sector alone, held-out gaps lie below zero three and four sessions before (\foLooTThree{} and \foLooTFour{}, with only the interval three sessions before excluding zero; a joint Wald test rejects that all four are zero, $p=\foLooPT{}$), which weighs against a levels claim for that sector but not by itself against the NC estimate.

Two further checks examine sensitivity to post-chair comparison sessions and to the choice of held-out window. First, dropping every future chair's post-chair comparison sessions from the first stage yields an NC estimate of \foNCNoCarry{} ($[\foNCNoCarryLo{},\foNCNoCarryHi{}]$), on fewer treated observations because some pairs then have no comparison session; among future chairs with no comparison session after their first chair, the four held-out differences are \foLooNPDiffFour{}, \foLooNPDiffThree{}, \foLooNPDiffTwo{}, and \foLooNPDiffOne{} (joint $p=\foLooNPP{}$). Second, holding out only the last comparison session before the first chair for the \foHeldChairs{} chairs with at least two prior comparison sessions yields a difference of \foHeldTgt{} ($[\foHeldTgtLo{},\foHeldTgtHi{}]$) at the regulated sector's mix (the 90\% interval does not rule out differences up to \foHeldMax{} in magnitude) and \foHeldDiff{} ($[\foHeldDiffLo{},\foHeldDiffHi{}]$) as a simple difference of group means.

\paragraph{Carryover check.} Following the carryover test of \citet{liu2024}, we separately hold out the comparison session one session, and two sessions, after each legislator's first spell as chair ends. In each check, we omit all sectors of that legislator-session from the first stage, refit the model, and impute the held-out outcomes (\nw{\foCarryChairsOne} former chairs in the one-session check; \nw{\foCarryChairsTwo} in the two-session check). One session after the first chair spell, the mean held-out gap is \foCarryTOne{} points (95\% interval $[\foCarryTOneLo{},\foCarryTOneHi{}]$) for the formerly regulated sector versus \foCarryPOne{} ($[\foCarryPOneLo{},\foCarryPOneHi{}]$) for other sectors, giving a difference of \foCarryDiffOne{} points ($[\foCarryDiffOneLo{},\foCarryDiffOneHi{}]$) at the regulated sector's mix (using the same reweighting as the NC estimate). Two sessions after the spell, the mean held-out gap is \foCarryTTwo{} points ($[\foCarryTTwoLo{},\foCarryTTwoHi{}]$) for the formerly regulated sector and \foCarryPTwo{} ($[\foCarryPTwoLo{},\foCarryPTwoHi{}]$) for other sectors, with a difference of \foCarryDiffTwo{} points ($[\foCarryDiffTwoLo{},\foCarryDiffTwoHi{}]$) at the regulated sector's mix. Immediately after a spell ends, the formerly regulated sector thus continues to give more to a former chair, which points against the assumption of no carryover unless its post-spell untreated outcomes depart from the model for another reason. Two sessions out, both the formerly regulated sector's gap and the difference between groups are smaller, and all three intervals include zero.

\subsection{The interaction coefficient in two studies}\label{sec:si-twfe-apps}

Table~\ref{tab:twfe-apps} compares the interaction regression coefficients with the imputation estimates from Sections~\ref{sec:si-case-lawall} and~\ref{sec:si-case-nc} for both applications. Each regression uses the same sample and outcome as the corresponding imputation estimate, and both estimators are reported under common period fixed effects and under moderator-specific period fixed effects. The table notes list the covariates and specification details.

\begin{table}[tp]
\centering
\caption{Interaction Coefficients and Imputation Estimates in Two Applications}
\label{tab:twfe-apps}
\setstretch{1}\footnotesize
\setlength{\tabcolsep}{3pt}
\begin{tabularx}{\textwidth}{@{}Y r r r r@{}}
\toprule
 & \multicolumn{2}{c}{Interaction regression} & \multicolumn{2}{c}{Imputation} \\
\cmidrule(lr){2-3}\cmidrule(l){4-5}
 & Common & Mod.-specific & Common & Mod.-specific \\
\midrule
\citet{lawall2025}, day 7 & \twfeLaCommon & \twfeLaSpecific & \lawallHunPool & \lawallHunCon \\
 & {[}\twfeLaCommonLo, \twfeLaCommonHi{]} & {[}\twfeLaSpecificLo, \twfeLaSpecificHi{]} & {[}\lawallHunPoolLo, \lawallHunPoolHi{]} & {[}\lawallHunConLo, \lawallHunConHi{]} \\
\quad all days, one coefficient & \twfeLaPooledCommon & \twfeLaPooledSpecific & & \\
 & {[}\twfeLaPooledCommonLo, \twfeLaPooledCommonHi{]} & {[}\twfeLaPooledSpecificLo, \twfeLaPooledSpecificHi{]} & & \\
\addlinespace[4pt]
\citet{fouirnaies2018} & \twfeFoCommon & \twfeFoSpecific & \foNCPool & \foNC \\
 & {[}\twfeFoCommonLo, \twfeFoCommonHi{]} & {[}\twfeFoSpecificLo, \twfeFoSpecificHi{]} & {[}\foNCPoolLo, \foNCPoolHi{]} & {[}\foNCLo, \foNCHi{]} \\
\bottomrule
\end{tabularx}
\par\smallskip
\begin{minipage}{\textwidth}\footnotesize\textit{Notes:} Brackets report 95\% intervals. For the interaction regressions, intervals equal the estimate plus or minus 1.96 standard errors clustered by recipient (Lawall) or legislator (Fouirnaies); for imputation, they are the bootstrap intervals from Sections~\ref{sec:si-case-lawall} and~\ref{sec:si-case-nc}. Units are donations per 100 recipients in Lawall and percentage points of a sector's donations to candidates in the chamber (regulated minus other sectors) in Fouirnaies. In Lawall, the first-row regression uses the pre-email days and day~7, whereas the second-row regression pools all days from 7~days before to 14~days after the email into a single coefficient. With a single email day for every recipient, the first-row coefficients equal the imputation contrasts exactly. In Fouirnaies, the regressions include pair fixed effects and sector-by-chamber-by-session effects. Because the two groups share a single pool of comparison legislators, ``moderator-specific'' denotes a separate regression for each group and ``common'' denotes a single regression pooling both groups, both with the same sector-by-chamber-by-session effects. In the imputation columns, period fixed effects instead either vary by sector (moderator-specific) or do not (common), and the estimate is the negative-control contrast within each chair's session.
\end{minipage}
\end{table}

In \citet{lawall2025}, the day-seven interaction coefficients reproduce the imputation contrasts exactly. Because this specification includes a single post-email day on which all treated units are treated, the regressors vary over time only through a post-email indicator. In a balanced panel, each specification therefore reduces to a two-period regression of the difference between the day-seven outcome and the mean of the pre-email days, whose coefficients are given by Proposition~\ref{v4:prop:interaction-main}. Proposition~\ref{v4:prop:period-effects} gives the corresponding imputation gaps for this design. Under moderator-specific period fixed effects, the contrast between the two groups' gaps equals the same DDD estimand. Under common period fixed effects, the never-treated units cancel from the contrast, leaving the difference between the mean changes of the two groups, which matches the interaction coefficient in Proposition~\ref{v4:prop:interaction-main}(a). Pooling all post-email days into a single coefficient yields smaller estimates. Because every treated recipient shares the same set of treated days, this coefficient averages every post-email day with equal weight (Remark~\ref{rem:twfe-many}(i)).

In \citet{fouirnaies2018}, a multi-period application, the interaction regressions with common and with moderator-specific period fixed effects yield \twfeFoCommon{} and \twfeFoSpecific{} percentage points, respectively. Because the two specifications differ in both their period fixed effects and their regression weights (Proposition~\ref{prop:twfe-many}), neither their agreement nor their divergence tests exclusion or parallel bias.

\section{Literature Audit}\label{sec:si-corpus-audit}

This section documents how we built and coded the literature audit, reports additional codings of moderator types, period effects, and stated assumptions, and presents article-by-article results for the held-out checks. Because the audit sample is drawn from three leading general-interest journals, it likely overstates the quality of applied practice.

\subsection{Corpus, claims, and checks}\label{sec:si-audit-first}

The corpus consists of \nw{\uniAllAud} articles using TWFE or DID with panel data or repeated cross-sections published in APSR (\nw{\auditAPSRArticles}), AJPS (\nw{\auditAJPSArticles}), and JOP (\nw{\auditJOPArticles}) from \uniFirstYear{} to early \uniLastYear{} (Table~\ref{tab:si-audit-years} reports annual counts). We converted each PDF to text with page markers and truncated it at the references or appendix heading, retaining only the main text and footnotes.

\begin{table}[tp]
\centering
\caption{Audited Articles by Year and Journal}\label{tab:si-audit-years}
{\setstretch{1}\footnotesize
\begin{tabular}{@{}lrrrrr@{}}
\toprule
Year & APSR & AJPS & JOP & All & With an interaction \\
\midrule
2010 & 7 & 5 & 7 & 19 & 9 \\
2011 & 11 & 9 & 6 & 26 & 14 \\
2012 & 6 & 4 & 10 & 20 & 15 \\
2013 & 8 & 3 & 4 & 15 & 10 \\
2014 & 11 & 8 & 9 & 28 & 21 \\
2015 & 5 & 7 & 7 & 19 & 14 \\
2016 & 7 & 13 & 13 & 33 & 16 \\
2017 & 3 & 7 & 14 & 24 & 13 \\
2018 & 20 & 11 & 23 & 54 & 25 \\
2019 & 16 & 14 & 21 & 51 & 28 \\
2020 & 22 & 12 & 24 & 58 & 32 \\
2021 & 28 & 17 & 27 & 72 & 38 \\
2022 & 23 & 13 & 40 & 76 & 49 \\
2023 & 21 & 15 & 29 & 65 & 30 \\
2024 & 18 & 23 & 31 & 72 & 35 \\
2025 & 27 & 30 & 64 & 121 & 66 \\
2026 & 24 & 27 & 41 & 92 & 49 \\
\midrule
All & 257 & 218 & 370 & 845 & 464 \\
\bottomrule
\end{tabular}}
\par\smallskip
\begin{minipage}{.97\linewidth}\footnotesize\textit{Notes:} The \nw{\uniAllAud} audited articles by year of publication. \emph{With an interaction}: articles with at least one audited contrast, an interaction with a binary or continuous moderator, three-way specifications included; the subset behind Tables~\ref{tab:universe} and~\ref{tab:current-practice}. Articles are dated by the year of their journal issue, or by the year of online publication if not yet assigned to an issue. Counts for 2026 are incomplete because our database ends in March 2026.\end{minipage}
\end{table}

To assemble the corpus, we screened all \screenPop{} items listed as research articles in our database of the three journals over this period: \screenAPSR{} in APSR, \screenAJPS{} in AJPS, and \screenJOP{} in JOP. This count includes \nw{\screenShort} items of four pages or fewer, mostly book reviews, editors' notes, and errata. An article enters the corpus only if its main text reports a regression meeting two conditions: (1) the data observe the same units in more than one period or form a repeated cross-section sampling the same groups, such as states, in each period, and (2) the specification includes unit or group fixed effects alongside period fixed effects, or the authors describe the design as DID, a triple difference, an event study, or staggered adoption.

Claude Sonnet~5.5 screened every item up to its references, recording the data structure, fixed effects, qualifying specification, and a quoted passage with its page number. For \nw{\screenNoCut} items lacking a references heading, it screened the full text; \nw{\screenTrunc} long texts were truncated at 320{,}000 characters. As a check, GPT-6.1-Sol independently screened \screenGPT{} items: all that Sonnet retained, all it excluded whose text mentions DID, a triple difference, or fixed effects, and \nw{\screenGPTOther} of its other exclusions, \nw{\screenGPTRandom} of which were drawn at random. Claude Opus~5.5 settled the \nw{\screenOpus} disagreements from the same article text. Screening retained \nw{\screenIn} articles, \nw{\screenInRCS} of which use repeated cross-sections; \nw{\screenNoFirstCoding} lacked an extraction record, leaving the \nw{\uniAllAud} audited articles.

For claim coding, Claude Sonnet~5.5 extracted every in-scope comparison and coded the authors' claims and diagnostic checks under instructions fixed in advance. Extraction proceeded in two steps to compile a record for each comparison containing the treatment, moderator, and outcome definitions along with verbatim passages and page numbers; only passages matched to those pages could determine a claim code. This step retained \auditRetainedComparisons{} comparisons across \nw{\auditArticlesWithComparison} articles.

In a separate step, seeing only the extraction record rather than the full article, Sonnet evaluated the three claim categories in a fixed order---negative control, causal moderation, and then effect modification---as defined in the main text, using the wording cues quoted there. A contrast is coded as a negative control when either of two criteria applies: (i) the authors describe the estimate or design as a triple difference (``triple interaction'' alone does not qualify), or (ii) they use the change in an additional group to net out influences shared with the treated group. Claim coding does not distinguish between these two criteria; assumption coding separates them (Section~\ref{sec:si-audit-recode}). Hedged causal statements (``may,'' ``suggests'') are coded as causal moderation, and claims of no difference are coded as effect modification. As a stability check, repeating this coding on \nw{\routeCheckN} articles yielded the same answer on whether an article contains an audited contrast in \nw{\routeCheckArticlesAgree} cases and the same claim code for \nw{\routeCheckLabelAgree} of \nw{\routeCheckPairs} matched contrasts.

To isolate eligible moderator contrasts, we exclude three groups of extracted comparisons: \nw{\auditTreatmentVersion} comparisons across versions or doses of the treatment, \nw{\auditUnresolved} comparisons whose structure the main text does not settle, and \nw{\auditExcludedModNotLabelled} comparisons without a claim code (usually because no matched passage states how the treatment effect varies across the moderator). These exclusions leave \auditAllFormsContrasts{} contrasts across \nw{\auditAllFormsArticles} articles.

From this pool, the audit retains the \auditContrasts{} contrasts (in \nw{\auditContrastArticles} articles) estimated with an interaction between the treatment and either a binary moderator (\nw{\auditBinaryN}) or a continuous moderator (\nw{\auditContinuousN}). The binary group includes \nw{\auditThreeWayN} three-way specifications, which in two periods are equivalent to the interaction regression with moderator-specific period fixed effects. The audit excludes \nw{\auditSplitN} split-sample contrasts, which compare treatment-effect coefficients from separate regressions in each moderator group, and \nw{\auditOtherFormN} contrasts in other forms, such as an interaction with two moderators at once. As Table~\ref{tab:si-audit-split} shows, excluded split-sample contrasts are coded as causal moderation less often than audited interaction contrasts (\auditSplitShareCM\% versus \auditKeptShareCM\%) and are accompanied by a pre-treatment check of the contrast less often (\auditSplitSharePre\% versus \auditKeptSharePre\%).

\begin{table}[tp]
\centering
\caption{Moderator Contrasts by Specification Form}\label{tab:si-audit-split}
\footnotesize\setlength{\tabcolsep}{3.5pt}
\begin{tabularx}{\textwidth}{@{}>{\raggedright\arraybackslash}X r r r r r r r r r@{}}
\toprule
 & & & & \multicolumn{3}{c}{Claim (share of row)} & \multicolumn{3}{c}{Check (share of row)} \\
\cmidrule(lr){5-7}\cmidrule(l){8-10}
& & & & & of which & & Contrast, & Contrast, & Main-effect \\
Specification form & Contrasts & Articles & Share & EM & mechanism & CM & pretrend & any & pretrend \\
\midrule
Audited: interaction contrasts & \auditKeptN & \auditKeptArticles & \auditKeptShareAllForms\% & \auditKeptShareEM\% & \auditKeptShareEMproc\% & \auditKeptShareCM\% & \auditKeptSharePre\% & \auditKeptShareEither\% & \auditKeptShareMainPre\% \\
Split sample & \auditSplitN & \auditSplitArticles & \auditSplitShareAllForms\% & \auditSplitShareEM\% & \auditSplitShareEMproc\% & \auditSplitShareCM\% & \auditSplitSharePre\% & \auditSplitShareEither\% & \auditSplitShareMainPre\% \\
Other form & \auditOtherFormN & \auditOtherFormArticles & \auditOtherFormShareAllForms\% & \auditOtherFormShareEM\% & \auditOtherFormShareEMproc\% & \auditOtherFormShareCM\% & \auditOtherFormSharePre\% & \auditOtherFormShareEither\% & \auditOtherFormShareMainPre\% \\
\addlinespace[3pt]
All forms & \auditAllFormsContrasts & \auditAllFormsArticles & \auditTabAllShare\% & \auditAllFormsShareEM\% & \auditAllFormsShareEMproc\% & \auditAllFormsShareCM\% & \auditAllFormsSharePre\% & \auditAllFormsShareEither\% & \auditAllFormsShareMainPre\% \\
\bottomrule
\end{tabularx}
\vspace{2pt}
\parbox{\textwidth}{\footnotesize \textit{Notes:} The unit is the contrast. EM: effect modification; CM: causal moderation. \emph{Audited}: interaction contrasts with a binary or continuous moderator; three-way specifications count as binary. \emph{Split sample}: the authors
estimate the treatment effect in separate regressions for each moderator group and compare the coefficients.
\emph{Other form}: a form the extraction did not assign to the first two, such as an interaction with two moderators
at once or a comparison shown only in a figure. An article can appear in several
rows. \emph{EM} includes the contrasts that invoke a mechanism (next column). Negative-control
contrasts (the remaining share of each row) number \nw{\auditKeptNCN} among the audited contrasts, \nw{\auditSplitNCN}
among split samples and \nw{\auditOtherFormNCN} among other forms. \emph{Contrast, pretrend}: a pre-treatment check of the contrast. \emph{Contrast, any}: that check or a support or balance check. \emph{Main-effect pretrend}: the article reports a pretrend check for the treatment's
main effect, pooled across groups. Coded by a language model from main texts.}
\end{table}

To code diagnostic checks, a second extraction collected up to 15 candidate diagnostic items from each article's main text. A classification step then coded three features of each item: whether the check was performed; whether it addressed pretrends, support or balance, or neither; and whether it covered the treatment's main effect or named contrasts at the moderator level. A pre-treatment check of the contrast includes pretrends compared across moderator groups, event-study leads for the interaction, or a placebo analysis of the interaction in pre-treatment periods, and all three forms count equally because the coding does not distinguish among them. A support or balance check examines whether treated and untreated observations exist across moderator values, restricts the sample to common support, or compares covariates across moderator groups. Unit-specific trends and added fixed effects count only when used to examine pre-treatment trends, and recoding the moderator does not count as a support or balance check. This step yielded \auditDiagItems{} coded items across \nw{\auditDiagItemArticles} of the \nw{\auditAllFormsArticles} articles containing a contrast of any form.

Automated quality checks flagged \nw{\auditFlagsAny} of the \auditContrasts{} audited claim codes. In \nw{\auditFlagsLongReason} cases, the flag indicates only that the model's rationale exceeded three sentences. In \nw{\auditValidationFailed} remaining case, the contrast triggered a validation rule---such as a decisive quotation not matching the text verbatim---and we retain it as coded. As a next step, we plan to validate these model codes by hand. Section~\ref{sec:si-audit-recode} reports the additional codings of moderator types, period effects, and stated assumptions.

\FloatBarrier
\subsection{Moderators, period effects, and stated assumptions}\label{sec:si-audit-recode}

To classify moderator types, two language models---Claude Sonnet~5.5 and GPT-6.1-Sol (run through Codex)---independently assigned the moderator of each of the \auditContrasts{} audited contrasts (across \nw{\auditMtAllArt} articles) to one of five categories using only the recorded moderator definitions. The models agreed on \auditMtAgree\% of contrasts (Cohen's kappa \auditMtKappa{}, 95\% article-bootstrap interval \auditMtKappaLo{} to \auditMtKappaHi), and Claude Opus~5.5 resolved the \nw{\auditMtDisagreeN} disagreements. Table~\ref{tab:si-audit-modtype} reports the resulting shares by claim.

Because claim coding did not record whether period fixed effects vary across moderator groups, we also coded period effects at the article level (Table~\ref{tab:si-audit-periodfx}); assumption coding records this feature at the contrast level as well. For each of the \nw{\auditInteractionArticles} articles with two-way interaction contrasts (excluding three-way specifications), we selected the first contrast with a time dimension: a calendar panel, repeated cross-sections, event time, birth or entry cohorts, or an outcome measured as a change. Excluding \nw{\pfxNoTimeN} articles whose contrasts compare units at a single time (cross-sections or one-wave experiments) leaves \nw{\pfxN} articles. Using each article's main text---and the most saturated specification when several appeared---Sonnet and GPT-6.1-Sol coded its period effects. (In a regression on changes, the intercept is a common period effect; it varies by moderator group when the regression includes the moderator's main effect.) The coders agreed on \pfxAgree\% of articles (kappa \pfxKappa{}, 95\% interval \pfxKappaLo{} to \pfxKappaHi), and Opus resolved the \nw{\pfxDisagreeN} disagreements from the quoted passages and page numbers. Of the \nw{\pfxN} articles, \nw{\pfxNoPeriodN} include no period effects and \nw{\pfxCannotTellN} cannot be coded; among the remaining \nw{\pfxPeriodTold} articles, \nw{\pfxPooledN} (\pfxPooledPeriodShare\%) impose common period fixed effects across moderator groups.

\begin{table}[tp]
\centering
\caption{Types of Moderator in the \auditModTypeSample{} Audited Contrasts}\label{tab:si-audit-modtype}
\footnotesize\setlength{\tabcolsep}{4pt}
\begin{tabularx}{\textwidth}{@{}>{\raggedright\arraybackslash}X r r r r r r@{}}
\toprule
 & & \multicolumn{5}{c}{Type of moderator (share of the row's contrasts)} \\
\cmidrule(l){3-7}
 & & & Value & Varies over time, & Feature of & \\
 & & Fixed & before & measured with or & treatment, context & Cannot \\
Claim & Contrasts & trait & treatment & after treatment & or period & tell \\
\midrule
Effect modification, description only & \auditMtEMdescN & \auditMtEMdescFixed\% & \auditMtEMdescBase\% & \auditMtEMdescConc\% & \auditMtEMdescCtx\% & \auditMtEMdescUnk\% \\
Effect modification, mechanism & \auditMtEMprocN & \auditMtEMprocFixed\% & \auditMtEMprocBase\% & \auditMtEMprocConc\% & \auditMtEMprocCtx\% & \auditMtEMprocUnk\% \\
Causal moderation & \auditMtCMN & \auditMtCMFixed\% & \auditMtCMBase\% & \auditMtCMConc\% & \auditMtCMCtx\% & \auditMtCMUnk\% \\
\addlinespace[3pt]
All audited contrasts & \auditMtAllN & \auditMtAllFixed\% & \auditMtAllBase\% & \auditMtAllConc\% & \auditMtAllCtx\% & \auditMtAllUnk\% \\
\bottomrule
\end{tabularx}
\vspace{2pt}
\parbox{\textwidth}{\footnotesize \textit{Notes:} All \auditModTypeSample{} audited contrasts, from \nw{\auditMtAllArt} articles. \emph{Fixed trait}: a characteristic of the unit that is fixed, or treated as fixed, over the
panel. \emph{Value before treatment}: a quantity measured before the treatment begins. \emph{Varies over
time, measured with or after treatment}: the treatment could have affected the moderator. \emph{Feature of
treatment, context or period}: a characteristic of the treatment event, of its setting or of the period.
\emph{Cannot tell}: the recorded definition does not say when the moderator was measured. The \nw{\auditMtNCN}
negative-control contrasts are counted in the last row and not shown separately. Two language models assigned the
types from the moderator definitions recorded at extraction, without the articles, and a third settled their
disagreements; hand validation is pending.}
\end{table}

\begin{table}[tp]
\centering
\caption{Period Effects in the \nw{\pfxN} Articles with a Two-Way Interaction over Time}\label{tab:si-audit-periodfx}
\footnotesize\setlength{\tabcolsep}{4pt}
\begin{tabularx}{\textwidth}{@{}>{\raggedright\arraybackslash}X r r r@{}}
\toprule
 & & \multicolumn{2}{c}{Share of} \\
\cmidrule(l){3-4}
 & & & articles with \\
 & & all & codable period \\
Period effects in the interaction specification & Articles & articles & effects \\
\midrule
Common across moderator groups & \pfxPooledN & \pfxPooledShare\% & \pfxPooledPeriodShare\% \\
Differ by moderator group & \pfxAllowN & \pfxAllowShare\% & \pfxAllowPeriodShare\% \\
\quad period effects by moderator group & \pfxModSpecN & \pfxModSpecShare\% & \pfxModSpecPeriodShare\% \\
\quad trends by moderator group & \pfxModTrendN & \pfxModTrendShare\% & \pfxModTrendPeriodShare\% \\
No period effects & \pfxNoPeriodN & \pfxNoPeriodShare\% & \\
Cannot tell & \pfxCannotTellN & \pfxCannotTellShare\% & \\
\addlinespace[3pt]
All & \pfxN & & \\
\bottomrule
\end{tabularx}
\vspace{2pt}
\parbox{\textwidth}{\footnotesize \textit{Notes:} The unit is the article: all \nw{\auditInteractionArticles} articles with at least one two-way contrast
specified as an interaction with a binary or continuous moderator (\nw{\auditInteractionContrasts} contrasts; three-way specifications excluded), less the \nw{\pfxNoTimeN} in which no such contrast has a time dimension; for each article the first such contrast listed with a time dimension was coded. \emph{Common}: the period fixed effects are common to the moderator groups; this includes before/after designs in which the period dummy is itself the treatment, where period effects cannot differ by moderator group because group-specific period effects would absorb the interaction. \emph{Differ by moderator group}: the specification includes period effects
or trends that vary with the moderator. In \nw{\pfxAllowFinerN} of these \nw{\pfxAllowN} articles this holds only because
the fixed effects are finer than the moderator (for example, state-by-year effects with a state-level
moderator). \emph{No period effects}: data observed over time, fitted without period effects or trends. \emph{Cannot tell}: the interacted
model appears only in an appendix and the main text does not tie it to a described specification. The last column uses the \nw{\pfxPeriodTold} articles that impose common period fixed effects or let them differ. Where an article shows several specifications, the most saturated one
was coded. Coded by two language models from the main text, with a third settling disagreements;
hand validation is pending.}
\end{table}

\begin{table}[tp]
\centering
\caption{Agreement between the Two Coders}\label{tab:si-audit-agreement}
\footnotesize\setlength{\tabcolsep}{3pt}
\begin{tabular*}{\textwidth}{@{\extracolsep{\fill}}l r r r l@{}}
\toprule
Field & Codes & Contrasts & Agreement & Kappa [95\% interval] \\
\midrule
Assumption stated & 6 & \auditKFullAssumptionN & \auditKFullAssumptionAgree\% & \auditKFullAssumption{} [\auditKFullAssumptionLo, \auditKFullAssumptionHi] \\
\quad any assumption for the contrast & 2 & \auditKFullAssumptionN & \auditKFullAssumptionTwoAgree\% & \auditKFullAssumptionTwo{} [\auditKFullAssumptionTwoLo, \auditKFullAssumptionTwoHi] \\
Unit fixed effects & 3 & \auditKFullUnitFEN & \auditKFullUnitFEAgree\% & \auditKFullUnitFE{} [\auditKFullUnitFELo, \auditKFullUnitFEHi] \\
Period fixed effects & 4 & \auditKFullPeriodFEN & \auditKFullPeriodFEAgree\% & \auditKFullPeriodFE{} [\auditKFullPeriodFELo, \auditKFullPeriodFEHi] \\
Negative-control use & 3 & \auditKFullNCUseN & \auditKFullNCUseAgree\% & \auditKFullNCUse{} [\auditKFullNCUseLo, \auditKFullNCUseHi] \\
EM target & 4 & \auditKFullEMTargetN & \auditKFullEMTargetAgree\% & \auditKFullEMTarget{} [\auditKFullEMTargetLo, \auditKFullEMTargetHi] \\
\addlinespace[3pt]
Purpose (sample) & 5 & \auditKPilotN & \auditKPilotPurposeAgree\% & \auditKPilotPurpose{} [\auditKPilotPurposeLo, \auditKPilotPurposeHi] \\
\bottomrule
\end{tabular*}
\vspace{2pt}
\parbox{\textwidth}{\footnotesize \textit{Notes:} Coders: Claude Sonnet~5.5 and GPT-6.1-Sol. All audited contrasts, except that negative-control use is shown for the contrasts coded as negative controls, EM target for those coded as effect modification, and purpose for a sample of \nw{\auditKPilotN} contrasts, \nw{\cpSampOut} of them from articles outside the corpus. Intervals from \auditKBootDraws{} bootstrap draws of articles.}
\end{table}

\begin{table}[tp]
\centering
\caption{Codebook for Stated Assumptions and Related Fields}\label{tab:si-audit-codebook}
\footnotesize\setlength{\tabcolsep}{4pt}
\begin{tabularx}{\textwidth}{@{}l >{\raggedright\arraybackslash}p{.27\textwidth} >{\raggedright\arraybackslash}X@{}}
\toprule
Field & Code & The authors \ldots \\
\midrule
Purpose & Describe group effects & report the effect within groups without saying how the effects compare \\
(sample only) & Compare effects & say the effect differs, or does not, across groups, without saying why \\
 & Mechanism & read the difference as evidence about why the treatment works, without saying that changing the moderator would change the effect \\
 & Causal moderation & say the moderator changes, amplifies or weakens the effect (a causal verb or a counterfactual) \\
 & Remove bias & use the other group to net out shared shocks or as a placebo, to estimate the target group's effect \\
\addlinespace[3pt]
Assumption & None & state no identifying assumption \\
stated & Pooled parallel trends only & state or check parallel trends for the pooled effect only \\
 & Within-group parallel trends & state or check parallel trends separately in each group \\
 & Equal biases & state that the groups' untreated trends differ by the same amount, or check pre-treatment differences in their DIDs \\
 & Unaffected group & state that the other group is not affected by treatment \\
 & As-if-random or adjusted moderator & state that the moderator is randomized, as good as random, or adjusted for its confounders \\
\addlinespace[3pt]
Fixed effects & Unit & yes, no, cannot tell \\
 & Period & common to the groups, moderator-specific, none, cannot tell \\
\addlinespace[3pt]
Negative-control & None & neither call the contrast a triple difference nor treat the other group as the comparison for the target group \\
use & Label only & call it a triple difference, or name the other group as the comparison, without saying that it removes bias \\
 & Bias removal & say that the other group nets out influences shared with the target group or removes bias \\
\addlinespace[3pt]
EM target & EM levels & state each group's effect (its sign, size or significance) without a statement about the difference \\
 & EM contrast & state how the groups' effects differ, or whether the interaction is significant \\
 & Both & state each group's effect and the difference between them \\
 & None & make no claim about the groups' effects \\
\bottomrule
\end{tabularx}
\vspace{2pt}
\parbox{\textwidth}{\footnotesize \textit{Notes:} One code per field and contrast. Ties go to the strongest purpose
(from the bottom of the list up), to the assumption most specific to the contrast (as-if-random or adjusted
moderator, equal biases, unaffected group, within-group, pooled, none) and to bias removal over label only. An
assumption counts as stated when the text names it or says a check supports it. A finding that the effect is
significant in one group and not in the other is coded EM levels unless the authors also test the difference.
Quotations of at most \nw{\auditQuoteMaxWords} words with page numbers support every code other than none or cannot tell.}
\end{table}

Claim coding captures authors' claims and diagnostic checks, but not the identifying assumptions they state for each contrast. In our assumption coding, Claude Sonnet~5.5 and GPT-6.1-Sol independently coded four contrast-level features across all \auditContrasts{} audited contrasts (in \nw{\auditContrastArticles} articles; codebook in Table~\ref{tab:si-audit-codebook}):
\begin{enumerate}
\item \emph{Assumption stated}: classifies the identifying assumption stated for the contrast into six categories---none, parallel trends for the pooled effect only, parallel trends within each group, equal biases across groups (the DDD assumption), an unaffected group, or a moderator that is randomized, as good as random, or adjusted for confounders. When multiple apply, coders record the one most specific to the contrast and list all stated assumptions.
\item \emph{Fixed effects}: records whether the regression includes unit fixed effects, whether it includes period fixed effects, and whether any period fixed effects are common across moderator groups.
\item \emph{Negative-control use}: distinguishes contrasts where authors merely label the comparison a triple difference or name the other group as a comparison (label only) from those where authors claim the other group nets out shared influences or removes bias (bias removal).
\item \emph{EM target}: records whether a claim concerns each group's effect (EM levels), the difference between groups' effects (the EM contrast), or both; finding significance in one group but not the other counts as EM levels unless the authors test the difference.
\end{enumerate}
Every code other than ``none'' requires a supporting quotation of at most \nw{\auditQuoteMaxWords} words and its page number. Both models read the extraction record (treatment, moderator, outcome, definitions, and where the estimate is reported) together with the article's main text truncated at the references, and both worked blind to the claim codes. To preserve that blindness, negative-control use and EM target were coded for every contrast; below, we report negative-control use for contrasts coded as negative controls in claim coding and EM target for those coded as effect modification.\par

Before coding stated assumptions for all contrasts, we had both models code three fields---\emph{purpose}, \emph{assumption stated}, and \emph{fixed effects}---on a sample of \nw{\auditKPilotN} contrasts: \nw{\auditKPilotSpecial} marked as negative controls or estimated with a three-way specification, plus \nw{\auditKPilotRandom} drawn at random. The purpose field classified each contrast as describing each group's effect, comparing effects, reading the difference as a mechanism, explicit causal moderation, or removing bias with another group, taking the strongest category when several apply. We had set a kappa of \auditKThreshold{} on purpose and stated assumption as the condition for coding the full set. Stated assumption met that threshold (\auditKPilotAssumption), but purpose did not (\auditKPilotPurpose), mostly because the coders split between reading a difference as a mechanism and explicit causal moderation. Departing from the rule we had set, we proceeded to code stated assumptions (along with fixed effects, negative-control use, and EM target), but not purpose, for all contrasts; the paper therefore retains claim coding's categories.

Table~\ref{tab:si-audit-agreement} reports inter-coder agreement, with one row per field (purpose on the \nw{\auditKPilotN}-contrast sample and every other field on all contrasts). Across all contrasts, kappa for stated assumption is \auditKFullAssumption{}, below the \auditKPilotAssumption{} observed on the \nw{\auditKPilotN}-contrast sample. Most disagreements fall between stating no assumption and stating only parallel trends for the pooled effect, two categories the main text groups together; on whether authors state any contrast-specific assumption, the coders agreed on \auditKFullAssumptionTwoAgree\% of contrasts (kappa \auditKFullAssumptionTwo). Kappa is \auditKFullNCUse{} for negative-control use and \auditKFullEMTarget{} for EM target. Claude Opus~5.5 adjudicated every disagreement on stated assumptions (\nw{\auditKFullAssumptionResolved} contrasts), negative-control use among negative controls (\nw{\auditKFullNCUseResolved}), and EM target among effect-modification contrasts (\nw{\auditKFullEMTargetResolved}). Working from the coders' quoted passages and page numbers alone, Opus selected Sonnet's code \nw{\auditKFullOpusSonnet} times, GPT's code \nw{\auditKFullOpusGPT} times, and a third code \nw{\auditKFullOpusNeither} times. Fixed effects are counted only where both coders agreed. Across coder--field pairs, \auditKFullVerbatimMin\% to \auditKFullVerbatimMax\% of supporting quotations matched the source text verbatim. The shares reported in the main text are unweighted shares of all audited contrasts under these settled codes, which still await hand validation.

Across all audited contrasts, authors state a contrast-specific identifying assumption in \auditAShareContrast\% of cases (95\% interval \auditAShareContrastLo{} to \auditAShareContrastHi): \auditAShareWithin\% state parallel trends within each group, \auditAShareEqual\% equal biases across groups, \auditAShareUnaffected\% an unaffected group, and \auditAShareRandom\% an as-if-random or adjusted moderator. By contrast, \auditAShareNone\% state no identifying assumption and \auditASharePooled\% state only parallel trends for the pooled effect, the boundary where coders disagreed most. At the article level, \auditAArtShareNoneOrPooled\% of the \nw{\auditContrastArticles} articles state no contrast-specific assumption for any contrast. Among causal-moderation contrasts, \auditAOldCMNoneOrPooled\% state no contrast-specific assumption and \auditAOldCMRandom\% state that the moderator is as good as random or adjusted.

The two claim-refinement fields clarify how authors interpret effect-modification and negative-control contrasts. Among effect-modification contrasts, \auditEMTLevelsShare\% (95\% interval \auditEMTLevelsShareLo{} to \auditEMTLevelsShareHi) make claims only about each group's effect (EM levels), \auditEMTContrastShare\% only about the difference (the EM contrast), \auditEMTBothShare\% about both, and \auditEMTNoneShare\% about neither; claims restricted to EM levels are more common among descriptive contrasts (\auditEMTLevelsShareEMdesc\%) than among contrasts invoking a mechanism (\auditEMTLevelsShareEMproc\%). Among the \nw{\auditAOldNCN} negative-control contrasts, \nw{\auditNCUseBiasN} claim that the other group removes bias, \nw{\auditNCUseLabelN} carry only a triple-difference label or name the other group as a comparison, and neither appears in \nw{\auditNCUseNoneN}. Authors describe the placebo group as unaffected by treatment in \nw{\auditNCConceptStated} contrasts and both groups as affected in \nw{\auditNCConceptBothAffected}. Both coders also found a triple-difference label or bias-removal claim in \nw{\auditNCUseOutsideN} contrasts not marked as negative controls in claim coding.

Finally, the fixed-effects fields provide a scope check on the corpus's regression specifications. Among the \nw{\auditFEBothN} contrasts where both coders agreed on both fixed-effects fields, \auditFEBothYes\% (95\% interval \auditFEBothYesLo{} to \auditFEBothYesHi) come from regressions with both unit and period fixed effects, confirming that the audited set extends beyond the TWFE regression studied in this paper. Among the \nw{\auditFECommonOfToldN} contrasts where both coders agreed on whether period fixed effects are common or moderator-specific, \auditFECommonOfTold\% (95\% interval \auditFECommonOfToldLo{} to \auditFECommonOfToldHi) impose common period fixed effects across moderator groups. This share is computed per contrast, whereas the \pfxPooledPeriodShare\% in Table~\ref{tab:si-audit-periodfx} is computed per article from each article's first two-way interaction contrast with a time dimension.

\FloatBarrier
\subsection{Held-out checks of published articles}\label{sec:si-em-screen}

This subsection documents, article by article, the held-out checks of parallel bias summarized in the main text. They cover published interaction and triple-difference analyses from our audit---across effect modification, causal moderation, and negative controls---whose designs permit a held-out check. Aside from excluding repeated cross-sections as noted below, we fixed the universe definition and the coding rules before opening any archive.

\paragraph{Universe.} An article enters the universe if at least one of its contrasts meets five conditions: (1) the contrast interacts a treatment with a moderator; (2) the treatment is binary and switches on at known dates, with untreated units in each moderator group; (3) the same units are observed in at least two periods before treatment; (4) the moderator is time-invariant or measured before treatment; and (5) the authors make a claim resting on the contrast---either that the effect varies with the moderator or, for a negative control, that the target-group effect survives the comparison-group adjustment. When treatment switches on and off, each treatment spell enters with its own start. Repeated cross-sections fall outside the universe through condition 3, because the check requires observing the same units over time. We excluded them only after computing the checks for \nw{\cpRcsDone} such articles; neither the joint Wald test nor the equivalence test rejects in any of them.

\paragraph{Coding.} Two coders, working independently from the published text, coded \nw{\cpContr} contrasts in \nw{\cpArt} panel-data articles---all contrasts not ruled out on conditions 2--4 by an initial reading of the extraction records. Before adjudication, the coders agreed on condition 2 for \cpAgreeTwo{} of contrasts (Cohen's kappa \cpKappaTwo{}), on condition 3 for \cpAgreeThree{} (kappa \cpKappaThree{}), on condition 4 for \cpAgreeFour{} (kappa \cpKappaFour{}), on condition 5 (the claim) for \cpAgreeClaim{} (kappa \cpKappaClaim{}), and on whether the article qualifies for \cpAgreeArt{} of articles. A third reader resolved \nw{\cpDisp} disputed contrasts in \nw{\cpDispArt} articles. The resulting universe comprises \nw{\emxU} articles---\nw{\emxEmU} effect modification, \nw{\emxCmU} causal moderation, and \nw{\emxNcU} negative control---with one key contrast per article; an article qualifying on more than one claim type keeps its effect-modification contrast. Another \nw{\cpNullOnly} articles meet conditions 1--4 but claim only that the effect does not vary; they remain outside the universe because a pre-treatment check cannot evaluate a null-heterogeneity claim. Because the universe is small, we checked every article rather than sampling.

Because the initial reading of the extraction records could have missed eligible articles---and was applied only to effect-modification contrasts, ruling out every such contrast in \nw{\cpOth} panel-data articles---the coders also coded the effect-modification contrasts in \nw{\cpChkN} of those articles drawn at random. Of these, \nw{\cpChkQual} qualified, which implies about \nw{\cpChkMissed} missed articles (95\% upper bound: \nw{\cpChkHi}).

\paragraph{The check.} In each article, we select the first qualifying contrast in the audit's order. For a negative control, the moderator is the target-group indicator, and the check asks whether the target and comparison groups diverge before treatment. We first reproduce the published interaction using the printed estimate from the main text, or from the supplement or a published corrigendum when the main text reports it only in a figure or in words. For \citet{gulzar2024}, who report only binned effects in a figure, we reproduce those instead. We then apply the imputation estimator in the main text with moderator-specific period fixed effects. Where the published model weights observations---\citet{atkinson2014}, \citet{benmenachem2023}, \citet{kramon2022}, \citet{moralesarilla2025}, and \citet{rendleman2025}---we apply the same weights in the first stage, the moderator contrast, and the held-out curve. \citet{atkinson2014} model the change in vote share without county effects, so our first stage omits unit effects there, and we drop county-elections exposed to the Republican convention, a second treatment. Before each treated unit's first treated period (or each spell's start), we hold out its last $k=\min(3, p-1)$ untreated periods, where $p$ is the number of pre-treatment periods in the data. When cohorts differ in $p$, the case files record whether $k$ is set per unit or in common, and units left with no untreated first-stage period drop from the held-out average. Confidence intervals come from \nw{\emcDraws} bootstrap draws, clustered as in the original article except in \citet{bisbee2025}, whose speaker-by-hearing clusters do not contain whole units (we cluster by speaker). A moderator with only a few values is treated as discrete---an extension of the binary case in which each category receives its own period fixed effects, the contrast is top minus bottom category, and the continuous-moderator flatness test defined below does not apply (this applies to the income tercile of \citet{cremaschi2025ajps}, which coders had recorded as continuous, and the three professionalism categories of \citet{mcgrath2025}). %

We report three tests at the 5\% level:
(1) a joint Wald test that all $k$ held-out contrasts (or moderator slopes) are zero, using the bootstrap covariance with the $F$ reference of Remark~\ref{rem:boot-se} (or, for \citet{dorsch2019}, the multiple-imputation statistic of \citet{li1991}), where a $\chi^2_k$ reference gives the same decision in all \nw{\emxWaldN} checks;
(2) an equivalence test whose null hypothesis is that the held-out average is at least half the post-treatment contrast in absolute value, rejecting when the average's 90\% interval lies within plus or minus half that contrast; and
(3) for continuous moderators, a flatness test of the null hypothesis that the held-out curve is flat between the moderator's 5th and 95th percentiles.
Before computing any check, we fixed $k$, the equivalence margin, and a decision rule based on the equivalence test, per-period 95\% intervals, and the curve's pointwise band; we added the joint Wald and flatness tests after seeing the first results and now report the tests in place of that rule. Because the equivalence margin is half the post-treatment contrast from the same estimator, the margin is itself estimated and the equivalence test is approximate. %

\paragraph{What we could check.} Table~\ref{tab:si-em-funnel} counts the articles at each step, Table~\ref{tab:si-em-census} lists every article, and Table~\ref{tab:si-em-census-data} gives each article's outcome, replication archive, sample size, and published and reproduced estimates. Of the \nw{\emxU} articles in the universe, \nw{\emxStatusOne} lack a public archive or the key data, leaving \nw{\emxWithData} with data (including \citet{kramon2022}, \citet{fouirnaies2018}, and \citet{xu2015}, whose data we already held). Among these, \nw{\emxNotRepro} print no numerical estimate for the key interaction in the main text or an accessible supplement, leaving nothing to reproduce. In another \nw{\emxOutData} articles, the data reveal that the moderator is measured after treatment starts or varies over time, reducing the eligible universe to \nw{\emxUonData} articles. In \nw{\emxNotComp} further articles, we reproduce the published estimate but cannot compute the check.

Each non-computable case lacks usable pre-treatment comparisons. In \citet{kogan2021}, all counties are treated by the end of the rollout, leaving no untreated comparisons in later held-out years. In \citet{rigterink2020}, only two groups carry the moderator, so some held-out months have no untreated moderated group and most bootstrap draws omit one of the two. In \citet{pulejo2024}, nearly all candidates first appear with the bishop already in office, leaving the single held-out election in the non-native group with no other untreated election to fit the candidate's own level. The check runs in the remaining \nw{\emxComputed} articles: \nw{\emxEmComputed} effect-modification, \nw{\emxCmComputed} causal-moderation, and \nw{\emxNcComputed} negative-control contrasts.

\paragraph{Test results.} Across the \nw{\tstN} computable checks, the equivalence test rejects in \nw{\tstEqRej} cases, including \citet{fouirnaies2018} under the simplified specification described below. Combining the two diagnostics, both the joint Wald test and the equivalence test reject in only \nw{\tstBoth} cases; only the joint Wald test rejects in \nw{\tstWaldOnly}, only the equivalence test in \nw{\tstEqOnly}, and neither in \nw{\tstNeither}. These counts use the version of the equivalence test that treats the margin as known (Section~\ref{sec:si-equivalence}). The version with asymptotic level 5\% (Section~\ref{sec:si-pretest-theory}) rejects in \nw{\tstEqTwoRej} of the \nw{\tstN} checks, and together with the joint Wald test in \nw{\tstBothTwo}; neither rejects in \nw{\tstNeitherTwo}. The two versions disagree in \nw{\tstEqTwoDiffer} checks, \citet{paglayan2020} and \citet{sances2016}, where only the known-margin version rejects. Of the \nw{\tstEqNoRej} checks in which the equivalence test does not reject, the held-out average itself falls outside the margin in \nw{\tstEqNoRejOut} and inside it---with a 90\% interval reaching past the margin---in \nw{\tstEqNoRejIn}. Among continuous-moderator checks, the flatness test rejects in \citet{atkinson2014}, \citet{morris2021}, \citet{gottlieb2019}, and \citet{cremaschi2025apsr}. Sample size matters for these counts: all \nw{\tstWaldRej} joint Wald rejections occur among the \nw{\tstBigN} checks with at least 250 clusters, and none among the \nw{\tstSmallN} with 200 or fewer.

Two binary checks in which the equivalence test rejects require specification qualifiers. In \citet{fouirnaies2018}, the main text's negative-control application, the check cannot include the published legislator-session effects, so it uses sector-group period fixed effects and drops legislator-sessions whose only post is another chair or a leadership position. These dropped legislator-sessions and the sessions of an earlier chair spell still count among the $k$ sessions before a spell and are not replaced by earlier ones. Under this specification, the held-out 90\% interval ($[\emxFoAvgLo{},\emxFoAvgHi{}]$) lies well inside the margin of plus or minus \emxFoHalf{} (equivalence $p\tstFoEqPrel{}$). In \citet{paglayan2020}, the held-out 90\% interval ($[\emxPgAvgLo{},\emxPgAvgHi{}]$) lies inside the margin of plus or minus \emxPgHalf{} (equivalence $p\tstPgEqPrel{}$) only because the imputation estimator's post-treatment contrast ($\emxPgPost{}$) is larger in absolute value than the published estimate ($\emxPgPub{}$). Evaluated against half the published coefficient, the interval extends past the margin. %

\paragraph{Multiple imputations.} \citet{dorsch2019} combine results across \nw{\dorNimp} multiple imputations of the Gini series. We run the check on each imputation using the same \nw{\emcDraws} country-level bootstrap draws and compute percentile intervals from all draws pooled across imputations. This pooled-sample approach \citep{schomaker2018} requires many imputations; because each imputation's draws center near its own estimate, the pooled spread approximately combines within- and between-imputation variation, though it differs from Rubin's combination rules. Percentile intervals match our procedure in the other checks and avoid distortion from the few draws on single imputations that yield extreme estimates. \citet{eubank2022} also impute missing outcomes; we rebuilt their imputations to reproduce the published estimate, but our check uses observed state-years only.

In \citet{dorsch2019}, the held-out slopes and curve band cover zero. The 90\% interval for the held-out average is $[\dorHoAvgLo{},\dorHoAvgHi{}]$ per ten Gini points, extending past the margin of plus or minus \dorHalf{} on both sides, so the equivalence test does not reject ($p\tstDoEqPrel{}$). By contrast, averaging the bootstrap draws across imputations omits between-imputation variation and would give $[\dorHoAvgLoNoMI{},\dorHoAvgHiNoMI{}]$, leading to a rejection. Intervals based on Rubin's total variance with a $t$ reference also reach past the margin ($[\dorHoAvgLoT{},\dorHoAvgHiT{}]$), and the joint Wald test uses the multiple-imputation statistic of \citet{li1991}. Separately, the article remains in the universe even though its moderator varies across a country's democratic spells (Section~\ref{sec:si-case-dorsch}).

\paragraph{Limits.} The check covers \nw{\emxComputed} of the \nw{\emxUonData} articles that remain eligible once the data are examined (out of \nw{\emxU} in the text-coded universe). We set the equivalence margin from the imputation contrast, which is smaller in absolute value than the published coefficient in \nw{\emxPostSmaller} of the \nw{\emxPostN} articles that print a comparable coefficient (narrowing the margin) and of opposite sign in \nw{\emxSignFlip}. Setting the margin at half the post-treatment contrast is one choice among several: a wider margin would cause the equivalence test to reject more often, whereas the joint Wald and flatness tests do not depend on the margin.

\begin{table}[tp]
\caption{From the Audit to the Check: Interaction Analyses}\label{tab:si-em-funnel}
\centering
\footnotesize
\begin{tabular}{@{}lrrrr@{}}
\toprule
Step & All & EM & CM & NC \\
\midrule
Universe: key contrast with a claim that rests on it & \emxU{} & \emxEmU{} & \emxCmU{} & \emxNcU{} \\
\quad No public archive, or key data not in it & \emxStatusOne{} & \emxEmStatusOne{} & \emxCmStatusOne{} & \emxNcStatusOne{} \\
Data available & \emxWithData{} & \emxEmWithData{} & \emxCmWithData{} & \emxNcWithData{} \\
\quad Key interaction not printed & \emxNotRepro{} & \emxEmNotRepro{} & \emxCmNotRepro{} & \emxNcNotRepro{} \\
\quad Out of the universe on the data: moderator timing & \emxOutData{} & \emxEmOutData{} & \emxCmOutData{} & \emxNcOutData{} \\
\quad Reproduced, check not computable & \emxNotComp{} & \emxEmNotComp{} & \emxCmNotComp{} & \emxNcNotComp{} \\
Check computed & \emxComputed{} & \emxEmComputed{} & \emxCmComputed{} & \emxNcComputed{} \\
\quad Wald test rejects & \tstWaldRej{} & \tstWaldRejEM{} & \tstWaldRejCM{} & \tstWaldRejNC{} \\
\quad Equivalence test rejects & \tstEqRej{} & \tstEqRejEM{} & \tstEqRejCM{} & \tstEqRejNC{} \\
\quad Curve testable (continuous moderator) & \tstCurveN{} & \tstCurveNEM{} & \tstCurveNCM{} & \tstCurveNNC{} \\
\quad\quad Flatness test rejects & \tstFlatRej{} & \tstFlatRejEM{} & \tstFlatRejCM{} & \tstFlatRejNC{} \\
\bottomrule
\end{tabular}
\par\smallskip
\begin{minipage}{0.92\textwidth}\footnotesize\textit{Notes:} One key contrast per article; the column is the claim type of that contrast. EM, effect modification; CM, causal moderation; NC, negative control. Of the \nw{\cpArt} articles coded, \nw{\cpNullOnly} meet conditions 1--4 but claim only that the effect does not differ, and \nw{\cpNoClaim} make no claim about it; neither group is in the universe. Data available includes \nw{\emxHeld} articles whose data we already held and \nw{\emxTermsAcc} whose archives' custom terms of use we accepted before downloading. Test rows count rejections at the 5\% level.
\end{minipage}
\end{table}

\clearpage
{\footnotesize\setlength{\tabcolsep}{2pt}\linespread{1}\selectfont
\begin{longtable}{@{}>{\raggedright\arraybackslash}p{0.27\textwidth} >{\raggedright\arraybackslash}p{0.32\textwidth} c c >{\raggedright\arraybackslash}p{0.17\textwidth} c@{}}
\caption{Held-Out Checks of Published Articles: Status of Each Article}\label{tab:si-em-census}\\
\toprule
Article & Key contrast & Claim & Moderator & $p$-values & Panel \\
\midrule
\endfirsthead
\multicolumn{6}{@{}l}{\textit{Table \thetable, continued}}\\
\toprule
Article & Key contrast & Claim & Moderator & $p$-values & Panel \\
\midrule
\endhead
\midrule\multicolumn{6}{r@{}}{\textit{Continued on next page}}\\
\endfoot
\bottomrule
\multicolumn{6}{@{}p{\textwidth}@{}}{\linespread{1}\selectfont\textit{Notes:} One row per article in the universe. Key contrast: treatment $\times$ moderator, the first qualifying contrast in the audit's order. Claim: EM, the authors present the interaction as effect modification; CM, they read the moderator causally; NC, the moderator marks a comparison group used to remove bias. Moderator: C, continuous; B, binary, as coded from the article text; D, discrete: a few categories, checked as an extension of the binary case (top minus bottom category). $p$-values, in order: the Wald test that all held-out contrasts are zero; the equivalence test, whose null hypothesis is that the held-out average is at least half the post-treatment contrast in absolute value; and, for a continuous moderator, the test that the held-out curve is flat between the moderator's 5th and 95th percentiles (--: fewer than 95\% of the bootstrap curves span that range). The equivalence test rejects at $p\le 0.05$, which matches the 90\% interval lying inside the margin; the others reject at $p<0.05$. For \citet{paglayan2020}, the printed number comes from the published corrigendum. $^{\dagger}$Data the project already held. $^{\ddagger}$Intervals include the variation between the authors' multiple imputations (paragraph ``Multiple imputations''). Panel: the panel number in Figures~\ref{fig:census-matrix-bin} and~\ref{fig:census-matrix-cont} of the main text, in alphabetical order of first author within each moderator type. In \citet{malesky2012}, the moderator is measured for groups rather than units and takes unevenly spaced values, so some neighboring values lie further apart than the kernel's bandwidth; where a window holds no observations, the curve is undefined and left blank, and near these points many bootstrap draws are undefined too, so the bands there rest on fewer draws.}\\
\endlastfoot
\citet{benmenachem2023} & traffic stop $\times$ Black voter & NC & B & \ensuremath{<}0.001; 0.005 & 1 \\
\citet{bisbee2025} & Yellen as chair $\times$ legislator's gender & EM & B & 0.078; 0.694 & 2 \\
\citet{buenodemesquita2023} & concordats $\times$ diocesan wealth & EM & B & 0.315; 0.070 & 3 \\
\citet{chen2025} & reform in stronghold $\times$ aristocrat & NC & B & 0.655; 0.568 & 4 \\
\citet{cremaschi2025ajps} & 2010 reform $\times$ prior household income & EM & D & \ensuremath{<}0.001; 1.000 & 5 \\
\citet{eubank2022} & Voting Rights Act Section 5 coverage $\times$ Black vs.\ white & NC & B & 0.539; 0.202 & 6 \\
\citet{fouirnaies2018} & committee chair $\times$ regulated sector & NC & B & 0.805; \ensuremath{<}0.005$^{\dagger}$ & 7 \\
\citet{gallego2025} & party quota $\times$ nuclear family & EM & B & 0.184; 0.580 & 8 \\
\citet{gulzar2020} & Scheduled Area after PESA $\times$ ST plurality & EM & B & 0.037; 0.955 & 9 \\
\citet{hankinson2023} & district elections $\times$ low segregation & EM & B & 0.607; 0.535 & 10 \\
\citet{mcgrath2025} & female legislator $\times$ professionalism & EM & D & 0.032; 0.970 & 11 \\
\citet{moralesarilla2025} & opposition visit $\times$ focal parish & EM & B & \ensuremath{<}0.001; 0.995 & 12 \\
\citet{paglayan2020} & democratization $\times$ prior primary enrollment & EM & B & 0.585; 0.050 & 13 \\
\citet{rendleman2025} & state EITC $\times$ county exposure & EM & B & 0.632; 0.840 & 14 \\
\citet{xu2015} & large clan's village chair $\times$ clan cohesion & EM & B & 0.932; 0.405$^{\dagger}$ & 15 \\
\citet{atkinson2014} & Democratic convention $\times$ county partisanship & EM & C & \ensuremath{<}0.001; 1.000; \ensuremath{<}0.005 & 16 \\
\citet{bokobza2022} & failed coup $\times$ minister's experience & EM & C & 0.338; 0.290; 0.540 & 17 \\
\citet{cremaschi2025apsr} & olive-tree disease $\times$ distance to public services & EM & C & \ensuremath{<}0.001; 0.420; \ensuremath{<}0.005 & 18 \\
\citet{dorsch2019} & democracy $\times$ pre-democracy inequality & EM & C & 0.999; 0.141; 1.000$^{\ddagger}$ & 19 \\
\citet{dreher2022} & Security Council seat $\times$ prior voting with the US & EM & C & 0.720; 0.270; 0.535 & 20 \\
\citet{fouirnaies2018ajps} & control of committee assignments $\times$ professionalization & EM & C & 0.233; 0.310; 0.200 & 21 \\
\citet{garfias2026} & mining technology $\times$ travel time to Mexico City & EM & C & 0.091; 0.975; 0.280 & 22 \\
\citet{gottlieb2019} & local government split $\times$ distance to old headquarters & EM & C & 0.001; 1.000; 0.015 & 23 \\
\citet{gulzar2024} & local elections $\times$ distance to mines & EM & C & \ensuremath{<}0.001; 0.280; 0.060 & 24 \\
\citet{kramon2022} & urban residence $\times$ age & EM & C & 0.395; 0.565; 0.075$^{\dagger}$ & 25 \\
\citet{malesky2012} & web transparency $\times$ provincial Internet use & CM & C & 0.209; 0.730; -- & 26 \\
\citet{morris2021} & Amendment Four (2018) $\times$ years since release & EM & C & \ensuremath{<}0.001; 0.005; \ensuremath{<}0.005 & 27 \\
\citet{sances2016} & appointed assessor $\times$ share aged 65+ & CM & C & 0.649; 0.020; 0.610 & 28 \\
\citet{kogan2021} & food stamps $\times$ high poverty & EM & B & Check not computable &  \\
\citet{rigterink2020} & leader killed $\times$ central control & EM & B & Check not computable &  \\
\citet{pulejo2024} & connected bishop in district $\times$ bishop native to district & CM & B & Check not computable &  \\
\citet{kogan2016} & AYP failure $\times$ pre-November election & CM & B & Out: moderator not fixed before onset &  \\
\citet{mangonnet2022} & mayor's alignment $\times$ president's prior vote share & EM & C & Out: moderator not fixed before onset &  \\
\citet{honig2023} & appeals mechanism $\times$ civil society involvement & EM & C & Out: moderator not fixed before onset &  \\
\citet{leipziger2024} & democratization $\times$ group socioeconomic status & EM & C & Out: moderator not fixed before onset &  \\
\citet{valentim2024} & no private booth $\times$ station turnout & EM & C & Out: moderator not fixed before onset &  \\
\citet{daniele2025} & fiscal rule extension $\times$ EU funds & NC & C & Out: moderator not fixed before onset &  \\
\citet{wood2015} & humanitarian aid $\times$ peacekeepers & CM & C & Out: moderator not fixed before onset &  \\
\citet{jiang2018} & connection to provincial secretary $\times$ secretary's preference & CM & B & Out: moderator not fixed before onset &  \\
\citet{helms2026} & IT boom $\times$ SC or ST share & EM & C & Out: moderator not fixed before onset &  \\
\citet{fouirnaies2015} & copartisan council $\times$ council tier & EM & B & No printed number &  \\
\citet{motolinia2021} & reelection incentives $\times$ single-seat district share & EM & C & No printed number &  \\
\citet{garciamontoya2022} & school shooting $\times$ gun-law strictness & EM & D & No printed number &  \\
\citet{baral2025} & Kumbh Mela $\times$ Muslim share & EM & C & No printed number &  \\
\citet{foos2022} & Sun boycott in Merseyside $\times$ birth cohort & NC & B & Data not in archive &  \\
\citet{morris2023} & post-hurricane administrative changes $\times$ weather-only voters & NC & B & Estimation sample not in archive &  \\
\citet{hainmueller2019} & direct democracy $\times$ SVP vote share & EM & C & Data private &  \\
\citet{pond2020} & corporate tax increase $\times$ asset mobility & CM & C & Data not in archive &  \\
\citet{pierskalla2020} & direct elections $\times$ Muslim share & EM & C & Data private &  \\
\citet{morris2025} & \emph{Shelby County} $\times$ Obama vote share & EM & C & Data not in archive &  \\
\pagebreak
\citet{anzia2011} & female representative $\times$ district ideology & EM & C & No public archive &  \\
\citet{carnegie2014} & joint WTO membership $\times$ contract intensity & EM & C & No public archive &  \\
\citet{truex2014} & CEO's NPC seat $\times$ state ownership share & EM & C & No public archive &  \\
\citet{beazer2015} & political centralization $\times$ political competition & EM & C & No public archive &  \\
\citet{margalit2013} & personal economic shock $\times$ initial party identification & EM & D & No public archive &  \\
\end{longtable}}

\clearpage %
{\scriptsize\setlength{\tabcolsep}{2.5pt}
\begin{longtable}{@{}>{\raggedright\arraybackslash}p{0.19\textwidth} >{\raggedright\arraybackslash}p{0.24\textwidth} >{\raggedright\arraybackslash}p{0.16\textwidth} r r c >{\raggedright\arraybackslash}p{0.1\textwidth} >{\raggedright\arraybackslash}p{0.1\textwidth}@{}}
\caption{Held-Out Checks of Published Articles: Data and Reproduction}\label{tab:si-em-census-data}\\
\toprule
Article & Outcome & Archive (DOI) & Units & Clusters & $k$ & Published & Reproduced \\
\midrule
\endfirsthead
\multicolumn{8}{@{}l}{\textit{Table \thetable, continued}}\\
\toprule
Article & Outcome & Archive (DOI) & Units & Clusters & $k$ & Published & Reproduced \\
\midrule
\endhead
\midrule\multicolumn{8}{r@{}}{\textit{Continued on next page}}\\
\endfoot
\bottomrule
\multicolumn{8}{@{}p{\textwidth}@{}}{\textit{Notes:} One row per article in the universe, in the order of Table~\ref{tab:si-em-census}, which gives each article's status. Outcome: the outcome of the key contrast. Archive: the replication archive on Harvard Dataverse, if any. Units: the panel units in the data used for the check. Clusters: the resampled clusters, as in the original study except in \citet{bisbee2025} (Section~\ref{sec:si-em-screen}); blank where our case record does not give the number. $k$: held-out pre-treatment periods. Published: the key interaction coefficient (standard error) as printed, with the sign reversed for \citet{sances2016}, who codes elected rather than appointed assessors, and blank for \citet{gulzar2024}, whose binned effects we reproduced instead. Reproduced: the same coefficient computed from the archive, rounded to one more digit than printed; every reproduced coefficient is within one unit of the last printed digit except in \citet{eubank2022}, whose multiple imputations we rebuilt from the archive, and \citet{atkinson2014}, whose posted code gives estimates slightly different from the printed table. $^\dagger$The reproduced standard error differs from the printed one by more than rounding.}\\
\endlastfoot
\citet{benmenachem2023} & Individual voter turnout & \nolinkurl{10.7910/DVN/YGTFBW} & 587452 & 231811 & 2 & $0.008$ ($0.002$) & $0.0078$ ($0.0025$) \\
\citet{bisbee2025} & Whether the utterance is an interruption of the Fed chair (Interrupting) & \nolinkurl{10.7910/DVN/N2XICI} & 251 & 251 & 3 & $0.0529$ ($0.0437$) & $0.05295$ ($0.04367$) \\
\citet{buenodemesquita2023} & Bishop aligned with the Church & \nolinkurl{10.7910/DVN/JBXFCE} & 187 & 187 & 3 & $-0.12$ ($0.06$) & $-0.117$ ($0.058$) \\
\citet{chen2025} & Highest office rank & \nolinkurl{10.7910/DVN/AU1MVC} & 147 & 106 & 3 & $3.381$ & $3.3815$ ($1.1168$) \\
\citet{cremaschi2025ajps} & Vote share for pro-redistribution parties & \nolinkurl{10.7910/DVN/I3VHZK} & 7964 & 7964 & 2 & $2.1$ & $2.10$ ($0.38$) \\
\citet{eubank2022} & Black minus white state prison admissions rate & \nolinkurl{10.7910/DVN/FUFDYH} & 36 & 18 & 3 & $4.75$ ($1.8$) & $4.782$ ($1.76$) \\
\citet{fouirnaies2018} & Legislator's share of a sector's donations (percentage points) & \nolinkurl{10.7910/DVN/GTXZ4J} & 138115 & 15499 & 3 & $0.94$ ($0.07$) & $0.945$ ($0.068$) \\
\citet{gallego2025} & Share of women councilors & \nolinkurl{10.7910/DVN/K3I9J2} & 6275 &  & 2 & $1.108$ ($0.313$) & $1.1077$ ($0.3126$) \\
\citet{gulzar2020} & PMGSY road (Road=1) & \nolinkurl{10.7910/DVN/BOWEJG} & 14933 & 14933 & 3 & $0.013$ ($0.006$) & $0.0132$ ($0.0055$) \\
\citet{hankinson2023} & Logged multifamily housing units permitted & \nolinkurl{10.7910/DVN/SMZD06} & 40 &  & 3 & $0.388$ ($0.872$) & $0.3879$ ($0.8220$)$^\dagger$ \\
\citet{mcgrath2025} & Logged State Legislative Effectiveness Score (SLES) & \nolinkurl{10.7910/DVN/SR0IQI} & 4059 & 4059 & 3 & $0.192$ ($0.092$) & $0.1920$ ($0.0922$) \\
\citet{moralesarilla2025} & Chavista vote share & \nolinkurl{10.7910/DVN/FLDXM9} & 1131 & 1131 & 3 & $0.0108$ ($0.00501$) & $0.01083$ ($0.005009$) \\
\citet{paglayan2020} & Primary school enrollment rate (SER) & \nolinkurl{10.7910/DVN/X2VJJX} & 78 & 78 & 3 & $-9.2$ ($4.0357$) & $-9.16$ ($4.03570$) \\
\citet{rendleman2025} & Two-party Democratic vote share for governor & \nolinkurl{10.7910/DVN/HDOEPP} & 3052 & 48 & 3 & $-0.01$ ($0.02$) & $-0.008$ ($0.020$) \\
\citet{xu2015} & Log public investment & authors' website & 200 & 200 & 3 & $0.204$ ($0.261$) & $0.2039$ ($0.2614$) \\
\citet{atkinson2014} & Change in Democratic vote share & author's website & 3108 & 3108 & 3 & $0.545$ ($0.149$) & $0.5565$ ($0.1541$)$^\dagger$ \\
\citet{bokobza2022} & Minister purged & \nolinkurl{10.7910/DVN/GCDJ25} & 121 &  & 3 & $-0.1$ ($0.05$) & $-0.10$ ($0.052$) \\
\citet{cremaschi2025apsr} & Far-right vote share in national elections & \nolinkurl{10.7910/DVN/3QAQ9O} & 250 & 250 & 3 & $4.3$ & $4.34$ ($0.96$) \\
\citet{dorsch2019} & Net Gini coefficient & \nolinkurl{10.7910/DVN/D64FNB} & 93 & 93 & 3 & $-0.026$ ($0.01$) & $-0.0256$ ($0.008$) \\
\citet{dreher2022} & Logged US aid & \nolinkurl{10.7910/DVN/CGXPF5} & 152 &  & 3 & $2.045$ ($0.936$) & $2.0451$ ($0.9360$) \\
\citet{fouirnaies2018ajps} & Interest-group contributions & \nolinkurl{10.7910/DVN/PGCVDP} & 16315 & 16315 & 3 & $-0.00$ ($0.01$) & $-0.004$ ($0.005$) \\
\citet{garfias2026} & Direct rule & \nolinkurl{10.7910/DVN/WGT8QV} & 144 & 144 & 3 & $0.11$ ($0.036$) & $0.110$ ($0.0360$) \\
\citet{gottlieb2019} & Change in incumbent (PDS) vote share & \nolinkurl{10.7910/DVN/QJ9E9M} & 3540 & 284 & 2 & $0.022$ ($0.015$) & $0.0218$ ($0.0148$) \\
\citet{gulzar2024} & VCF forest index & \nolinkurl{10.7910/DVN/01HXNF} & 59737 &  & 3 &  &  \\
\citet{kramon2022} & Importance of ethnic or tribal origin & \nolinkurl{10.7910/DVN/B8TWK2} & 8922 & 141 & 1 & $-0.015$ ($0.007$) & $-0.0149$ ($0.0074$) \\
\citet{malesky2012} & Query-session participation & \nolinkurl{10.7910/DVN1/22636} & 461 & 64 & 3 & $-0.17$ ($0.03$) & $-0.170$ ($0.030$) \\
\citet{morris2021} & General election turnout & \nolinkurl{10.7910/DVN/A81LPK} & 246288 &  & 3 & $0.002$ ($0.0002$) & $0.0021$ ($0.00015$) \\
\citet{sances2016} & Reassessment & \nolinkurl{10.7910/DVN/VDH088} & 510 & 510 & 3 & $-31.3$ ($11.18$) & $-31.30$ ($11.181$) \\
\citet{kogan2021} & Democratic vote share & \nolinkurl{10.7910/DVN/WX6ZPC} & 2996 & 2996 & 3 & $1.08$ ($0.331$) & $1.080$ ($0.3317$)$^\dagger$ \\
\citet{rigterink2020} & Logged attacks by the group & \nolinkurl{10.7910/DVN/MNRIEP} & 13 & 13 & 2 & $1.247$ ($0.393$) & $1.2473$ ($0.4617$)$^\dagger$ \\
\citet{pulejo2024} & Log preference votes (also share of preference votes and probability of election) & \nolinkurl{10.7910/DVN/KJWKLR} & 180 & 180 & 1 & $0.291$ ($0.097$) & $0.2907$ ($0.0966$) \\
\citet{kogan2016} & Levy passage & \nolinkurl{10.7910/DVN/29095} & 562 & 562 &  & $0.0468$ ($0.033$) & $0.04680$ ($0.0330$) \\
\citet{mangonnet2022} & Federal protected area coverage & \nolinkurl{10.7910/DVN/N6LIMH} & 121141 & 2075 &  & $-0.036$ ($0.017$) & $-0.0360$ ($0.0182$)$^\dagger$ \\
\citet{honig2023} & Project Success & \nolinkurl{10.7910/DVN/JQGLHX} & 12 &  &  & $0.0197388$ ($0.0410255$) & $0.01973880$ ($0.04102230$)$^\dagger$ \\
\citet{leipziger2024} & Relative group income & \nolinkurl{10.7910/DVN/4UOQUR} & 395 & 395 &  & $15.308$ ($3.909$) & $15.3080$ ($3.9090$) \\
\citet{valentim2024} & PP vote share & \nolinkurl{10.7910/DVN/AGSROX} &  &  &  & $-2.682$ &  \\
\citet{daniele2025} & Corruption investigations per 1,000 inhabitants (standardized) & \nolinkurl{10.7910/DVN/UMMAJU} & 2339 & 2339 &  & $0.351$ ($0.162$) & $0.3510$ ($0.1620$) \\
\citet{wood2015} & Violence (one-sided violence against civilians) & \nolinkurl{10.7910/DVN/29076} & 388 &  &  & $-0.001$ ($0.001$) & $-0.0015$ ($0.0011$) \\
\citet{jiang2018} & City GDP growth at t+2 & \nolinkurl{10.7910/DVN/XZ0IZE} & 326 & 326 &  & $0.481$ ($0.214$) & $0.4813$ ($0.2147$)$^\dagger$ \\
\citet{helms2026} & Logged bilateral internal migration flow & \nolinkurl{10.7910/DVN/E0BJIZ} &  &  &  & $-0.003$ ($0.001$) & $-0.0034$ ($0.0009$) \\
\citet{fouirnaies2015} & Log Specific Grants per capita & \nolinkurl{10.7910/DVN/29427} &  &  &  &  &  \\
\citet{motolinia2021} & Proportion of discussion allocated to particularistic legislation & \nolinkurl{10.7910/DVN/NOMC0H} &  &  &  &  & $0.001591$ ($0.001001$) \\
\citet{garciamontoya2022} & County Democratic vote share (turnout in appendix) & \nolinkurl{10.7910/DVN/5TBFXL} &  &  &  &  &  \\
\citet{baral2025} & Party vote shares (three outcomes) & \nolinkurl{10.7910/DVN/J8BBJB} &  &  &  &  &  \\
\citet{foos2022} & Sun readership and support for leaving the EU & \nolinkurl{10.7910/DVN/NYPOQD} &  &  &  &  &  \\
\citet{morris2023} & Voter turnout & \nolinkurl{10.7910/DVN/VDQF6I} &  &  &  &  &  \\
\citet{hainmueller2019} & Ordinary naturalization rate & \nolinkurl{10.7910/DVN/T8OYHT} &  &  &  &  &  \\
\citet{pond2020} & Monthly stock return & \nolinkurl{10.7910/DVN/HI1CUP} &  &  &  &  &  \\
\citet{pierskalla2020} & Promotion & \nolinkurl{10.7910/DVN/8L1SHV} &  &  &  &  &  \\
\citet{morris2025} & County-level racial turnout gap & \nolinkurl{10.7910/DVN/XFNP4H} &  &  &  &  &  \\
\citet{anzia2011} & Federal discretionary spending &  &  &  &  &  &  \\
\citet{carnegie2014} & Log Imports (industry level) &  &  &  &  &  &  \\
\citet{truex2014} & ROA and operating profit margin (MARGIN) &  &  &  &  &  &  \\
\citet{beazer2015} & ECONOMIC GROWTH (GDP growth) &  &  &  &  &  &  \\
\citet{margalit2013} & Support for expanding welfare spending &  &  &  &  &  &  \\
\end{longtable}}

\FloatBarrier
\vspace{3em}
{%
\bibliographystyleSM{apsr}
\bibliographySM{references,refs_census}
\par}
\end{document}